\documentclass[aps,prl,reprint,amsmath,amssymb,floatfix,nofootinbib,superscriptaddress]{revtex4-2}
\usepackage[T1]{fontenc}
\usepackage{lmodern,microtype,graphicx,mathrsfs,amsthm}
\usepackage[unicode,colorlinks,allcolors=blue]{hyperref}
\hypersetup{pdftitle={Quantization Law for Magic Angles in Chiral Twisted Bilayer Graphene}}
\newcommand{\ii}{\mathrm i}
\newcommand{\dd}{\,\mathrm d}
\newcommand{\Real}{\operatorname{Re}}

\newcommand{\ev}[1]{\langle#1\rangle}

\newtheorem{theorem}{Theorem}

\renewcommand{\leq}{\leqslant}
\renewcommand{\le}{\leqslant}

\renewcommand{\geq}{\geqslant}
\renewcommand{\ge}{\geqslant}

\begin{document}
\title{Quantization Law for Magic Angles in Chiral Twisted Bilayer Graphene}

\author{Kangle Li}
\email{lklmr123@gmail.com}
\affiliation{Department of Physics, National University of Singapore, 117551, Singapore}

\author{Zi-Ting Sun}
\email{zsunaw@connect.ust.hk}
\affiliation{RIKEN Center for Emergent Matter Science (CEMS), Wako, Saitama 351-0198, Japan}

\begin{abstract}
In the chiral continuum model of twisted bilayer graphene, the two central bands become exactly flat at special twist angles known as magic angles. We prove that infinitely many magic angles accumulate at zero and that their reciprocals are asymptotically equally spaced. We describe their distribution in terms of the dimensionless coupling \(t\), which grows as the inverse twist angle near alignment.
Starting at zero, we divide the positive coupling axis into equal intervals whose width is set by a geometric integral of the moiré potential. Each open interval contains exactly one magic coupling, and no endpoint is magic. Every such coupling is algebraically simple and gives two independent zero-energy states per spin and valley at every Bloch momentum. At large index the couplings approach the interval midpoints from below, with an explicit inverse-index correction. Under small symmetry-preserving analytic changes of the moiré potential, the interval width can change, but each interval still contains one coupling and the asymptotic location law persists.
\end{abstract}
\maketitle

\textit{Introduction.---}A small twist between two graphene sheets can narrow the moiré bands near charge neutrality~\cite{Lopes2007,SuarezMorell2010,BM}.
{Photoemission near the first magic angle reveals a band so flat~\cite{Utama2021,Lisi2021}
that interactions can determine the ground state~\cite{Koshino2018,Po2018,Kang2019,Bultinck2020}.
Tunneling spectroscopy and momentum-resolved tunneling measurements reveal how interactions reshape the bands as filling varies~\cite{Kerelsky2019,Xie2019,Choi2019,Xiao2026}.
Transport experiments reveal a correlated insulator at half filling~\cite{Cao2018} and superconductivity at nearby fillings~\cite{CaoSC2018,Yankowitz2019,Lu2019}.}
In the noninteracting chiral model, where tunneling connects only opposite sublattices, both central bands become exactly flat at a sequence of twist angles~\cite{TKV}.
What determines the sequence of magic angles as the two graphene sheets approach alignment?

\begin{figure}[thb]
\centering
\includegraphics[width=\columnwidth]{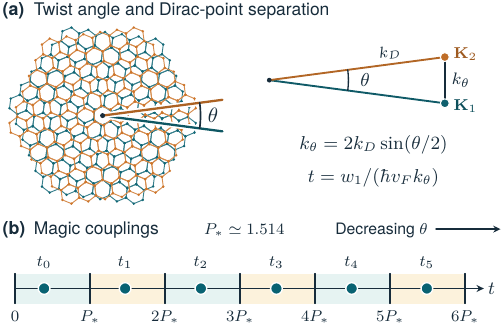}
\caption{\label{l:figure}From twist angle to magic couplings.
(a) The two colors identify the graphene layers and their Dirac points \(\mathbf K_1\) and \(\mathbf K_2\) in the same valley. As the twist angle \(\theta\) decreases, the separation \(k_\theta\) shrinks and \(t\) increases. The angle is exaggerated for clarity.
(b) For the three-wave potential, each shaded phase cell of width \(P_*\) contains exactly one magic coupling. Dots mark the centers of the certified disks enclosing \(t_0,\ldots,t_5\) (SM Sec.~S4.4.2).}
\end{figure}

At small twist angles \(\theta\), the dimensionless ratio \(t\) of the tunneling amplitude to the kinetic-energy scale grows as \(1/\theta\) [Fig.~\ref{l:figure}(a)]. When both central bands have zero energy at every crystal momentum, we call \(\theta\) a \emph{magic angle} and the corresponding \(t\) a \emph{magic coupling}. For the standard three-wave moiré potential, the first positive magic coupling is simple and lies in \((0.583,0.589)\)~\cite{BHZintegrability,WL}, and numerical calculations reveal a striking regularity in the sequence of magic couplings~\cite{TKV,BEWZ}. Their spacing approaches \(1.515\) near the thirteenth coupling~\cite{BEWZ}, whereas semiclassical theory yields \(1.47\)~\cite{WKB} and a proposed quantization rule predicts \(3/2\)~\cite{NLN,navarrolabastida2026theorymagicanglestwisted}. What fixes the limiting spacing? Can one exclude additional returns to flatness between the predicted ones?

In this work, we resolve the asymptotic quantization problem posed by Zworski~\cite{BHZintegrability, Zsurvey}. We prove that infinitely many magic angles accumulate at zero and determine the exact limiting spacing of the corresponding magic couplings.
Starting at zero, we divide the positive coupling axis into equal intervals of width \(P_*\) set by the moiré potential. We call such intervals the \emph{phase cells}.
We show that every phase cell contains exactly one magic coupling and that none lies at an endpoint [Fig.~\ref{l:figure}(b)]. Moreover, as the coupling index grows, the magic couplings approach the midpoints of their intervals from below, fixing their limiting spacing at \(P_*\) (for the three-wave potential this is approximately \(1.514\)).
Both the count and the approach to the midpoints persist under small symmetry-preserving analytic perturbations, even as the numerical value of \(P_*\) varies.

\emph{Model and spectrum.}---We work at fixed spin and valley. At twist angle \(\theta\) the Dirac points of the layers are separated in momentum by \(k_\theta=2k_D\sin(\theta/2)\), where \(k_D\) is the magnitude of a monolayer Dirac wavevector. For intersublattice tunneling amplitude \(w_1\) and monolayer Fermi velocity \(v_F\), let \(t=w_1/(\hbar v_F k_\theta)\) be the coupling.

To describe the spatial dependence of interlayer tunneling, we write \(z=x+\ii y\) in rescaled units and let \(\Gamma=\mathbb Z+\omega\mathbb Z\) be the moiré lattice, with \(\omega=e^{2\pi\ii/3}\). The dimensionless moiré potential is denoted as \(P(z,\bar z)\).
With \(k=2\pi/3\), we take the standard three-wave potential $P_0(z,\bar z)$ of the chiral Bistritzer--MacDonald model~\cite{BM,TKV,BEWZ} and its perturbations $P(z,\bar z)$,
\[
 P=P_0+g,\qquad P_0(z,\bar z)=\sum_{\mu^3=1}\mu\,e^{\ii k(z\bar \mu+\bar z \mu)},
\]
where \(g\) preserves the translation, threefold rotation and mirror symmetries of \(P_0\). We measure the strength of $g$ by the analytic norm \(\|g\|_{\varsigma}^2=\sum_\nu|\widehat g_\nu|^2 e^{2\varsigma|\nu|}\) with a fixed, sufficiently large weight parameter \(\varsigma\) and $\widehat g_\nu$ the Fourier components of $g$. Section~S1.1 of the Supplemental Material (SM) specifies the symmetry laws and allowed frequencies~\cite{SM}.

The two tunneling entries \(P(z,\bar z)\) and \(Q(z,\bar z)=P(-z,-\bar z)\) couple the layers within the chiral block
\begin{equation}\label{l:model}
D_{P,t}=\partial_{\bar z}+ktV_P(z,\bar z),\qquad
 V_P=\begin{pmatrix}0&P\\Q&0\end{pmatrix}.
\end{equation}
Here \(\partial_{\bar z}=(\partial_x+\ii\partial_y)/2\). The Hamiltonian has off-diagonal blocks \(D_{P,t}\) and \(D_{P,t}^{\dagger}\). We call a real or complex \(t\) magic when \(D_{P,t}\) has a zero mode at every Bloch momentum, namely $D_{P,t}s(z,\bar z) = 0$ for two-component spinor $s = (s_1, s_2)^{\mathsf T}$ at each Bloch momentum. On the physical plane, we abbreviate \(s(z,\bar z)\) to \(s(z)\), without assuming that \(s\) is holomorphic.

Next we consider momentum and Bloch boundary conditions. We take \(\mathbf p\) modulo the reciprocal lattice \(\Gamma^*\). Under translation by \(\gamma=m+n\omega\in\Gamma\), both $s_1 $ and $ s_2$ acquire the Bloch phase \(\rho(\gamma)=e^{\ii\mathbf p\cdot\gamma}\), and $s_2$ acquires an additional phase \(\chi(\gamma)=\omega^{m+n}=e^{-2\ii k\Real\gamma}\). Thus a spinor \(s(z)\) in either chiral sector satisfies
\[
 s(z+\gamma)=\rho(\gamma)U_\gamma s(z),\qquad
 U_\gamma=\operatorname{diag}(1,\chi(\gamma)).
\]
Zero modes persist for all \(t\) at the \emph{protected}
momenta \(\mathbf p=0\) (\(\rho=1\)) and \((2k,0)\)
(\(\rho=\chi^{-1}\)). At all other momenta they occur
precisely at magic couplings~\cite{BEWZ,Fine}.

To study the multiplicity of magic couplings, we rewrite the zero-mode equation as an eigenvalue problem. At each
\emph{unprotected} momentum, both layer phases in $\rho(\gamma)U_\gamma$ exclude the
constant Fourier mode, so \(\partial_{\bar z}\) is invertible.
In particular, at \(\mathbf p=(-2k,0)\) (\(\rho=\chi\)) and \(t\ne0\),
the zero-mode equation becomes \(K_Ps=\lambda s\), where
\(K_P=\partial_{\bar z}^{-1}V_P\) is compact and
\(\lambda=-1/(kt)\). The dimension of \(\ker(K_P-\lambda I)\)
counts independent zero modes of \(D_{P,t}\) at this momentum.
Since \(K_P\) need not be Hermitian, the generalized eigenspace
\(\ker[(K_P-\lambda I)^m]\) for sufficiently large \(m\)
can be larger~\cite{Deg}. Its dimension is the
\emph{algebraic multiplicity} of \(t\). We call a magic coupling
\emph{algebraically simple} if this dimension is one. Physically, it implies that there is exactly one pair of zero-energy flat bands per spin and valley.

\begin{figure*}[t]
\centering
\includegraphics[width=\textwidth]{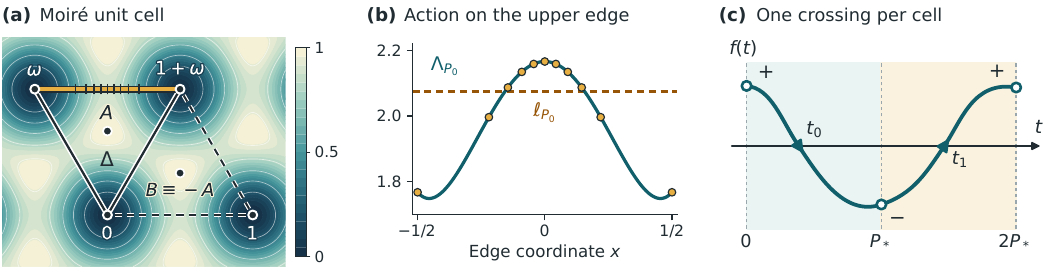}
\caption{\label{l:geometry}From moiré geometry to magic couplings for \(P=P_0\). (a) The four AA sites bound a moiré cell. Solid lines enclose \(\Delta\), and dashed lines complete the cell. The two triangles are centered at the stacking sites \(A\) and \(B\equiv -A\pmod{\Gamma}\). Color shows the tunneling intensity \((|P|^2+|Q|^2)/9\). Ticks divide the gold edge into ten intervals of equal harmonic measure at \(A\). (b) Dots mark the values of $\Lambda_{P_0}(z)$
[Eq.~\eqref{eq:Lambda}] at the ticks in (a). Its weighted mean \(\ell_{P_0}\) (dashed) sets \(P_*=\pi/\ell_{P_0}\). (c) Schematic of \(f(t)\) [Eq.~\eqref{l:scalar}]. Open circles indicate signs at cell boundaries and arrows show crossing directions. The vertical scale is arbitrary.}
\end{figure*}

\emph{Quantization law.}---To determine the full sequence on the positive real axis~\cite{Zsurvey}, we follow the relative propagation phase \(t\ell_P\) of the two eigenmodes of \(V_P\). The coefficient \(\ell_P>0\) is a geometric integral of the moiré potential [Eqs.~\eqref{eq:Lambda},\eqref{l:action} and Fig.~\ref{l:geometry}(a,b)]. Across each phase cell introduced above, the relative propagation phase \(t\ell_P\) increases by \(\pi\). The cell width is therefore \(P_*(P)=\pi/\ell_P\).
We consider moiré potentials \(P\) that preserve the symmetries of \(P_0\) and satisfy \(\|P-P_0\|_{\varsigma}<\varepsilon\) for sufficiently small \(\varepsilon>0\).
Let \(N_P(R)\) count the positive real magic couplings at most \(R\).

\begin{theorem}\label{l:real}
There is an open ball around \(P_0\) in this analytic symmetry class on which the following hold for every \(P\).
\begin{enumerate}

\item\par\noindent\textup{Count and multiplicity.}
For every integer \(n\ge0\), the open cell \((nP_*,(n+1)P_*)\) contains exactly one magic coupling \(t_n(P)\), and \(nP_*\) is nonmagic. Each \(t_n(P)\) is algebraically simple and gives exactly two independent zero-energy Bloch states at every momentum, one for each chiral block. For all \(R\ge0\),
\begin{equation}\label{l:count}
 N_P(nP_*)=n,\qquad |N_P(R)-R/P_*|<1.
\end{equation}

\item\par\noindent\textup{Bandwidth.}
As \(t\to t_n\) along the real axis with \(n\) fixed,
the bandwidth of either central band satisfies
\[
 \operatorname{BW}_P(t)=C_n(P)|t-t_n|+O((t-t_n)^2),
 \quad C_n(P)>0.
\]

\item\par\noindent\textup{Location.}
With \(\nu_n=n+1/2\), there is a continuous coefficient \(\gamma_{\rm mid}(P)\in(-0.08985,-0.08187)\) such that as \(n\to\infty\), uniformly on the ball,
\begin{equation}\label{l:root}
 t_n(P)=P_*(P)\nu_n+\frac{\gamma_{\rm mid}(P)}{\nu_n}+O\!\left(\frac{\log(2+n)}{\nu_n^2}\right).
\end{equation}
For \(P=P_0\), \(P_*=1.514208631\ldots\).
\end{enumerate}
\end{theorem}
Equal spacing is no longer visible numerically for a symmetry-preserving second harmonic of strength comparable to $P_0$~\cite{BEWZ}, whereas our Theorem~\ref{l:real} shows that it survives when the perturbation is sufficiently small.

To translate the spacing back to twist angles, subtract consecutive instances of Eq.~\eqref{l:root} to obtain \(t_{n+1}-t_n=P_*+O(\log n/n^2)\). At fixed \(w_1,v_F,k_D\), the corresponding angle is \(\theta_n=2\arcsin[w_1/(2\hbar v_F k_Dt_n)]\) whenever the argument is at most one. Thus \(\theta_n-\theta_{n+1}\sim w_1/(\hbar v_F k_D P_*\nu_n^2)\), while the reciprocals become equally spaced in the limit,
\[
 \lim_{n\to\infty}\left(\frac{1}{\theta_{n+1}}-\frac{1}{\theta_n}\right)
 =\frac{\hbar v_F k_D P_*}{w_1}.
\]

\emph{Proof outline.}---We first show that \(t\) is magic
if and only if a zero mode at \(\mathbf p=0\) vanishes at
a specific stacking site. We then express this condition
as \(f(t)=0\) for a real scalar function \(f\). By examining
the sign of \(f\) at the cell boundaries and its slope at
each zero, we show that every phase cell contains exactly
one simple zero \(t_n\). We use \(f'(t_n)\ne0\) to prove
that \(t_n\) is algebraically simple and that the bandwidth
grows linearly with \(|t-t_n|\). Finally, we expand \(f(t)\)
for large \(t\) to locate the zeros relative to the cell
midpoints and determine the asymptotic spacing of the
magic couplings.

\emph{Detecting flatness from a single site.}---For every \(t\),
threefold rotation symmetry guarantees a \emph{protected} zero
mode \(s\) at \(\mathbf p=0\) with \(s(\omega z)=s(z)\)~\cite{TKV,Fine}.
The coupling \(t\) is magic if and only if both components of
\(s\) vanish at the same point~\cite{Deg} (See Appendix~\ref{app:flatness}
of the End Matter for a self-contained discussion). Thus we need to search for a zero of $s$ in the plane.

We choose \(s\) analytic in \(t\) and impose mirror
symmetry \(s(z)=J\overline{s(-\bar z)}\) for real \(t\),
where \(J=\operatorname{diag}(1,-1)\).
Rotation and reflection reduce the search to one of six
equilateral sectors of a moiré hexagon, with vertices congruent
to \(0,\pm A\) modulo \(\Gamma\), where \(A=\ii/\sqrt3\). In SM Appendix~A we construct a holomorphic function \(\mathcal A(z)\) from \(s(z)\) and its lattice translate \(s(z+1)\). Since \(s(z+1)=U_{1}s(z)\), $s(z)$ and $s(z+1)$ have the same zeros. By construction, a zero of \(s\) of order \(m\) gives a zero of \(\mathcal A\) of order at least \(2m\). On the other hand, we prove that \(\mathcal A\) has strictly positive real part in the interior of the equilateral sector and therefore cannot vanish there. Thus any common zero of \(s\) must lie on the boundary.

We next show that such a zero can occur only at a vertex. Suppose \(\mathcal A\) has a zero of order \(n\ge 2m\) at a boundary point \(z_0\). Near \(z_0\), its leading term is proportional to \((z-z_0)^n\). As the direction of \(z-z_0\) varies over the interior angle \(\alpha\), the phase of this term changes by \(n\alpha\). Since \(\mathcal A\) takes values in the right half-plane, this change cannot exceed \(\pi\). Hence
\[
2m\alpha\le n\alpha\le\pi.
\]
On an open edge, \(\alpha=\pi\), which rules out a zero of $s$. At a vertex, \(\alpha=\pi/3\), which allows only a simple zero of \(s\).

It remains to distinguish the three vertices \(0,\pm A\). At a zero of \(s\), the zero-mode equation gives \(\partial_{\bar z}s=-ktV_Ps=0\). A simple zero therefore requires \(\partial_zs\ne0\). However, rotation and translation symmetries force \(\partial_zs(0)=\partial_zs(A)=0\), leaving \(-A\) as the only possible common zero modulo \(\Gamma\) (SM Appendix A).

Since \(s_2(\pm A)=0\) by symmetry and \(s(A)\ne0\), we
normalize \(s(A)=e_1=(1,0)^{\mathsf T}\). Mirror symmetry
makes \(F(t)\equiv s_1(-A;t)\) real, and \(t\) is magic
precisely when \(F(t)=0\). The unique simple zero of \(s\)
then gives one zero mode per chiral block at every
momentum~\cite{Deg}.

\emph{Recovering the amplitude from the boundary.}---Let
\(\Delta\) be the triangle of AA sites \(0,\omega,1+\omega\)
centered at \(A\) [Fig.~\ref{l:geometry}(a)]. Although \(-A\) lies outside \(\Delta\), we can recover \(F(t)\) from a zero mode at the center \(A\). Indeed, the partner spinor \(u(z)=\sigma_y s(-z)\), where \(\sigma_y\) is the Pauli matrix, also satisfies \(D_{P,t}u=0\) and has \(u_2(A)=\mathrm i F(t)\). By the mean-value property, the value of a holomorphic function at \(A\) is a weighted average of its boundary values. To exploit this property, we transform both \(s\) and \(u\) into holomorphic functions while preserving their values at \(A\).

At fixed \(z\), let $T_z(\tau,\tau_0)$ be the $2\times 2$ matrix satisfying \(\partial_\tau T_z=-ktV_P(z,\tau)T_z\) with $T_z(\tau_0,\tau_0)=I_2$. Here $V_P(z,\tau)$ is obtained from $V_P(z,\bar z)$ replacing $\bar z$ by a complex variable $\tau$. We choose a holomorphic endpoint \(\tau_*(z)\) with \(\tau_*(A)=\bar A\). We call $T_z(\tau,\tau_0)$ a transfer matrix and abbreviate $T_z(\tau_*(z),\bar z) = T$.
Since \(\tau_*(z)\) is holomorphic, by $\partial_\tau(T_z(\tau_1,\tau)T_z(\tau,\tau_0))=0$ we can derive
\(\partial_{\bar z}T=ktTV_P(z,\bar z)\). For either solution \(u\), the zero-mode equation then gives
\[
\partial_{\bar z}(Tu)
=(\partial_{\bar z}T)u+T\partial_{\bar z}u=0.
\]
Thus \(h=Ts(z)\) and \(h^\sharp=T\sigma_y s(-z)\) are holomorphic in \(\Delta\). Since \(\tau_*(A)=\bar A\), we have \(T(A)=I_2\), so both transferred spinors preserve their values at \(A\).

On the three edges of triangle $\Delta$, mirror, rotation and translation symmetries together with $\det T=1$ give $W^{-1}h = -\sigma_y \overline{h^\sharp}$, where $W = T J T^\dagger$ (SM Sec. S2.2.1).

To extract the center value, map the unit disk ($|\zeta|\leq 1$) conformally to \(\Delta\) by \(z(\zeta)\) with \(z(0)=A\). Let \(\mathsf P_+\) be a projection preserving only the nonnegative Fourier modes of a two-component function on the unit circle,
\[
\mathsf P_+\left(\sum_{n\in\mathbb Z}\psi_n\zeta^n\right)
=\sum_{n\geq0}\psi_n\zeta^n,\qquad |\zeta|=1.
\]
Note that $h^\sharp(z(\zeta))=\sum_{n\geq0}a_n\zeta^n$, and $a_0=h^\sharp(A)=\sigma_ys(-A) = iF(t)e_2$ by the mean-value property. Hence under projection we get
\begin{equation}\label{eq:edge_identity}
    \mathsf{P}_+(W^{-1}h) = \mathsf P_+(-\sigma_y \overline{h^\sharp}) = -\sigma_y \overline{a_0}= F(t) e_1.
\end{equation}
To recover $F(t)$, we study $W$ and boundary values of $h$ in the following paragraphs.

To understand how \(W\) depends on \(t\), we follow the two eigenmodes of \(V_P\) along the transfer path. Their eigenvalues \(\pm\sqrt{PQ}\) give propagation factors \(e^{\mp\mathrm i tu}\), where \(du=-\mathrm i k\sqrt{PQ}\,d\tau\). As the eigenvectors vary along the path, amplitude can pass from one mode to the other. We refer to this effect as mode mixing. In computing \(W\), we can choose the transfer paths and endpoints so that the phase accumulation $u$ reaches the same value \(u_*=\ell_P/2\) along all three edges of $\Delta$ (SM Secs.~S2.2–S2.4). The relative propagation phase \(t\ell_P\) (of the two eigenmodes) is therefore independent of position along the boundary.

We now use Eq.\eqref{eq:edge_identity} to turn the magic condition into a real scalar equation. Define an inner product $\ev{a,b} = \frac{1}{2\pi}\int_0^{2\pi} a(e^{i\theta})^\dagger b(e^{i\theta})d\theta$. Then $\ev{h, W^{-1}h} = F(t)\ev{h,e_1} = F(t)$ because $h(z)$ on unit circle has only non-negative modes and $\ev{h,e_1}=1$.
We further express $h$ in the eigenbasis of $V_P(z,\tau_*(z))$. Concretely, let $Z$ be the matrix of column eigenvectors of $V_P$, which are chosen to depend holomorphically on \(\zeta\) and normalized so that \(\det Z=\zeta\) (SM Sec. S2.5). Although $h$ is holomorphic, its coefficients in this basis have a simple pole at $\zeta=0$, where the two eigenvectors coalesce, as can be seen from $Z^{-1}=\operatorname{adj}(Z)/\zeta$ with $\operatorname{adj}(Z)$ the adjugate. If we write $h = \lambda_Z^{-1} Z \tilde\psi$ with a normalization constant $\lambda_Z$, then by the holomorphicity of $h$, we can write
\[
\tilde\psi=v+\eta,\qquad
v=\frac{\zeta^{-1}}{\sqrt2}(1,-1)^{\mathsf T},
\qquad \mathsf{P}_+\eta=\eta.
\]
Since \((1,-1)^{\mathsf T}\) lies in the kernel of \(Z(0)\), the $\zeta^{-1}$ term vanishes in \(Zv\).
Let $M = Z^\dagger W^{-1} Z$. Following Eq.~\eqref{eq:edge_identity}, we have identity ${\mathsf P}_+(M\tilde\psi) = \lambda_Z\mathsf P_+(Z^\dagger W^{-1} h ) = 0$, because $Z^\dagger\cdot W^{-1}h=Z(0)^\dagger F(t)e_1 + ({\text{negative Fourier modes}})$ and $Z(0)^\dagger e_1=0$.
Using \(Z\tilde\psi=\lambda_Z h\) and
\(F(t)=\ev{h,W^{-1}h}\), we obtain
\begin{equation}\label{l:scalar}
 f(t)\equiv\ev{\tilde\psi,M\tilde\psi}
 =|\lambda_Z|^2F(t),
\end{equation}
where \(\lambda_Z\ne0\) is independent of \(t\)
(SM Sec.~S2.5).
We thus obtain the desired scalar equation \[
\boxed{t\text{ is magic}\quad\Longleftrightarrow\quad f(t)=0.}
\]

\emph{One magic coupling per cell.}---At large \(t\), the relative propagation phase accumulates rapidly along the transfer path, suppressing the net mixing between the two eigenmodes. So the mode mixing is negligible. The two modes then propagate independently with phase factors \(e^{\mp\mathrm i tu_*}\), giving \(M\approx J_t=-D_tSD_t^\dagger\), where \(D_t=e^{-\mathrm i tu_*J}\) and \(S=\sigma_x\) interchanges the two modes. Since \(J_t\) preserves Fourier modes, \(\eta\approx0\), and the opposite phases combine to give \(f(t)\approx\langle v,J_tv\rangle=\cos(t\ell_P)\). So at large $t$, $f(t)=0$ asymptotically gives uniformly distributed zeros $(n+\frac{1}{2})\frac{\pi}{\ell_P}$.

Even with mixing, two properties of this cosine suffice to fix the count [Fig.~\ref{l:geometry}(c)],
\begin{equation}\label{eq:sign}
 (-1)^nf(nP_*)>0,\quad f'(t)\sin(t\ell_P)<0\quad(f(t)=0).
\end{equation}
The first inequality gives opposite signs at consecutive cell boundaries, forcing at least one zero. The second forces \(f\) to cross downward at every zero in an even cell and upward at every zero in an odd cell. Two consecutive crossings would have opposite directions, so no cell can contain a second zero.

Both inequalities in Eq.~\eqref{eq:sign} follow from
a single condition,
\begin{equation}\label{l:cross}
 f(t)\cos(t\ell_P)
 -\frac{f'(t)}{\ell_P}\sin(t\ell_P)>0.
\end{equation}
Without mode mixing, the left-hand side is simply
\(\cos^2(t\ell_P)+\sin^2(t\ell_P)=1\).
At a cell boundary, the second term vanishes,
leaving the required sign of \(f(t)\). At a zero of
\(f(t)\), only the second term survives, fixing the
crossing direction. To understand why this inequality survives mode mixing, we separate the propagation phases by writing
\(M=D_tHD_t^\dagger\), where \(H=-S\) in the absence
of mixing. Since \(\mathsf P_+(M\tilde\psi)=0\),
differentiating \(f(t)\) gives
\(f'(t)=\langle\tilde\psi,(\partial_tM)\tilde\psi\rangle\).
The slope thus receives contributions from both the
advance of the relative propagation phase and the
variation of \(H\) with \(t\).
At large \(t\), mode conversion at different points
along the transfer path carries rapidly oscillating
relative phases, leading to destructive interference.
We show that the contribution from \(\partial_t H\)
is sufficiently small to preserve the positivity
in Eq.~\eqref{l:cross}, even at finite coupling
(SM Sec.~S3.1).

For \(P_0\), we establish Eq.~\eqref{l:cross} in two
overlapping coupling ranges, by interval arithmetic for \(0\le t\le9.5\) and by exploiting oscillatory cancellation for \(t\ge9\) (SM Secs. S3.1 and S4.2–S4.3). The two methods use different transfer endpoints and bases, but Eq.~\eqref{l:scalar} ensures that both scalar functions are positive, \(t\)-independent multiples of \(F(t)\). Both estimates persist under sufficiently small symmetry-preserving perturbations of \(P_0\), establishing exactly one magic coupling per phase cell.

\emph{Algebraic simplicity and bandwidth.}---The matrix
\(\mathcal F=[s(z),\sigma_y s(-z)]\) preserves the Bloch
boundary conditions at every momentum. Its determinant is
holomorphic and periodic, hence equal to its value
\(\ii F(t)\) at \(A\). Both columns solve the zero-mode
equation, so \(D_{P,t}(\mathcal F \phi)=\mathcal F\partial_{\bar z}\phi\) for an arbitrary spinor $\phi$.
At any unprotected momentum, away from magic couplings,
\[
 D_{P,t}^{-1}=\mathcal F\partial_{\bar z}^{-1}\mathcal F^{-1}
 =\frac{\mathcal F\partial_{\bar z}^{-1}\operatorname{adj}\mathcal F}
        {\ii F(t)}.
\]
Equations~\eqref{l:scalar} and~\eqref{eq:sign} give
\(F'(t_n)\ne0\), so $D_{P,t}^{-1}$ has at most a simple pole.
Since \(D_{P,t_n}\) has a zero mode, its inverse must diverge as \(t\to t_n\). Thus $D_{P,t}^{-1}$ has a simple pole. At \(\mathbf p=(-2k,0)\), the identity
\((I+ktK_P)^{-1}=I-ktD_{P,t}^{-1}V_P\) allows at most a
simple pole on the left. A generalized eigenvector outside
the one-dimensional eigenspace would force a pole of order
at least two, so \(t_n\) is algebraically simple (SM Sec.~S3.1.5).

The two central bands have energies $E_\pm = \pm\sigma_{\rm min}(D_{P,t})$ where $\sigma_{\rm min}$ denotes the smallest singular value. At every unprotected momentum, \(E_+ =\|D_{P,t}^{-1}\|^{-1}\) for \(t\ne t_n\) near \(t_n\),
so the simple pole implies the two bands split linearly in \(|t-t_n|\).
Since both bands remain pinned to zero energy at the two protected momenta, the bandwidth of either band is \(\max_{\mathbf p}E_+(\mathbf p,t)\). The gap to the remaining bands ensures that the quadratic correction is uniform in momentum, yielding the linear bandwidth law
(Appendix~\ref{app:bandwidth} of End Matter).

\emph{Location and spacing.}---Next, we discuss the location and spacing of magic couplings.
To locate each root of $f(t)=0$, we determine the leading
correction to the cosine due to mode mixing.
In the eigenbasis of \(V_P\), removing the propagation
factors \(e^{\mp\ii tu}\) leaves coupling terms
proportional to \(e^{\pm2\ii tu}\).
At large \(t\), their rapid oscillations allow us
to extract the leading correction by integration
by parts (SM Sec.~S3.2),
\begin{equation}\label{l:cos}
 f(t)=\cos(t\ell_P)+\frac{\kappa(P)}{t}\sin(t\ell_P)
 +O\!\left(\frac{1+\log t}{t^2}\right).
\end{equation}
The leading effect of mode mixing can therefore
be interpreted as a phase shift of
\(-\kappa(P)/t\) in the cosine.
Since each cell contains exactly one root, we obtain
\[
 t_n\ell_P-\frac{\kappa(P)}{t_n}
 =\pi\nu_n+O\!\left(\frac{\log t_n}{t_n^2}\right).
\]
Using \(P_*\ell_P=\pi\) gives Eq.~\eqref{l:root}
with \(\gamma_{\rm mid}(P)=\kappa(P)/\pi\).
Numerical integration with rigorous error bounds gives \(\gamma_{\mathrm{mid}}(P_0)<0\) (SM Sec. S4.1.4). By continuity, this sign persists under sufficiently small perturbations of \(P_0\).
Hence the magic couplings approach their cell
midpoints from below, and the spacings
converge to \(P_*\).

\emph{Computing the spacing.}---Finally,
we show how to calculate the limiting spacing
\(P_*=\pi/\ell_P\) directly from the moiré
potential $P$. Recall that we chose the transfer endpoint
\(\tau_*(z)\) to make the relative propagation phase
\(t\ell_P\) independent of the boundary position.
Although this construction requires solving for
\(\tau_*(z)\), the value of \(\ell_P\) can be obtained
using fixed endpoints alone.

Consider the upper edge of \(\Delta\), shared by two
triangles with centers \(A=\ii/\sqrt3\) and
\(B=2\ii/\sqrt3\) [Fig.~\ref{l:geometry}(a)].
For each \(z\) on this edge, we evaluate the phase
accumulation along the straight segment from \(\bar B\)
to \(\bar A\) in the \(\tau\)-plane,
\begin{equation}\label{eq:Lambda}
 \Lambda_P(z)=-\ii k\int_{\bar B}^{\bar A}
 \sqrt{P(z,\tau)Q(z,\tau)}\dd\tau,
\end{equation}
where we choose the square root with positive real part.
Reflection symmetry ensures that \(\Lambda_P(z)\)
is real, and threefold rotation extends it to the
other two edges. Although \(\Lambda_P(z)\) varies
along the boundary [Fig.~\ref{l:geometry}(b)], its
weighted average gives precisely \(\ell_P\).
Using the conformal map \(z(\zeta)\) introduced
above, we obtain
\begin{equation}\label{l:action}
 \ell_P=\frac{1}{2\pi}\int_0^{2\pi}
 \Lambda_P\bigl(z(e^{\ii\varphi})\bigr)\dd\varphi.
\end{equation}
To understand why this average gives \(\ell_P\),
let \(\delta u(z)\) denote the change in phase
accumulation upon moving the endpoint from
\(\bar A\) to \(\tau_*(z)\). Reflection contributes
the complex conjugate change, so that
\[
 \ell_P=\Lambda_P(z)+2\Real\delta u(z).
\]
Since \(\delta u(z)\) is holomorphic in \(\Delta\)
and vanishes at \(A\), its boundary average vanishes
by the mean-value property (SM Sec.~S2.2). For the three-wave potential \(P_0\), verified
quadrature gives \(\ell_{P_0}\simeq2.074742271\)
and hence \(P_*\simeq1.514208631\)
(SM Sec.~S4.1).

\emph{Discussion.}---The near periodicity of magic couplings has been observed numerically in the chiral model \cite{TKV}, and we show it originates from the accumulation of a relative propagation phase. The moiré potential sets the limiting spacing of magic couplings through this phase, while mode mixing shifts the magic couplings away from the cell midpoints. This distinction explains how a robust sequence of magic angles can coexist with sensitivity to microscopic details. A small symmetry-preserving perturbation that changes the limiting spacing by \(\delta P_*\) shifts the \(n\)th magic coupling by approximately \((n+1/2)\delta P_*\) at large \(n\), even though every return to flatness survives.

Our simplicity result can also allow perturbation theory beyond the chiral limit~\cite{BZnonchiral} to be applied at each magic angle. Whereas detuning the twist angle splits the central bands symmetrically about zero energy, weak tunneling between like sublattices shifts both bands equally to first order at each momentum. Retuning the twist angle therefore cannot remove this common dispersion to first order. Its dependence on the magic-angle index could help explain the greater sensitivity of higher magic angles to nonchiral tunneling~\cite{NPGN}.

\emph{Data availability.}---The archive \mbox{\texttt{verification.zip}} contains the verification code and logs (SM Sec.~S4.5~\cite{SM}), the data for Fig.~\ref{l:figure}(b), and the plotting script for Fig.~\ref{l:geometry}. Theorem~\ref{l:real} and Theorems S1–S3 of the Supplemental Material have been formally verified in Lean 4. The source code and verification instructions are available at the \href{https://github.com/kangle-morning/magic-angle-quantization-law}{GitHub repository}.
\begin{acknowledgments}
We thank Maciej Zworski for sharing his note on the spacing of magic angles. His energy estimate and relation between three lattice translates led to the geometric simplicity argument in the Supplemental Material.

\emph{AI Use Disclosure.} We have used GPT 6.2 Astra and Gemini Neon for the exploration of proofs and simplifications, assistance with manuscript preparation and figure production. The authors are responsible for the validity of all results in the manuscript.
\end{acknowledgments}

\emph{Note added.}---Near the end of this work, we learned that Ammari and Fu~\cite{AF} had independently proved that the three-wave potential \(P_0\) has infinitely many positive real magic couplings. Their proof uses a boundary operator on the Fourier lattice and leaves open the asymptotic spacing between consecutive magic couplings.

\interlinepenalty=10000\relax
\hypersetup{allcolors=red}
\bibliography{reference}

\interlinepenalty=0\relax
\hypersetup{allcolors=blue}
\clearpage
\section{End Matter}
\appendix
\setcounter{secnumdepth}{1}
\section{Detecting flatness at every momentum}\label{app:flatness}

\emph{The protected mode.}---We first show why a zero mode
survives at \(\mathbf p=0\) for every \(t\)~\cite{TKV,Fine}.
At \(t=0\) only the first layer admits a nonzero constant,
so the rotation-invariant spinor \(e_1=(1,0)^{\mathsf T}\)
spans the kernel of \(D_{P,0}\). To see why a mode survives
when we turn on tunneling, we restrict \(D_{P,t}\) to
rotation-invariant spinors \(\phi\). Since
\[
 (D_{P,t}\phi)(\omega z)=\omega(D_{P,t}\phi)(z),
\]
we take the target to consist of spinors \(u\) satisfying
\(u(\omega z)=\omega u(z)\). The only constant satisfying
this condition is zero. At \(t=0\), inverting
\(\partial_{\bar z}\) on the nonconstant Fourier modes
therefore gives a rotation-invariant solution for every
\(u\) in the target. Thus the restricted map has one zero
mode and its adjoint has none. The difference between these
counts, the Fredholm index, stays equal to one as \(t\)
varies because the tunneling term is compact from \(H^1\)
to \(L^2\) on a moiré cell. Hence at least one
rotation-invariant zero mode survives for every \(t\).
We can choose such a mode \(s\) to depend locally analytically
on \(t\) while remaining a nontrivial solution at every
coupling and respecting mirror symmetry for real \(t\)
(SM Secs.~S1.1 and S2.1).

\emph{Common zeros and flatness.}---A common zero of the two
components of \(s\) lets us change the Bloch phase while
preserving the local equation. Suppose \(s(z_0)=0\).
For any nontrivial Bloch phase \(\rho\), multiply \(s\) by a
meromorphic function \(\phi\) with
\(\phi(z+\gamma)=\rho(\gamma)\phi(z)\) and one simple pole
per cell at \(z_0\) modulo \(\Gamma\)~\cite{TKV,Fine,Deg}.
Away from the poles, \(D_{P,t}(\phi s)=(\partial_{\bar z}\phi)s=0\).
The common factor \(z-z_0\) in \(s\) cancels the pole
(SM Lemma~S2.1), giving a regular zero mode at the new
momentum. Since \(s\) itself supplies the mode for \(\rho=1\),
\(t\) is magic.

Conversely, suppose a zero mode \(u\ne0\) exists at
\(\mathbf p=(-2k,0)\), where \(\rho=\chi\)~\cite{PM,Deg}.
Since both columns of \([s,u]\) solve the zero-mode equation,
their determinant \(\mathcal W=\det[s,u]\) satisfies
\[
\begin{aligned}
 \partial_{\bar z}\mathcal W
 &=-kt\bigl(\det[V_Ps,u]+\det[s,V_Pu]\bigr)\\
 &=-kt(\operatorname{tr}V_P)\mathcal W=0.
\end{aligned}
\]
Thus \(\mathcal W\) is entire. Its periodic modulus makes it
bounded, hence constant by Liouville's theorem. Its translation
phase \(\chi^2\) forces this constant to vanish. If \(s\)
were nowhere zero, we could therefore write \(u=\phi s\).
By the product rule, \((\partial_{\bar z}\phi)s=0\), so
\(\phi\) would be entire. Its phase \(\chi\) would then
force \(\phi=0\) by the same argument, a contradiction.
Thus a common zero is necessary and sufficient for flatness.

At a magic coupling the number of common zeros per moiré cell,
counted with multiplicity, equals the number of independent
zero modes of \(D_{P,t}\) at each momentum~\cite{Deg}
(SM Sec.~S2.1). Without the rotation restriction, \(D_{P,t}\)
has index zero, so its adjoint has equally many zero modes.

\emph{Location and order of the zero.}---We now take \(t\)
real and \(P\) as in Theorem~\ref{l:real}. Since \(J\) maps
solutions at \(t\) to solutions at \(-t\), we may assume
\(t\ge0\).
Rotations and the reflection \(z\mapsto-\bar z\) carry the
triangle with vertices \(0\) and
\(z_\pm=-1/2\pm\ii/(2\sqrt3)\) onto the six sectors of a
hexagonal moiré cell. Here \(z_-=\omega A=A+\omega^2\)
and \(z_+=-A+\omega\).

Using the transfer matrix of the main text, set
\(G(z)=(1,\ii)T_z(0,\bar z)s(z)\). This function is
holomorphic. In SM Appendix~A we construct a nonvanishing
holomorphic factor \(c(z)\) such that
\[
 \mathcal A(z)=c(z)G(z)G(z+1)
\]
has nonnegative real part on the boundary of the sector,
strictly positive somewhere. The minimum principle gives
\(\Real\mathcal A>0\) in the interior. If \(s\) has a common
zero of order \(m\) at \(z_0\), then \(s(z+1)=U_1s(z)\)
has the same zero. Each factor \(G(z)\) and \(G(z+1)\)
therefore vanishes to order at least \(m\) there.

Such a zero must lie on the boundary. If \(\mathcal A\)
vanishes to order \(n\) at \(z_0\), its leading term along
\(z=z_0+r e^{\ii\theta}\) is \(a r^n e^{\ii n\theta}\)
with \(a\ne0\). Its real part must be nonnegative for
every inward direction. As \(\theta\) ranges over the
interior angle \(\alpha\), the phase changes by \(n\alpha\),
so \(2m\alpha\le n\alpha\le\pi\). On an open edge
\(\alpha=\pi\), which is impossible for \(m\ge1\).
At a vertex \(\alpha=\pi/3\), so \(m=1\).

To distinguish the vertices, take \(z_0=0,\pm A\) and
write \(\gamma=\omega z_0-z_0\in\Gamma\). Rotation and
translation give
\[
 s(z_0+h)=U_\gamma s(z_0+\omega h).
\]
At \(z_0=\pm A\) we have \(\gamma=\pm\omega^2\) and
\(\chi(\gamma)=\omega^{\pm1}\), so setting \(h=0\) gives
\(s_2(\pm A)=0\). At a simple zero, the
zero-mode equation gives \(\partial_{\bar z}s(z_0)=0\),
hence \(s(z_0+h)=hv+O(|h|^2)\) with \(v\ne0\). Comparing
linear terms yields \(v=\omega U_\gamma v\).
At \(0\) and \(A\) the matrices \(\omega U_\gamma\) are
\(\omega I_2\) and \(\operatorname{diag}(\omega,\omega^2)\),
respectively. Neither admits a nonzero fixed vector.
At \(-A\) the matrix is \(\operatorname{diag}(\omega,1)\),
so only the second component can have a nonzero linear term.
Since rotation and reflection preserve \(-A\) modulo
\(\Gamma\), this is the only possible common zero in the
entire cell.

\section{Splitting of the central bands}\label{app:bandwidth}

Fix \(P\) and \(n\) and let \(\delta=t-t_n(P)\) be real.
Write \(E_\pm(\mathbf p,t)\) for the two central energies,
ordered so that \(E_+=-E_-\ge0\).

\emph{A simple pole at each unprotected momentum.}---The two
columns of \(\mathcal F=[s(z),\sigma_y s(-z)]\) have Bloch
phases \(1\) and \(\chi^{-1}\), respectively, since
\(\sigma_y U_{-\gamma}=\chi(\gamma)^{-1}U_\gamma\sigma_y\).
Hence
\[
 \mathcal F(z+\gamma)=U_\gamma\mathcal F(z)U_\gamma^{-1}.
\]
If \(u(z+\gamma)=\rho(\gamma)U_\gamma u(z)\), then
\(\mathcal F u\) obeys the same boundary condition. The
columns themselves supply zero modes at the two protected
momenta. At every other momentum, \(\partial_{\bar z}\)
is invertible.

As in Appendix~\ref{app:flatness}, \(\operatorname{tr}V_P=0\)
makes \(\det\mathcal F\) holomorphic. The translation law
makes it periodic. Since \(s(A)=e_1\) and
\(s(-A)=F(t)e_1\), its constant value is \(\ii F(t)\).
The numerator in the inverse formula in the main text
depends analytically on \(t\). Since \(F'(t_n)\ne0\), the
inverse has at most a simple pole. The singularity cannot
be removable because \(D_{P,t_n}\) has a nontrivial kernel.
Thus
\[
 D_{P,t}^{-1}=\frac{R_n(\mathbf p)}{\delta}+O(1),
 \qquad R_n(\mathbf p)\ne0.
\]
Squaring the chiral Hamiltonian gives diagonal blocks
\(D_{P,t}^\dagger D_{P,t}\) and \(D_{P,t}D_{P,t}^\dagger\).
Thus \(E_+\) is the smallest singular value of \(D_{P,t}\).
For \(\delta\ne0\) sufficiently small, the \(L^2\) operator
norm gives
\[
 E_+(\mathbf p,t)=\|D_{P,t}^{-1}\|^{-1}
 =\frac{|\delta|}{\|R_n(\mathbf p)\|}+O_{\mathbf p}(\delta^2).
\]

\emph{Why the coupling is simple.}---By Appendix~\ref{app:flatness},
the eigenspace of \(K_P\) at \(\lambda_n=-1/(kt_n)\) is
one-dimensional. A larger generalized eigenspace would
contain \(u_0\ne0\) and \(u_1\) with
\[
 (K_P-\lambda_n I)u_0=0,\qquad
 (K_P-\lambda_n I)u_1=u_0.
\]
Inverting on their span gives
\[
 (I+ktK_P)^{-1}u_1
 =\frac{u_1}{1-t/t_n}
 -\frac{kt\,u_0}{(1-t/t_n)^2}.
\]
On the other hand, \(D_{P,t}=\partial_{\bar z}(I+ktK_P)\)
gives
\[
 (I+ktK_P)^{-1}=I-ktD_{P,t}^{-1}V_P.
\]
The right-hand side has at most a simple pole,
contradicting the double pole above.

\emph{Uniformity in momentum.}---The norm of
\(\partial_{\bar z}^{-1}\) diverges near the protected
momenta. We obtain a uniform remainder by using the gap
to the other bands. At \(t_n\)
exactly two states have zero energy at every momentum.
In a periodic gauge, changing the momentum adds a bounded
matrix that varies continuously with \(\mathbf p\)
(SM Sec.~S1.1). Consequently the gap to the remaining
bands is continuous and positive on the compact Brillouin
zone. Denote its minimum by \(g_n>0\).

At each momentum choose normalized zero modes \(u_{\mathbf p}\)
and \(v_{\mathbf p}\) of \(D_{P,t_n}\) and \(D_{P,t_n}^\dagger\),
respectively. In the basis \((u_{\mathbf p},0)^{\mathsf T}\),
\((0,v_{\mathbf p})^{\mathsf T}\), the perturbation restricted
to the zero-energy subspace is
\[
 \delta\begin{pmatrix}0&\overline{b_n(\mathbf p)}\\
 b_n(\mathbf p)&0\end{pmatrix},
 \quad b_n(\mathbf p)=k\langle v_{\mathbf p},V_Pu_{\mathbf p}\rangle_{L^2},
\]
where the inner product is over one moiré cell.
In our units, \(|b_n|\) is the first-order coefficient
in Eq.~(5.3) of Ref.~\cite{Fine}.

Let \(\varepsilon=k|\delta|\|V_P\|\), where \(\|V_P\|\)
is the operator norm of multiplication by \(V_P\).
Testing \(D_{P,t}\) on \(u_{\mathbf p}\) gives
\(E_+\le\varepsilon\). Suppose \(\varepsilon<g_n/4\).
For either central energy \(E\), the diagonal block of
the Hamiltonian minus \(E\) on the orthogonal complement
of the two zero modes at \(t_n\) has inverse norm at most
\((g_n-\varepsilon-|E|)^{-1}\le 2/g_n\).
The two blocks coupling this complement to the zero modes
have norms at most \(\varepsilon\). Solving for the component
in the complement and substituting back therefore changes
the displayed two-by-two matrix by at most
\(2\varepsilon^2/g_n\) in norm. Thus \(E\) lies within
\(2\varepsilon^2/g_n\) of one of the eigenvalues
\(\pm|b_n(\mathbf p)|\,|\delta|\) of the original matrix.
For \(E_+\ge0\) the nonnegative eigenvalue is always at
least as close. Chiral symmetry then gives, uniformly in momentum,
\[
 E_\pm(\mathbf p,t)=\pm |b_n(\mathbf p)|\,|\delta|
 +O(\delta^2).
\]

The modulus \(|b_n|\) is continuous, since the two zero modes
can be chosen continuously near each momentum and their
phases drop out. Comparing with the fixed-momentum expansion
gives \(|b_n(\mathbf p)|=1/\|R_n(\mathbf p)\|>0\) at every
unprotected momentum. At the two protected momenta both
energies stay zero, so \(|b_n|=0\). Either band therefore
has bandwidth
\[
 \operatorname{BW}_P(t)=\max_{\mathbf p}E_+(\mathbf p,t)
 =C_n(P)|\delta|+O(\delta^2),
\]
where \(C_n(P)=\max_{\mathbf p}|b_n(\mathbf p)|>0\).
The error bound may depend on \(P\) and \(n\).

\end{document}

\setcounter{secnumdepth}{3}
\setcounter{tocdepth}{2}
\renewcommand{\thesection}{S\arabic{section}}
\renewcommand{\thesubsection}{\thesection.\arabic{subsection}}
\renewcommand{\thesubsubsection}{\thesubsection.\arabic{subsubsection}}
\makeatletter
\def\p@subsection{}\def\p@subsubsection{}
\makeatother
\renewcommand{\thetheorem}{S\arabic{theorem}}
\renewcommand{\thelemma}{\thesection.\arabic{lemma}}
\renewcommand{\theequation}{S\arabic{equation}}
\renewcommand{\thefigure}{S\arabic{figure}}
\renewcommand{\thetable}{S\arabic{table}}
\title{Supplemental Material for ``\textit{Quantization Law for Magic Angles in Chiral Twisted Bilayer Graphene}''}

\author{Kangle Li}
\email{lklmr123@gmail.com}
\affiliation{Department of Physics, National University of Singapore, 117551, Singapore}

\author{Zi-Ting Sun}
\email{zsunaw@connect.ust.hk}
\affiliation{RIKEN Center for Emergent Matter Science (CEMS), Wako, Saitama 351-0198, Japan}

\maketitle

\begingroup
\makeatletter
\def\l@f@section{\addpenalty{\@secpenalty}\addvspace{.45em plus .5pt}}
\let\l@subsubsection\@gobbletwo
\makeatother
\tableofcontents
\endgroup

In this supplemental material, we give a largely self-contained proof of the quantization law for magic angles in the chiral model of twisted bilayer graphene. We consider both the standard three-wave moiré potential and sufficiently small analytic perturbations that preserve its symmetries. We also show that each positive magic coupling gives rise to exactly one pair of flat bands, whereas a nonreal magic coupling can give rise to more than one pair.

Specifically, Section~\ref{sec:intro} introduces the model, states our main results and outlines the proof of the quantization law. In Section~\ref{sec:scalar-reduction}, we show that the two central bands are flat at zero energy precisely when a particular wave function vanishes at a specified point in the moiré cell. Appendix~\ref{app:site} justifies the choice of this point. In Section~\ref{sec:real-couplings}, we use this criterion to count the positive magic couplings and determine their limiting spacing. Section~\ref{sec:quantitative-estimates} provides the computer-assisted estimates used in the proof and gives explicit stability bounds for the first two magic couplings. In Section~\ref{sec:alternative-proofs}, we give an independent proof that there are infinitely many positive magic couplings. Finally, Section~\ref{sec:pert} studies the multiplicities of complex magic couplings.

\section{Bloch model, perturbation space and results}\label{sec:intro}

In the continuum model of Bistritzer and MacDonald~\cite{BM}, the twist angle \(\theta\) controls the relative strength of tunnelling between the two graphene sheets. In the chiral limit, electrons tunnel only between opposite sublattices (\(AB/BA\)). We measure the tunnelling amplitude \(w_1\) in units of the kinetic energy \(\hbar v_F k_\theta\), so the dimensionless coupling is \(t=w_1/(\hbar v_F k_\theta)\). Here \(v_F\) is the monolayer Fermi velocity and \(k_\theta=2k_D\sin(\theta/2)\) is the separation of the two Dirac points, with \(k_D\) the magnitude of a monolayer Dirac wavevector. At small twist angles, \(t\) grows as \(1/\theta\).

For the three-wave model, Tarnopolsky, Kruchkov and Vishwanath observed numerically that the magic couplings are nearly equally spaced in \(t\)~\cite{TKV}. Becker, Embree, Wittsten and Zworski proved that the magic couplings form a discrete subset of the complex plane~\cite{BEWZ}. Several authors have proposed quantization rules for the three-wave model~\cite{WKB,NLN}. For rigorous results on the first magic coupling and a discussion of quantization, see Refs.~\cite{WL,BHZintegrability,Zsurvey}.

As the first section, we set up our notions and conventions of the chiral twisted bilayer graphene system in Sec.~\ref{sec:model-count}, present our main theorems in Sec.~\ref{sec:roots}, and in Sec.~\ref{subsec:proof_outline} we discuss the proof outline for an overview.

\subsection{Moiré lattice, chiral block and Bloch conditions}\label{sec:model-count}
\paragraph{The moiré lattice.}
Let $\Lambda$ be the Bravais lattice of one sheet and $R_\theta$ the rotation of the other. In the continuum model the relative displacement between the two layers at the in-plane position $r$ is $(R_{-\theta}-I)r$ modulo $\Lambda$. It repeats under translations in $(R_{-\theta}-I)^{-1}\Lambda$, even for incommensurate atomic layers. After rotation and rescaling, we write $z=x+\ii y$ for the in-plane coordinate. The moiré lattice and its real-space torus are
\begin{equation}\label{eq:moire-lattice}
  \omega\equiv e^{2\pi\ii/3},\quad
  \Gamma=\Z+\omega\Z,\quad
  X=\C/\Gamma .
\end{equation}
A translation by $\gamma=m+n\omega$ displaces $(x,y)$ by $(m-n/2,\sqrt3 n/2)$. The points $z$ and $z+\gamma$ represent the same point of $X$ for every $m,n\in\Z$.

\paragraph{The moiré potential and the chiral block.}
Let \(k\equiv2\pi/3\) and \(\Dbar=(\partial_x+\ii\partial_y)/2\). We denote the standard three-wave moiré potential by \(P_0\) and the potential under consideration by \(P=P_0+g\), where $g$ is a small perturbation with translation, rotation and reflection symmetries. \(g=0\) gives the three-wave model. The entry \(P\) in the upper right of the tunnelling matrix \(V_P\) determines the lower-left entry \(Q(z,\tau)=P(-z,-\tau)\). On the physical plane \(\tau=\bar z\). Here $\tau$ is introduced as a parameter and later we vary \(\tau\) while keeping \(z\) fixed for our proofs. With these conventions the reference potential, the tunnelling matrix $V_P$ and the chiral block $D_{P,t}$ acting on the two layer components are
\begin{subequations}\label{eq:model}
\begin{gather}
  P_0(z,\tau)=\sum_{\mu^3=1}\mu e^{\ii k(z\bar \mu+\tau \mu)}, \label{eq:model-reference-potential} \\
  V_P(z,\tau)=\begin{pmatrix}0&P(z,\tau)\\Q(z,\tau)&0\end{pmatrix}, \label{eq:model-potential-matrix} \\
  D_{P,t}=\Dbar+kt V_P(z,\bar z). \label{eq:model-chiral-block}
\end{gather}
\end{subequations}
For comparison with the usual normalization, $z'=2\ii k z$ takes the exponent on the physical plane to $(z'\bar \mu-\bar z'\mu)/2$ and gives $k^{-1}\Dbar=-2\ii\partial_{\bar z'}$. Thus $t$ is the dimensionless coupling used in Refs.~\cite{TKV,Deg}. When the other physical parameters are fixed it scales as the inverse twist angle at small angles.

\paragraph{Translation phases of the moir\'e potential.}
On the physical plane the three waves in \(P_0(z,\bar z)\) have wavevectors \(2k\mu\), where we identify a complex number with a vector in the plane. For every \(\gamma=m+n\omega\in\Gamma\), the scalar product of \(2k(\mu-1)\) with \(\gamma\) belongs to \(2\pi\Z\). Consequently, under a translation by \(\gamma\), all three waves acquire the phase \(e^{2\ii k\re\gamma}\). We denote the inverse phase by \(\chi(\gamma)\) and the corresponding change of layer basis by \(U_\gamma\),
\begin{subequations}\label{eq:layer-translation}
\begin{gather}
  \chi(\gamma)=e^{-2\ii k\re\gamma}=\omega^{m+n}, \label{eq:layer-translation-a} \\
  U_\gamma=\diag(1,\chi(\gamma)),\qquad \gamma=m+n\omega. \label{eq:layer-translation-b}
\end{gather}
\end{subequations}
The upper-right entry \(P_0\) acquires the factor \(\chi(\gamma)^{-1}\). In the lower-left entry \(P_0(-z,-\bar z)\) the same displacement acts as \(-\gamma\), so the factor is \(\chi(-\gamma)^{-1}=\chi(\gamma)\). Thus, for \(P=P_0\) and for every potential obeying the same translation law,
\[
 V_P(z+\gamma,\bar z+\bar\gamma)
 =\begin{pmatrix}0&\chi(\gamma)^{-1}P(z,\bar z)\\
             \chi(\gamma)Q(z,\bar z)&0\end{pmatrix}
 =U_\gamma V_P(z,\bar z)U_\gamma^{-1}.
\]
Note that both \(P\) and \(Q\) are periodic under translations by \(\gamma=m+n\omega\) whenever \(m+n\) is a multiple of three, and the corresponding unit cell has three times the area of the moiré cell. In remaining discussions we keep the smaller moiré cell of \(\Gamma\) and include \(U_\gamma\) in the boundary condition.

\paragraph{Symmetry and size of the perturbation.}
To preserve the same boundary conditions and the symmetries of the chiral model, we require the potential \(P\) to obey this translation law for every moiré lattice vector, as well as threefold rotation and reflection combined with complex conjugation. In the two independent variables these conditions read
\begin{subequations}\label{eq:sym}
\begin{gather}
  P(z+\gamma,\tau+\bar\gamma)=\chi(\gamma)^{-1}P(z,\tau)\qquad(\gamma\in\Gamma), \label{eq:sym-translation} \\
  P(\omega z,\bar\omega\tau)=\omega P(z,\tau), \label{eq:sym-rotation} \\
  P(-\bar z,-\bar\tau)=\overline{P(z,\tau)},\enspace
  Q(z,\tau)=P(-z,-\tau). \label{eq:sym-reflection}
\end{gather}
\end{subequations}
For $P_0$ these identities follow directly from Eq.~\eqref{eq:model-reference-potential}. Translation supplies their common phase, the substitution $\mu=\omega \mu'$ in the rotation supplies the factor $\omega$, and conjugation followed by $\mu\mapsto\bar \mu$ gives reflection. For a perturbation the first three identities are hypotheses and the last defines $Q$.

Since \(P\) and \(P_0\) obey the same symmetry laws, so does the perturbation \(g=P-P_0\). To specify the allowed wavevectors and the strength of the perturbation, we define the reciprocal lattice
\begin{equation}\label{eq:reciprocal-lattice}
  \Gamma^*=\{\eta\in\R^2:\eta\cdot\gamma\in2\pi\Z\ \text{for every }\gamma\in\Gamma\}.
\end{equation}
Write \(\mathbf r=(x,y)\), \(z=x+\ii y\), and let \(\Omega\) be a fundamental parallelogram of \(\Gamma\), of area \(|\Omega|=\sqrt3/2\). By \eqref{eq:sym-translation}, \(e^{-2\ii kx}g(z,\bar z)\) is periodic on \(\Gamma\). Its Fourier series therefore gives the following expansion of \(g\) on the shifted reciprocal lattice.
\[
 g(z,\bar z)=\sum_{\nu\in(2k,0)+\Gamma^*}\widehat g_\nu e^{\ii\nu\cdot\mathbf r},
 \qquad
 \widehat g_\nu=\frac{1}{|\Omega|}\int_\Omega
 g(z,\bar z)e^{-\ii\nu\cdot\mathbf r}\,\dd x\,\dd y .
\]
The integrand in the coefficient formula is periodic, so the result is independent of the choice of \(\Omega\).

For a fixed \(\varsigma>0\) we measure the strength of a perturbation by
\[
  \|g\|_{\varsigma}^2=\sum_{\nu\in(2k,0)+\Gamma^*}|\widehat g_\nu|^2 e^{2\varsigma|\nu|}.
\]
Let \(\pertspace_{\varsigma,\R}\) be the real Hilbert space of perturbations with finite norm that obey the translation, rotation and reflection laws in \eqref{eq:sym}. We call a potential \(P\) \emph{admissible} if \(P=P_0+g\) with \(g\in\pertspace_{\varsigma,\R}\). Admissibility alone places no smallness bound on \(\|g\|_{\varsigma}\). The exponential weight allows us to continue the Fourier series to independent \(z,\tau\). We take \(\varsigma\) large enough to cover the regions specified in Section~\ref{sec:stability}. We measure the distance between two admissible potentials \(P\) and \(\widetilde P\) by \(\|P-\widetilde P\|_{\varsigma}\).

\paragraph{The four-component Bloch eigenvalue problem.}
The layer phase \(\chi\) is fixed by the moiré potential. To specify the crystal momentum, we also need the phase common to both layers. For Bloch momentum \(\mathbf p=(p_x,p_y)\) modulo \(\Gamma^*\), this \emph{Bloch phase} is \(\rho(\gamma)=e^{\ii\mathbf p\cdot\gamma}\). On the \(x\) axis write \(\mathbf p=(p,0)\). Then \(\rho=1\) corresponds to \(p=0\), and \(\rho=\chi\) corresponds to \(p=-2k=-4\pi/3\), since \(\chi(\gamma)=e^{-2\ii k\re\gamma}\).

Each chiral sector has one component per layer, with multipliers \(\rho\) and \(\rho\chi\). The full spinor and its eigenvalue equation are
\begin{subequations}\label{eq:bloch-problem}
\begin{gather}
  \Psi(z)=\begin{pmatrix}s_+(z)\\s_-(z)\end{pmatrix}\in\C^4,\qquad s_\pm(z)\in\C^2, \label{eq:bloch-problem-spinor} \\
  \mathcal H_{P,t}\Psi=E\Psi,\quad
  \mathcal H_{P,t}=\begin{pmatrix}0&D_{P,t}^{\dagger}\\D_{P,t}&0\end{pmatrix}, \label{eq:bloch-problem-eigenvalue} \\
  \Psi(z+\gamma)=\rho(\gamma)\mathcal U_\gamma\Psi(z)\quad(\gamma\in\Gamma), \label{eq:bloch-problem-boundary} \\
  \mathcal U_\gamma=\diag(U_\gamma,U_\gamma). \label{eq:bloch-problem-translation}
\end{gather}
\end{subequations}
Note that $\Psi, s$ are not necessary holomorphic (they can depend on $z,\bar z$), and we use $\Psi(z), s_{\pm}(z)$ only for convenience.
We call the space of states (spinors) at fixed \(\rho\) a \emph{Bloch fiber}. For either chiral sector, \(L^2_\rho\) consists of two-component functions $u(z)$ with boundary condition \(u(z+\gamma)=\rho(\gamma)U_\gamma u(z)\) and finite norm \(\|u\|_{L^2_\rho}^2=\int_\Omega |u(z)|^2\,\dd x\,\dd y\). The domain of each chiral block is
\[
 H^1_\rho=\{u\in L^2_\rho:\partial_xu,\partial_yu\in L^2_\rho\},
\]
where the derivatives are weak derivatives. More generally, \(H^m\) denotes Sobolev regularity through order \(m\)~\cite[Sec.~5.2]{EvansPDE}. We reserve \(\mathcal H_{P,t}\) for the four-component Hamiltonian.

For real \(t\), \(D_{P,t}^{\dagger}=-\partial_z+ktV_P(z,\bar z)^{\dagger}\), where \(\partial_z=(\partial_x-\ii\partial_y)/2\). The adjoint acts on the same Bloch fiber. Equation~\eqref{eq:bloch-problem-eigenvalue} gives \(D_{P,t}s_+=E s_-\) and \(D_{P,t}^{\dagger}s_-=E s_+\).

\paragraph{Periodic gauge.}
Although the tunnelling matrix \(V_P(z,\bar z)\) in \eqref{eq:model-potential-matrix} changes under translation, its two phase factors precisely cancel the change of layer basis. Consequently, for every \(\gamma\in\Gamma\),
\begin{equation}\label{eq:translation-commutes}
  D_{P,t}\big[U_\gamma^{-1}u(\,\cdot+\gamma)\big](z)
  =U_\gamma^{-1}(D_{P,t}u)(z+\gamma).
\end{equation}
For a Bloch state the operation \(u(z)\mapsto U_\gamma^{-1}u(z+\gamma)\) thus leaves only the Bloch phase \(\rho(\gamma)\). For example, the second layer component \(s_{+,2}\) has multiplier \(\rho\chi\). Multiplying by the upper-right entry \(P\) cancels \(\chi\), so \(P s_{+,2}\) has the multiplier \(\rho\) of the first layer. To work with periodic functions, put \(G(x)=\operatorname{diag}(1,e^{-2\ii kx})\) and \(s_\pm(z)=e^{\ii\mathbf p\cdot(x,y)}G(x)u_\pm(z)\) with \(u_\pm\) periodic on \(\Gamma\). The transformed \(D\) block on \(u_+\) is
\begin{equation}\label{eq:periodic-bloch-block}
  \begin{aligned}
      D_{P,t}^{\rm per}(\mathbf p)&=\Dbar+\tfrac{\ii}{2}(p_x+\ii p_y)I \\
      &\mathrel{+}\operatorname{diag}(0,-\ii k)+ktG^{-1}V_P G.
    \end{aligned}
\end{equation}
In this periodic gauge the momentum appears explicitly in the operator. For the proof we return to \eqref{eq:bloch-problem-boundary}, where changing the momentum changes only the boundary conditions.

\paragraph{The two-component problem at zero energy.}
At $E=0$ the two equations decouple. We write $s$ for a solution in the first chiral sector, so that
\begin{equation}\label{eq:chiral-zero}
  D_{P,t}s=0,\quad
  s(z+\gamma)=\rho(\gamma)U_\gamma s(z),\quad
  \Psi=(s,0)^{\mathsf T} .
\end{equation}
At each momentum, the free operator \(\Dbar\) and its adjoint have the same number of constant zero modes and no others. The difference between their kernel dimensions, called the Fredholm index, is therefore zero. Since \(H^1_\rho\) embeds compactly into \(L^2_\rho\) and \(V_P\) is bounded, multiplication by \(V_P\) is compact from \(H^1_\rho\) to \(L^2_\rho\). The tunnelling term therefore leaves the Fredholm index unchanged~\cite[Chap.~IV, Theorem~5.26]{KatoPerturbation}. Thus \(D_{P,t}\) and its adjoint have equally many zero modes in each fiber.

We call \(t\) \emph{magic} if the system \eqref{eq:chiral-zero} admits a nonzero solution at every Bloch momentum. For real $t$ this condition is precisely a zero-energy flat band. The same kernel condition defines a magic coupling for complex $t$.

\paragraph{A protected zero mode at zero momentum.}
At \(p=0\) (\(\rho=1\)), chiral symmetry and threefold rotation together protect the zero modes~\cite{TKV,WL}. At \(t=0\), the two zero modes of the full Hamiltonian at this momentum have different \(C_3\) eigenvalues. Chiral symmetry pairs nonzero energies \(E\) and \(-E\) within each rotation sector, so each of these two sectors retains at least one zero mode as we turn on the tunnelling.

To see this in the first chiral sector, set \(t=0\) in \eqref{eq:chiral-zero}. The first component is periodic and can be constant, whereas the second has the nontrivial multiplier \(\chi\). Thus the free equation \(\Dbar s=0\) has just one independent solution, \(e_1=(1,0)^{\mathsf T}\). We decompose this fiber into rotation sectors. For \(j\in\Z/3\Z\), set
\begin{subequations}\label{eq:protected-index}
\begin{gather}
  \mathcal E_j^0=\{u\in L^2_{\rho=1}:u(\omega z)=\omega^j u(z)\},\qquad
  \mathcal E_j^1=\mathcal E_j^0\cap H^1_{\rho=1}, \label{eq:protected-index-sectors} \\
  D_{P,t}:\mathcal E_0^1\longrightarrow\mathcal E_1^0 . \label{eq:protected-index-operator}
\end{gather}
\end{subequations}
Both \(\Dbar\) and multiplication by \(V_P\) raise \(j\) by one modulo three. At \(t=0\), \(\Dbar\) is invertible on the nonconstant Fourier modes. The constant \(e_1\) belongs to the rotation-invariant sector and is absent from the sector with \(j=1\). Thus the restricted map \eqref{eq:protected-index-operator} has one zero mode and its adjoint has none. The compactness argument above applies within these sectors, so the difference between the two counts stays equal to one as \(t\) varies. At least one rotation-invariant zero mode therefore survives at \(p=0\) for every \(t\). We call it a \emph{protected zero mode}. It exists even when the bands disperse. The same argument applies at \(\mathbf p=(2k,0)\) (\(\rho=\chi^{-1}\)), where there is another protected zero mode $(0,1)^{\mathsf T}$ at \(t=0\).

\subsection{Results}\label{sec:roots}
\emph{Counting states and counting couplings.} We call all momenta other than $\mathbf{p}=0$ and $\mathbf{p}=(2k,0)$ unprotected. At any such momentum, the two layer components of spinors acquire two nontrivial phases under lattice translations. Therefore, neither spinor component can be a nonzero constant, so the free equation has no zero mode. In the following, we focus on the unprotected momentum $\mathbf{p}=(-2k,0) (\rho=\chi)$, at which the spinor components acquire phases $\chi,\chi^2$ under translation. Denote the zero-mode count in one chiral block by
\begin{equation}\label{eq:geometric-multiplicity}
  d_P(t):=\dim_\C\ker(D_{P,t}|_{\rho=\chi}).
\end{equation}
Here the domain is \(H^1_\chi\), with \(s(z+\gamma)=\chi(\gamma)U_\gamma s(z)\) for every \(\gamma\in\Gamma\). As we prove in Section~\ref{sec:bundle-criterion}, a nonzero solution in this one fiber implies the existence of a zero mode at every momentum. At a real magic coupling the two chiral blocks together give \(2d_P(t)\) zero modes at each momentum~\cite[Theorem 1]{Deg}. We count each distinct positive magic coupling once, regardless of this degeneracy, by setting
\begin{equation}\label{eq:counting-function}
  N_P(R)=\#\{t\in(0,R]:t\text{ magic}\}.
\end{equation}
\emph{Inverting the free operator.} To define the algebraic multiplicity of a magic coupling, we rewrite the zero-mode equation as an eigenvalue problem by applying \(\Dbar^{-1}\) to both sides of \(\Dbar s=-ktV_Ps\). Let us first explain why \(\Dbar\) is invertible at the unprotected momentum \(\rho=\chi\). The two multipliers are \(\chi\) and \(\chi^2=\chi^{-1}\). The first layer therefore has wavevectors \(\nu\in(-2k,0)+\Gamma^*\) and the second has \(\nu\in(2k,0)+\Gamma^*\). On either layer,
\[
 \Dbar e^{\ii\nu\cdot\mathbf r}
   =\tfrac{\ii}{2}(\nu_x+\ii\nu_y)e^{\ii\nu\cdot\mathbf r},
 \qquad
 \widehat u_\nu=\frac{2\,\widehat f_\nu}{\ii(\nu_x+\ii\nu_y)} .
\]
Thus \(\Dbar^{-1}:L^2_\chi\to H^1_\chi\) is well defined and bounded. Both sets of wavevectors stay a positive distance from zero. The denominator therefore never vanishes, and the inverse gains one derivative. This is why no choice of an additive constant is needed on this fiber.

\emph{Multiplicity as a root.} Set \(K_P=\Dbar^{-1}V_P\) on \(L^2_\chi\). This operator is compact because \(H^1_\chi\) embeds compactly into \(L^2_\chi\). The factorization \(D_{P,t}=\Dbar(I+ktK_P)\) holds on \(H^1_\chi\). Every eigenvector of \(K_P\) with nonzero eigenvalue lies in this domain because \(K_P\) gains one derivative. Combining the factorization with the single-momentum test of Section~\ref{sec:bundle-criterion} gives, for \(t\ne0\),
\[
 t\ \text{magic}\quad\Longleftrightarrow\quad
 d_P(t)>0\quad\Longleftrightarrow\quad
 \lambda=-1/(kt)\ \text{is an eigenvalue of }K_P .
\]
The \emph{geometric multiplicity} of \(\lambda\) is \(d_P(t)\), the dimension of its eigenspace. The \emph{algebraic multiplicity} also counts generalized eigenvectors, so it is the dimension of the generalized eigenspace at \(\lambda\), or equivalently the rank of the corresponding spectral projection (the Riesz projection). A single independent zero mode need not by itself give a simple root.

\begin{figure}[htbp]
\centering
\begin{tikzpicture}[scale=2.12, every node/.style={font=\small},line join=round]
\begin{scope}
\draw[thick] (0,0)--(-.5,.866)--(.5,.866)--cycle;
\draw[line width=2pt,teal!70!black] (0,.866)--(.5,.866);
\fill (0,.577) circle (.018) node[below] {$A$};
\node[below] at (0,0){$0$}; \node[left] at (-.5,.866){$\omega$}; \node[right] at (.5,.866){$1+\omega$};
\fill (0,.866) circle (.013) node[above] {$M$};
\end{scope}
\end{tikzpicture}
\caption{The triangle used to predict the spacing and to test for flat bands. Its center is \(A\), and \(M\) is the midpoint of its upper edge. Rotation and reflection carry the marked segment from \(M\) to \(1+\omega\) to the other five half-edges.}\label{fig:domains}
\end{figure}
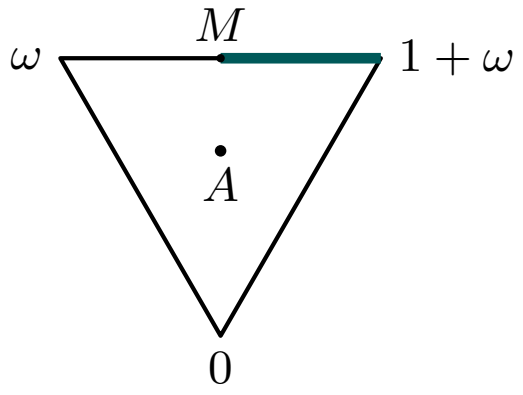

\emph{Predicting the spacing from the moiré potential.} The spectral characterization identifies the couplings one by one. To predict their spacing directly from \(P\), we use the relative phase of the two eigenmodes of \(V_P\). Its rate of change with \(t\) is an average of the action between two reflected endpoints. We first give the formula for \(P\) close to \(P_0\). Consider the triangle \(\Delta\) of AA stacking sites \(0,\omega,1+\omega\) and center \(A=\ii/\sqrt3\) in Fig.~\ref{fig:domains}. On its upper edge \(z=x+\ii\sqrt3/2\), set \(\tau(r)=-\ii\sqrt3/2+\ii r/k\) and compute
\[
 \Lambda_P(z)=
 \int_{-k/(2\sqrt3)}^{k/(2\sqrt3)}
   \sqrt{P(z,\tau(r))Q(z,\tau(r))}\,\dd r .
\]
We take the square root with positive real part. The values at \(r\) and \(-r\) are complex conjugates, so \(\Lambda_P(z)\) is real (Section~\ref{sec:near-endpoint}). We extend it to the other two edges by rotation. Map the unit disk conformally onto \(\Delta\) by \(\zeta\mapsto z(\zeta)\), with \(z(0)=A\) and \(z(1)\) the midpoint of the upper edge. Average over the boundary by taking \(\varphi\) uniformly on the circle, with \(\zeta=e^{\ii\varphi}\). This is the harmonic measure \(\mu_A\) used in the Letter. The average gives the phase coefficient \(\ell_P\) and the cell width
\[
 \ell_P=\frac{1}{2\pi}\int_0^{2\pi}\Lambda_P(z(e^{\ii\varphi}))\,\dd\varphi,
 \qquad P_*(P)=\frac{\pi}{\ell_P}.
\]
Sections~\ref{sec:endpoint}--\ref{sec:stability} explain why this average enters the proof. Along the paths constructed there, the two modes of \(V_P\) acquire propagation factors \(e^{\mp\ii t\ell_P/2}\) before we account for mixing. Their interference in the absence of mixing would give \(\cos(t\ell_P)\). A change of \(\pi\) in relative phase takes this cosine from one extremum to the next.

For a fixed potential, write \(P_*=P_*(P)\). We call the cell boundary \(nP_*\) the \(n\)th \emph{node}. It is an extremum of the reference cosine. For \(n=0,1,\ldots\), the \(n\)th \emph{phase cell} and its midpoint are
\[
 (nP_*,(n+1)P_*),\qquad P_*\nu_n,\qquad \nu_n=n+\tfrac12 .
\]
The reference cosine vanishes once per cell, at its midpoint. The next theorem shows that mixing preserves this count and gives the leading displacement from the midpoint.

\begin{theorem}[Real magic couplings and flat-band multiplicity]\label{thm:main}
Fix \(\varsigma\ge10\). There exists \(\varepsilon_{\varsigma}>0\) such that the following conclusions hold on the open ball
\[
 \mathcal B=\bigl\{P_0+g:\ g\in\pertspace_{\varsigma,\R},\ \|g\|_{\varsigma}<\varepsilon_{\varsigma}\bigr\}.
\]
\begin{enumerate}[label=\textnormal{(\roman*)},leftmargin=*]
\item\label{item:near} \textbf{One neighborhood for all real couplings.}
For every \(P\in\mathcal B\), each positive real magic coupling gives exactly one independent zero mode per chiral block at every momentum. Thus
\begin{subequations}\label{eq:zero-mode-dimensions}
\begin{gather}
  d_P(t)=1, \label{eq:zero-mode-dimensions-a} \\*
  \dim\ker(\mathcal H_{P,t}|_\rho)=2\quad\text{for all }\rho . \label{eq:zero-mode-dimensions-b}
\end{gather}
\end{subequations}
For every integer \(n\ge0\), the node \(nP_*(P)\) is nonmagic and the open cell \((nP_*(P),(n+1)P_*(P))\) contains exactly one positive real magic coupling \(t_n(P)\). The corresponding eigenvalue \(-1/(kt_n(P))\) of \(K_P\) is algebraically simple. Write \(\gamma_{\mathrm{mid}}(P)\) for the leading coefficient in the displacement of \(t_n(P)\) from the cell midpoint \(P_*(P)\nu_n\). The location of \(t_n(P)\) for large \(n\) and the counting function for \(R\ge0\) satisfy
\begin{subequations}\label{eq:near-count}
\begin{gather}
  \begin{aligned}
   t_n(P)&=P_*(P)\nu_n+\frac{\gamma_{\mathrm{mid}}(P)}{\nu_n}\\
            &\mathrel{+}O\!\left(\frac{\log(2+n)}{\nu_n^2}\right),
  \end{aligned} \label{eq:near-count-root} \\*
  \lvert N_P(R)-R/P_*(P)\rvert<1, \label{eq:near-count-count} \\*
  N_P(nP_*(P))=n . \label{eq:near-count-nodes}
\end{gather}
\end{subequations}
The remainder in \eqref{eq:near-count-root} is uniform on \(\mathcal B\). In particular, \(t_{n+1}(P)-t_n(P)=P_*(P)+O(\log n/n^2)\) uniformly on this ball. Both \(P\mapsto P_*(P)\) and \(P\mapsto\gamma_{\mathrm{mid}}(P)\) are continuous in \(\|\cdot\|_{\varsigma}\) on \(\mathcal B\). The ball can be chosen so that \(-0.08985<\gamma_{\mathrm{mid}}(P)<-0.08187\) throughout.

\item\label{item:exact} \textbf{Exact three-wave model.}
For \(P=P_0\) the limiting spacing is \(P_*=P_*(P_0)\simeq1.514208631\) by \eqref{eq:period-enclosures-period}. Writing \(t_n=t_n(P_0)\) and \(\gamma_{\mathrm{mid}}=\gamma_{\mathrm{mid}}(P_0)\), we obtain from \eqref{eq:near-count-root}
\begin{subequations}\label{eq:location}
\begin{gather}
  t_n=P_*\nu_n+\frac{\gamma_{\mathrm{mid}}}{\nu_n} +O\!\left(\frac{\log n}{n^2}\right), \label{eq:location-asymptotic} \\
  -0.08985<\gamma_{\mathrm{mid}}<-0.08187. \label{eq:location-coefficient-range}
\end{gather}
\end{subequations}
\end{enumerate}
\end{theorem}
For all sufficiently large \(n\), uniformly in \(P\in\mathcal B\), the negative leading correction in \eqref{eq:near-count-root} places \(t_n(P)\) below the midpoint of its cell. More precisely,
\begin{equation}\label{eq:midpoint-bound}
  \frac{0.08}{\nu_n}<P_*(P)\nu_n-t_n(P)<\frac{0.09}{\nu_n}.
\end{equation}
Theorem~\ref{thm:main} gives precisely one pair of flat bands at each positive real magic coupling. For complex couplings the multiplicity can be higher. We call a magic coupling \emph{degenerate} if \(d_P(t)\ge2\), following Ref.~\cite{Deg}. An eigenvalue is \emph{semisimple} if its ordinary and generalized eigenspaces coincide. A semisimple double eigenvalue therefore gives two independent solutions of the chiral equation at each Bloch momentum.

To distinguish what holds for every nearby potential from what holds for a typical one, we use the Baire category theorem. A property holds \emph{generically} in \(\mathcal B\) if it holds on a \emph{residual set} of potentials. Precisely, \(\mathcal R_{\rm gen}\subseteq\mathcal B\) is residual if there are sets \(\mathcal O_j\) open in \(\mathcal B\) such that
\[
  \overline{\mathcal O_j}^{\,\mathcal B}=\mathcal B\quad(j=1,2,\ldots),
  \qquad
  \bigcap_{j=1}^{\infty}\mathcal O_j\subseteq\mathcal R_{\rm gen} .
\]
The closure is relative to the ball in the norm \(\|\cdot\|_{\varsigma}\). Each \(\mathcal O_j\) is thus dense in the ball, and the Baire category theorem makes their intersection dense as well. We use the same definition in other spaces with their stated topology.

\begin{theorem}[Nonreal magic couplings and multiplicity]\label{thm:generic}
Fix \(\varsigma\ge10\) sufficiently large. The following assertions hold on every sufficiently small open ball \(\mathcal B\) about \(P_0\) in \(P_0+\pertspace_{\varsigma,\R}\). We may use the same ball in Theorems~\ref{thm:main} and~\ref{thm:generic}.
\begin{enumerate}[label=\textnormal{(\roman*)},leftmargin=*]
\item\label{item:quartets}
For every \(P\in\mathcal B\), no purely imaginary coupling is magic. Nonreal magic couplings occur in quartets \(\{t,-t,\bar t,-\bar t\}\) of equal geometric multiplicity. For \(P_0\), each open quadrant contains infinitely many degenerate magic couplings.
\item\label{item:doubles}
For a residual set of potentials in \(\mathcal B\), every nonzero eigenvalue of \(K_P\) is semisimple and has multiplicity at most two. For each such \(P\), every open quadrant contains infinitely many magic couplings of multiplicity two.
\end{enumerate}
\end{theorem}

\noindent\emph{Proofs.} For Theorem~\ref{thm:main}\ref{item:near}, the \hyperref[sec:analytic-geometric]{geometric argument} in Section~\ref{sec:frozen} gives the number of zero modes. Propositions~\ref{prop:cell-count}, \ref{prop:physical-pole} and~\ref{prop:mid-law} prove the count, simplicity and location of the couplings, respectively. Section~\ref{sec:near-endpoint} proves continuity of \(P_*\) using Eq.~\eqref{eq:perturbed-edge-action}. For part~\ref{item:exact}, see the end of Section~\ref{sec:cell-location} and the numerical bounds in Sections~\ref{sec:period-value} and~\ref{sec:coefficient-check}.

The proof of Theorem~\ref{thm:generic} uses Section~\ref{sec:frozen} and Appendix~\ref{app:site} to exclude real degeneracies. It is independent of the quantitative estimates in Section~\ref{sec:quantitative-estimates}. Lemma~\ref{lem:quartets} proves Theorem~\ref{thm:generic}\ref{item:quartets}. For part~\ref{item:doubles}, Proposition~\ref{prop:infinitely-many} gives infinitely many degenerate couplings in each quadrant. Proposition~\ref{prop:generic-bound} shows that generically all these couplings are exactly double.

\emph{Stability of the first coupling.} Returning to the real axis, the limiting gap \(P_*(P)\) alone does not determine the first few couplings. For \(P_0\) the first two disks in Table~\ref{tab:s-disks} put the first gap between \(1.634\) and \(1.637\), whereas the limiting gap is about \(1.514\). A uniform rescaling illustrates how both gaps depend on the tunnelling strength. For \(P=(1+\varepsilon)P_0\) with \(\varepsilon\) real and sufficiently small, both tunnelling entries scale by \(1+\varepsilon\). The integral above gives
\[
 P_*((1+\varepsilon)P_0)=\frac{P_*(P_0)}{1+\varepsilon}.
\]
For other nearby potentials we use the same fixed segments in \eqref{eq:perturbed-edge-action}. Theorem~\ref{thm:main} does not give a numerical radius \(\varepsilon_{\varsigma}\) valid for all cells. For the first coupling alone we can give an explicit bound using just the size of the perturbation on the physical plane.

\begin{proposition}[Explicit stability at the first magic coupling]\label{prop:first-quantitative}
For an admissible \(P\), let \(d=\max_{z\in\overline\Omega}|P(z,\bar z)-P_0(z,\bar z)|\). This maximum is independent of the moiré cell since translation changes the difference only by a phase. If \(d\le 3\cdot10^{-5}\), there is exactly one real magic coupling in \(0<t\le 3/5\), and it is algebraically simple. Denote it by \(t_{\min}(P)\). It satisfies \begin{subequations}\label{eq:first-root-stability}
\begin{gather}
  0.583<t_{\min}(P)<0.589, \label{eq:first-root-stability-a} \\
  |t_{\min}(P)-t_{\min}(P_0)|\le d . \label{eq:first-root-stability-b}
\end{gather}
\end{subequations}
The interval \([-3/5,0)\) contains only \(-t_{\min}(P)\), also simple.
\end{proposition}
Section~\ref{app:first-sup} proves Proposition~\ref{prop:first-quantitative} by separating the lowest-frequency Fourier modes from the higher ones in each symmetry block. Section~\ref{app:fourier-window} gives the six reference disks and an explicit Fourier coefficient bound that preserves the first two roots and excludes other positive real couplings through \(t=3\).

\subsection{Outline of the proofs}\label{subsec:proof_outline}
We first outline the proof of Theorem~\ref{thm:main} in six steps.

\begin{enumerate}[label=\textnormal{(\roman*)},leftmargin=*,itemsep=4pt]
\item \emph{From all momenta to one site.}
We first reduce the problem of determining whether \(t\) is magic to an equivalent problem of finding a common zero of the two components of the protected zero mode at momentum \(p=0\). We then need to search for this common zero over the entire moiré cell. Symmetries further restrict the search, and we show in Appendix A that, for real \(t\) and \(P\) sufficiently close to \(P_0\), such a common zero, if it exists, must lie at \(-A\). Normalizing the protected mode by \(s_1(A)=1\), we thus reduce the magic condition to \(F(t)=s_1(-A;t)=0\).

\item \emph{From the site amplitude to a boundary equation.}
To follow \(F(t)\) without solving for \(s\) at each \(t\), we seek a boundary equation whose coefficients depend only on \(P\) and \(t\).
We first bring the values at \(A\) and \(-A\) to the same point by considering \(s(z)\) and \(\sY s(-z)\) together.
Since \(s_2(\pm A)=0\) by symmetry, these solutions equal \(e_1\) and \(\ii F(t)e_2\) at \(A\), respectively.
If both solutions were holomorphic, we could recover these values by averaging over the boundary of \(\Delta\) in the disk coordinate.
To make them holomorphic, we transfer both solutions at fixed \(z\) from \(\tau=\bar z\) to a holomorphic endpoint \(\tau_*(z)\) using \(\partial_\tau Y=-ktV_P(z,\tau)Y\) (Lemma~\ref{lem:freeze}).
We impose \(\tau_*(A)=\bar A\) so that the transfer \(T\) leaves their values at \(A\) unchanged.

Write \(h=Ts\) and \(h^\sharp=T\sY s(-z)\).
On the boundary, mirror symmetry gives
\[
 W_t^{-1}h=-\sY\overline{h^\sharp},\qquad W_t=TJT^\dagger,\qquad J=\diag(1,-1).
\]
Since \(h^\sharp\) is holomorphic, its conjugate has only nonpositive Fourier modes on the circle.
Projection onto the nonnegative modes keeps only the mean on the right. Using \(h^\sharp(A)=\ii F(t)e_2\) and mirror symmetry, which makes \(F(t)\) real, we obtain
\(\mathsf P_+(W_t^{-1}h)=F(t)e_1\).

\item \emph{Eliminating the unknown boundary values.}
The transfer determines \(W_t\), but \(h\) remains unknown. To eliminate \(h\), we express it in the eigenbasis \(Z\) of \(V_P\) at the transfer endpoint.
In the disk coordinate \(\zeta\), the normalized basis satisfies \(\det Z=\zeta\).
Thus \(Z^{-1}h\) can have a simple pole at the center, with residue in the one-dimensional kernel of \(Z(0)\).
The only possible negative Fourier mode is \(\zeta^{-1}v_0\), where \(v_0=(1,-1)^{\mathsf T}/\sqrt2\) spans this kernel. Its coefficient is fixed by \(h(A)=e_1\).
Section~\ref{sec:count} shows that the equations for the nonnegative modes can be solved uniquely.
Substituting this solution into the equation for the extra mode gives \(f(t)=|\lambda_Z|^2F(t)\), where \(\lambda_Z\ne0\) depends only on the basis. Thus \(f\) and \(F\) have the same signs and zeros.

\item \emph{Why the zeros are nearly equally spaced.}
In this basis the two eigenvalues \(\pm\sqrt{PQ}\) give opposite propagation phases.
We choose the transfer paths for \(W_t\) so that the two propagation factors are \(e^{\mp\ii t\ell_P/2}\) all along the boundary (Sections~\ref{sec:endpoint}--\ref{sec:stability}).
As the eigenvectors vary along a path, amplitude can pass between the two modes.
If we neglect this \emph{mode mixing}, the boundary matrix \(Z^\dagger W_t^{-1}Z\) is constant along the circle, so the Fourier modes decouple.
Only the mode \(\zeta^{-1}v_0\) contributes to \(f\).
The two propagation factors enter the off-diagonal entries through their relative phase, giving
\[
 f(t)=v_0^\dagger
 \begin{pmatrix}0&-e^{-\ii t\ell_P}\\-e^{\ii t\ell_P}&0\end{pmatrix}
 v_0=\cos(t\ell_P).
\]
This cosine has one zero at the midpoint of each cell of width \(P_*=\pi/\ell_P\).
We must now determine whether mixing changes the number of zeros and how far it shifts them.

\item \emph{Why each cell still contains exactly one zero.}
Section~\ref{sec:all-real} shows that \(f\) retains two properties of the cosine.
It has opposite signs at consecutive nodes, so it vanishes at least once between them.
At every zero in a given cell, the slope is nonzero and has the same sign.
This rules out a second crossing, which would have the opposite direction.
To bound the effect of mixing, we use direct estimates in a trial basis for the first six cells and oscillatory estimates in the eigenbasis thereafter.
The estimates overlap at \(6P_*\), and both scalars are positive multiples of \(F\), so the two tests agree there.

To see why the coupling is algebraically simple, we use two facts.
First, the common zero at \(-A\) is simple in space (Appendix A), so the kernel on the fiber \(\rho=\chi\) is one-dimensional (Section~\ref{sec:frozen}).
Second, the nonzero slope at the crossing makes \(t_n\) a simple zero of \(\det[s(z),\sY s(-z)]=\ii F(t)\).
Proposition~\ref{prop:physical-pole} uses this identity to show that \(D_{P,t}^{-1}\) has a simple pole there, ruling out nontrivial Jordan chains for \(K_P\).

\item \emph{How far is the zero from the midpoint?}
At large \(t\), the relative phase varies rapidly along the transfer path, so contributions to mixing from different parts of the path largely cancel.
Integration by parts gives the leading correction to the cosine, \((\kappa(P)/t)\sin(t\ell_P)\) (Section~\ref{sec:exact-asymp}).
To this order the cosine thus has argument \(t\ell_P-\kappa(P)/t\).
Setting this argument equal to \(\pi\nu_n\) and using \(P_*\ell_P=\pi\) gives the leading displacement \(\kappa(P)/(\pi\nu_n)\) from \(P_*\nu_n\).
Since \(\kappa(P)<0\), the couplings approach the midpoints from below.
\end{enumerate}

Next, we outline the proof of Theorem \ref{thm:generic}. Unlike real magic couplings, nonreal ones can be degenerate. To detect such degeneracies, we return to the unprotected momentum \(p=-4\pi/3\) and show that a magic coupling is degenerate if and only if there exists a rotation-invariant zero mode at this momentum. We can therefore study the degeneracies by restricting \(K_P\) to a single rotation sector. Using a Fredholm determinant, we show that the existence of infinitely many degenerate magic couplings, previously established for \(P_0\), persists for generic nearby potentials. We then study how the eigenvalues in different symmetry sectors respond to perturbations and show that generically their algebraic multiplicity cannot exceed two. Combining these results with the quartet symmetry gives infinitely many double magic couplings in each open quadrant. The details are given in Section \ref{sec:pert}.

\section{Reduction to a scalar boundary equation}\label{sec:scalar-reduction}

A magic coupling requires a zero mode at every momentum. We show that it suffices to study the protected zero mode at \(p=0\). More precisely, \(t\) is magic if and only if the two components of this protected mode have a common zero. We first establish this criterion at fixed \(t\) and count the resulting zero modes. We then let \(t\) vary and derive a scalar boundary equation for determining the magic couplings.

\subsection{From all Bloch momenta to one stacking site}\label{sec:frozen}

\subsubsection{The common-zero criterion for magic couplings}\label{sec:common-zero}

Fix an admissible potential \(P\) and a coupling \(t\in\C\).
At \(p=0\), the rotation-invariant zero modes of Section~\ref{sec:model-count} form the protected space
\begin{equation}\label{eq:protected-line}
  \begin{aligned}
      &\mathcal L_{P,t}=\big\{s\in H^1_{\rm loc}(\C;\C^2):\ D_{P,t}s=0,\ s(\omega z)=s(z), \\
      &\quad s(z+\gamma)=U_\gamma s(z),\ \gamma\in\Gamma\big\}.
    \end{aligned}
\end{equation}
Here \(H^1_{\rm loc}\) means that the spinor and its first weak derivatives are square-integrable on every bounded region of the plane.
The index argument for \eqref{eq:protected-index-operator} gives \(\dim\mathcal L_{P,t}\ge1\).
Since \(V_P\) is smooth, elliptic regularity for \(\Dbar s=-ktV_Ps\) makes every such zero mode smooth.

Choose any nonzero \(s=(s_1,s_2)^{\mathsf T}\in\mathcal L_{P,t}\).
The common zeros of its two components determine whether \(t\) is magic.
At a magic coupling, counting these zeros with their orders gives the number of independent zero modes of \(D_{P,t}\) at each momentum,
\begin{subequations}\label{eq:common-zero}
\begin{gather}
  \begin{aligned}
      t\text{ magic}&\ \Longleftrightarrow\ s_1(z_0)=s_2(z_0)=0 \\
      &\qquad\text{ for some }[z_0]\in X=\mathbb C/\Gamma,
    \end{aligned} \label{eq:common-zero-criterion} \\
  d_P(t)=\sum_{[z_0]\in X:\,s(z_0)=0}\operatorname{ord}_{z_0}(s) \qquad(t\text{ magic}). \label{eq:common-zero-multiplicity}
\end{gather}
\end{subequations}
We count each common zero once per moiré cell, since translation by \(\gamma\) multiplies \(s\) by the constant invertible matrix \(U_\gamma\).
The order \(\operatorname{ord}_{z_0}(s)\) is the largest integer \(m\) for which \((z-z_0)^m\) divides both components after the holomorphic transfer of Lemma~\ref{lem:freeze}.
The common-zero criterion and the multiplicity formula are known results~\cite{Fine,Deg}.
We \hyperref[sec:bundle-criterion]{prove both assertions below} for completeness.

\emph{The local form of a common zero.}
Given a common zero at \(z_0\), we will change the Bloch phase by multiplying \(s\) by a scalar function with a simple pole at \(z_0\).
To cancel this pole we need a factor \(z-z_0\) in both components.
Since \(s\) need not be holomorphic, we establish this factorization by transferring \(s\) to a holomorphic spinor.

In the equation \(\Dbar s(z)=-ktV_P(z,\bar z)s(z)\), fix \(z\) and replace \(\bar z\) in the coefficients by an independent complex variable \(\tau\).
For \(P_0\) the coefficients are entire in \(\tau\). For an admissible perturbation with \(\varsigma\ge10\), the Fourier weight gives joint holomorphy in the tube \eqref{eq:analytic-tube-radius}, whose slice at fixed \(z\) is a disk centered at \(\bar z\).
Take \(\tau_0,\tau_1\) in this disk (or anywhere in \(\C\) for \(P_0\)) and solve the initial value problem with data \(v\in\C^2\),
\begin{subequations}\label{eq:transfer-ivp}
\begin{gather}
  \partial_\tau T_z(\tau,\tau_0)=-kt V_P(z,\tau)T_z(\tau,\tau_0), \label{eq:transfer-ivp-a} \\
  T_z(\tau_0,\tau_0)=I_2, \label{eq:transfer-ivp-b} \\
  \partial_\tau Y(z,\tau)=-kt V_P(z,\tau)Y(z,\tau), \label{eq:transfer-ivp-c} \\
  Y(z,\tau_0)=v,\quad
  Y(z,\tau_1)=T_z(\tau_1,\tau_0)v. \label{eq:transfer-ivp-d}
\end{gather}
\end{subequations}
The columns of \(T_z\) are the solutions with initial data \(e_1=(1,0)^{\mathsf T}\) and \(e_2=(0,1)^{\mathsf T}\).
For the protected state we take \((\tau_0,v)=(\bar z,s(z))\).

The monodromy theorem~\cite[Theorem~4.7]{TeschlODE} gives the same \(T_z(\tau_1,\tau_0)\) along any path between the endpoints in this simply connected domain.
By uniqueness, successive transfers satisfy
\(T_z(\tau_2,\tau_1)T_z(\tau_1,\tau_0)=T_z(\tau_2,\tau_0)\), and interchanging the endpoints gives the inverse.
Moreover, \(\det T_z=1\) since \(\tr V_P=0\).
We will use the freedom to choose paths in estimating the mixing of the two modes of \(V_P\) in Sections~\ref{sec:geometry}--\ref{sec:count}.

\emph{Choosing the endpoint.}
We transfer \(s(z)\) from \(\bar z\) to an endpoint \(\tau_e(z)\) and denote the resulting spinor by \(H(z)\),
\begin{subequations}\label{eq:frozen-vector}
\begin{gather}
  \begin{aligned}
      H(z)&=\begin{pmatrix}H_1(z)\\H_2(z)\end{pmatrix}:=Y(z,\tau_e(z)) \\
      &=T_z(\tau_e(z),\bar z)s(z),
    \end{aligned} \label{eq:frozen-vector-a} \\
  s(z)=T_z(\bar z,\tau_e(z))H(z). \label{eq:frozen-vector-b}
\end{gather}
\end{subequations}
A fixed endpoint \(\tau_e\) suffices near any given point \(z_0\), where we can take \(\tau_e=\bar z_0\).
We call this choice \emph{freezing}. For the boundary equation in Section~\ref{sec:operator} we will also need endpoints that vary holomorphically with \(z\).
\begin{lemma}\label{lem:freeze}
If $\tau_e(z)$ is holomorphic, then $H$ in \eqref{eq:frozen-vector-a} is holomorphic wherever the transfer is defined. Its common zeros coincide with those of $s$ with the same orders.
\end{lemma}
\begin{proof}
Differentiate the composition law in the starting endpoint to get
$\partial_{\tau_0}T_z(\tau_e,\tau_0)=ktT_z(\tau_e,\tau_0)V_P(z,\tau_0)$.
Along the straight segment between the endpoints, Picard iteration of \eqref{eq:transfer-ivp-a} gives a locally uniformly convergent series of integrals of products of \(V_P\).
The segment depends affinely on both endpoints, so the series is jointly holomorphic in \(z\) and the endpoints.
As \(\tau_e(z)\) is holomorphic, only the starting endpoint and \(s\) contribute to the \(\bar z\) derivative. These contributions cancel by the zero-mode equation,
\begin{equation}\label{eq:frozen-holomorphy}
  \begin{aligned}
      \Dbar H&=kt T_z(\tau_e,\bar z)V_P(z,\bar z)s(z) \\
      &\mathrel{+}T_z(\tau_e,\bar z)\Dbar s(z)=0 .
    \end{aligned}
\end{equation}
For \(s\not\equiv0\), the common zeros are isolated. Otherwise both components of \(H\) would vanish on a disk by the identity theorem, and invertibility of the transfer and continuation through overlapping disks would give \(s\equiv0\).
At a common zero write \(H(z)=(z-z_0)^m\widetilde H(z)\), with \(\widetilde H(z_0)\ne0\).
The inverse transfer gives \(s(z)=(z-z_0)^m\widetilde s(z)\), where \(\widetilde s\) is smooth and \(\widetilde s(z_0)\ne0\).
Within the same domain of holomorphy, changing the holomorphic endpoint multiplies \(H\) by a holomorphic invertible matrix, so the order \(m\) is independent of that choice.
\end{proof}

\phantomsection\label{sec:bundle-criterion}\emph{A common zero implies that \(t\) is magic.}
Suppose that \(s_1\) and \(s_2\) have a common zero at \(z_0\). To show that \(t\) is magic, we construct a zero mode \(u\) at each momentum with \(\rho\ne1\).
Since momentum enters only through the boundary condition, we try multiplying \(s\) by a scalar function \(\phi(z)\) carrying the desired Bloch phase \(\rho\),
\begin{equation}\label{eq:bloch-factor}
  u(z)=\phi(z)s(z),\qquad
  \phi(z+\gamma)=\rho(\gamma)\phi(z).
\end{equation}

The product rule gives \(D_{P,t}(\phi s)=(\Dbar\phi)s\), so \(\phi\) must be holomorphic wherever at least one component of \(s\) is nonzero.
If \(\phi\) were entire, its periodic modulus would make it bounded and hence constant by Liouville's theorem. Since \(\rho\ne1\), this constant would have to be zero.
The common zero at \(z_0\) allows \(\phi\) to have a pole while \(u\) remains regular.
Indeed, if the zero has order \(m\), Lemma~\ref{lem:freeze} gives \(s(z)=(z-z_0)^m\widetilde s(z)\) with \(\widetilde s(z_0)\ne0\).
The factor \((z-z_0)^m\) cancels any pole of order at most \(m\) in both components. Thus \(u\) extends smoothly across \(z_0\) and satisfies the zero-mode equation there by continuity.

It therefore suffices to find a meromorphic function with Bloch phase \(\rho\) whose only pole modulo \(\Gamma\) is a simple pole at \(z_0\).
Following Refs.~\cite{TKV,Deg}, we construct it using
the odd Jacobi theta function~\cite{ThetaDLMF}.
Write \(\vartheta(z)=\theta_1(\pi z\mid\omega)\), whose zeros are simple and lie precisely at the lattice points.
Its translation laws are
\[
 \vartheta(z+1)=-\vartheta(z),\qquad
 \vartheta(z+\omega)=-e^{-\ii\pi\omega-2\pi\ii z}\vartheta(z).
\]
Write \(\rho(1)=e^{2\pi\ii\alpha}\), \(\rho(\omega)=e^{2\pi\ii\beta}\) with \(0\le\alpha,\beta<1\).
Since \(\rho\ne1\), the two numbers are not both zero. Thus \(\delta=\alpha\omega-\beta\notin\Gamma\), so \(\vartheta(\delta)\ne0\).
The function
\begin{equation}\label{eq:theta-factor}
 G_\rho(z)=e^{2\pi\ii\alpha z}
 \frac{\vartheta'(0)\,\vartheta(z+\delta)}
      {\vartheta(\delta)\,\vartheta(z)}
\end{equation}
has a simple pole of residue one at \(0\) and no other pole modulo \(\Gamma\).
Translation by \(1\) gives the factor \(e^{2\pi\ii\alpha}\), while translation by \(\omega\) gives \(e^{2\pi\ii(\alpha\omega-\delta)}=e^{2\pi\ii\beta}\).
Taking \(\phi(z)=G_\rho(z-z_0)\) places the pole at the common zero. Thus \(\phi s\) is a nonzero solution for every \(\rho\ne1\).
Together with \(s\) at \(\rho=1\), this proves that \(t\) is magic.

\emph{A magic coupling implies a common zero.}
Conversely, suppose that \(t\) is magic. In particular, there exists a nonzero solution \(u\) at the unprotected momentum \(\mathbf{p}=(-2k,0) \,(\rho=\chi)\). Following the proof of Proposition~3.1 in Ref.~\cite{Deg}, we compare \(u\) with the protected state \(s\) through the determinant \(\mathcal W(z)=\det[s(z),u(z)]\).
Since both columns solve the same zero-mode equation and \(V_P\) has trace zero,
\[
 \Dbar\mathcal W
 =-kt\bigl(\det[V_Ps,u]+\det[s,V_Pu]\bigr)
 =-kt(\tr V_P)\mathcal W=0 .
\]
Under translation by \(\gamma\), both columns acquire the layer matrix \(U_\gamma\), and \(u\) acquires the additional phase \(\chi(\gamma)\).
As \(\det U_\gamma=\chi(\gamma)\), we have \(\mathcal W(z+\gamma)=\chi(\gamma)^2\mathcal W(z)\).
Thus \(\mathcal W\) is entire with periodic modulus and hence constant. The nontrivial phase \(\chi^2\) forces this constant to vanish.

If \(s_1\) and \(s_2\) had no common zero, we could write \(u=\phi s\) everywhere by setting \(\phi=u_j/s_j\) wherever \(s_j\ne0\).
The two ratios agree on overlaps because \(\mathcal W=0\).
The product rule then gives \(\Dbar\phi=0\) everywhere, while the boundary conditions give \(\phi\) the Bloch phase \(\chi\).
Since \(|\phi|\) is periodic, Liouville's theorem makes \(\phi\) constant. The phase \(\chi\ne1\) then forces \(\phi=0\), contradicting \(u\ne0\).
Hence \(s_1\) and \(s_2\) have a common zero. This proves \eqref{eq:common-zero-criterion}.
The converse used only a nonzero solution at \(\rho=\chi\). Such a solution therefore suffices to establish that \(t\) is magic.

\emph{Counting the independent zero modes.}
To prove the multiplicity formula \eqref{eq:common-zero-multiplicity} of Ref.~\cite[Theorem~1]{Deg}, we first show that at a magic coupling every zero mode \(u\) of \(D_{P,t}\) has the form \eqref{eq:bloch-factor}.
For an arbitrary Bloch phase \(\rho\), the same determinant argument gives
\[
 \Dbar\mathcal W=0,\qquad
 \mathcal W(z+\gamma)=\rho(\gamma)\chi(\gamma)\mathcal W(z).
\]
Again \(\mathcal W\) is constant. For \(\rho\ne\chi^{-1}\) the translation law forces this constant to vanish.
For \(\rho=\chi^{-1}\) the determinant is periodic, but it vanishes at any common zero of \(s_1\) and \(s_2\), and at least one exists by \eqref{eq:common-zero-criterion}. Thus \(\mathcal W=0\) for every \(\rho\).

It follows that \(u=\phi s\) with \(\phi\) holomorphic away from the common zeros of \(s\) and carrying the Bloch phase \(\rho\).
Near a common zero \(z_0\) of order \(m\), write \(s(z)=(z-z_0)^m\widetilde s(z)\) and choose \(j\) so that \(\widetilde s_j(z_0)\ne0\).
The holomorphic function \((z-z_0)^m\phi=u_j/\widetilde s_j\) on the punctured disk is bounded near \(z_0\). Its singularity is removable, so \(\phi\) has at most a pole of order \(m\).
Conversely, we have seen that every such pole is cancelled in \(\phi s\).
Since \(s\) is nonzero away from these isolated zeros, distinct scalar factors give distinct wavefunctions.
It therefore suffices to count the independent meromorphic functions with phase \(\rho\) and the allowed poles.

The common zeros form a closed set of isolated points on the compact torus \(X\), so there are only finitely many.
Choose representatives \(z_1,\ldots,z_N\) in one cell, with orders \(m_1,\ldots,m_N\), and put \(d=\sum_j m_j\).

For \(\rho\ne1\), differentiation preserves the Bloch phase because the translation factors are constant. Consider the \(d\) functions
\[
 \partial_z^{\,r}G_\rho(z-z_j),\qquad 1\le j\le N,\quad 0\le r<m_j.
\]
At \(z_j\) the function indexed by \((j,r)\) has just one singular term, \((-1)^r r!/(z-z_j)^{r+1}\), since \(G_\rho\) has residue one at its simple pole.
The distinct positions and orders of the poles make these \(d\) functions linearly independent.
Subtracting a linear combination that matches all the pole terms of \(\phi\) leaves an entire function with Bloch phase \(\rho\ne1\), which must vanish.

For \(\rho=1\), choose a cell with no poles on its boundary. The integrals of \(\phi\) along opposite edges cancel by periodicity, so the residue theorem forces the residues to sum to zero.
This is the only constraint on the pole terms.
Indeed, the logarithmic derivative \(g_\vartheta=\vartheta'/\vartheta\) has simple poles of residue one. The two translation laws give \(g_\vartheta(z+1)=g_\vartheta(z)\) and \(g_\vartheta(z+\omega)=g_\vartheta(z)-2\pi\ii\).
Thus the \(N-1\) periodic differences \(g_\vartheta(z-z_j)-g_\vartheta(z-z_1)\), \(j=2,\ldots,N\), realize all allowed residues.
The derivatives \(\partial_z^{\,r}g_\vartheta(z-z_j)\), \(1\le r<m_j\), are periodic and supply the \(d-N\) higher-order pole terms independently.
After subtracting these pole terms, the remaining entire periodic function is an arbitrary constant.
We obtain \((N-1)+(d-N)+1=d\) independent modes also at \(p=0\).
Taking \(\rho=\chi\) gives \(d_P(t)=d\), proving \eqref{eq:common-zero-multiplicity}.

\emph{Uniqueness away from magic couplings.}
If \(t\) is nonmagic, \(s\) has no common zero.
For any zero mode \(u\) at \(\rho=1\), the determinant \(\det[s,u]\) is constant and has Bloch phase \(\chi\ne1\), so it vanishes.
Thus every zero mode at \(p=0\) is an entire periodic multiple of \(s\), hence a constant multiple.
In particular, \(\dim\mathcal L_{P,t}=1\).

\subsubsection{Reduction to the zeros of \texorpdfstring{\(F(t)\)}{F(t)}}\label{sec:site-criterion}

The criterion \eqref{eq:common-zero-criterion} leaves us with a search for a common zero over the entire moiré cell.
We now reduce this search to a single stacking site for real \(t\) and \(P\in\mathcal B\).
We choose the radius of \(\mathcal B\) in Theorem~\ref{thm:main} small enough for the estimates in Appendix~\ref{app:site} to hold for all real \(t\).

\emph{The protected state at the two stacking sites.}
The stacking sites \(\pm A\) lie on the imaginary axis. We use the notation
\begin{equation}\label{eq:triangle-constants}
  a=1/\sqrt3,\qquad A=\ii a.
\end{equation}
Since \((\omega-1)A=\omega^2\in\Gamma\), rotation carries each of \(\pm A\) to a lattice translate of itself.
By \eqref{eq:protected-line}, \(s_2(\pm A)=s_2(\pm\omega A)=\chi(\pm\omega^2)s_2(\pm A)\).
Since \(\chi(\pm\omega^2)\ne1\), the second component vanishes at both sites.

To make the first component real at both sites, we use reflection about the imaginary axis.
Define \((\mathcal M s)(z)=J\overline{s(-\bar z)}\) with \(J=\diag(1,-1)\).
The chain rule gives \(\Dbar(\mathcal M s)=-\mathcal M(\Dbar s)\).
By \eqref{eq:sym-reflection} and \(JV_P=-V_PJ\), the potential term also changes sign, so \(D_{P,t}\mathcal M=-\mathcal M D_{P,\bar t}\).
Reflection reverses the rotation and \(\overline{U_{-\bar\gamma}}=U_\gamma\), so \(\mathcal M\) preserves both symmetry conditions in \eqref{eq:protected-line}.
For real \(t\), \(\mathcal M\) is therefore an antilinear involution on \(\mathcal L_{P,t}\).

For any nonzero protected state \(u\), the two spinors \((u+\mathcal Mu)/2\) and \((u-\mathcal Mu)/(2\ii)\) are fixed by \(\mathcal M\).
At least one is nonzero, and we take it as \(s\).
The mirror normalization \(\mathcal Ms=s\) makes \(s_1(\ii y)\) real and \(s_2(\ii y)\) purely imaginary, while leaving the overall real scale free.

\leavevmode\phantomsection\label{sec:analytic-geometric}\emph{The only possible common zero.}
For a mirror-symmetric protected state, Appendix~\ref{app:site} shows that any common zero must lie at \(-A\) modulo \(\Gamma\) and must be simple in \(z\).
The proof adapts an energy estimate and a relation between three translates from a note shared by Maciej Zworski.
Since \(2A\notin\Gamma\), the site \(A\) cannot be a common zero. We already know that \(s_2(A)=0\), so \(s_1(A)\ne0\).
At \(-A\), where \(s_2(-A)=0\) as well, a common zero occurs precisely when \(s_1(-A)=0\).

At a magic coupling, the single simple zero gives \(d_P(t)=1\) by \eqref{eq:common-zero-multiplicity}.
The count in Section~\ref{sec:common-zero} gives one zero mode of \(D_{P,t}\) at every momentum, and the index-zero argument of Section~\ref{sec:model-count} gives one in the other chiral block as well.

\emph{The site amplitude.}
In particular, the protected state at \(p=0\) is unique up to scale at a magic coupling.
Section~\ref{sec:common-zero} gives the same uniqueness away from magic couplings.
Thus for every real \(t\) and \(P\in\mathcal B\) we can fix \(s\) uniquely by setting \(s_1(A;t)=1\).
We denote the first component at \(-A\) in this normalization by \(F(t)\).
For an arbitrary nonzero protected state the same amplitude is
\[
 F(t)=\frac{s_1(-A;t)}{s_1(A;t)} .
\]
Rescaling \(s\) leaves the ratio unchanged, so its value is real by the mirror normalization.
Since \(-A\) is the only possible common zero and \(s_2(-A;t)=0\), we obtain from \eqref{eq:common-zero-criterion}
\[
 t\text{ is magic}
 \quad\Longleftrightarrow\quad s(z_0;t)=0\text{ for some }[z_0]\in X
 \quad\Longleftrightarrow\quad s_1(-A;t)=0
 \quad\Longleftrightarrow\quad F(t)=0 .
\]

\emph{Analytic dependence on the coupling.}
A simple spatial zero at \(-A\) determines the number of zero modes at a magic coupling \(t_*\).
Whether \(F'(t_*)\ne0\) is a separate question, which we address in Section~\ref{sec:all-real}.
We first show that \(F\) is real analytic.

Fix \(t_0\in\R\) and choose a nonzero protected state \(s_0\) there.
The map in \eqref{eq:protected-index-operator} has index one and a one-dimensional kernel, so it is onto.
Its restriction to a closed complement of \(\C s_0\) is invertible at \(t_0\).
Since \(D_{P,t}\) is affine in \(t\), the Neumann series gives an analytic inverse on this complement for \(t\) near \(t_0\).
Solving \(D_{P,t}v(t)=-D_{P,t}s_0\) in the complement gives \(v(t_0)=0\).
Thus \(s(t)=s_0+v(t)\) is an analytic family of protected states in \(H^1\) with \(s(t_0)=s_0\).

To evaluate \(s\) at a site we need more regularity, since point evaluation is not continuous on \(H^1\) in two dimensions.
If \(s\) is analytic in \(t\) with values in \(H^j\), \(j\ge1\), so is \(\Dbar s=-ktV_Ps\), since \(V_P\) is smooth.
The elliptic estimate for \(\Dbar\) bounds the \(H^{j+1}\) norm of each Taylor coefficient by a constant times the sum of its \(H^j\) norm and the \(H^j\) norm of its \(\Dbar\) derivative.
Thus the series converges locally in \(H^{j+1}\). Iterating twice from \(H^1\) gives analytic dependence in \(H^3\), which embeds continuously into \(C^1\) in two dimensions.

In particular, \(s_1(\pm A;t)\) are analytic near \(t_0\).
Since \(s_1(A;t_0)\ne0\), we can divide by \(s_1(A;t)\) on a neighborhood of \(t_0\).
For real \(t\), reflection preserves the normalization \(s_1(A;t)=1\), so uniqueness gives \(\mathcal Ms=s\).
The normalized states agree on overlaps by the same uniqueness.
Thus we have proved that \(F\) is real analytic on \(\R\), and its real zeros give precisely the real magic couplings.

\subsection{The boundary equation and the choice of transfer endpoint}\label{sec:operator}

For real \(t\) and \(P\in\mathcal B\), we have reduced the magic condition to \(F(t)=0\).
How can we determine \(F(t)\) without solving for the protected state at each coupling?
We first derive a boundary equation for \(F(t)\). We then choose the transfer endpoint so that the relative propagation phase of the two modes of \(V_P\) is the same at every boundary point.

\subsubsection{Recovering the site amplitude from the boundary}\label{sec:site-boundary}

\emph{Bringing both site values to the center.}
Let \(\Delta\) be the open triangle with vertices \(0,\omega,1+\omega\), center \(A\) and upper-edge midpoint \(M=3\ii a/2\) (Figure~\ref{fig:domains}).
To compute \(F(t)=s_1(-A)/s_1(A)\), we need the protected state \(s\) at two sites, one of which lies outside the triangle.
We can bring the value at \(-A\) to \(A\) by introducing the partner \(s^\sharp(z)=\sY s(-z)\), where \(\sY=\left(\begin{smallmatrix}0&-\ii\\ \ii&0\end{smallmatrix}\right)\).
Indeed, \(s_2(\pm A)=0\) gives \(s(A)=s_1(A)e_1\) and \(s^\sharp(A)=\ii s_1(-A)e_2\).

\emph{A determinant that tests for flat bands.}
To cover all admissible potentials, we need a criterion that still works if \(s_1(A)=0\). Fix an admissible \(P\) and a real \(t\), and choose a nonzero protected state \(s\) with \(\mathcal Ms=s\).
Since \(V_P(z)\sY=-\sY V_P(-z)\), the partner solves the same zero-mode equation.
Its additional Bloch phase is \(\chi^{-1}\), since \(\sY U_{-\gamma}=\chi(\gamma)^{-1}U_\gamma\sY\).
Define the matrix \(\mathcal F\) of the two solutions and the scalar \(C(t)\) by
\begin{subequations}\label{eq:physical-wronskian}
\begin{gather}
  \mathcal F(z)=[s(z),\,\sY s(-z)],\label{eq:physical-wronskian-a} \\
  \det\mathcal F=\ii C(t).\label{eq:physical-wronskian-b}
\end{gather}
\end{subequations}
The translation laws and the zero-mode equation give
\begin{subequations}\label{eq:wronskian-laws}
\begin{gather}
  \mathcal F(z+\gamma)=U_\gamma\mathcal F(z)U_\gamma^{-1}, \label{eq:wronskian-laws-a} \\
  \Dbar\mathcal F=-ktV_P\mathcal F . \label{eq:wronskian-laws-b}
\end{gather}
\end{subequations}
The determinant is periodic by \eqref{eq:wronskian-laws-a} and holomorphic by \eqref{eq:wronskian-laws-b} since \(\tr V_P=0\).
It is therefore constant in \(z\). Evaluating at \(A\) gives \(C(t)=s_1(A)s_1(-A)\).
For \(P\in\mathcal B\) and \(s_1(A)=1\) we recover \(C(t)=F(t)\).

Even when we cannot divide by \(s_1(A)\), \(t\) is magic exactly when \(C(t)=0\)~\cite[proof of Proposition~3.4]{Fine}.
Indeed, at a magic coupling, \eqref{eq:common-zero-criterion} gives a common zero of \(s\), where the constant determinant must vanish.
Conversely, if \(C(t)=0\), at least one of \(s_1(A)\) and \(s_1(-A)\) vanishes.
Since \(s_2\) vanishes at both sites, the spinor has a common zero, and \eqref{eq:common-zero-criterion} applies.

\emph{The boundary identities.}
To recover the center values by averaging, we first make the two columns holomorphic.
Take a holomorphic endpoint \(\tau_*(z)\) on \(\Delta\), continuous on its closure, with the transfer from \(\bar z\) to \(\tau_*(z)\) in the domain of holomorphy of the coefficients.
Define the transfer matrix \(T\), the transferred columns \(h,h^\sharp\), and the boundary matrix \(W_t\) by
\begin{equation}\label{eq:boundary-symbol}
 T=T_z(\tau_*(z),\bar z),\qquad
 h=Ts,\qquad h^\sharp=Ts^\sharp,\qquad W_t=TJT^\dagger .
\end{equation}
Here \(J=\diag(1,-1)\). By Lemma~\ref{lem:freeze}, both columns of \(G=T\mathcal F=[h,h^\sharp]\) are holomorphic.
Since \(\det T=1\), we have \(\det W_t=-1\).

For real \(z\), mirror symmetry gives \(s(-z)=J\overline{s(z)}\), hence
\(Js=-\sY\overline{s^\sharp}\) and \(Js^\sharp=-\sY\overline s\).
Rotation extends these identities to the two sides through zero.
Translation by \(\omega\) extends them to the upper side \(\omega+[0,1]\), since
\(\sY\overline{U_\omega}=\chi(\omega)^{-1}U_\omega\sY\).
Using \((T^\dagger)^{-1}\sY=\sY\overline T\), which follows from \(\det T=1\), we obtain on \(\partial\Delta\)
\begin{equation}\label{eq:edge-partner-pair}
 W_t^{-1}h=-\sY\overline{h^\sharp},\qquad
 W_t^{-1}h^\sharp=-\sY\overline h .
\end{equation}

\emph{From the unit disk to the triangle.}
To isolate \(h(A)\) and \(h^\sharp(A)\) as the constant Fourier modes, we map the unit disk \(\mathbb D\) conformally onto the triangle \(\Delta\).
We choose the map \(z=z(\zeta)\) so that \(z(0)=A\) and \(z(1)=M\).
In disk coordinates we write \(h[\zeta]:=h(z(\zeta))\) and similarly for \(h^\sharp\).
In particular, \(h[0]=h(A)\) and \(h[1]=h(M)\).
The Taylor series of \(h[\zeta]\) becomes a Fourier series on the unit circle. In \(L^2\),
\[
 h[e^{\ii\varphi}]=h[0]+\sum_{n\ge1}h_n e^{\ii n\varphi},\qquad
 h(A)=h[0]=\int_0^{2\pi}h[e^{\ii\varphi}]\,\frac{\dd\varphi}{2\pi}.
\]
The uniform measure \(\dd\varphi/(2\pi)\) on the circle gives the harmonic measure \(\dd\mu_A\) on the triangle boundary, so averaging harmonic functions with this measure gives their value at \(A\).

The boundary values of \(h^\sharp\) likewise have only nonnegative Fourier modes.
Let \(\mathscr H=H^2(\mathbb D;\C^2)\) be the Hardy space of square-integrable boundary functions with only nonnegative Fourier modes, and let \(\mathsf P_+\) project onto this space.
For \(\psi\in\mathscr H\), define the boundary operator \(B_t\) by
\[
 B_t\psi=\mathsf P_+(W_t^{-1}\psi).
\]
The conjugated columns on the right of \eqref{eq:edge-partner-pair} have only nonpositive modes.
The projection therefore keeps just their constant terms,
\begin{equation}\label{eq:projected-partner-pair}
 B_t h=-\sY\overline{h^\sharp(A)},\qquad
 B_t h^\sharp=-\sY\overline{h(A)} .
\end{equation}
If \(\tau_*(A)=\bar A\), then \(T(A)=I\) and \(h^\sharp(A)=\ii s_1(-A)e_2\).
For \(P\in\mathcal B\) and \(s_1(A)=1\), the first equation becomes
\begin{equation}\label{eq:site-boundary-centered}
 B_t h=F(t)e_1,\qquad h(A)=e_1 .
\end{equation}
This is the boundary equation we sought. Its coefficients depend only on \(P,t\) and the chosen endpoint. Section~\ref{sec:count} eliminates the unknown boundary values of \(h\) to recover \(F(t)\).

\emph{When does the boundary operator have a zero mode?}
Although \(W_t\) is invertible at each boundary point, the projection in \(B_t\) can destroy invertibility.
We use the circle inner product \(\langle a,b\rangle=\int_0^{2\pi}a^\dagger b\,\dd\varphi/(2\pi)\) and the operator norm induced by the Euclidean norm for matrices.
For a bounded matrix function \(W\), let \(M_W\) act by multiplication and write \(\T(W)=\mathsf P_+M_W|_{\mathscr H}\).
Thus \(B_t=\T(W_t^{-1})\).

\begin{lemma}\label{lem:toeplitz}
For any admissible \(P\), real \(t\) and endpoint as in \eqref{eq:boundary-symbol}, \(t\) is magic if and only if \(B_t\) fails to be invertible.
\end{lemma}
\begin{proof}
If \(t\) is magic, \(C(t)=0\), so either \(s^\sharp(A)=0\) or \(s(A)=0\).
If \(s^\sharp(A)=0\), then \(h^\sharp(A)=0\) and \eqref{eq:projected-partner-pair} gives \(B_t h=0\).
If \(s(A)=0\), the same argument gives \(B_t h^\sharp=0\).
The resulting kernel vector is nonzero because \(T\) is invertible and \(s\not\equiv0\). This argument works even when \(\tau_*(A)\ne\bar A\).

If \(t\) is nonmagic, \(\det G=\ii C(t)\ne0\), so \(G\) and \(G^{-1}\) are bounded and holomorphic on the disk.
Multiplication by \(G\) is therefore invertible on \(\mathscr H\).
On the boundary, \eqref{eq:edge-partner-pair} and \(\det G=\ii C(t)\) give \(G^\dagger W_t^{-1}G=C(t)J\) by direct multiplication, since \(C(t)=s_1(A)s_1(-A)\) is real.
For any \(a,b\in\mathscr H\), \(Ga\) has only nonnegative modes, so
\[
 \langle Ga,B_t Gb\rangle=\langle Ga,W_t^{-1}Gb\rangle=C(t)\langle a,Jb\rangle .
\]
Thus \(M_G^\dagger B_t M_G=C(t)J\) on \(\mathscr H\), proving invertibility.
\end{proof}

\subsubsection{Making the propagation phase independent of position}\label{sec:endpoint}

Lemma~\ref{lem:toeplitz} lets us change the endpoint without changing the magic couplings.
We choose the endpoint so that the leading relative phase depends on \(t\) alone.
We first work with \(P_0\). Section~\ref{sec:stability} treats nearby potentials.

\emph{Why a segment with two reflected endpoints?}
On the upper edge \(z=M+x\), reflection across the horizontal line through \(\bar M\) acts on \(\tau\) by \(R_m\tau=\bar\tau-3\ii a\).
The wave formula and vertical period give \(V_P(z,\tau)^\dagger=V_P(z,R_m\tau)\).
Taking adjoints reverses the order of transfer, so for real \(t\) the identity \(JV_PJ=-V_P\) gives
\begin{equation}\label{eq:reflected-transfer}
 JT_z(\tau_1,\tau_0)^\dagger J=T_z(R_m\tau_0,R_m\tau_1).
\end{equation}
Since \(R_m\bar z=\bar z\), we can combine the two factors in \(W_t\) into one transfer,
\[
 W_tJ=T_z(\tau_*,\bar z)T_z(\bar z,R_m\tau_*)=T_z(\tau_*,R_m\tau_*).
\]
Splitting at any reflection-fixed point \(\tau_c\) thus gives \(W_t=T_z(\tau_*,\tau_c)J T_z(\tau_*,\tau_c)^\dagger\).
In Section~\ref{sec:geometry} we choose \(\tau_c\) so that the action from \(\tau_c\) to \(\tau_*\) is real.
The transferred columns \(h,h^\sharp\) still start at \(\bar z\).

\emph{The phase on a fixed segment.}
Start with \(\tau_*=\bar A\). Its reflection is \(\bar B\), where \(B=2\ii a\).
Put \(D=ka\), \(X_1=kx\), and parametrize the segment from \(\bar B\) to \(\bar A\) by
\(\tau=-3\ii a/2+\ii r/k\), \(-D/2\le r\le D/2\).
In this coordinate reflection sends \(r\) to \(-\bar r\).
Write \(\epsilon_1=1\) and \(\epsilon_\omega=\epsilon_{\omega^2}=-1\).

The off-diagonal entries \(p,q\) of \(V_{P_0}\), its eigenvalues \(\pm\lambda\), and the action \(\Lambda(x)\) along this segment are given by
\begin{subequations}\label{eq:edge}
\begin{gather}
  p(r,X_1)=\sum_{\mu^3=1} \mu \epsilon_\mu e^{\ii\bar \mu X_1-r\mu}, \label{eq:edge-p} \\
  q(r,X_1)=\sum_{\mu^3=1} \mu \epsilon_\mu e^{-\ii\bar \mu X_1+r\mu}, \label{eq:edge-q} \\
  \lambda(r,X_1)=\sqrt{pq},\quad
  \Lambda(x)=\int_{-D/2}^{D/2}\lambda(r,X_1)\,dr . \label{eq:edge-speed}
\end{gather}
\end{subequations}
Here \(p\) is a wave amplitude, distinct from the momentum component in Section~\ref{sec:model-count}.
We choose the branch of \(\lambda\) with positive real part on this segment, as justified in Section~\ref{sec:geometry}.
The transfer equation is \(\partial_r T=-\ii t\left(\begin{smallmatrix}0&p\\q&0\end{smallmatrix}\right)T\).
The eigenvalues \(\mp\ii t\lambda\) give propagation factors \(e^{\mp\ii tu}\) with \(\dd u=\lambda\,\dd r\).
The eigenvectors \((\pm p/\lambda,1)^{\mathsf T}\) change direction when \(p/q\) varies, since \((p/\lambda)^2=p/q\).
At \(x=r=0\), for example, \(p=q=2\), \(\partial_r p=-2\), \(\partial_r q=2\), so \(\partial_r\log(p/q)=-2\). Expressing the spinor in this changing basis couples the two modes.

The action \(\Lambda(x)\) varies along the edge. We will move the endpoints to make the total action constant, then choose paths in Section~\ref{sec:geometry} to keep the action real and control the mixing.
The wave sums give \(\lambda(-\bar r,X_1)=\overline{\lambda(r,X_1)}\) and \(\lambda(r,-X_1)=\overline{\lambda(\bar r,X_1)}\).
Thus \(\Lambda\) is real, positive and even in \(x\). Extend it to all three sides by rotation about \(A\).

\emph{Determining the constant action.}
Moving the upper endpoint changes the action by \(\Delta u(z)\). Moving the lower endpoint by reflection adds \(\overline{\Delta u(z)}\).
To reach a constant total action \(\ell\) while keeping \(\tau_*(A)=\bar A\), we seek a holomorphic correction \(\Delta u\) satisfying
\[
 2\re\Delta u=\ell-\Lambda\quad\text{on }\partial\Delta,\qquad \Delta u(A)=0 .
\]
Taking the boundary average in the disk coordinate fixes \(\ell\), since the mean of \(\Delta u\) is zero.

Let \(L\) be the holomorphic function with \(\re L=\Lambda\) on the boundary and \(\im L(A)=0\).
It is obtained from the harmonic extension of \(\Lambda\) by adding its harmonic conjugate.
The boundary data are Hölder continuous in the circle coordinate, so Privalov's theorem gives Hölder continuity of \(L\) up to the boundary~\cite[Sec.~IV]{MerkerPorten}.
The mean-value property gives
\begin{equation}\label{eq:period}
  \ell=\ell_{P_0}=L(A)=\frac1{2\pi}\int_0^{2\pi}\Lambda(z(e^{\ii\varphi}))\,d\varphi .
\end{equation}
The desired correction is therefore \(\Delta u=(\ell-L)/2\).
With this correction the two halves have total action \(\ell\). Their actions are complex conjugates by reflection, so whenever they are real, each equals \(\ell/2\). The factors \(e^{\mp\ii t\ell/2}\) then give the same relative phase \(t\ell\) all along the boundary.

\subsubsection{Constructing the endpoint for the three-wave potential}\label{sec:endpoint-construction}

We now find a holomorphic endpoint that produces the correction \((\ell-L)/2\).
Set \(V=\ii k(z-A)\), \(U=V^3\) and \(\eta=\ii k(\tau-\bar A)\). We require the endpoint to respect rotation about \(A\), so \(\eta_*(\omega V)=\omega^2\eta_*(V)\). Its Taylor series can contain only powers \(2,5,8,\ldots\). We therefore seek \(\eta_*=V^2 h\), or equivalently \(\tau_*(z)=\bar A+V^2h/(\ii k)\), where \(h\) now denotes a scalar holomorphic function invariant under rotation about \(A\).

Since \(e^{\ii k(A\bar\mu+\bar A\mu)}=\mu\) for \(\mu^3=1\), the two entries become
\[
 P=\sum_{\mu^3=1}\mu^2 e^{V\bar\mu+\eta\mu},\qquad
 Q=\sum_{\mu^3=1}e^{-V\bar\mu-\eta\mu}.
\]
In the Taylor expansion, \(V^m\eta^l\) carries a factor \(\mu^{2-m+l}\) in \(P\) and \(\mu^{-m+l}\) in \(Q\).
Only exponents divisible by three survive the sum over \(\mu\).
With \(\eta=V^2h\), the power of \(V\) is \(m+2l\equiv m-l\pmod 3\).
Thus \(P=3V^2 A_0(U,h)\) and \(Q=3B_0(U,h)\) at the endpoint, where
\begin{subequations}\label{eq:endpoint-series}
\begin{gather}
  A_0=\sum_{j\ge0}U^j\sum_{m+2l=3j+2}\frac{h^l}{m!\,l!}, \label{eq:endpoint-series-a} \\
  B_0=\sum_{j\ge0}U^j\sum_{m+2l=3j}\frac{(-1)^{m+l}h^l}{m!\,l!}. \label{eq:endpoint-series-b}
\end{gather}
\end{subequations}
Continue the roots from $A_0(0,0)=1/2$, $B_0(0,0)=1$. At the midpoint $V=-D/2$, and the continuation of the old positive root to the endpoint is $-3V\sqrt{A_0 B_0}$.
At fixed \(z\), parametrize the displacement from \(\bar A\) to \(\tau_*(z)\) by \(\eta=V^2s\), with \(s\) running from \(0\) to \(h\).
Then \(dr=-d\eta=-V^2\,ds\), so
\[
 \lambda\,dr=3V^3\sqrt{A_0(U,s)B_0(U,s)}\,ds .
\]
Integrating gives the change in action \(\Delta u=U\Psi(U,h)\). Equating this to \((\ell-L)/2\), we obtain
\begin{subequations}\label{eq:move}
\begin{gather}
  \Psi(U,h)=3\int_0^h\sqrt{A_0(U,s)B_0(U,s)}\,ds, \label{eq:move-a} \\
  U\Psi(U,h)=(\ell-L(z))/2 . \label{eq:move-b}
\end{gather}
\end{subequations}
The new action across the two endpoints will therefore be $\Lambda+\re(\ell-L)=\ell$. It remains to solve for \(h\) and then to connect the endpoints on the same branch of the square root. Section~\ref{sec:geometry} addresses the second step.

\emph{Existence of the endpoint.}
By threefold invariance and \(L(A)=\ell\), the quotient \((\ell-L)/(2U)\) is removable at \(A\).
We solve \(\Psi(U,h)=(\ell-L)/(2U)\) near the degree-six trial polynomial \(h_0\) given by
\begin{equation}\label{eq:trial-polynomial-coefficients}
 h_0(u)=\sum_{j=0}^6 c_j u^j,\qquad u=U/D^3 .
\end{equation}
This polynomial also determines the trial endpoint for the first six cells.
We abbreviate \(h_0(U/D^3)\) to \(h_0\). Section~\ref{sec:trial-accuracy} gives the coefficients and proves that
\begin{equation}\label{eq:trial-action-residual}
 \|h_0\|_\infty<0.141,\qquad
 \|\ell-L-2U\Psi(U,h_0)\|_\infty<0.00429,\qquad
 \re\partial_h\Psi>0.49\quad (|U|\le1.78,\ |h|\le0.2).
\end{equation}
Here \(|V|\le D\) on the closed triangle and \(D^3<1.78\).
Since \(|V|\ge D/2\) on its boundary, the maximum principle gives
\[
 \left\|\frac{\ell-L}{2U}-\Psi(U,h_0)\right\|_\infty
 \le \frac{0.00429}{2(D/2)^3}<0.49(0.05).
\]
On \(|h-h_0|=0.05\), integrating the derivative along the segment from \(h_0\) to \(h\) gives
\(|\Psi(U,h)-\Psi(U,h_0)|\ge0.49(0.05)\).
The same derivative bound makes \(\Psi(U,\cdot)\) injective in this disk.
For each \(z\in\overline\Delta\), Rouché's theorem therefore gives a unique solution \(h(z)\) in this disk.
Since \(\partial_h\Psi\ne0\), the implicit function theorem gives \(h\) locally as a holomorphic function of the two independent parameters \(U\) and \((\ell-L)/(2U)\).
Both are holomorphic in \(\Delta\) and continuous on \(\overline\Delta\). By uniqueness the local solutions agree, so \(h(z)\) has the same regularity.
Uniqueness preserves rotation and reflection symmetry.
Since \(|h-h_0|\le|\Psi(U,h)-\Psi(U,h_0)|/0.49\), we obtain
\begin{subequations}\label{eq:endpoint}
\begin{equation}\label{eq:endpoint-a}|h|<0.191,\end{equation}
\begin{equation}\label{eq:endpoint-b}
  |V|^3|h-h_0((V/D)^3)|<0.0045\quad(z\in\partial\Delta).
\end{equation}
\end{subequations}
Section~\ref{sec:trial-accuracy} also shows that \(A_0,B_0\) are nonzero in the stated region. Hence
\begin{equation}\label{eq:endpoint-eigenvector-ratio}
  b_*(z)=-V\sqrt{A_0(U,h)/B_0(U,h)}
\end{equation}
is holomorphic, has precisely one simple zero at $A$ and equals the eigenvector ratio $p/\lambda$ at the new upper endpoint. Its rotation character about $A$ is $\omega$. Under rotation through $2\pi/3$ about $A$, $V$ acquires a factor $\omega$ and $U,h$ are unchanged.

\subsection{A path with real action and a bound on mode mixing}\label{sec:geometry}

Section~\ref{sec:endpoint-construction} fixes the total action \(\ell\) between the two reflected endpoints.
We now choose the path between them.
If \(u\) is the action accumulated along the path, then \(|e^{\mp\ii tu}|=e^{\pm t\im u}\) for real \(t\).
Thus one mode can grow exponentially along the way even when the total action is real.
For the three-wave potential \(P_0\), we will construct a path on which \(u\) increases from \(0\) to \(\ell\) through real values and bound the mixing of the two modes along this path.

\subsubsection{From the spinor transfer to a half-contour}

Rotation and reflection relate the six half-edges of \(\Delta\), so we consider the right half of the upper edge.
Fix \(z=M+x\), \(0\le x<1/2\), and write \(\delta=k(1/2-x)\) for the scaled distance to the right AA vertex.
Throughout the transfer \(z\) stays fixed and only \(\tau\) varies.

The transfer \(T\) acting on the spinors in \eqref{eq:boundary-symbol} starts at \(\bar z\).
Since the coefficients for \(P_0\) are entire in \(\tau\), we may take any path to \(\tau_*=\tau_*(z)\).
As shown in Fig.~\ref{fig:wedge}(a), we first go along the reflection axis \(\im\tau=\im\bar M\) to a point \(\tau_c\), then follow a curve to \(\tau_*\).

Writing \(T_0=T_z(\tau_c,\bar z)\) and \(T_+=T_z(\tau_*,\tau_c)\), we have \(T=T_+T_0\).
Both endpoints of the first segment are fixed by \(R_m\), so \eqref{eq:reflected-transfer} gives \(JT_0^\dagger J=T_0^{-1}\).
Thus \(T_0JT_0^\dagger=J\), and the first segment cancels when we form \(W_t\),
\[
 W_t=T_+JT_+^\dagger,\qquad
 W_tJ=T_z(\tau_*,\tau_c)\,T_z(\tau_c,R_m\tau_*) .
\]
Thus the path for \(W_tJ\) runs from \(R_m\tau_*\) through \(\tau_c\) to \(\tau_*\).
We need only construct the second half, \(\tau_c\to\tau_*\), since reflecting it and reversing the direction gives the first half.
The condition of real action selects \(\tau_c\), which generally differs from \(\bar z\).

We measure \(u\) from \(\tau_c\) on this half-contour, so our target is \(u=\ell/2\) at \(\tau_*\). Recall that \(p,q\) are the two off-diagonal entries of \(V_{P_0}\) and \(\lambda=\sqrt{pq}\) in Eq. (S33).
We also want a uniform bound on the variation \(B_\delta\) of the eigenvector ratio \(p/\lambda\),
\begin{equation}\label{eq:target-angle}
 B_\delta=\tfrac12\int_{\tau_c}^{\tau_*}|\dd\log(p/\lambda)|
 =\tfrac14\int_{\tau_c}^{\tau_*}|\dd\log(p/q)|<\pi/4 .
\end{equation}
The equality follows from \(\lambda^2=pq\).
Differentiating the normalized eigenvectors gives the coupling \(c(u)=\tfrac14\partial_u\log(p/q)\) in \eqref{eq:half-contour-evolution}.
Thus \(B_\delta=\int_0^{\ell/2}|c(u)|\,\dd u\) bounds the mixing.
A uniform margin below \(\pi/4\) keeps \(\cos(2B_\delta)\) positive in \eqref{eq:coerc}, allowing us to invert the block \(A_t\) on the nonnegative Fourier modes in Section~\ref{sec:count}.

\subsubsection{Constructing the half-contour as a level curve}

\begin{figure}[tbp]
\centering
\includegraphics[width=0.90\linewidth]{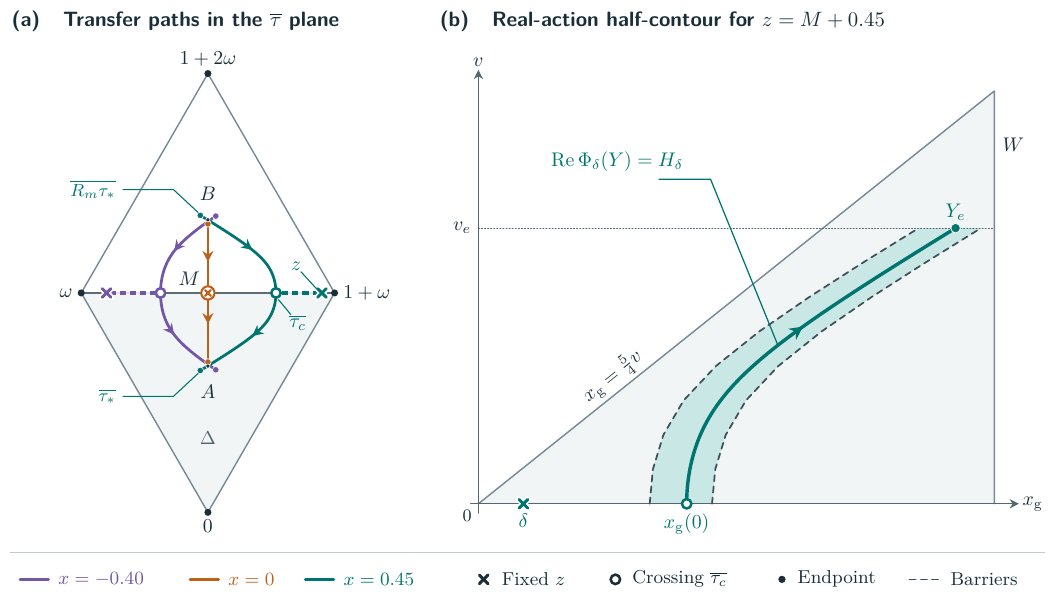}
\caption{Transfer paths for \(P_0\).
(a) In the \(\bar\tau\)-plane the starting point \(\tau=\bar z\) appears at the cross \(z=M+x\) on the upper edge of \(\Delta\).
The path for \(T\) follows the colored dashed segment to the open circle \(\bar\tau_c\), then the lower solid arc to \(\overline{\tau_*}\).
At \(x=0\) the cross and circle coincide.
The path for \(W_tJ\) follows both solid arcs from \(\overline{R_m\tau_*}\) to \(\overline{\tau_*}\).
(b) The lower teal arc for \(x=0.45\) in coordinates \((x_{\rm g},v)\), with \(v=-\im Y\) increasing upward.
The cross marks \(\delta=\pi/30\). The arc starts at \(x_{\rm g}(0)\simeq0.48446\) and ends at \(Y_e\simeq1.11003-0.64120\ii\).
The gray dashed curves illustrate the barriers bracketing the level \(H_\delta\).}\label{fig:wedge}
\end{figure}

To find the path, use \(b=k/2=\pi/3\) and change from the variable \(r\) of \eqref{eq:edge} to \(Y=b-\ii r\).
Then
\[
 z=1+\omega-\delta/k,\qquad \tau=\overline{1+\omega}-Y/k .
\]
Reflection now sends \(Y\) to \(\bar Y\), and \(\bar z\) corresponds to \(Y=\delta\).
Writing \(Y=X-\ii v\), we restrict the half-contour to the wedge
\[
 0\le X\le W=6/5,\qquad 0\le v\le X/c_{\rm w},\qquad
 c_{\rm w}=\begin{cases}
 5/4 & (0<\delta<3/20),\\
 17/10 & (3/20\le\delta\le b).
 \end{cases}
\]
This triangle in the \(Y\)-plane [Fig.~\ref{fig:wedge}(b)] keeps \(p,q\) nonzero and lets us choose a single branch of \(\lambda\).

To express the real-action condition, introduce the normalized waves \(p_\pm\), their product \(F_\delta\) and the primitive \(\Phi_\delta\).
Translating the wave sums in \eqref{eq:edge} by \(1+\omega\) gives \(p=3\omega p_-\) and \(q=3\omega^2p_+\), so
\begin{subequations}\label{eq:corner-product-primitive}
\begin{gather}
 p_\pm(Y)=\tfrac13\sum_{\mu^3=1}\mu\exp\big(\pm\ii(\delta\bar\mu+Y\mu)\big),\qquad
 F_\delta(Y)=p_+(Y)p_-(Y)=pq/9, \label{eq:corner-product-primitive-a}\\
 \Phi_\delta(Y)=\int_0^Y\sqrt{F_\delta(w)}\,\dd w,\qquad
 \dd u=\lambda\,\dd r=3\ii\,\dd\Phi_\delta . \label{eq:corner-product-primitive-b}
\end{gather}
\end{subequations}
We justify the choice \(\re\sqrt{F_\delta}>0\) below.
Since \(\im\dd u=3\,\dd\re\Phi_\delta\), the action stays real precisely when \(\re\Phi_\delta\) stays constant.
The endpoint \(Y_e\) fixes this constant, which we denote by \(H_\delta\).

\begingroup\interlinepenalty=10000
The reference endpoint \(\bar A\) and the chosen endpoint \(\tau_*(z)\) correspond to
\(Y_A=b-\ii D/2\) and \(Y_e=b-\ii(D/2-V^2h)=x_e-\ii v_e\), respectively.
By \eqref{eq:move-b}, the action from \(Y_A\) to \(Y_e\) is \(3\ii[\Phi_\delta(Y_e)-\Phi_\delta(Y_A)]=(\ell-L(z))/2\).
Taking imaginary parts gives
\begin{equation}\label{eq:level}
 H_\delta=\re\Phi_\delta(Y_e)=\re\Phi_\delta(Y_A)-\tfrac16\im L(z).
\end{equation}
\endgroup

\emph{The path.}
At each height \(0\le v\le v_e\), let \(x_{\rm g}(v)\) solve
\(\re\Phi_\delta(x_{\rm g}(v)-\ii v)=H_\delta\) in the wedge.
We show below that there is exactly one such point.
Write \(Y(v)=x_{\rm g}(v)-\ii v\), \(Y_c=Y(0)\) and \(\tau_c=\overline{1+\omega}-Y_c/k\).
Since \(Y(v_e)=Y_e\), the complete path for the spinors is
\[
 \boxed{\begin{aligned}
  \bar z\longrightarrow\tau_c &\qquad \tau=\bar z+\xi(\tau_c-\bar z), &0&\le \xi\le1,\\
  \tau_c\longrightarrow\tau_*(z) &\qquad \tau=\overline{1+\omega}-Y(v)/k, &0&\le v\le v_e .
 \end{aligned}}
\]
Since \(\Phi_\delta\) is real on the real axis, the first segment has purely imaginary action \(3\ii[\Phi_\delta(Y_c)-\Phi_\delta(\delta)]\).
This is why the cancellation of \(T_0\) in \(W_t\) is useful.
On the remaining half-contour, \(\Phi_\delta(Y_c)=H_\delta\), so \(u(v)=3\ii[\Phi_\delta(Y(v))-H_\delta]\) is real.

\emph{The branch of the square root.}
We first check that the endpoint and the reference segment lie in the stated region.
Replacing \(h\) by \(h_0\) moves \(Y_e\) by \(|V|^2|h-h_0|<0.0045/|V|\) by \eqref{eq:endpoint-b}.
Section~\ref{sec:wedge-tests} places this entire disk between \(X=c_{\rm w}v\) and \(X=W\), with \(0<v<33/50\).
Also \(b>(17/10)D/2\), so the segment from \(b\) to \(Y_A\) lies in the wedge.
Convexity then includes the segment from \(Y_A\) to \(Y_e\).

On the inclined and right sides, Section~\ref{sec:wedge-tests} verifies positivity of the harmonic function
\begin{equation}\label{eq:slant-sector-test}
 \begin{cases}
 2c_{\rm w}\re F_\delta-(c_{\rm w}^2-1)\im F_\delta & (c_{\rm w}=17/10),\\
 \re F_\delta-3\im F_\delta & (c_{\rm w}=5/4).
 \end{cases}
\end{equation}
On the real side \(F_\delta=|p_-|^2\ge0\).
The minimum principle gives strict positivity of \eqref{eq:slant-sector-test} in the interior, excluding the entire cut \(F_\delta\in(-\infty,0]\).
A zero inside the real side would have even order \(2m\ge2\).
On a small semicircle inside the wedge the leading term would turn through \(2m\pi\), making \eqref{eq:slant-sector-test} negative somewhere.
The side tests cover the two remaining real endpoints.
Thus \(\re\sqrt{F_\delta}>0\) throughout the wedge, and by conjugation in its reflection.
At \(\delta=0\) the only exception is \(Y=0\), where both waves vanish.
At \(x=0\) the endpoint value of \(\lambda=3\sqrt{F_\delta}\) agrees with \(-3V\sqrt{A_0B_0}\) from Section~\ref{sec:endpoint-construction}.
The signs therefore agree by continuity along the half-edge.
This justifies using one primitive in \eqref{eq:level}.

\emph{Existence and direction of the path.}
Since \(\partial_X\re\Phi_\delta=\re\sqrt{F_\delta}>0\), it suffices at each height to find two points where \(\re\Phi_\delta\) lies below and above \(H_\delta\), respectively.
Section~\ref{app:weighted-variation} supplies these two bounding curves, or barriers, using the vertex estimates below.
Between them there is exactly one solution \(x_{\rm g}(v)\), and \(x_{\rm g}(v_e)=x_e\) by \eqref{eq:level}.

With \(w=\sqrt{F_\delta(Y(v))}\), differentiation of the level condition gives
\(0=\re[w(x_{\rm g}'-\ii)]\), hence \(x_{\rm g}'=-\im w/\re w\).
Taking the imaginary part of the same product yields
\begin{equation}\label{eq:level-action-derivative}
 \frac{d}{dv}\im\Phi_\delta(Y(v))=-\frac{|F_\delta|}{\re w}<0,\qquad
 \frac{du}{dv}=\frac{3|F_\delta|}{\re w}>0 .
\end{equation}
The reflected half runs from \(\bar Y_e\) to \(Y_c\).
Reversal cancels the sign change of \(3\ii\) under conjugation, so its action is \(\overline{u(v_e)}=u(v_e)\).
The two halves have total action \(\ell\), hence \(u(v_e)=\ell/2\).

The graph also varies smoothly with \(z\) along the open edge.
Indeed, \(\Lambda\) is real analytic there because the reference segment is regular.
Subtracting a local holomorphic extension of \(\Lambda\) from \(L\) leaves purely imaginary boundary values, so Schwarz reflection extends \(L\) across the edge.
Equations~\eqref{eq:move-b} and~\eqref{eq:trial-action-residual} then give a smooth endpoint by the implicit function theorem.
Thus \(H_\delta\) is smooth, and the same theorem applies to the level equation since \(\re w>0\).

\subsubsection{The level near an AA vertex}\label{sec:radial}

To place the barriers near the vertex, we need an accurate value of \(H_\delta\).
Estimating the two terms in \eqref{eq:level} separately would miss a cancellation.
We first compute the slope of \(\re\Phi_\delta(Y_A)\), then show that \(\im L/6\) has the same slope.
Here \(f\lesssim g\) means \(f\le Cg\) uniformly in the indicated parameters, and \(f\asymp g\) means both comparisons hold.

\emph{The contribution from the reference segment.}
Write \(g(\delta)=\Lambda(x)\) for the action on the segment from \(\bar B\) to \(\bar A\).
Since its endpoints correspond to \(\bar Y_A\) and \(Y_A\), reflection gives
\(g(\delta)=-6\im\Phi_\delta(Y_A)=6\int_0^{D/2}\re\sqrt{F_\delta(b-\ii v)}\,\dd v\).
Put \(\eta=e^{-\ii\pi/6}\), so \(Y_A=\eta D\), and let \(\dot\Phi_0=\left.\partial_\delta\Phi_\delta(Y_A)\right|_{0+}\).
We claim that \(\re\Phi_0(Y_A)=0\) and
\begin{subequations}\label{eq:slope}
\begin{gather}
 g'(0)=-6\im\dot\Phi_0,\qquad 6\re\dot\Phi_0=-g'(0)/\sqrt3, \label{eq:slope-a}\\
 -3D/8<g'(0)<0 . \label{eq:slope-c}
\end{gather}
\end{subequations}

To compute \(\dot\Phi_0\) we integrate along the ray \(Y=\eta R\), where \(R=|Y|\).
The root vanishes at the origin when \(\delta=0\), so we must justify integrating its linear term down to \(R=0\).
In \eqref{eq:corner-product-primitive-a} the constant and linear powers of \(Y\) cancel at \(\delta=0\), leaving \(p_\pm=-Y^2/2+O(Y^5)\).
Since their \(\delta\)-derivatives are bounded, both waves remain nonzero on \(|\delta'|\le\epsilon R^2\) for small fixed \(\epsilon>0\) and small \(R>0\).
On that disk the root is \(O(R^2)\), so Cauchy's estimate bounds its first derivative at zero by \(O(1)\).
For fixed large \(K\) the integrated error after linear subtraction is therefore bounded by a constant times
\[
 \int_0^{K\sqrt\delta}(R^2+\delta)\,\dd R+
 \int_{K\sqrt\delta}^{D}\frac{\delta^2}{R^2}\,\dd R=O(\delta^{3/2}).
\]
The first bound applies to both the root and its linear approximation. The second follows from Cauchy's estimate near zero and ordinary Taylor expansion on the regular part of the ray.
On the short ray the bounds are uniform for families with common analytic bounds and leading quadratic coefficients bounded away from zero.

We now group powers of \(R\) using \(u_{\rm o}=R^3\).
In this expansion only, \(q=\delta/R^2\) denotes the scale ratio.
\begin{subequations}\label{eq:outer-expansion}
\begin{gather}
 \Fout(u_{\rm o},q;\eta)=R^{-4}F_{qR^2}(\eta R)
 =A_{\rm o}(u_{\rm o})+qB_{\rm o}(u_{\rm o})+q^2C_{\rm o}(u_{\rm o},q), \label{eq:outer-expansion-a}\\
 A_{\rm o}=\eta^4 A(u_{\rm o}),\qquad B_{\rm o}=\eta^5u_{\rm o}B(u_{\rm o}). \label{eq:outer-expansion-b}
\end{gather}
\end{subequations}
Indeed, \eqref{eq:corner-product-coefficients} gives powers \(Y^{4+6j}\) at order zero and \(Y^{5+6j}\) at first order in \(\delta\).
The real series \(A,B\) start at \(1/4,-3/20\), respectively.
For \(j\ge1\) their terms have moduli
\(\tfrac23\,3^{(4+6j)/2}u_{\rm o}^{2j}/(4+6j)!\) and
\(\tfrac23\,3^{(6+6j)/2}u_{\rm o}^{2j}/(5+6j)!\).
For \(0\le u_{\rm o}\le1.78\) the first omitted terms are below \(0.00015\) and successive ratios below \(1/100\).
Hence \(0.249<A<0.251\), \(-0.151<B<-0.149\), and
\begin{subequations}\label{eq:outer-linear-correction}
\begin{gather}
 \sqrt{A_{\rm o}}=\eta^2\sqrt A,\qquad
 B_{\rm o}/(2\sqrt{A_{\rm o}})=\ii m(u_{\rm o}), \label{eq:outer-linear-correction-a}\\
 0<m(u_{\rm o})=-u_{\rm o}B(u_{\rm o})/(2\sqrt A)<0.152u_{\rm o}\quad(u_{\rm o}>0). \label{eq:outer-linear-correction-c}
\end{gather}
\end{subequations}
Since \(\eta^3=-\ii\), the differential \(\sqrt{F_0}\,\dd Y\) is purely imaginary along this ray, giving \(\re\Phi_0(Y_A)=0\).
For the linear term the factor \(R^2\) in \(\sqrt{F_\delta}=R^2\sqrt{\Fout}\) cancels \(\partial_\delta q=1/R^2\).
Thus \(\dot\Phi_0=\ii\eta\int_0^D m(R^3)\,\dd R\).
Its direction \(\ii\eta=e^{\ii\pi/3}\) gives \eqref{eq:slope-a}, and \(0.152\sqrt3 D^3/4<1/8\) gives \eqref{eq:slope-c}.

\phantomsection\label{sec:cubic}\emph{The contribution from the endpoint correction.}
We know \(\re L=g\) on the half-edge and need \(\im L\).
We first remove the linear variation of \(g\) using a holomorphic polynomial \(G\) with the same symmetry as \(L\).
The lowest nonconstant power invariant under threefold rotation about \(A\) is \((z-A)^3\).
Since \([\ii k(z-A)/D]^3=(1+\eta_1\delta)^3\) on this edge, with \(\eta_1=e^{5\pi\ii/6}/D\), we take
\begin{equation}\label{eq:cubic-comparator}
 G(\delta)=\frac{g'(0)}{3\re\eta_1}(1+\eta_1\delta)^3 .
\end{equation}
Its prefactor is positive. Expanding on \(0\le\delta\le b\) gives
\begin{subequations}\label{eq:cubic-boundary-data}
\begin{gather}
 (\re G)'=g'(0)(1-\delta/b),\label{eq:cubic-boundary-data-a}\\
 \im G\le -g'(0)\delta/\sqrt3.\label{eq:cubic-boundary-data-b}
\end{gather}
\end{subequations}
Indeed, the imaginary part beyond linear order is the prefactor times \(\delta^2(-3\sqrt3/(2D^2)+\delta/D^3)\le0\).
The residual \(e(\delta)=g(\delta)-\re G(\delta)\) satisfies \(e'(0)=0\).
Section~\ref{sec:wedge-tests} gives
\begin{subequations}\label{eq:barrier-derivative-bounds}
\begin{align}
 e''(\delta)&>1.8950 &&(0\le\delta\le3/20),\label{eq:barrier-derivative-bounds-a}\\
 \frac{e'(\delta)}{b-\delta}&>0.4228 &&(3/20\le\delta\le b),\label{eq:barrier-derivative-bounds-b}
\end{align}
\end{subequations}
where the quotient at \(b\) denotes its one-sided limit.
Integrating the first inequality and using the second shows that \(e\) increases from the vertex to the midpoint.

This monotonicity fixes the sign of the harmonic conjugate.
In the disk coordinate \(\zeta\) of Section~\ref{sec:site-boundary}, the map \(-\zeta^3\) identifies the three edges by rotation.
Along the right half-edge its argument \(\sigma\) increases from \(0\) at the vertex to \(\pi\) at the midpoint.
Reflection extends \(\widetilde e(\sigma)=e(\delta(\sigma))\) evenly to the circle.
Since \(L(A)-G(A)\) is real, the imaginary part has zero mean.
The circular Hilbert transform therefore gives \(\im(L-G)\) as the principal value integral of
\(\widetilde e(t)\cot((\sigma-t)/2)/(2\pi)\) over \([-\pi,\pi]\).
Subtracting \(\widetilde e(\sigma)\) and pairing \(t\) with \(-t\) gives, for \(0<\sigma<\pi\),
\begin{equation}\label{eq:conjugate-boundary-integral}
 \im(L-G)=\frac{\sin\sigma}{\pi}\int_0^\pi
 \frac{\widetilde e(t)-\widetilde e(\sigma)}{\cos t-\cos\sigma}\,\dd t\le0 .
\end{equation}
The numerator and denominator have opposite signs on either side of \(\sigma\).
At both endpoints the imaginary part vanishes by symmetry.
Together with \eqref{eq:cubic-boundary-data-b} and \eqref{eq:slope-a} this yields
\begin{equation}\label{eq:conj}
 \im L/6\le\im G/6\le\delta\re\dot\Phi_0 .
\end{equation}

To see how closely the slopes match, use \(e'(0)=0\) and the regularity of the reference segment to get \(e'(\delta)=O(\delta)\).
Equations~\eqref{eq:SC-primitive}--\eqref{eq:SC-coordinate} give
\(\delta\asymp\sigma^{1/3}\) and \(d\delta/d\sigma=O(\sigma^{-2/3})\).
Hence \(|\widetilde e(t)-\widetilde e(\sigma)|\lesssim|t^{2/3}-\sigma^{2/3}|\) near zero.
There \(|\cos t-\cos\sigma|\asymp|t^2-\sigma^2|\), so setting \(t=\sigma s\) in \eqref{eq:conjugate-boundary-integral} bounds the local part by a constant times
\(\sigma^{2/3}\int_0^\infty |s^{2/3}-1|/|s^2-1|\,\dd s=O(\delta^2)\).
The remainder is \(O(\sigma)\).
Adding back the cubic gives
\begin{equation}\label{eq:local}
 \im L/6=\delta\re\dot\Phi_0+O(\delta^2).
\end{equation}
For bounded \(C^2[0,b]\) families with the same symmetries, matching the cubic to each slope separately makes the bound on \(\im(L-G)\) uniform.
Finally, the radial calculation gave \(\re\Phi_\delta(Y_A)=\delta\re\dot\Phi_0+O(\delta^{3/2})\).
Subtracting \eqref{eq:local} as in \eqref{eq:level} leaves \(H_\delta=O(\delta^{3/2})\).

\subsubsection{The limiting path and the uniform bound}\label{sec:quartic}

Section~\ref{sec:stability} will use the shape of the path near the vertex to treat nearby potentials.
By \eqref{eq:corner-product-primitive-a}, the leading terms of \(p_\pm\) are \(\pm\ii\delta-Y^2/2\), which are comparable when \(|Y|\asymp\sqrt\delta\).
Setting \(Y=\sqrt\delta\,s\) gives \(F_\delta(\sqrt\delta\,s)/\delta^2\to 1+s^4/4\).
The root contributes a factor \(\delta\) and \(\dd Y\) a factor \(\sqrt\delta\).
Thus \(\Phi_\delta(\sqrt\delta\,s)/\delta^{3/2}\) tends on compact subsets of \(|\arg s|<\pi/4\) to the primitive \(I(s)\) below.
The corresponding limiting level is the positive constant \(C\), where
\begin{subequations}\label{eq:quartic-primitive}
\begin{gather}
 I(s)=\int_0^s\sqrt{1+w^4/4}\,\dd w,\label{eq:quartic-primitive-a}\\
 C=\int_0^\infty(\sqrt{1+w^4/4}-w^2/2)\,\dd w . \label{eq:quartic-primitive-b}
\end{gather}
\end{subequations}
Indeed, the calculation on fixed segments in \eqref{eq:radial-uniform-a} gives \(H_\delta/\delta^{3/2}\to C\) for \(a_{P_0}=1\), \(b_{P_0}=1/2\).
That calculation uses the cancellation just proved and does not require the path.
Our limiting equation is therefore \(\re I(s)=C\).

To locate this curve, reflect to the upper sector and take the root positive on the real axis.
On \(s=R e^{\ii\pi/6}\), the argument of \(1+s^4/4\) lies in \([0,2\pi/3)\), so \(\re[e^{\ii\pi/6}I'(s)]>0\).
Also, throughout \(0\le\arg s\le\pi/6\),
\(I(s)=C+s^3/6+O(|s|^{-1})\) as \(|s|\to\infty\).
Indeed, \(I'(s)-s^2/2=O(|s|^{-2})\) uniformly there, so its integral over a large circular arc tends to zero.
On the ray \(s^3\) is imaginary. Hence \(\re I\) increases to \(C\) and stays below \(C\) at every finite radius.

At fixed \(y\ge0\), \(\re I(X+\ii y)\) increases for \(X>y\) because \(\re I'>0\), and tends to infinity with \(X\).
There is therefore exactly one level point in this sector, with \(X>\sqrt3\,y\).
The curve starts at the unique \(s_0>0\) with \(I(s_0)=C\) and approaches the ray, since the expansion gives \(X(X^2-3y^2)=O(|s|^{-1})\).
Reflection gives the lower branch used in the \(Y\)-plane.

For the part away from the origin we can set \(\delta=0\).
Rotation identifies the three vertex values of \(h\), and reflection exchanges the two upper vertices, so their common value is real.
At the right vertex \(V=D\omega\), giving \(Y_e=(D+D^2h)e^{-\ii\pi/6}\).
Thus the limiting ray reaches the endpoint, with \(\re\Phi_0=0\) along it by \eqref{eq:outer-linear-correction-a} and continuation.

We now return to the mixing estimate \eqref{eq:target-angle} for \(P_0\).
To obtain a numerical margin below \(\pi/4\), we enclose the paths over the entire half-edge.

\begin{lemma}[Real action and mode mixing for the three-wave potential]\label{lem:ref-variation}
For \(P_0\) and \(0<\delta\le\pi/3\), the level \eqref{eq:level} determines a unique graph in the stated wedge from \(Y_c\) to \(Y_e\).
Along the corresponding path from \(\tau_c\) to \(\tau_*(z)\), the action increases from \(0\) to \(\ell/2\), and
\begin{subequations}\label{eq:reference-angle}
\begin{gather}
 B_\delta(P_0)=\tfrac14\int_{\tau_c}^{\tau_*}|\dd\log(p/q)|,\label{eq:half-edge-angle-definition}\\
 \sup_{0<\delta\le\pi/3} B_\delta(P_0)<0.663510<\pi/4 .\label{eq:half-edge-angle-bound}
\end{gather}
\end{subequations}
\end{lemma}
\begin{proof}
Section~\ref{app:weighted-variation} brackets \(H_\delta\) at every height \(0\le v\le v_e\).
For \(0<\delta\le2^{-14}\) it uses inner and outer barriers joined by the bounds \(1.55v\le x_{\rm g}\le1.95v\) in the intermediate region.
On 185 contiguous intervals covering \([2^{-14},\pi/3]\) it uses polygonal barriers.
Strict horizontal increase gives the unique graph, and \eqref{eq:level-action-derivative} gives its orientation.
Integrating the bounds on \(\tfrac14|\dd\log(p/q)|\) between the barriers gives \(B_\delta<0.616484\) on the vertex interval and the uniform bound \eqref{eq:half-edge-angle-bound} on the whole half-edge.
\end{proof}

\subsection{Real-action half-contours for nearby moiré potentials}\label{sec:stability}

We now extend Lemma~\ref{lem:ref-variation} to nearby moiré potentials \(P\).
The key is to keep the mixing \(B_\delta(P)\) in \eqref{eq:half-edge-angle-definition} below \(\pi/4\) without shrinking the ball around \(P_0\) as \(z\) approaches the AA vertex. We first show that the endpoint \(\tau_*(z)\) varies continuously with \(P\).
Both waves stay away from zero near this endpoint, but they become small near the starting point \(\tau_c\).
We therefore rescale the path near \(\tau_c\).
Finally, we join the two parts of the path and bound the mixing along the entire half-contour.

\subsubsection{The endpoint for a perturbed potential}\label{sec:near-endpoint}

To construct the endpoint, we need to control the perturbation even when \(\tau\) moves away from \(\bar z\).
In the complexified coordinates \(x_{\rm c}=(z+\tau)/2\), \(y_{\rm c}=(z-\tau)/(2\ii)\), the waves are analytic in the tube
\begin{equation}\label{eq:analytic-tube-radius}
 |(\im x_{\rm c},\im y_{\rm c})|=|z-\bar\tau|/2<10 .
\end{equation}
Indeed, on a smaller tube of radius \(\varsigma'<10\), a Fourier mode has modulus at most \(e^{\varsigma'|\nu|}\).
Since \(\varsigma\ge10\), Cauchy--Schwarz with the norm in Section~\ref{sec:model-count} bounds each derivative of order \(j\) of \(P-P_0\) by \(C_{j,\varsigma'}\|P-P_0\|_\varsigma\).

We use this estimate both near the endpoint and along the path.
For the endpoint we use \(V=\ii k(z-A)\), \(\eta=\ii k(\tau-\bar A)=V^2h\), with \(|V|^3\le1.78\) and \(|h|\le0.2\).
For the path we use the wedge of Section~\ref{sec:geometry} and its reflection,
\begin{subequations}\label{eq:edge-wedge-coordinates}
\begin{align}
 z&=1+\omega-\delta/k,\qquad 0\le\delta\le b=k/2, \label{eq:edge-wedge-coordinates-point}\\
 \tau&=\bar M+\ii r/k=\overline{1+\omega}-Y/k, \label{eq:edge-wedge-coordinates-transfer-variable}\\
 Y&=b-\ii r=X-\ii v, \label{eq:edge-wedge-coordinates-graph}\\
 0&\le X\le W=6/5,\qquad 0\le v\le X/c_{\rm w}. \label{eq:edge-wedge-coordinates-wedge}
\end{align}
\end{subequations}
Here \(c_{\rm w}=5/4\) for \(\delta<3/20\) and \(17/10\) otherwise.
The left side of \eqref{eq:analytic-tube-radius} is at most \((|V|+0.2|V|^2)/(2k)\) at the endpoint and \((b+W\sqrt{1+(4/5)^2})/(2k)\) in the wedges.
Both are below 1, leaving room for small neighborhoods and, by convexity at fixed \(z\), the straight segments to \(\bar z\) and \(\bar A\).

\emph{The change in action.}
Rotation about \(A\) combines rotation about zero with translation by \((1-\omega)A=1+\omega\).
By \eqref{eq:sym} the entries \(P,Q\) acquire factors \(\omega^2,1\), respectively.
Since \(V^m\eta^n\) acquires \(\omega^{m-n}\) and \(m+2n\equiv m-n\pmod3\), substituting \(\eta=V^2h\) gives
\[
 P=3V^2A_P(U,h),\qquad Q=3B_P(U,h),\qquad U=V^3 .
\]
As \(P\to P_0\), the factors converge with their derivatives to \(A_0,B_0\) on \(|U|\le1.78,\ |h|\le0.2\).
The first entry has no constant or linear term in \(V\), so Cauchy's formula controls the quotient by \(V^2\) even at zero.
Section~\ref{sec:trial-accuracy} bounds both reference factors away from zero.
Thus \(A_P/A_0\) and \(B_P/B_0\) are close to one, and their principal square roots continue the choice in \eqref{eq:move-a}.
The change in action from \(\bar A\) to \(\tau_*(z)\) is therefore \(U\Psi_P(U,h)\), where
\[
 \Psi_P(U,h)=3\int_0^h\sqrt{A_P(U,s)B_P(U,s)}\,\dd s .
\]

\emph{The action on the fixed segment.}
To find the required change, we need the action before moving the endpoint.
Write \(p=P(z,\tau(r))\), \(q=Q(z,\tau(r))\) and \(\lambda=\sqrt{pq}\).
On the fixed segment of \eqref{eq:edge-speed}, the reference product avoids the cut \((-\infty,0]\) by Section~\ref{sec:geometry}.
By compactness and uniform convergence this remains true in a common neighborhood for nearby \(P\).
Thus the action
\begin{equation}\label{eq:perturbed-edge-action}
 \Lambda_P(z)=g_P(\delta)=\int_{-D/2}^{D/2}\lambda(r)\,\dd r,\qquad D=k/\sqrt3 ,
\end{equation}
and its first two edge derivatives converge uniformly to their reference values.
The period \(1+2\omega\) and \eqref{eq:sym-reflection} give \(Q(z,R_m\tau)=\overline{P(z,\tau)}\) on the upper edge.
Hence \(\lambda(-r)=\overline{\lambda(r)}\) for real \(r\), so the action is real.
The mirror in \eqref{eq:sym-reflection} exchanges \(M+x\) and \(M-x\) and fixes \(\tau(r)\), making the action even in \(x\).

Extend \(\Lambda_P\) to the other edges by rotation.
Its mean \(\ell_P=\int_{\partial\Delta}\Lambda_P\,\dd\mu_A\) determines the spacing \(P_*(P)=\pi/\ell_P\).
On a small enough ball \(\ell_P\ge\ell_{P_0}/2\).
Since \(\mu_A\) has mass one and the square root stays away from its cut, the spacing satisfies
\[
 |P_*(P)-P_*(\widetilde P)|
 \le \frac{4\pi}{\ell_{P_0}^2}\|\Lambda_P-\Lambda_{\widetilde P}\|_\infty
 \le C\|P-\widetilde P\|_\varsigma .
\]

\emph{Solving for the endpoint.}
We also need the variation of \(\Lambda_P\) about its mean.
As in Section~\ref{sec:endpoint}, let \(L_P\) be holomorphic in \(\Delta\) with \(\re L_P=\Lambda_P\) on the boundary and \(L_P(A)=\ell_P\).
The edge values agree at each vertex by symmetry.
The \(C^1\) convergence of \(\Lambda_P\) on each edge and the \(1/3\)-Hölder parametrization in \eqref{eq:SC-primitive}--\eqref{eq:SC-coordinate} give convergence in \(C^\beta\) on the circle for \(0<\beta<1/3\).
Privalov's theorem then gives uniform convergence of \(L_P\) on the closed triangle.

The required change in action is \((\ell_P-L_P)/2\), so we solve
\begin{equation}\label{eq:perturbed-endpoint-equation}
 \Psi_P(U,h)=\frac{\ell_P-L_P(z)}{2U},\qquad
 \tau_*(z)=\bar A+\frac{V^2h}{\ii k} .
\end{equation}
Rotation makes the quotient removable at \(U=0\).
Since \(|V|\ge D/2\) on the boundary, the maximum principle gives uniform convergence of the quotient throughout the triangle.
For \(P_0\), \eqref{eq:trial-action-residual} bounds the residual at \(h_0\) by \(0.00429/[2(D/2)^3]<0.49(0.05)\).
On \(|h-h_0|=0.05\), the change in \(\Psi_{P_0}\) from \(h_0\) exceeds \(0.49(0.05)\) by the derivative bound in the same equation.
These strict inequalities persist for nearby \(P\).

Rouché's theorem thus gives a unique solution \(h\) in the disk.
As in Section~\ref{sec:endpoint-construction}, the implicit function theorem gives holomorphy in the interior, and the divided difference bound gives continuity up to the boundary and uniform convergence to the reference solution.
Uniqueness preserves rotation and reflection since the trial polynomial has real coefficients and depends only on \(U\).
The nonvanishing of \(A_P,B_P\) ensures that \(b_*=-V\sqrt{A_P/B_P}\) still has a single simple zero at \(A\).
By uniform convergence, the endpoint \(Y_e=b-\ii(D/2-V^2h)\) stays strictly inside the wedge.

For fixed \(t\), the original transfer \(T_z(\tau_*(z),\bar z)\) is continuous even at the vertices.
Indeed, along the straight segment in the tube \eqref{eq:analytic-tube-radius}, both the coefficients and the endpoints vary continuously with \(z\).

\subsubsection{The scale of the path near an AA vertex}\label{sec:corner}

The endpoint fixes the level that the path must follow.
To find where this level meets the real axis near the AA vertex, we let \(P\to P_0\) and \(\delta\downarrow0\) together.

\emph{The waves near the vertex.}
As in \eqref{eq:corner-product-primitive-a}, remove the constant layer phases and write
\[
 p_\pm(\delta,Y)=\tfrac13 P(\pm\delta/k,\pm Y/k),\qquad
 p=3\omega p_-,\qquad q=3\omega^2p_+,\qquad F_\delta(Y)=p_+p_-=pq/9 .
\]
These identities follow from \eqref{eq:edge-wedge-coordinates} and \(\chi(1+\omega)=\omega^2\).
We keep this order of \(p,q\) because interchanging them reverses the sign of \(\partial_u\log(p/q)\) in the endpoint term of \eqref{eq:location-coefficient-integral}.

To compare \(\delta\) with \(Y^2\), assign weight two to \(\delta\) and one to \(Y\).
By \eqref{eq:sym}, a monomial \(\delta^mY^n\) in \(p_+\) has \(m-n\equiv1\pmod3\) and coefficient \(\ii^{m+n}\) times a real number.
Thus \(2m+n\equiv2\pmod3\). Only \(\delta,Y^2\) have weight two, and the next possible weight is five.
Writing \(\varrho=|Y|+\sqrt\delta\), we obtain
\begin{subequations}\label{eq:perturbed-corner-expansion}
\begin{gather}
 p_\pm=-b_PY^2\pm\ii a_P\delta+O(\varrho^5),\label{eq:perturbed-corner-expansion-a}\\
 (a_P,b_P)\longrightarrow(1,1/2)\quad\text{as }P\to P_0 .\label{eq:perturbed-corner-expansion-b}
\end{gather}
\end{subequations}
In particular \(a_P,b_P\) are real and positive for nearby \(P\).
The mixed terms cancel in the product, giving \(F_\delta=F_{\rm q}+O(\varrho^7)\), where \(F_{\rm q}=a_P^2\delta^2+b_P^2Y^4\).
In the wedges \(4|\arg Y|\le4\arctan(4/5)<\pi\), so the two terms in \(F_{\rm q}\) cannot cancel.
Thus \(|F_{\rm q}|\asymp\varrho^4\) and its argument stays bounded away from \(\pm\pi\).
The \(O(\varrho^7)\) error preserves this separation for small \(\varrho>0\), giving \(\re\sqrt{F_\delta}\gtrsim\varrho^2\) uniformly in \(P\).

On the remaining compact region, the same branch persists by the strict bounds of Section~\ref{sec:geometry}.
At \(Y_e\) the two expressions \(3\sqrt{F_\delta}\) and \(-3V\sqrt{A_PB_P}\) for \(\lambda\) agree by continuity from \(P_0\).
We can therefore use the primitive \(\Phi_\delta(Y)=\int_0^Y\sqrt{F_\delta(w)}\,\dd w\) for both the path and the endpoint correction.
As in \eqref{eq:level}, reflection and \eqref{eq:perturbed-endpoint-equation} give, with \(Y_A=De^{-\ii\pi/6}\),
\begin{subequations}\label{eq:near-height}
\begin{gather}
 g_P(\delta)=-6\im\Phi_\delta(Y_A),\label{eq:near-height-a}\\
 H_\delta=\re\Phi_\delta(Y_e)=\re\Phi_\delta(Y_A)-\tfrac16\im L_P(z).\label{eq:near-height-b}
\end{gather}
\end{subequations}

\emph{Cancellation of the linear terms.}
When \(|Y|\asymp\sqrt\delta\), the two terms in each wave in \eqref{eq:perturbed-corner-expansion-a} are comparable.
Integrating a root of order \(\delta\) over a distance of order \(\sqrt\delta\) gives \(\Phi_\delta(Y)=O(\delta^{3/2})\).
To see whether the level \(H_\delta\) reaches this region, we first check that the terms of order \(\delta\) in \eqref{eq:near-height-b} cancel for every nearby \(P\).

Write \(F(\delta,Y)=F_\delta(Y)\).
Interchanging the waves shows that \(F\) is even under simultaneous negation.
Its coefficients are real and only terms with \(m-n\equiv2\pmod3\) occur.
Thus the powers of \(Y\) in \(F(0,Y)\) and \(\partial_\delta F(0,Y)\) are \(4+6j\) and \(5+6j\), respectively.
On the ray \(Y=\xi R\), \(\xi=e^{-\ii\pi/6}\), we have \(\xi^6=-1\).
Thus \(F(0,Y)/\xi^4\) and \(\partial_\delta F(0,Y)/\xi^5\) are real, and the former stays positive up to \(Y_A\) for \(R>0\) by nonvanishing.
Since \(\partial_\delta\sqrt F=(\partial_\delta F)/(2\sqrt F)\) and \(\dd Y=\xi\,\dd R\), \(\Phi_0(Y_A)\) is purely imaginary and \(\dot\Phi_0=\left.\partial_\delta\Phi_\delta(Y_A)\right|_{0+}\) is a real multiple of \(\xi^4\).
The radial estimate of Section~\ref{sec:radial} justifies differentiating under the integral down to \(R=0\).

It follows from \eqref{eq:near-height-a} that \(6\re\dot\Phi_0=-g_P'(0)/\sqrt3\).
Choosing the cubic in \eqref{eq:cubic-comparator} with this \(g_P'(0)\) makes the residual slope zero.
Since the \(C^2\) bounds on \(g_P\) are uniform, \eqref{eq:local} gives \(\im L_P/6=\delta\re\dot\Phi_0+O(\delta^2)\).
This cancels the linear term of \(\re\Phi_\delta(Y_A)\) in \eqref{eq:near-height-b}.

\emph{The remaining level.}
We can compute it before constructing the path.
Integrate to \(Y_A\) along a short fixed real segment \([0,Y_0]\) followed by a fixed path away from zero in the wedge.
After subtracting the constant and linear terms in \(\delta\), the second part contributes \(O(\delta^2)\).
On the first part set \(E=\sqrt{F_\delta}-\sqrt{F_{\rm q}}\). We claim
\begin{equation}\label{eq:perturbed-taylor-error}
 |E|\lesssim\varrho^5,\qquad |\partial_\delta^2 E|\lesssim\varrho .
\end{equation}
Indeed, on this real segment \(F_{\rm q}\gtrsim\varrho^4\).
For \(|\delta'-\delta|\le\epsilon\varrho^2\) in the complex plane, \(F_{\rm q}\) changes by \(O(\epsilon\varrho^4)\) and the Taylor remainder for \(F-F_{\rm q}\) stays \(O(\varrho^7)\).
For small \(\epsilon,Y_0,\delta\) both values thus stay in the right half-plane for \(\varrho>0\).
Dividing \(F-F_{\rm q}\) by \(\sqrt F+\sqrt{F_{\rm q}}\) gives the first bound throughout the disk, and Cauchy's estimate gives the second.

The second bound in \eqref{eq:perturbed-taylor-error} gives an integrated Taylor remainder of order \(\delta^2\) for \(E\).
For \(Y>0\) the linear term of \(\sqrt{F_{\rm q}}\) vanishes, leaving
\(\int_0^{Y_0}(\sqrt{F_{\rm q}}-b_PY^2)\,\dd Y\).
Substituting \(Y=\sqrt{a_P\delta/b_P}\,x\) gives
\begin{subequations}\label{eq:radial-uniform}
\begin{gather}
 H_\delta=\frac{a_P^{3/2}}{\sqrt{b_P}}\,J_{\rm q}\,\delta^{3/2}+O(\delta^2),\label{eq:radial-uniform-a}\\
 J_{\rm q}=\int_0^\infty(\sqrt{1+x^4}-x^2)\,\dd x
 =\frac{\Gamma_{\rm E}(1/4)^2}{6\sqrt\pi}.\label{eq:radial-uniform-b}
\end{gather}
\end{subequations}
The integrand is \(O(x^{-2})\) at infinity, so extending the rescaled upper limit to infinity costs \(O(\delta^2)\) after restoring the prefactor.
To evaluate \(J_{\rm q}\), replace \(1\) by \(a>0\), rescale \(x\) by \(a^{1/4}\) and differentiate at \(a=1\).
This gives \(J_{\rm q}=\tfrac23\int_0^\infty(1+x^4)^{-1/2}\,\dd x\), a beta integral yielding \eqref{eq:radial-uniform-b} with Euler's gamma function \(\Gamma_{\rm E}\).
By \eqref{eq:perturbed-corner-expansion-b}, \(H_\delta/\delta^{3/2}\to\sqrt2\,J_{\rm q}=C\) in the joint limit.
We have thus recovered the level in \eqref{eq:quartic-primitive-b}.

\subsubsection{Constructing the half-contour and bounding the mixing}\label{sec:glue}

We now follow the level \(\re\Phi_\delta(X-\ii v)=H_\delta\) from \(v=0\) to the endpoint \(Y_e=x_e-\ii v_e\).
Since \(\partial_X\re\Phi_\delta=\re\sqrt{F_\delta}>0\) for \(\delta>0\), any two solutions at the same height coincide.
We can therefore construct the graph \(X=x_{\rm g}(v)\) in pieces.

Near the vertex we use the scale \(\sqrt\delta\) at the start and the original scale near the endpoint.
Fix a large \(K\) and a small \(d>0\) below the limiting endpoint height.
For \(P\) close to \(P_0\) and \(\delta>0\) sufficiently small, we can cut the path at \(v=K\sqrt\delta\) and \(v=d\), with \(0<K\sqrt\delta<d<v_e\).
The interval between the cuts grows in the rescaled coordinate \(v/\sqrt\delta\), so we must bound its contribution to \(B_\delta(P)\) separately.

\emph{Near the start, \(0\le v\le K\sqrt\delta\).}
Set \(Y=\sqrt\delta\,s\).
By \eqref{eq:perturbed-corner-expansion-a} and \eqref{eq:radial-uniform-a}, as \(P\to P_0\) and \(\delta\downarrow0\),
\[
 \frac{p_\pm(\delta,\sqrt\delta\,s)}{\delta}\longrightarrow -s^2/2\pm\ii,\qquad
 \frac{\re\Phi_\delta(\sqrt\delta\,s)-H_\delta}{\delta^{3/2}}
 \longrightarrow \re I(s)-C .
\]
Up to scaled height \(K\), the curve \(\re I(s)=C\) of Section~\ref{sec:quartic} lies in a compact region where the limiting waves are nonzero and \(\re I'(s)>0\).
There the Taylor expansion gives convergence with first derivatives.
The implicit function theorem therefore gives the nearby graph and its \(C^1\) convergence, using reflection at the real axis.
The common factor \(\delta\) cancels in the ratio of the waves, so the logarithmic derivatives along the graphs also converge.
This gives convergence of the variation on this first part.

\emph{Between the cuts, \(K\sqrt\delta\le v\le d\).}
To locate the graph, take two rays of arguments \(-\theta_\pm\) with
\(0<\theta_-<\pi/6<\theta_+<\arctan(4/5)\).
Between them \(v\le|Y|\le v/\sin\theta_-\).
For small \(d\) the radial estimates of Section~\ref{sec:radial} apply throughout this region.
The integral up to a fixed large multiple of \(\sqrt\delta\) is \(O(\delta^{3/2})\).
Beyond it, the constant and linear terms of the root are \(b_PY^2+O(|Y|^5)\) and \(O(\delta |Y|^3)\), since \(\partial_\delta F(0,Y)=O(|Y|^5)\).
The remainder \(O(\delta^2/|Y|^2)\) integrates to \(O(\delta^{3/2})\). Hence
\begin{equation}\label{eq:overlap-action}
 \Phi_\delta(Y)=b_PY^3/3+O(|Y|^6+\delta|Y|^4+\delta^{3/2}).
\end{equation}
On the two rays \(\re(Y^3)/|Y|^3=\cos(3\theta_\pm)\) has opposite signs.
After division by \(|Y|^3\), the error and \(H_\delta\) together are \(O(d^3+\delta d+K^{-3})\).
Thus for large \(K\) and small \(d\) the rays bracket the level at every height, giving a unique graph between them.

To bound the mixing, recall that \(p_+/p_-=1+O(|Y|^3)\) at \(\delta=0\) by \eqref{eq:perturbed-corner-expansion-a}.
On a disk of radius \(\epsilon|Y|\) about \(Y\), each wave has modulus comparable to \(|Y|^2\) at \(\delta=0\) and changes by \(O(\delta)\).
The relative change is \(O(\delta/|Y|^2)=O(K^{-2})\), so both waves stay nonzero.
Thus \(\log(p_+/p_-)=O(|Y|^3+\delta/|Y|^2)\) on the branch near one.
Cauchy's estimate gives
\begin{equation}\label{eq:overlap-log-derivative}
 |\partial_Y\log(p_+/p_-)|\lesssim |Y|^2+\delta/|Y|^3 .
\end{equation}
As in \eqref{eq:level-action-derivative}, \(x_{\rm g}'=-\im\sqrt{F_\delta}/\re\sqrt{F_\delta}\) is bounded by the sector estimate.
Since \(|Y|\asymp v\) and \(|\dd Y|\lesssim\dd v\), the variation between the cuts is at most a constant times
\[
 \int_{K\sqrt\delta}^{d}(v^2+\delta v^{-3})\,\dd v
 \lesssim d^3+K^{-2},
\]
with a constant independent of \(P,\delta,K,d\).

\emph{Near the endpoint, \(d\le v\le v_e\).}
The limiting graph is the ray of angle \(-\pi/6\) in Section~\ref{sec:quartic}.
On a compact neighborhood of this part of the ray, \(\re\sqrt{F_\delta}\) stays positive and bounded away from zero.
The primitives converge by dominated convergence on the straight integration segments, and their derivatives converge uniformly on the neighborhood.
The implicit function theorem gives the nearby graph up to and slightly beyond the limiting endpoint height.
Since \(Y_e\) converges and satisfies the level equation, it lies on this graph.
Both waves stay nonzero here, so the variation also converges.

At each cut the adjacent graphs solve the same level equation and hence agree.
We have thus obtained a single half-contour from the real axis to \(Y_e\).
By \eqref{eq:level-action-derivative} the action increases along it.
The reflected half has the same action, so each half contributes \(\ell_P/2\).

\emph{One ball for the entire half-edge.}
For fixed \(K,d\) the variations on the first and last parts have limits.
Since the middle part contributes \(O(d^3+K^{-2})\), any two subsequential limits of \(B_\delta(P)\) differ by at most a constant times \(d^3+K^{-2}\).
Letting \(K\to\infty\) and \(d\downarrow0\) shows that the joint limit equals the limit along \(P=P_0\).
It is at most \(0.616484\) by the vertex estimate in the proof of Lemma~\ref{lem:ref-variation}.

If instead \(\delta\to\delta_*>0\) as \(P\to P_0\), the argument near the endpoint applies to the entire reference graph, with reflection at the start.
On each closed arc away from the vertex, the waves and their derivatives converge in a common neighborhood of the graphs.
Thus \(B_\delta(P)\to B_{\delta_*}(P_0)<0.663510\).
At \(\delta_*=3/20\) the wedges are nested, so uniqueness at each height gives the same reference graph from either side.

Set \(B_*=(\pi/4+0.663510)/2\).
If the path construction or the bound \(B_\delta(P)\le B_*\) failed in arbitrarily small balls, we could take a sequence \(P\to P_0\) with such a failure and pass to a subsequence with \(\delta\to\delta_*\in[0,k/2]\).
The two cases above exclude every possible limit.
Thus one ball \(\mathcal B\) as in Theorem~\ref{thm:main} suffices, and
\begin{equation}\label{eq:uniform-angle}
 \sup_{\substack{P\in\mathcal B\\0<\delta\le k/2}}B_\delta(P)\le B_*<\pi/4 .
\end{equation}

\emph{The first moment of the mixing.}
In Section~\ref{sec:effective}, differentiating \(e^{\mp\ii tu}\) with respect to \(t\) introduces a factor \(u\).
With \(u=\int_{r_c}^r\lambda\,\dd r\) measured from the point \(r_c\) corresponding to \(\tau_c\), set \(u_*=\ell_P/2\) and \(c(u)=\tfrac14\partial_u\log(p/q)\).
We will therefore need the first moment \(m_1(u_*)=\int_0^{u_*}u|c(u)|\,\dd u\) as well as the total variation \(B_\delta(P)=\int_0^{u_*}|c(u)|\,\dd u\).

At the cut \(Y_d=x_{\rm g}(d)-\ii d\), the action \(u(d)=-3\im\Phi_\delta(Y_d)\) converges for fixed \(d\) to the action on the limiting ray.
The latter is \(O(d^3)\) because the limiting root is \(O(|Y|^2)\).
By \eqref{eq:uniform-angle},
\begin{equation}\label{eq:moment-at-cut}
 \int_0^{u(d)}u|c(u)|\,\dd u\le B_*u(d).
\end{equation}
Above the cut, the graph, the density \(|c(u)|\,\dd u\) and the endpoint converge.
Letting \(d\downarrow0\) thus gives the same joint limit for \(m_1(u_*)\) as along \(P=P_0\).

All these estimates hold on one ball independent of \(t\), which we will shrink further in Section~\ref{sec:whole-ball}.

\subsection{One extra Fourier mode and the amplitude at the stacking site}\label{sec:count}
We now return to the boundary equation \eqref{eq:site-boundary-centered}, \(B_t h=F(t)e_1\) with \(h(A)=e_1\).
Our goal is to recover the site amplitude \(F(t)\) from \(W_t\) alone for every real \(t\) and \(P\in\mathcal B\).

We express \(h\) in the eigenbasis \(Z\) of \(V_P\) at the endpoint \(\tau_*(z)\).
The two eigenvectors coalesce at \(A\), and with our normalization \(\det Z=\zeta\).
Thus \(Z^{-1}h\) can have just one negative Fourier mode, of index \(-1\).
We first solve for all the nonnegative modes in terms of its amplitude.
We then use \(h(A)=e_1\) to fix this amplitude and show that the remaining equation gives \(f_P(t)=|\lambda_Z|^2F(t)\), where \(\lambda_Z\ne0\) depends only on \(Z\).

\emph{Controlling the nonnegative Fourier modes.}
In the basis \(Z\), the boundary matrix is \(M=Z^\dagger W_t^{-1}Z\).
To solve for the nonnegative modes we need to invert its compression \(A_t=\T(M)\) to \(\mathscr H\).
We use two facts from Section~\ref{sec:stability}.
The action from \(\tau_c\) to \(\tau_*(z)\) has the same value \(u_*=\ell_P/2\) along the edge, and the mixing satisfies the uniform bound \eqref{eq:uniform-angle}.

Let \(S\) interchange the two components and put \(K(b)=\left(\begin{smallmatrix}b&-b\\1&1\end{smallmatrix}\right)\).
Along the half-contour write \(u=\int_{r_c}^r\lambda\,\dd r\), \(b_r=p/\lambda\) and \(E(u)=(2b_r)^{-1/2}K(b_r)\), choosing the square root continuously along the path.
Let \(U(u)\) transfer the coefficients in this varying eigenbasis from action \(0\) to \(u\). Concretely, if the initial spinor has coefficients \(a_+(0),a_-(0)\) in the eigenbasis, its coefficients at \(u\) are
\begin{equation}\label{eq:mode_mixing}
\begin{pmatrix}a_+(u)\\a_-(u)\end{pmatrix}
=
U(u)\begin{pmatrix}a_+(0)\\a_-(0)\end{pmatrix}.
\end{equation}
The spinor transfer from \(\tau_c\) to \(\tau_*\) is then
\[
 T_+=E(u_*)U(u_*)E(0)^{-1}.
\]
Since \(E^{-1}V_PE=\lambda J\) and \(E^{-1}\partial_u E=-cS\), the equation for \(U\) is
\begin{subequations}\label{eq:half-contour-evolution}
\begin{gather}
  U'=(-\ii tJ+c(u)S)U = \left(\begin{array}{cc}
     -\ii t  & c(u) \\
      c(u) & \ii t
  \end{array}\right)U, \label{eq:half-contour-evolution-a} \\
  c(u)=\tfrac12\partial_u\log b_r=\tfrac14\partial_u\log(p/q),\quad
  U(0)=I. \label{eq:half-contour-evolution-b}
\end{gather}
\end{subequations}
Here the prime denotes \(\partial_u\). The off-diagonal terms \(c(u)\) in the evolution equation
generate off-diagonal elements in \(U(u)\), which describe
the mixing between the two eigenmodes as shown in
Eq.~\eqref{eq:mode_mixing}.
At \(\tau_c\), reflection gives \(q=\bar p\), so \(|b_{r_c}|=1\) and \(E(0)^{-1}JE(0)^{-\dagger}=-S\), where \(G^{-\dagger}=(G^{-1})^\dagger\).
Substituting \(T_+\) into \(W_t=T_+JT_+^\dagger\) from Section~\ref{sec:geometry} gives
\(W_t=-E_+U(u_*)S U(u_*)^\dagger E_+^\dagger\), with \(E_+=E(u_*)\).

To use Fourier modes we choose a normalization of the endpoint eigenvectors that is holomorphic in the disk.
Write \(b_*=b_*(z(\zeta))\) and set
\begin{subequations}\label{eq:symbol-normalization}
\begin{gather}
  Z=(2b_*/\zeta)^{-1/2}K(b_*), \label{eq:symbol-normalization-a} \\
  N_t=Z^{-1}W_t Z^{-\dagger},\qquad M=N_t^{-1}\quad (|\zeta|=1). \label{eq:symbol-normalization-c}
\end{gather}
\end{subequations}
By Section~\ref{sec:near-endpoint}, \(b_*\) has just one zero, simple at \(A=z(0)\).
Thus \(b_*/\zeta\) is holomorphic in the disk, continuous and nonzero on its closure.
It follows that \(\det Z=\zeta\) and that \(Z\) differs from \(E_+\) only by a phase on the circle.
Since \(Z\) is invertible there and \(W_t\) is continuous at the vertices, \(N_t\) extends continuously to the vertices.

We remove the propagation phases from \(U\) by setting \(X_t(u)=e^{\ii tuJ}U(u)\) and \(X_{t,*}=X_t(u_*)\).
Put \(D_t=e^{-\ii tu_*J}\) and \(J_t=-D_t S D_t^\dagger\).
The phase relating \(Z\) to \(E_+\) cancels in \eqref{eq:symbol-normalization-c}, giving
\begin{equation}\label{eq:symbol}
  N_t=-D_t X_{t,*} S X_{t,*}^{\dagger} D_t^{\dagger},\quad
  \det N_t=-1 .
\end{equation}
Put \(Y_*=X_{t,*}^{-1}\). Since \(S^2=I\) and \(D_t\) is unitary, we obtain
\begin{equation}\label{eq:unitary-inverse-symbol}
 J_t M=J_t N_t^{-1}=D_t(SY_*^{\dagger}SY_*)D_t^{\dagger} .
\end{equation}
Without mixing, \(X_{t,*}=I\), so \(M=J_t\) and \(J_tM=I\).
To invert \(A_t\) in the presence of mixing, it suffices to keep the Hermitian part \(\re(J_tM)\) uniformly positive.
Here \(\re G=(G+G^\dagger)/2\).
By \eqref{eq:unitary-inverse-symbol}, we need to bound how much \(Y_*\) changes the length of each \(S\)-eigenvector and rotates it away from its eigenspace.

\begin{lemma}[Inverse-transfer estimate]
For fixed \(P\), write \(B_\delta=\int_0^{u_*}|c|\,\dd u\) and \(R=\int_0^{u_*}|\re c|\,\dd u\). For real \(t\) and \(B_\delta<\pi/4\), the Hermitian part of \(SY_*^{\dagger}SY_*\) is bounded below by \(aI\), where
\begin{equation}\label{eq:crossing-coercivity-b}
 \begin{aligned}
 a&=\min_{0\le\phi\le\pi/2}e^{-2m(\phi)}\cos(2B_\delta\sin\phi),\\
 m(\phi)&=\min\{R,B_\delta\cos\phi\}.
 \end{aligned}
\end{equation}
\end{lemma}
\begin{proof}
Fix a unit vector \(e\) with \(Se=\sigma e\), \(\sigma=\pm1\).
By \eqref{eq:half-contour-evolution-a}, \(X_t'=cS_tX_t\), where \(S_t(u)=e^{\ii tuJ}S e^{-\ii tuJ}\) is a Hermitian unitary.
Running this evolution backwards gives \(x(s)=X_t(u_*-s)Y_*e\) from \(x(0)=e\) to \(x(u_*)=Y_*e\).
Write \(x=g n\), where \(g=\|x\|\) and \(\|n\|=1\), and use a dot for \(\partial_s\).
The Hermitian part of the generator \(-cS_t\) at \(u=u_*-s\) has norm \(|\re c|\), so \(|\dot g/g|\le|\re c|\) and
\begin{equation}\label{eq:radius-angle-speed}
 |\dot g/g|^2+\|\dot n\|^2=\|\dot x\|^2/g^2\le |c|^2 .
\end{equation}
The angle \(\theta=\arccos|\langle e,n(u_*)\rangle|\) to the initial eigenspace is at most \(\int_0^{u_*}\|\dot n\|\,\dd s\).
Put \(g_*=g(u_*)\). The triangle inequality applied to the two speeds in \eqref{eq:radius-angle-speed} gives \((\log g_*)^2+\theta^2\le B_\delta^2\).
Combining this with \(|\log g_*|\le R\) and writing \(\theta=B_\delta\sin\phi\), \(0\le\phi\le\pi/2\), we get
\[
 -\log g_*\le\min\{R,\sqrt{B_\delta^2-\theta^2}\}=m(\phi).
\]
The components of \(n(u_*)\) in the initial and opposite eigenspaces have norms \(\cos\theta\) and \(\sin\theta\).
Since \(Y_*e=g_*n(u_*)\) and \(\theta<\pi/4\), each diagonal entry in the \(S\)-eigenbasis satisfies
\[
 \sigma\langle Y_*e,SY_*e\rangle
 =g_*^2\cos(2\theta)\ge e^{-2m(\phi)}\cos(2B_\delta\sin\phi)\ge a .
\]
Finally, \(G=Y_*^\dagger SY_*\) is Hermitian, so \(\re(SG)=(SG+GS)/2\).
The off-diagonal entries cancel because the two eigenvalues of \(S\) have opposite signs.
\end{proof}
We retain \eqref{eq:crossing-coercivity-b} for the crossing estimate in Section~\ref{sec:effective}.
Here \eqref{eq:unitary-inverse-symbol} and \(R\le B_\delta\le B_*<\pi/4\) give the uniform bound
\begin{equation}\label{eq:coerc}
 \re(J_tM)\ge aI\ge e^{-2B_*}\cos(2B_*)I>0\quad(t\in\R).
\end{equation}
The same estimate holds on all six half-edges. Rotation about \(A\) sends
\(\zeta\mapsto\omega\zeta\), \(W_t\mapsto U_{1+\omega}W_tU_{1+\omega}^{\dagger}\), and
\(Z\mapsto\omega U_{1+\omega}Z\), leaving \(M\) unchanged.
Reflection \(z\mapsto-\bar z\) sends \(M\mapsto S\overline M S\) and fixes \(J_t\) under the same operation.
Continuity of \(W_t,Z\) extends the uniform bound to the vertices.

The bound \(a=a(\zeta)\) in \eqref{eq:crossing-coercivity-b} depends on the half-contour at \(\zeta\). Set
\[
 a_{\min}=\operatorname*{ess\,inf}_{|\zeta|=1}a(\zeta)
 \ge e^{-2B_*}\cos(2B_*)>0 .
\]
Since \(u_*=\ell_P/2\) is constant on the boundary, \(J_t\) commutes with the Hardy projection.
Compressing \eqref{eq:coerc} therefore gives \(\re(J_tA_t)\ge a_{\min}I\).
Both \(J_t A_t\) and its adjoint are bounded below by \(a_{\min}\).
Thus \(J_t A_t\) has closed range and its adjoint has zero kernel, so \(J_t A_t\) is onto.
Since \(J_t\) is unitary, \(\|A_t^{-1}\|\le1/a_{\min}\).

\phantomsection\label{sec:scalar}\emph{The equation for the remaining amplitude.}
We have inverted \(A_t\) on \(\mathscr H\), but \(Z^{-1}\) need not preserve this space.
Since \(\det Z=\zeta\), for any \(\psi\in\mathscr H\) the function \(Z^{-1}\psi\) can have a simple pole at \(\zeta=0\), with residue in \(\ker Z(0)\).

Let \(v_0=(1,-1)^{\mathsf T}/\sqrt2\), \(\Pi=v_0v_0^{\dagger}\) and \(B_{\rm in}=I-\Pi+\zeta\Pi\). Since \(Z(0)v_0=0\), the singularity of \(Z_1=ZB_{\rm in}^{-1}\) at zero is removable and \(\det Z_1=1\). Thus \(Z_1\) and its inverse are bounded analytic multipliers. On the circle \(B_{\rm in}\) is unitary, and \(B_{\rm in}^{\dagger} Z_1^{-1}\) maps \(\mathscr H\) bijectively onto
\begin{equation}\label{eq:enlarged-hardy-space}
  \mathscr H\oplus\C v,\qquad v=\zeta^{-1}v_0 .
\end{equation}
Indeed \(B_{\rm in}^{\dagger}\) shifts the Fourier series along \(\C v_0\) down by one index and fixes its orthogonal complement. Thus multiplication by \(Z\) defines a bounded bijection \(U_Z\) from the enlarged space onto \(\mathscr H\).

For two vectors \(a,b\) in the enlarged space we have \(\langle U_Z a,B_t U_Z b\rangle=\langle a,Mb\rangle\). Hence the compression \(\widetilde B_t\) of \(M\) to that space satisfies \(\widetilde B_t=U_Z^{\dagger}B_t U_Z\). Both operators are singular at the same couplings.

Write a vector in the enlarged space as \(\eta+\alpha v\), where \(\eta\in\mathscr H\) and \(\alpha\in\C\).
In this decomposition the compression has the block form
\begin{equation}\label{eq:enlarged-compression}
  \widetilde B_t=\begin{pmatrix} A_t&h_t\\ h_t^{\dagger}&d_t\end{pmatrix},\qquad
  A_t\eta=\mathsf P_+(M\eta),\quad h_t^{\dagger}\eta=\langle h_t,\eta\rangle .
\end{equation}
The off-diagonal block \(h_t\) couples the extra mode \(v\) to the nonnegative modes.
The first row of \(\widetilde B_t(\eta+\alpha v)=0\) determines \(\eta=-\alpha A_t^{-1}h_t\).
The second row then reads \(\alpha f(t)=0\), where the Schur complement \(f(t)\) and the entries \(h_t,d_t\) are
\begin{subequations}\label{eq:schur}
\begin{gather}
  f(t)=d_t-\langle h_t,A_t^{-1}h_t\rangle, \label{eq:schur-scalar} \\
  h_t=\mathsf P_+(Mv),\qquad d_t=\langle v,Mv\rangle . \label{eq:schur-vector}
\end{gather}
\end{subequations}
For every real \(t\), fixing \(\alpha=1\) and solving the first row gives
\[
 \tilde\psi=v-A_t^{-1}h_t,\qquad \widetilde B_t\tilde\psi=f(t)v .
\]
Thus \(\tilde\psi\) solves the full homogeneous equation precisely when \(f(t)=0\).
When \(f(t)\ne0\), the block equations have a unique solution for every right-hand side.
The scalar \(f(t)\) is real by self-adjointness of \(M\) and \(A_t^{-1}\).
We write \(f_P\) for the scalar in the constant-action frame \eqref{eq:symbol-normalization-a}. Lemma~\ref{lem:toeplitz} now gives
\begin{equation}\label{eq:schur-magic-criterion}
  t\text{ is magic for }P\quad\Longleftrightarrow\quad f_P(t)=0 \qquad (t\in\R).
\end{equation}

\paragraph{Changing the frame and differentiating the scalar.}\label{par:frame}
For the first six phase cells we will use the simpler trial frame of Section~\ref{sec:trial}.
Lemma~\ref{lem:toeplitz} allows any endpoint satisfying its continuation hypotheses.
The factorization \(Z=(ZB_{\rm in}^{-1})B_{\rm in}\) gives the same change of coordinates for any bounded holomorphic frame \(Z\) with \(Z(0)v_0=0\) and \(\det Z=\zeta\).
The scalar reduction further requires that the corresponding block \(A_t\) be invertible.
Below, \(f\) denotes the scalar in either frame. We will show that both are positive multiples of \(F\).

To distinguish a crossing from a tangency we need \(f'(t)\).
In each frame we hold \(P\), the endpoint and \(Z\) fixed as \(t\) varies.
The Picard series for \(T\) in Lemma~\ref{lem:freeze} converges uniformly on the boundary for \(t\) in compact sets and can be differentiated term by term.
Thus \(M\), \(A_t\) and \(h_t\) are differentiable in norm for real \(t\), as is \(A_t^{-1}\) wherever it exists.
Since the coefficient of \(v\) in \(\tilde\psi=v-A_t^{-1}h_t\) is fixed, \(\partial_t\tilde\psi\in\mathscr H\).
The first row gives \(M\tilde\psi\perp\mathscr H\), so both terms involving \(\partial_t\tilde\psi\) vanish when we differentiate the quadratic form.
We obtain
\begin{equation}\label{eq:sc}
  f(t)=\langle v,M\tilde\psi\rangle=\langle\tilde\psi,M\tilde\psi\rangle,\qquad
  f'(t)=\langle\tilde\psi,(\partial_t M)\tilde\psi\rangle .
\end{equation}
At a root \(M\tilde\psi\) is also orthogonal to \(v\), so it is orthogonal to the entire enlarged space.

\phantomsection\label{sec:site-scalar}
\emph{Recovering the site amplitude.}
We now show that the transferred protected state \(h=Ts\) gives the same solution of the first row after normalization.
In both frames the endpoint satisfies \(\tau_*(A)=\bar A\), so \(T(A)=I\).
For any mirror-symmetric normalization we therefore have \(h(A)=s_1(A)e_1\) and \(h^\sharp(A)=\ii s_1(-A)e_2\).
With \(S\) as in \eqref{eq:half-contour-evolution-a}, put
\begin{equation}\label{eq:constant-matrices}
 S=\begin{pmatrix}0&1\\1&0\end{pmatrix},\qquad
JS=\ii\sY=\begin{pmatrix}0&1\\-1&0\end{pmatrix}.
\end{equation}
The first identities in \eqref{eq:edge-partner-pair} and \eqref{eq:projected-partner-pair} give
\begin{equation}\label{eq:conjugate-boundary-mode}
 W_t^{-1}h=\ii J S \overline{h^\sharp},\qquad
 B_t h=\ii J S \overline{h^\sharp(A)}=s_1(-A)e_1 .
\end{equation}
For \(P\in\mathcal B\), the \hyperref[sec:analytic-geometric]{geometric claim} in Section~\ref{sec:frozen} gives \(s_1(A)\ne0\), so \(F(t)=s_1(-A)/s_1(A)\).

Both frames have the form \(Z=(2b/\zeta)^{-1/2}K(b)\), with \(b=b_*\) in \eqref{eq:symbol-normalization-a} and \(b=-V/\sqrt2\) in the trial frame of Section~\ref{sec:trial}.
In either case \(b/\zeta\) is holomorphic, bounded and bounded away from zero in the disk.
Put \(\beta=(b\circ z)'(0)\) in the disk coordinate.
The columns of \(Z(0)\) span \(\C e_2\), while \(Zv=\sqrt{b/\zeta}\,e_1\) with the corresponding choice of square root.
Thus \((Zv)(0)=\lambda_Z e_1\) with \(\lambda_Z^2=\beta\).
Since \(\lambda_Z h/s_1(A)-Zv\) vanishes at the center and \(Z^{-1}\) has at most a simple pole there,
\[
 \frac{\lambda_Z}{s_1(A)} Z^{-1}h\in v+\mathscr H .
\]
For any \(a\in\mathscr H\oplus\C v\), \(Za\in\mathscr H\), so \eqref{eq:conjugate-boundary-mode} and the mean-value property give
\[
 \left\langle a,M\frac{\lambda_Z}{s_1(A)} Z^{-1}h\right\rangle
 =\frac{\lambda_Z}{s_1(A)}\langle Za,B_t h\rangle
 =\lambda_Z F(t)\langle (Za)(0),e_1\rangle .
\]
For \(a\in\mathscr H\) the last inner product vanishes because \((Za)(0)\in\C e_2\).
Hence wherever \(A_t\) is invertible, uniqueness in the first row of \eqref{eq:enlarged-compression} gives \(\tilde\psi=\lambda_Z Z^{-1}h/s_1(A)\).
For \(a=v\) the inner product is \(\overline{\lambda_Z}\), so \eqref{eq:sc} gives
\[
 f(t)=|\lambda_Z|^2 F(t)=|\beta|\,\frac{s_1(-A)}{s_1(A)} .
\]
Since \(|\beta|>0\) is independent of \(t\), \(f\) and \(F\) have the same signs and cross zero in the same direction.

\section{Counting, simplicity, and location on the real axis}\label{sec:real-couplings}

We have reduced flatness to the vanishing of one real amplitude. We now use the boundary representation to count its zeros as the coupling varies. First we prove that \(F(t)\) crosses zero exactly once in each phase cell and relate its slope to algebraic simplicity. We then estimate how far the crossings lie from the cell midpoints. This estimate gives the asymptotic spacing of consecutive magic couplings.

\subsection{One simple crossing in every phase cell}\label{sec:all-real}
The \hyperref[sec:site-scalar]{site formula} allows us to work with \(f_P\), a positive multiple of \(F\). Recall the endpoint constructed in Section~\ref{sec:operator}. It makes the relative propagation phase \(t\ell_P\) the same at every boundary point. We call the corresponding basis of Section~\ref{sec:count} the \emph{constant-action frame}.

First consider what would happen if the two modes propagated independently. Suppressing mixing in \eqref{eq:half-contour-evolution-a} gives \(X_{t,*}=I\), hence \(M=J_t\). Since \(M=J_t\) is independent of \(\zeta\), we have \(Mv=\zeta^{-1}J_tv_0\), which contains only a negative Fourier mode. Thus \(h_t=\mathsf P_+(Mv)=0\) in \eqref{eq:schur-vector} and
\[
 f(t)=v_0^{\dagger}J_t v_0=\cos(t\ell_P).
\]
This cosine has one zero at the midpoint of each cell \((nP_*,(n+1)P_*)\). Mixing can move a zero away from the midpoint. To preserve the count, it suffices to retain two properties of the cosine: 1) opposite signs at consecutive nodes guarantee at least one zero between them, and 2) every zero in that cell crosses in the same direction with nonzero slope, so there can be only one zero in each cell.

Both properties follow from the positive definiteness of the two matrices \(\mathcal C_\pm\) in Eq. \eqref{eq:cross}. We verify this condition in the trial frame of Section \ref{sec:trial} for the first six phase cells and in the constant-action frame for the remaining cells. The corresponding scalar functions \(f_{\rm tr}\) and \(f_{\rm ca}\) are both positive multiples of \(F(t)\), as shown in Section \ref{sec:count}.

\subsubsection{A crossing test for the scalar equation}

We now show how to determine the sign of \(f(t)\) at each node and its crossing direction within each phase cell by proving Eq.~\ref{eq:derivative-at-crossing} (Eq.~(7) of the Letter).
For either choice of endpoint and basis, let \(M(t,z)=Z^\dagger(z)W_t^{-1}(z)Z(z)\) be the Hermitian boundary matrix.
With \(J=\diag(1,-1)\) and \(S\) the matrix interchanging the two components in Eq.~\eqref{eq:constant-matrices}, put
\[
 D_t=e^{-\ii\ell_P tJ/2},\qquad J_t=-D_t S D_t^\dagger,\qquad H(t,z)=D_t^\dagger M(t,z)D_t .
\]

Using \(M=D_t H D_t^\dagger\) in Eq.~\eqref{eq:sc}, we separate the slope \(f'(t)\) into two contributions, one from the phase factors in \(D_t\) and the other from the \(t\)-dependence of \(H\).
To bound the second contribution, we introduce the two Hermitian matrices
\begin{equation}\label{eq:cross}
 \mathcal C_\pm(t,z)=\ell_P\re((-S)H(t,z))\pm\partial_t H(t,z).
\end{equation}

\begin{lemma}\label{lem:cross}
If both matrices in Eq.~\eqref{eq:cross} are uniformly positive definite for \(z\in\partial\Delta\) and \(t\) in an interval \(I\), then \(A_t\) defined in Eq.~\eqref{eq:enlarged-compression} is invertible throughout \(I\), and
\begin{equation}\label{eq:derivative-at-crossing}
 {f(t)\cos(t\ell_P)-\frac{f'(t)}{\ell_P}\sin(t\ell_P)>0
 \qquad(t\in I).}
\end{equation}
\end{lemma}
\begin{proof}
Averaging the two matrices in Eq.~\eqref{eq:cross} and conjugating by \(D_t\) gives
\[
 D_t\frac{\mathcal C_++\mathcal C_-}{2}D_t^\dagger
 =\ell_P\re(J_tM)>0 .
\]
Since \(\ell_P>0\) and \(J_t\) is independent of \(z\), the same compression argument as after Eq.~\eqref{eq:coerc} gives the invertibility of \(A_t\).

We can therefore solve the first block equation in \eqref{eq:enlarged-compression} with the coefficient of \(v\) fixed to one, obtaining
\[
 \tilde\psi=v-A_t^{-1}h_t,\qquad M\tilde\psi\perp\mathscr H .
\]
By Eq.~\eqref{eq:sc},
\[
 f(t)=\langle\tilde\psi,M\tilde\psi\rangle,\qquad
 f'(t)=\langle\tilde\psi,(\partial_tM)\tilde\psi\rangle .
\]

\emph{The two contributions to the slope.}
Differentiating \(M=D_t H D_t^\dagger\) gives
\[
 \partial_t M=-\frac{\ii\ell_P}{2}[J,M]+D_t(\partial_t H)D_t^\dagger .
\]
Since \(J\) and \(M\) are Hermitian,
\[
 \langle\tilde\psi,[J,M]\tilde\psi\rangle
 =2\ii\im\langle J\tilde\psi,M\tilde\psi\rangle .
\]
Thus, writing \(w=D_t^\dagger\tilde\psi\), we obtain
\[
 f'(t)=\ell_P\im\langle J\tilde\psi,M\tilde\psi\rangle
 +\langle w,(\partial_t H)w\rangle .
\]

\emph{Establishing the crossing inequality.}
To relate the first contribution to \(f(t)\), recall that \(Sv=-v\), so
\[
 J_tv=\cos(t\ell_P)v-\ii\sin(t\ell_P)Jv .
\]
Since \(J\) and \(J_t\) both preserve \(\mathscr H\), the vectors \(J(\tilde\psi-v)\) and \(J_t(\tilde\psi-v)\) are orthogonal to \(M\tilde\psi\).
Using the convention that the inner product is linear in its second entry, we obtain
\[
 \re\langle J_t\tilde\psi,M\tilde\psi\rangle
 =f(t)\cos(t\ell_P)-\sin(t\ell_P)\im\langle J\tilde\psi,M\tilde\psi\rangle .
\]
Combining this identity with the expression for \(f'(t)\) gives
\[
 \begin{aligned}
 &\ell_P f(t)\cos(t\ell_P)-f'(t)\sin(t\ell_P)\\
 &\qquad=\ell_P\re\langle J_t\tilde\psi,M\tilde\psi\rangle
 -\sin(t\ell_P)\langle w,(\partial_t H)w\rangle .
 \end{aligned}
\]

It remains to show that the right-hand side is positive.
Since
\[
 \re\langle J_t\tilde\psi,M\tilde\psi\rangle=\re\langle -Sw,Hw\rangle ,
\]
evaluating both inequalities \(\mathcal C_\pm>0\) on \(w\ne0\) and integrating over the circle gives
\[
 \big|\langle w,(\partial_t H)w\rangle\big|
 <\ell_P\re\langle J_t\tilde\psi,M\tilde\psi\rangle .
\]
Together with \(|\sin(t\ell_P)|\le1\) and \(\ell_P>0\), this proves Eq.~\eqref{eq:derivative-at-crossing}.
\end{proof}

At each node \(t=nP_*\), Eq.~\eqref{eq:derivative-at-crossing} gives \((-1)^n f(t)>0\).
At every zero of \(f\), it gives \(f'(t)\sin(t\ell_P)<0\).
Thus the two matrix inequalities in Eq.~\eqref{eq:cross} guarantee both properties needed to establish exactly one crossing per phase cell.

We next verify these inequalities, first for the three-wave potential \(P_0\) and then for nearby moiré potentials.

\subsubsection{A polynomial endpoint for \texorpdfstring{\(0\le t\le19/2\)}{0 <= t <= 19/2}}\label{sec:trial}

For \(P=P_0\) and \(0\le t\le19/2\), we check the positivity of \(\mathcal C_\pm\) in Eq.~\eqref{eq:cross} on a grid and bound their variation between grid points.
In Section~\ref{sec:endpoint-construction} we used the polynomial \(h_0\) to approximate the constant-action endpoint.
Here we use \(h_0\) itself to define the endpoint, so we need not solve Eq.~\eqref{eq:move-b} at each grid point.
By Lemma~\ref{lem:toeplitz}, changing the endpoint in this way leaves the magic couplings unchanged.

Recall \(V=\ii k(z-A)\) and \(\eta=\ii k(\tau-\bar A)\).
We define the trial endpoint \(\tau_{\rm tr}\) by \(\eta=V^2h_0((V/D)^3)\).
On the upper edge \(z=x+\ii\sqrt3/2\), put \(X_1=kx\), so that \(V=-D/2+\ii X_1\) and \(\eta=D/2-r\).
We denote the endpoint in the \(r\) coordinate by \(e\) and use Eq.~\eqref{eq:symbol-normalization-a} with \(b_*\) replaced by \(b\), where
\begin{equation}\label{eq:trial-endpoint-and-frame}
 e=D/2-V^2h_0((V/D)^3),\qquad b=-V/\sqrt2 .
\end{equation}
This choice of \(b\) replaces \(A_0,B_0\) in Eq.~\eqref{eq:endpoint-eigenvector-ratio} by their values \(1/2,1\) at \((U,h)=(0,0)\).
The resulting trial basis \(Z\) need not diagonalize \(V_P\).
Since \(\tau_{\rm tr}(A)=\bar A\) and \(b\) has just one zero, simple at \(A\), the \hyperref[sec:site-scalar]{site formula} of Section~\ref{sec:count} applies.
Thus wherever \(A_t\) is invertible, \(f_{\rm tr}(t)=0\) if and only if \(t\) is magic.

\emph{Computing the boundary matrix.}
The physical transfer runs from \(r=-\ii X_1\) (\(\tau=\bar z\)) to \(e\).
Since \(r\mapsto-\bar r\) fixes the imaginary axis pointwise, the transfer along it cancels in \(W_t\) by Eq.~\eqref{eq:reflected-transfer}.
We may therefore compute \(W_t=TJT^\dagger\) using the transfer \(T\) from any \(r_c\in\ii\R\) to \(e\).
Since \(p,q\) in Eq.~\eqref{eq:edge} are entire in \(r\), we may integrate \(\partial_rT=-\ii t\left(\begin{smallmatrix}0&p\\q&0\end{smallmatrix}\right)T\), \(T(r_c)=I\), along the straight segment.
Thus \(M=Z^\dagger W_t^{-1}Z\) and Eq.~\eqref{eq:symbol-normalization-a} give
\begin{equation}\label{eq:interface}
 B=(T^{-1}K(b))^\dagger J(T^{-1}K(b))=2|b|M .
\end{equation}
We use \(B\) in the matrix inequalities because \(2|b|>0\) on the boundary and is independent of \(t\).
In the scalar equation we retain \(M\), since the factor \(2|b|\) varies along the boundary and cannot be taken outside the Fourier projection.

\emph{Reduction to one half-edge.}
Under rotation about \(A\), \(V\mapsto\omega V\), so Eq.~\eqref{eq:trial-endpoint-and-frame} gives \(\eta\mapsto\omega^2\eta\) at the endpoint and \(b\mapsto\omega b\).
As in Section~\ref{sec:count}, \(W_t\) transforms by conjugation with \(U_{1+\omega}\) and \(Z\) becomes \(\omega U_{1+\omega}Z\), leaving \(M\) unchanged.
Under \(X_1\mapsto-X_1\), both \(e\) and \(b\) are conjugated.
For \(r_c=0\), conjugating the transfer equation and using \(JV_PJ=-V_P\) gives \(T(-X_1)=J\overline{T(X_1)}J\).
Since \(JK(b)=-K(b)S\), Eq.~\eqref{eq:interface} gives \(M(-X_1)=S\overline{M(X_1)}S\).
Now \(S\overline{D_t}S=D_t\), so \(H\), \(\partial_tH\) and hence both \(\mathcal C_\pm\) obey the same reflection law.
Thus it suffices to check positivity on the right half of the upper edge of the triangle $\Delta$, \(0\le x\le1/2\).

Set \(\hat x=2x\) and \(\widehat H=D_t^\dagger BD_t=2|b|H\).
For \(0\le\hat x\le1\) and \(0\le t\le19/2\), Section~\ref{app:windows} gives
\begin{equation}\label{eq:finite}
 \max_{\pm}\big\|\ell_{P_0}\re((-S)\widehat H)
             \pm\partial_t\widehat H-4I\big\|_2<3.899 .
\end{equation}
Thus \(2|b|\mathcal C_\pm\ge(4-3.899)I=0.101I\).
Since \(2|b|=\sqrt2|V|\le\sqrt2D\), both matrices are uniformly positive.

\subsubsection{The crossing test for \texorpdfstring{\(t\ge9\)}{t >= 9}}\label{sec:effective}

To cover the unbounded interval \(t\ge9\) for \(P_0\), we return to the constant-action endpoint.
We use the oscillations of \(e^{\pm2\ii tu}\) along each half-contour to bound the effect of mixing on the slope.

Write \(\ell=\ell_{P_0}\) and \(u_*=\ell/2\).
By Eq.~\eqref{eq:cross}, it suffices to find \(a_{\rm eff}\) bounded away from zero such that, uniformly along the boundary and for \(t\ge9\),
\[
 \re((-S)H)\ge a_{\rm eff}I,\qquad
 \frac{\|\partial_t H\|}{\ell a_{\rm eff}}<1 .
\]
Indeed, both \(\mathcal C_\pm\) are then bounded below by \((\ell a_{\rm eff}-\|\partial_tH\|)I\).
We first bound \(\|\partial_tH\|\) and then find \(a_{\rm eff}\).

\emph{Bounding the coupling derivative.}
As in Section~\ref{sec:count}, let \(S_t(u)=e^{\ii tuJ}Se^{-\ii tuJ}\) and \(c=\tfrac14\partial_u\log(p/q)\).
With primes denoting \(\partial_u\), the transfer \(X_t\) and its inverse \(Y_t=X_t^{-1}\) satisfy
\[
 X_t'=cS_tX_t,\qquad Y_t'=-Y_tcS_t,\qquad X_t(0)=Y_t(0)=I .
\]
Put \(Y_*=Y_t(u_*)\), \(B_\delta=\int_0^{u_*}|c|\,\dd u\) and \(R=\int_0^{u_*}|\re c|\,\dd u\).
Since the Hermitian part of \(cS_t\) is \((\re c)S_t\), propagation in either direction has norm at most the exponential of the integral of \(|\re c|\) over the arc traversed.
In particular \(\|Y_*\|\le e^R\).
By Eq.~\eqref{eq:unitary-inverse-symbol}, \(H=-Y_*^\dagger S Y_*\), so \(\|\partial_tH\|\le2e^R\|\partial_tY_*\|\).

Duhamel's formula gives
\[
 \partial_tY_*=-\int_0^{u_*}Y_t(u)c(u)\bigl(\partial_t S_t(u)\bigr)X_t(u)Y_*\,\dd u .
\]
The factors \(X_t(u)Y_*\) and \(Y_t(u)\) propagate from \(u_*\) to \(u\) and from \(u\) to \(0\), respectively.
Their norms therefore have product at most \(e^R\).

Near a vertex, \(c\) can vary rapidly at the start of the path.
There we use the small factor \(u\) in \(\|\partial_tS_t(u)\|=2u\).
Farther along the path we integrate by parts to gain a factor \(1/t\).
For a cut \(0\le u_c\le u_*\), define
\begin{subequations}\label{eq:weighted-variation-data}
\begin{align}
 m_1(u_c)&=\int_0^{u_c} u|c(u)|\,\dd u, \label{eq:weighted-variation-data-a}\\
 \mathcal V(u_c)&=u_c|c(u_c)|+u_*|c(u_*)|+\int_{u_c}^{u_*}|(uc)'|\,\dd u. \label{eq:weighted-variation-data-b}
\end{align}
\end{subequations}
The contribution from \(0\le u\le u_c\) has norm at most \(2e^Rm_1(u_c)\).
On \(u_c\le u\le u_*\) we use
\begin{equation}\label{eq:transfer-derivative-identity}
 t\,\partial_t(cS_t)=\partial_u(ucS_t)-(uc)'S_t .
\end{equation}
In the integration by parts, \(Y_t'(ucS_t)X_t+Y_t(ucS_t)X_t'=0\) by the two evolution equations.
The boundary terms and the integral of \(|(uc)'|\) thus contribute at most \(e^R\mathcal V(u_c)/t\).
We can also use the direct bound on the whole path, giving
\begin{equation}\label{eq:transfer-derivative-bounds-inverse}
 \|\partial_t Y_*\|\le e^R\min\{2m_1(u_*),\,2m_1(u_c)+\mathcal V(u_c)/t\}.
\end{equation}
The first bound avoids differentiating \(c\) and will be used near the vertices.

\emph{Improving the lower bound.}
Since \((-S)H=SY_*^\dagger SY_*\) and \(B_\delta<\pi/4\), Eq.~\eqref{eq:crossing-coercivity-b} gives \(\re((-S)H)\ge aI\).
On some subintervals away from the vertices, this estimate alone does not give a ratio below one.
There we improve the bound by estimating how close \(Y_*\) is to \(I\).

For a complex amplitude \(a_c\), put
\begin{equation}\label{eq:oscillatory-matrix}
 \mathcal R_t(u,a_c)=a_cJS_t(u)
 =\begin{pmatrix}0&a_c e^{2\ii tu}\\-a_c e^{-2\ii tu}&0\end{pmatrix}.
\end{equation}
Then \(\partial_u\mathcal R_t(u,c)=2\ii t cS_t+\mathcal R_t(u,c')\).
Substituting this identity in \(Y_*-I=-\int_0^{u_*}Y_tcS_t\,\dd u\) and integrating by parts gives
\[
 2\ii t(Y_*-I)=-[Y_t\mathcal R_t(u,c)]_0^{u_*}
 +\int_0^{u_*}\bigl(Y_t'\mathcal R_t(u,c)+Y_t\mathcal R_t(u,c')\bigr)\,\dd u .
\]
Since \(Y_t(0)=I\), \(\|Y_t\|\le e^R\) and \(\|Y_t'\|\le e^R|c|\), we obtain \(\|Y_*-I\|\le Q_{\rm osc}/(2t)\), where
\begin{equation}\label{eq:inverse-first-order-majorant}
 Q_{\rm osc}=|c(0)|+e^R\biggl[|c(u_*)|+\int_0^{u_*}(|c'|+|c|^2)\,\dd u\biggr].
\end{equation}

For \(t\ge9\), write \(\eta_{\rm osc}=Q_{\rm osc}/18\), so \(\|Y_*-I\|\le\eta_{\rm osc}\).
Suppose \(\eta_{\rm osc}<1/2\).
For a unit vector \(e\) with \(Se=\sigma e\), \(\sigma=\pm1\), write \(Y_*e=e+h\) and \(s=|\langle e,h\rangle|\).
The component of \(h\) orthogonal to \(e\) has squared norm at most \(\eta_{\rm osc}^2-s^2\).
Thus
\[
 \sigma\langle Y_*e,SY_*e\rangle
 \ge (1-s)^2-(\eta_{\rm osc}^2-s^2)\ge(1-\eta_{\rm osc})^2 ,
\]
since the middle expression decreases for \(0\le s\le\eta_{\rm osc}<1/2\).
For \(\sigma=\pm1\) the left-hand side gives the two diagonal entries of \(\re((-S)H)\) in the \(S\)-eigenbasis. The off-diagonal entries vanish as in Section~\ref{sec:count}.
On each interval where the computed upper bound on \(\eta_{\rm osc}\) is strictly below \(1/2\), we therefore take \(a_{\rm eff}=\max\{a,(1-\eta_{\rm osc})^2\}\).
Elsewhere we take \(a_{\rm eff}=a\).

\emph{Combining the bounds.}
Using Eq.~\eqref{eq:transfer-derivative-bounds-inverse} and \(1/t\le1/9\), we obtain
\[
 \frac{\|\partial_t H\|}{\ell a_{\rm eff}}
 \le\frac{e^{2R}}{u_*a_{\rm eff}}
 \min\!\left\{2m_1(u_*),\,2m_1(u_c)+\frac{\mathcal V(u_c)}9\right\}.
\]
The right-hand side is independent of \(t\).
Section~\ref{app:weighted-variation} uses the direct estimate or a suitable cut on each subinterval of the half-edge and gives
\begin{equation}\label{eq:onset}
 \frac{\|\partial_t H\|}{\ell a_{\rm eff}}<0.887\qquad(t\ge9).
\end{equation}
By symmetry the same bound holds on all six open half-edges.
Since \(a_{\rm eff}\ge a\ge e^{-2B_*}\cos(2B_*)>0\) by Eq.~\eqref{eq:coerc}, both \(\mathcal C_\pm\) are uniformly positive.
Continuity of \(M\) and \(\partial_tM\) extends this conclusion to the vertices.

\subsubsection{One crossing per phase cell for nearby potentials}\label{sec:whole-ball}

We now extend both estimates from \(P_0\) to a single ball of moiré potentials.
On the finite interval we can use continuity in \(P\) directly.
For \(t\ge9\), continuity at each fixed \(t\) would not give a common radius, so we use the \(t\)-independent bound leading to Eq.~\eqref{eq:onset}.

\begin{lemma}[Uniform crossing]\label{lem:uniform-cross}
We can shrink \(\mathcal B\) so that for every \(P\in\mathcal B\), both \(\mathcal C_\pm\) are uniformly positive definite on \(\partial\Delta\) in the trial frame for \(0\le t\le19/2\) and in the constant-action frame for \(t\ge9\).
Moreover, \(9<6P_*(P)<19/2\).
\end{lemma}
\begin{proof}
For \(0\le t\le19/2\), keep the trial endpoint and \(b\) fixed.
Since \(\|h_0\|_\infty<0.141\) by Eq.~\eqref{eq:trial-action-residual}, the segments from \(\bar z\) to \(\tau_{\rm tr}(z)\) lie in the common tube of Section~\ref{sec:near-endpoint}.
Along these segments the coefficients of the joint evolution for the transfer and its \(t\)-derivative converge uniformly as \(P\to P_0\).
Gronwall's inequality gives uniform convergence of both solutions on the closed boundary and the whole coupling interval.
Since \(\ell_P\to\ell_{P_0}\) as well, the positive margin in Eq.~\eqref{eq:finite} persists.

For \(t\ge9\), set \(u_*=\ell_P/2\) and recall that \(\delta=k(1/2-x)\) measures the distance to the vertex.
Near the vertex we take \(a_{\rm eff}=a\) and use the direct bound \(2e^{2R}m_1(u_*)/(u_*a)\) for the ratio in Eq.~\eqref{eq:onset}.
Replacing \(R\) by \(B_\delta\) both in the exponential and in Eq.~\eqref{eq:crossing-coercivity-b} can only increase this bound.
As \((P,\delta)\to(P_0,0)\), \(B_\delta\) and \(m_1(u_*)\) converge to their respective vertex limits for \(P_0\) by Section~\ref{sec:glue} and Eq.~\eqref{eq:moment-at-cut}.
Section~\ref{app:weighted-variation} bounds these limits by \(0.61648373\) and \(0.03471861\), respectively.
Since \(u_*\to\ell_{P_0}/2\), the resulting bound has a limit below \(0.88678\).
We can therefore choose \(\delta_0>0\) and a ball about \(P_0\) on which the ratio stays below \(0.95\) for all \(0<\delta<\delta_0\).

The remaining arc \(\delta_0\le\delta\le k/2\) is compact.
At each point retain the direct estimate or the cut used for \(P_0\), keeping \(u_c/u_*\) fixed as \(P\) varies.
By Section~\ref{sec:glue}, the contours and wave derivatives vary continuously away from the vertex, so the integrals and endpoint values in Eqs.~\eqref{eq:weighted-variation-data} and~\eqref{eq:inverse-first-order-majorant} do as well.
Wherever we used the improved lower bound, the strict inequality \(\eta_{\rm osc}<1/2\) persists locally.
Thus each point has a neighborhood and a ball about \(P_0\) on which the chosen bound stays below \(0.95\).
Take a finite cover of the arc and intersect the corresponding balls with the ball chosen near the vertex. By symmetry, on this single ball all six half-edges satisfy
\begin{equation}\label{eq:uniform-cross-ratio}
 \|\partial_t H\|<0.95\,\ell_P a_{\rm eff}\qquad(t\ge9).
\end{equation}
Here \(a_{\rm eff}\) is the lower bound used on each arc.
Since \(a_{\rm eff}\ge e^{-2B_*}\cos(2B_*)>0\) and \(\ell_P\) stays bounded away from zero, both matrices are uniformly positive up to the vertices by continuity.

Finally, Eq.~\eqref{eq:period-enclosures-period} gives \(6P_*(P_0)\simeq9.08525\).
By continuity of \(P_*=\pi/\ell_P\), this node stays inside \((9,19/2)\) after a further reduction of the radius.
\end{proof}

\phantomsection\label{sec:centered-signs}\emph{From the two scalar equations to \(F(t)\).}
The node \(6P_*\) lies in both coupling intervals.
We can therefore use \(f_{\rm tr}\) for the first six cells and \(f_{\rm ca}\) for all subsequent cells.
Lemmas~\ref{lem:cross} and~\ref{lem:uniform-cross} ensure that the corresponding \(A_t\) is invertible and Eq.~\eqref{eq:derivative-at-crossing} holds on each closed cell.
In either case the \hyperref[sec:site-scalar]{site formula} of Section~\ref{sec:count} gives \(f(t)=|\beta|F(t)\), where \(\beta=(b\circ z)'(0)\ne0\) is independent of \(t\).
Dividing Eq.~\eqref{eq:derivative-at-crossing} by \(|\beta|\) therefore gives a single inequality for all \(t\ge0\),
\[
 F(t)\cos(t\ell_P)-\frac{F'(t)}{\ell_P}\sin(t\ell_P)>0 .
\]

\begin{proposition}[Node signs and exact cell count]\label{prop:cell-count}
For every \(P\in\mathcal B\) and integer \(n\ge0\), \((-1)^nF(nP_*)>0\).
The open cell \((nP_*,(n+1)P_*)\) contains exactly one magic coupling \(t_n\), and \(F'(t_n)\ne0\).
Consequently \(N_P(nP_*)=n\).
\end{proposition}
\begin{proof}
Since \(P_*=\pi/\ell_P\), at \(t=nP_*\) the sine vanishes and the cosine equals \((-1)^n\), giving the stated sign.
Since \(F\) is continuous and has opposite signs at consecutive nodes, it vanishes at least once between them.
To prove uniqueness, we use the fact that the sine never vanishes inside the cell. There the same inequality gives
\[
 \frac{\mathrm d}{\mathrm dt}\left(\frac{F(t)}{\sin(t\ell_P)}\right)
 =-\frac{\ell_P}{\sin^2(t\ell_P)}
 \left[F(t)\cos(t\ell_P)-\frac{F'(t)}{\ell_P}\sin(t\ell_P)\right]<0 .
\]
Thus the quotient is strictly decreasing and has the same zeros as \(F\) in this cell. The zero is therefore unique.
At that zero \(F'(t_n)\sin(t_n\ell_P)<0\), so the slope is nonzero.

By Section~\ref{sec:site-criterion}, the zeros of \(F\) are precisely the magic couplings.
Hence the nodes are nonmagic and \(N_P(nP_*)=n\).
For \(nP_*<R<(n+1)P_*\), the count is either \(n\) or \(n+1\), giving \(|N_P(R)-R/P_*|<1\) as claimed in Eq.~\eqref{eq:near-count-count}.
\end{proof}

\subsubsection{Algebraic simplicity of the magic couplings}\label{par:pole}

Proposition~\ref{prop:cell-count} shows that each magic coupling \(t_*>0\) is a simple zero of \(F\).
To prove that \(-1/(kt_*)\) is algebraically simple for \(K_P\), we must also rule out nontrivial Jordan chains.
We do this by relating \(F\) to the inverse of the chiral block on the fiber \(\rho=\chi\).

\begin{proposition}[Simple pole and rank-one spectral projection]\label{prop:physical-pole}
For each \(P\in\mathcal B\) and each positive real magic coupling \(t_*\), the inverse of \(D_{P,t}\) on the fiber \(\rho=\chi\) has a simple pole at \(t_*\).
The Riesz projection of \(K_P\) at \(\lambda_*=-1/(kt_*)\) has rank one.
\end{proposition}
\begin{proof}
Choose the analytic protected state \(s(t)\) of Section~\ref{sec:site-criterion} with \(s_1(A;t)=1\) for complex \(t\) near \(t_*\).
For \(\mathcal F=[s(z),\sY s(-z)]\), evaluating the Wronskian at \(A\) gives \(\det\mathcal F=\ii C(t)\) with \(C(t)=s_1(-A;t)\).
Thus \(C\) is holomorphic and agrees with \(F\) on the real axis.
By Proposition~\ref{prop:cell-count}, \(C'(t_*)=F'(t_*)\ne0\).

Write \(M_G\) for multiplication by \(G\).
By Eq.~\eqref{eq:wronskian-laws-a}, both \(\mathcal F\) and its adjugate transform by conjugation with \(U_\gamma\).
Their \(C^1\) regularity makes them bounded multipliers on \(H^1_\chi\) and \(L^2_\chi\).
Since both columns of \(\mathcal F\) solve the chiral equation, the product rule gives
\begin{equation}\label{eq:operator-intertwining}
 D_{P,t}M_{\mathcal F}=M_{\mathcal F}\Dbar .
\end{equation}
For \(t\) sufficiently close to \(t_*\) with \(t\ne t_*\), \(C(t)\ne0\) and \(\mathcal F^{-1}=(\ii C(t))^{-1}\operatorname{adj}\mathcal F\).
Using the free inverse \(\Dbar^{-1}:L^2_\chi\to H^1_\chi\) of Section~\ref{sec:roots}, we obtain
\begin{equation}\label{eq:physical-resolvent}
 D_{P,t}^{-1}=(\ii C(t))^{-1}M_{\mathcal F}\Dbar^{-1}M_{\operatorname{adj}\mathcal F}.
\end{equation}
The numerator is analytic since \(s(t)\) is analytic in \(C^1\).
Hence the inverse has at most a simple pole.

To pass to \(K_P=\Dbar^{-1}V_P\) on \(L^2_\chi\), take any \(g\in L^2_\chi\) and set \(u=D_{P,t}^{-1}V_Pg\).
Applying \(\Dbar^{-1}\) to \(D_{P,t}u=V_Pg\) gives \((I+ktK_P)u=K_Pg\).
Hence \((I+ktK_P)(g-ktu)=g\).
Every vector in \(\ker(I+ktK_P)\) belongs to \(H^1_\chi\) since \(K_P\) gains one derivative. It therefore lies in \(\ker D_{P,t}=\{0\}\).
It follows that
\[
 (I+ktK_P)^{-1}=I-ktD_{P,t}^{-1}V_P .
\]
Both operators are singular at \(t_*\) by Section~\ref{sec:roots}, so neither inverse can extend holomorphically there.
Both poles are therefore simple.

Finally \(I+ktK_P=-kt(\lambda I-K_P)\) with \(\lambda=-1/(kt)\).
Since \(\lambda'(t_*)\ne0\), the resolvent of \(K_P\) has a simple pole at \(\lambda_*\).
A Jordan chain \((K_P-\lambda_*I)y=x\ne0\), \((K_P-\lambda_*I)x=0\) would give
\[
 (\lambda I-K_P)^{-1}y
 =\frac{y}{\lambda-\lambda_*}+\frac{x}{(\lambda-\lambda_*)^2},
\]
contradicting the simple pole.
Thus the generalized eigenspace equals the eigenspace, whose dimension is \(d_P(t_*)=1\) by Sections~\ref{sec:roots} and~\ref{sec:site-criterion}.
The Riesz projection therefore has rank one.
\end{proof}

\emph{Counting up to a cutoff inside a cell.}
We return to the count in Proposition~\ref{prop:cell-count}.
To decide whether to count the root, we compare the signs of \(F\) at the cutoff and the left node.
We illustrate this for \(P_0\) at \(9\) and \(121\).

\begin{corollary}[Exact count through \(121\)]\label{cor:count121}
For the exact three-wave potential there are 74 distinct real magic couplings in \((9,121)\), and \(N_{P_0}(121)=80\).
\end{corollary}
\begin{proof}
By Eq.~\eqref{eq:period-enclosures-period}, \(5P_*<9<6P_*\).
At \(t=9\), Section~\ref{app:windows} gives \(\re((-S)B)>0\), hence \(\re((-S)M)>0\) by Eq.~\eqref{eq:interface}.
Since \(-Sv=v\), we have \((-S)\tilde\psi-v\in\mathscr H\), while \(M\tilde\psi\perp\mathscr H\).
Thus Eq.~\eqref{eq:sc} gives
\begin{equation}\label{eq:node-sign}
 f_{\rm tr}(9)=\re\langle(-S)\tilde\psi,M\tilde\psi\rangle>0 .
\end{equation}
Hence \(F(9)>0\).
Since \(F(5P_*)<0\), the sixth root lies below \(9\), so \(N_{P_0}(9)=6\).

At \(t=121\) we use the constant-action scalar \(f_{P_0}=f_{\rm ca}\).
The same enclosure of \(P_*\) and the sign estimate in Section~\ref{app:weighted-variation} give
\begin{equation}\label{eq:exact-node-brackets-b}
 79P_*<121<80P_*,\qquad f_{P_0}(121)>0.40 .
\end{equation}
Thus \(F(79P_*)<0<F(121)\), so the eightieth root lies below \(121\) and \(N_{P_0}(121)=80\).
Neither cutoff is magic, leaving \(80-6=74\) roots in \((9,121)\).
\end{proof}

\subsection{A uniform two-term location law}\label{sec:exact-asymp}
 Section~\ref{sec:all-real} establishes that each phase cell contains exactly one magic coupling. This fixes the mean spacing at \(P_*\), but does not yet establish that \(t_{n+1}-t_n\to P_*\). To determine the asymptotic spacing of consecutive magic couplings, we now estimate the displacement of each magic coupling from its cell midpoint.

In the absence of mode mixing, \(f_P(t)=\cos(t\ell_P)\) vanishes exactly at the cell midpoints. We will show that, for large \(t\), mode mixing introduces a leading correction \(\kappa(P)\sin(t\ell_P)/t\) to \(f_P(t)\). We first compute this correction at each boundary point of the triangle $\Delta$ and then average over the boundary to obtain \(\kappa(P)\).

\begin{proposition}[Displacement from the cell midpoint]\label{prop:mid-law}
Let \(t_n(P)\) be the magic coupling in the \(n\)th phase cell and put \(\nu_n=n+1/2\). After shrinking \(\mathcal B\) if necessary, we have
\[
 t_n(P)-P_*(P)\nu_n
 =\frac{\gamma_{\mathrm{mid}}(P)}{\nu_n}
  +O\!\left(\frac{\log(2+n)}{\nu_n^2}\right)
 \qquad(n\to\infty)
\]
uniformly for \(P\in\mathcal B\). The coefficient \(\gamma_{\mathrm{mid}}(P)=\kappa(P)/\pi\) is continuous and strictly negative, with \(\kappa(P)\) given by Eq.~\eqref{eq:location-coefficient-integral}.
\end{proposition}

\phantomsection\label{sec:transfer-correction}
\begin{proof}
In the constant-action basis, Eq.~\eqref{eq:schur} gives
\[
 f_P(t)=d_t-\langle h_t,A_t^{-1}h_t\rangle,\qquad
 d_t=\langle v,Mv\rangle,\qquad h_t=\mathsf P_+(Mv).
\]
We first compute how mode mixing changes the integrand \(v^\dagger Mv\) of \(d_t\).
We then average over the boundary and show that the second term in \(f_P\) is of smaller order than \(1/t\).

\emph{Mode mixing near a vertex.}
To extract the leading correction we will integrate by parts twice along each half-contour.
This requires bounds on the mixing coefficient \(c=\tfrac14\partial_u\log(p/q)\) and its first two action derivatives.
As the boundary point approaches a vertex, the two eigenvalues \(\pm\lambda\) of \(V_P\) approach each other at the start of the path, so these bounds deteriorate.
We keep track of this growth to see how much it contributes to the boundary average.

Fix \(P\in\mathcal B\) and put \(u_*=\ell_P/2\).
On the right half of the upper edge, let \(\delta=k(1/2-x)>0\) be the scaled distance from the vertex.
As in Section~\ref{sec:glue}, write \(Y=k/2-\ii r=X-\ii v_{\rm g}\) along the contour and set \(\varrho=|Y|+\sqrt\delta\).
We use \(\dd u=\ii\lambda\,\dd Y\) with \(\lambda=\sqrt{pq}\) as in Eq.~\eqref{eq:corner-product-primitive-b}. All bounds below are uniform in \(P\) and \(\delta\).

For small \(\varrho\), Section~\ref{sec:corner} gives \(|p|,|q|,\re\lambda\asymp\varrho^2\) along the contour.
On a disk of radius \(\epsilon\varrho\) about such a point, the leading terms \(-b_PY^2\pm\ii a_P\delta\) in Eq.~\eqref{eq:perturbed-corner-expansion-a} vary by \(O(\epsilon\varrho^2)\), and the remainder is \(O(\varrho^5)\).
Thus for small fixed \(\epsilon\), \(|p|,|q|,|\lambda|\asymp\varrho^2\) throughout the disk.
Cauchy's estimate gives \(|\partial_Yp|+|\partial_Yq|\lesssim\varrho\), hence \(\partial_Y\log(p/q)=O(\varrho^{-1})\).
Each application of \(\partial_u=(\ii\lambda)^{-1}\partial_Y\) on a smaller disk introduces a factor \(O(\varrho^{-3})\).
Applying this to \(c=(4\ii\lambda)^{-1}\partial_Y\log(p/q)\) gives
\begin{equation}\label{eq:mixing-pointwise-derivatives}
 |\partial_u^j c|\lesssim\varrho^{-3(j+1)}\qquad(0\le j\le2).
\end{equation}
Away from this region the waves stay nonzero in a common neighborhood of the contours by Section~\ref{sec:glue}, so the same bounds hold there.

The graph has bounded slope by the argument preceding Eq.~\eqref{eq:level-action-derivative}.
Thus \(\dd u\lesssim\varrho^2\dd v_{\rm g}\), with \(\varrho\ge v_{\rm g}+\sqrt\delta\).
With primes denoting \(\partial_u\), the integrands \((|c'|+|c|^2)\dd u\) and \(|c''|\dd u\) are therefore bounded by constants times \((v_{\rm g}+\sqrt\delta)^{-4}\dd v_{\rm g}\) and \((v_{\rm g}+\sqrt\delta)^{-7}\dd v_{\rm g}\), respectively.
Integrating in height and using Eq.~\eqref{eq:mixing-pointwise-derivatives} for the suprema gives
\begin{subequations}\label{eq:mixing-derivatives}
\begin{align}
 \|c\|_\infty+\int_0^{u_*}(|c'|+|c|^2)\dd u&\lesssim\delta^{-3/2},\label{eq:mixing-derivatives-a}\\
 \|c'\|_\infty+\int_0^{u_*}|c''|\dd u&\lesssim\delta^{-3}.\label{eq:mixing-derivatives-b}
\end{align}
\end{subequations}

\emph{The leading correction to the inverse transfer.}
By Eq.~\eqref{eq:unitary-inverse-symbol}, \(M=-D_tY_*^\dagger S Y_*D_t^\dagger\), where \(Y_*=Y_t(u_*)\).
We can therefore work directly with the inverse transfer \(Y_t=X_t^{-1}\) of Section~\ref{sec:effective}.
Recall that \(Y_t'=-Y_tcS_t\), \(Y_t(0)=I\), and \(\mathcal R_t(u,c)=cJS_t(u)\).
Since \(S_tJS_t=-J\), we have \(Y_t'\mathcal R_t(u,c)=Y_tc^2J\).
The square is \(c^2\) because neither factor is conjugated.
The integration by parts preceding Eq.~\eqref{eq:inverse-first-order-majorant} thus gives, for \(0\le u_0\le u_*\),
\begin{equation}\label{eq:transfer-parts-identity}
 2\ii t\bigl(Y_t(u_0)-I\bigr)
 =-[Y_t\mathcal R_t(u,c)]_0^{u_0}
 +\int_0^{u_0}Y_t\bigl(c^2J+\mathcal R_t(u,c')\bigr)\dd u .
\end{equation}

For \(t>0\), put \(\varepsilon_\delta=1/(t\delta^{3/2})\).
Since \(\int_0^{u_*}|c|\dd u\le B_*\) by Eq.~\eqref{eq:uniform-angle}, we have \(\|Y_t\|\le e^{B_*}\).
Thus \(Y_t-I\) is uniformly bounded. Combining this with Eqs.~\eqref{eq:transfer-parts-identity} and~\eqref{eq:mixing-derivatives-a} gives
\[
 \sup_{0\le u\le u_*}\|Y_t(u)-I\|\lesssim\min(1,\varepsilon_\delta).
\]
By Eq.~\eqref{eq:mixing-derivatives-a}, replacing \(Y_t\) by \(I\) on the right of Eq.~\eqref{eq:transfer-parts-identity} introduces an error of order \(\varepsilon_\delta\delta^{-3/2}\).
A second integration by parts in \(e^{\pm2\ii tu}\) gives
\[
 \left\|\int_0^{u_*}\mathcal R_t(u,c')\dd u\right\|
 \le\frac{2\|c'\|_\infty+\int_0^{u_*}|c''|\dd u}{2t}
 \lesssim\frac{1}{t\delta^3}
\]
by Eq.~\eqref{eq:mixing-derivatives-b}.
Thus both errors are \(O(\varepsilon_\delta^2)\) after division by \(2\ii t\). At \(u_0=u_*\) we obtain
\begin{equation}\label{eq:transfer-correction}
 Y_*-I=\frac{-[\mathcal R_t(u,c)]_0^{u_*}+J\int_0^{u_*}c(u)^2\dd u}{2\ii t}
 +O(\varepsilon_\delta^2).
\end{equation}

\emph{The correction at a boundary point.}
Recall that \(v=\zeta^{-1}v_0\) with \(v_0=(1,-1)^{\mathsf T}/\sqrt2\).
Since \(|\zeta|=1\), the integrand of \(d_t\) is \(v_0^\dagger Mv_0\).
Put \(\phi=t\ell_P\), \(e=D_t^\dagger v_0\) and \(w=(Y_*-I)e\).
Using \(-e^\dagger S e=\cos\phi\), we find
\begin{equation}\label{eq:inverse-symbol-expansion}
 v_0^\dagger Mv_0=-(e+w)^\dagger S(e+w)
 =\cos\phi-2\re(e^\dagger S w)-w^\dagger S w .
\end{equation}
The last term is \(O(\varepsilon_\delta^2)\).
For the linear term, direct multiplication gives
\begin{subequations}\label{eq:oscillatory-expectations}
\begin{gather}
 e^\dagger S\mathcal R_t(u,c)e=\ii c\sin(2tu),\label{eq:oscillatory-expectations-a}\\
 e^\dagger SJ e=-\ii\sin\phi.\label{eq:oscillatory-expectations-b}
\end{gather}
\end{subequations}
Thus the endpoint term at \(u=0\) in Eq.~\eqref{eq:transfer-correction} vanishes in the quadratic form.
Since \(2tu_*=\phi\), the upper endpoint and the integral both enter \(-2\re(e^\dagger S w)\) with the factor \(\sin\phi/t\).
Consequently
\begin{subequations}\label{eq:integrand-estimates}
\begin{gather}
 v_0^\dagger Mv_0=\cos\phi+
 \frac{\sin\phi}{t}\re\!\left(c(u_*)+\int_0^{u_*}c(u)^2\dd u\right)
 +R(t,\delta),\label{eq:integrand-correction}\\
 |R(t,\delta)|\lesssim\min(\varepsilon_\delta,\varepsilon_\delta^2),\label{eq:integrand-estimates-remainder}\\
 \|M-J_t\|\lesssim\min(1,\varepsilon_\delta).\label{eq:integrand-estimates-symbol}
\end{gather}
\end{subequations}
Equation~\eqref{eq:integrand-estimates-symbol} follows by comparing \(M=-D_tY_*^\dagger S Y_*D_t^\dagger\) with \(J_t=-D_tSD_t^\dagger\) and using the bounds on \(Y_*\) and \(Y_*-I\).
It also gives the coarser bound on \(R\) near a vertex, since the explicit correction in Eq.~\eqref{eq:integrand-correction} is \(O(\varepsilon_\delta)\) by Eq.~\eqref{eq:mixing-derivatives-a}.

\emph{Averaging over the boundary.}
By Section~\ref{sec:count}, rotation leaves \(M\) unchanged and reflection sends \(M\) to \(S\overline M S\).
Since \(Sv_0=-v_0\) and \(v_0^\dagger Mv_0\) is real, the same correction applies on all six half-edges.
The uniform average on the circle is the average with respect to harmonic measure \(\dd\mu_A\) on \(\partial\Delta\).

One integral controls both the error in \(d_t\) and the contribution from the nonnegative Fourier modes.
Indeed, \(J_t\) is constant on the circle, so \(\mathsf P_+(J_tv)=0\).
Since the projection does not increase the norm and \(|v|=1\), Eq.~\eqref{eq:integrand-estimates-symbol} gives
\[
 \|h_t\|^2=\|\mathsf P_+((M-J_t)v)\|^2
 \le\int_{\partial\Delta}\|M-J_t\|^2\dd\mu_A
 \lesssim\int_{\partial\Delta}\min(\varepsilon_\delta,\varepsilon_\delta^2)\dd\mu_A .
\]
The last step uses \(\min(1,\varepsilon_\delta)^2\le\min(\varepsilon_\delta,\varepsilon_\delta^2)\). By Eq.~\eqref{eq:integrand-estimates-remainder}, the same integral bounds the average of \(|R|\) up to a constant.

By Eqs.~\eqref{eq:SC-primitive}--\eqref{eq:SC-coordinate}, the angle \(\pi/3\) at each vertex gives \(\dd\mu_A\asymp\delta^2\dd\delta\) near that vertex.
This small weight compensates for the loss of accuracy there.
The two bounds coincide at \(\varepsilon_\delta=1\), or \(\delta=t^{-2/3}\).
Splitting each half-edge at this point gives, for \(t\ge2\),
\[
 \int_{\partial\Delta}\min(\varepsilon_\delta,\varepsilon_\delta^2)\dd\mu_A
 \lesssim\frac1t\int_0^{t^{-2/3}}\delta^{1/2}\dd\delta
 +\frac1{t^2}\int_{t^{-2/3}}^{k/2}\frac{\dd\delta}{\delta}
 =O\!\left(\frac{1+\log t}{t^2}\right).
\]
Since \(\|A_t^{-1}\|\) is uniformly bounded by Section~\ref{sec:count}, the term \(\langle h_t,A_t^{-1}h_t\rangle\) is of this same order.
Thus the leading correction to \(f_P\) comes entirely from \(d_t\), and we obtain
\begin{subequations}\label{eq:location-coefficient}
\begin{gather}
 f_P(t)=\cos(t\ell_P)+\frac{\kappa(P)}{t}\sin(t\ell_P)
 +O\!\left(\frac{1+\log t}{t^2}\right),\label{eq:scalar-correction}\\*
 \kappa(P)=\int_{\partial\Delta}
 \re\!\left(c(u_*)+\int_0^{u_*}c(u)^2\dd u\right)\dd\mu_A,\label{eq:location-coefficient-integral}\\*
 \gamma_{\mathrm{mid}}(P)=\kappa(P)/\pi .\label{eq:location-coefficient-midpoint}
\end{gather}
\end{subequations}
Here we evaluate \(c\) on the half-contour at each point of the reference half-edge and extend the real integrand by symmetry. The vertices have zero harmonic measure.

\emph{Dependence on the potential.} For fixed \(\delta>0\), the endpoint varies continuously with \(P\) by Section~\ref{sec:near-endpoint}.
To compare graphs with different endpoint heights \(v_e\), set \(v_{\rm g}=s v_e\) with \(0\le s\le1\).
In the level equation \(\re\Phi_\delta(X-\ii s v_e)=H_\delta\), the derivative with respect to \(X\) is \(\re\sqrt{F_\delta}>0\). The implicit function theorem therefore gives continuous dependence of the graph on \(P\) in \(C^1[0,1]\).
The waves and their first derivatives also vary continuously, so both terms in the integrand of Eq.~\eqref{eq:location-coefficient-integral} are continuous in \(P\).
By Eq.~\eqref{eq:mixing-derivatives-a} their absolute values sum to at most \(C\delta^{-3/2}\), which is integrable against \(\dd\mu_A\).
Thus \(\kappa(P)\) is uniformly bounded and, by dominated convergence, continuous in \(P\).

\phantomsection\label{sec:cell-location}\emph{From the scalar correction to the displacement.}
Write \(t_n=t_n(P)\). The phase difference between \(t_n\) and the cell midpoint is \(\alpha_n=\ell_P(t_n-P_*\nu_n)=t_n\ell_P-\pi\nu_n\).
By Proposition~\ref{prop:cell-count}, \(t_n\) lies in the \(n\)th cell, hence \(|\alpha_n|<\pi/2\).
Also \(t_n\asymp n\) uniformly for \(n\ge1\), since \(P_*=\pi/\ell_P\) stays bounded above and away from zero.
Since \(f_P(t_n)=0\), substituting \(t_n\ell_P=\pi\nu_n+\alpha_n\) into Eq.~\eqref{eq:scalar-correction} and cancelling \((-1)^n\) gives
\begin{equation}\label{eq:root-tangent-law}
 \sin\alpha_n=\frac{\kappa(P)}{t_n}\cos\alpha_n
 +O\!\left(\frac{1+\log t_n}{t_n^2}\right).
\end{equation}
Since \(|\sin\alpha_n|\ge2|\alpha_n|/\pi\) and \(\kappa(P)\) is bounded, we have \(\alpha_n=O(t_n^{-1})\).
Replacing \(\sin\alpha_n\) by \(\alpha_n\) and \(\cos\alpha_n\) by \(1\) in Eq.~\eqref{eq:root-tangent-law} therefore introduces only an \(O(t_n^{-3})\) error.
Moreover, \(\ell_Pt_n=\pi\nu_n+O(n^{-1})\), so \(1/(\ell_Pt_n)=1/(\pi\nu_n)+O(n^{-3})\).
Dividing by \(\ell_P\), we obtain
\[
 t_n-P_*\nu_n=\frac{\kappa(P)}{\ell_Pt_n}+O\!\left(\frac{\log n}{n^2}\right)
 =\frac{\kappa(P)}{\pi\nu_n}+O\!\left(\frac{\log n}{n^2}\right).
\]
This proves Eq.~\eqref{eq:near-count-root}.
Section~\ref{sec:coefficient-check} gives \(-0.08985<\gamma_{\mathrm{mid}}(P_0)<-0.08187\).
By continuity these strict bounds persist on a smaller ball.
\end{proof}

Thus the magic couplings approach their cell midpoints from below.
Indeed, \(\nu_n(P_*\nu_n-t_n)=-\gamma_{\mathrm{mid}}(P)+o(1)\) uniformly in \(P\). Since \((0.08187,0.08985)\) lies strictly inside \((0.08,0.09)\), this gives Eq.~\eqref{eq:midpoint-bound} for all sufficiently large \(n\).

Finally, the leading displacement changes by only \(O(n^{-2})\) between consecutive cells, since \(1/\nu_{n+1}-1/\nu_n=-1/(\nu_n\nu_{n+1})\).
Subtracting the two expansions in Eq.~\eqref{eq:near-count-root} therefore gives the asymptotic spacing
\[
 t_{n+1}(P)-t_n(P)=P_*(P)+O\!\left(\frac{\log n}{n^2}\right)
\]
uniformly for \(P\in\mathcal B\). This completes the proof of Theorem~\ref{thm:main} using the estimates verified in Section~\ref{sec:quantitative-estimates}.

\section{Quantitative estimates and numerical verification}\label{sec:quantitative-estimates}
To complete the proof of Theorem~\ref{thm:main}, we verify the estimates used in Sections~\ref{sec:scalar-reduction} and~\ref{sec:real-couplings} for the three-wave potential \(P_0\).
Although the theorem concerns infinitely many magic couplings, a finite computation suffices.
Indeed, for \(t\ge9\), Section~\ref{sec:effective} bounds the effect of mode mixing in terms of the waves along the transfer paths, independently of \(t\).

Section~\ref{sec:checks} checks the geometry of the paths and computes the limiting spacing and the leading shift from the cell midpoint.
Sections~\ref{app:windows} and~\ref{app:weighted-variation} verify the crossing inequalities for \(0\le t\le19/2\) and \(t\ge9\), respectively.
The two ranges overlap at the sixth node, \(9<6P_*<19/2\).
Lemma~\ref{lem:uniform-cross} extends both estimates to a common neighborhood of \(P_0\).

Section~\ref{app:first-quantitative} uses Fourier series to give explicit perturbation bounds for the first two couplings.
Section~\ref{app:replay} explains how to reproduce the calculations.

\subsection{Transfer paths, limiting spacing and midpoint correction}\label{sec:checks}
For \(P=P_0\) write \(\ell=\ell_{P_0}\).
By symmetry we work on the right half of the upper edge of \(\Delta\), where \(x\in[0,1/2]\) measures distance from the midpoint.
Recall \(X_1=kx\), \(b=k/2\), \(D=k/\sqrt3\) and the waves \(p,q\) and eigenvalue \(\lambda=\sqrt{pq}\) in Eq.~\eqref{eq:edge}.
We round numerical enclosures outwards.

\subsubsection{Accuracy of the trial endpoint}\label{sec:trial-accuracy}
The first step is to show that the trial endpoint used for the first six cells is close to the constant-action endpoint.
For \(V=\ii k(z-A)\), \(U=V^3\), we use \(h_0=h_0(U/D^3)\) from Eq.~\eqref{eq:trial-polynomial-coefficients} with coefficients
\[
 10^8(c_0,\ldots,c_6)=(8835795,-3129589,-736842,-141668,-442086,435551,-287487).
\]
To prove Eq.~\eqref{eq:trial-action-residual} we first use a trial value \(a_0\) of \(\ell\) and verify
\[
 \big\|\re\big(a_0-L-2U\Psi(U,h_0)\big)\big\|_\infty<\eps=0.000055,
 \qquad a_0=2.0747422707975 .
\]
Rotation preserves \(U\) and reflection conjugates the data, so the half-edge bound holds on the whole boundary.
The mean of the real residual with respect to harmonic measure at \(A\) is \(a_0-\ell\), since \(L(A)=\ell\) and \(U(A)=0\).
Thus the holomorphic residual
\(E=\ell-L-2U\Psi(U,h_0)\) satisfies \(\|\re E\|_\infty\le2\eps\).
Once we have verified the real bound, the Hilbert transform will give the imaginary part.

\emph{Bounds for the two integrands.}
On the edge \(\re L=\Lambda\).
The two halves of the reference segment give conjugate contributions, so setting \(y=2r/D\) on its positive half gives
\(\Lambda(x)=D\int_0^1\re\lambda(Dy/2,kx)\,\dd y\).
To bound the integration and interpolation errors we extend the integrand in one variable at a time to the rectangles of Table~\ref{tab:action-tubes}.
\begin{table}[b]
\caption{Zero-free rectangles for continuing the reference action in one variable at a time.}\label{tab:action-tubes}
\centering
\begin{tabular}{@{}ccccc@{}}
\toprule
Variable & Fixed real range & Real part & Imaginary part & Use\\
\midrule
\(r\) & \(|X_1|\le1.05\) & \(|\re r|\le0.68\) & \(|\im r|\le0.07\) & Integration in \(y\)\\
\(X_1\) & \(|r|\le0.61\) & \(|\re X_1|\le1.13\) & \(|\im X_1|\le0.075\) & Interpolation in \(x\)\\
\bottomrule
\end{tabular}
\end{table}
In each rectangle the wave sums give \(p,q\ne0\) and \(\sqrt{|p||q|}<6\).
For the first test we split the imaginary range into eight equal intervals and for the second we use the full range.
We bisect both real ranges until one component of each complex wave sum excludes zero and the modulus bound holds on every box.
Since the rectangles are simply connected, the chosen square root extends holomorphically.
Averaging this extension with its conjugate reflection continues its real part on the real interval.

For the endpoint correction, Eq.~\eqref{eq:move-a} gives
\(\partial_h\Psi=3\sqrt{A_0B_0}\).
In Eq.~\eqref{eq:endpoint-series} we sum absolute coefficients through \(j=19\).
On \(|U|=20\), \(|h|\le1/4\), the exponential majorant for both series is
\(\exp(20^{1/3}+20^{2/3}/4)<500\).
Cauchy's estimate bounds each tail by \(500(|U|/20)^{20}/(1-|U|/20)\).
For \(|U|\le1.78,\ |h|\le0.2\) we obtain
\[
 |A_0-1/2|<0.316,\qquad |B_0-1|<0.723 .
\]
The absolute value of \(\arg\sqrt{A_0B_0}\) is at most
\((\arcsin(2\cdot0.316)+\arcsin(0.723))/2\).
Together with the modulus bounds this gives
\(\re\partial_h\Psi>0.49\) and \(|\partial_h\Psi|<5\).

\emph{Bounding the real part.}
We integrate in \(y\) for \(\Lambda\) and in \(s\) for
\(\Psi(U,h_0)=h_0\int_0^1\partial_h\Psi(U,sh_0)\,\dd s\).
On a cell of length \(h_c\), suppose the integrand is holomorphic and bounded by \(M\) on the disk of radius \(R_c\) about the center.
The 12-point Gauss--Legendre rule has error per unit length at most
\begin{subequations}\label{eq:quadrature-remainder}
\begin{gather}
  E_{\rm GL}(M,q_c)=2M q_c^{24}/(1-q_c),\label{eq:quadrature-remainder-a} \\
  q_c=h_c/(2R_c)<1.\label{eq:quadrature-remainder-b}
\end{gather}
\end{subequations}
Indeed the rule is exact through degree 23. The Taylor tail is bounded by \(Mq_c^{24}/(1-q_c)\) both in the integral average and in the positive normalized quadrature.
We isolate the roots \(\xi\) of the Legendre polynomial \(P_{12}\) by disjoint rational sign brackets and use nodes \((1+\xi)/2\) with weights \(1/[(1-\xi^2)P_{12}'(\xi)^2]\) on the unit interval.

For \(\Lambda\) we use 16 cells and \(R_c=0.11\) in \(y\).
Table~\ref{tab:action-tubes} gives \(M=8\) including \(D\).
For \(\Psi\) we use two cells and \(R_c=0.6\) in \(s\).
Summing the absolute coefficients gives \(|h_0|<0.141\) for \(|V|\le D\), so \(|sh_0|\le1.35(0.141)<0.2\) on both disks.
We can therefore take \(M=5\) before multiplying by \(h_0\).
The combined error in the real residual is at most
\begin{equation}\label{eq:action-quadrature-error}
  E_{\rm GL}(8,1/(32\cdot0.11))+2|U h_0|E_{\rm GL}(5,0.25/0.6).
\end{equation}

It remains to control the variation with \(x\).
On disks of radius \(0.02\) about the half-edge, \(|V|\le D+0.02k\) gives \(|U|<1.97\) and \(|h_0|<0.16\).
For real \(0\le s\le1\) the same series estimates give nonvanishing and \(|\partial_h\Psi(U,sh_0)|<5\).
The continued real residual is thus bounded by \(2.075+8+2(1.97)(0.16)5<25\).

Divide \([0,1/2]\) into 96 equal cells and interpolate on each at the 12 rescaled Chebyshev nodes \(\cos((2j+1)\pi/24)\), \(0\le j<12\).
We include Eq.~\eqref{eq:action-quadrature-error} at each node and bound the interpolant by the sum of its absolute Chebyshev coefficients.
For nodal values of modulus at most one, the discrete cosine formula bounds these coefficients by one for the constant and two otherwise.
Thus the interpolation norm is at most \(23\).
Subtracting the degree-11 Taylor polynomial at the center leaves an interpolation error at most
\(24\cdot25 q_c^{12}/(1-q_c)\), with \(q_c=1/(4\cdot96\cdot0.02)\).
Including this error gives a maximum below \(0.000053195<\eps\).

\emph{Bounding the imaginary part.}
The Cauchy derivative bound in \(x\) is \(25/0.02\).
To convert it to a bound in the circle angle, let \(\sigma\) run from \(0\) at the vertex to \(\pi\) at the midpoint in the coordinate \(-\zeta^3\), as in Eq.~\eqref{eq:conjugate-boundary-integral}.
The distance along the edge has bounded derivative in \(v=(\sigma/\pi)^{1/3}\).
Indeed Eqs.~\eqref{eq:SC-primitive}--\eqref{eq:SC-coordinate} below give \(1\le I_0'\le(\pi/2)^{2/3}\).
Folding the circle onto a half-edge changes angular distances by at most a factor of three.
Using \(|a^{1/3}-b^{1/3}|\le|a-b|^{1/3}\) for \(a,b\ge0\), we may therefore take \(H=12000\) as a \(1/3\)-Hölder constant for \(\re E\).

Since \(E(A)=0\), the circular Hilbert transform determines \(\im E\) without an additive constant.
Subtract the value at the evaluation point.
Each increment of \(\re E\) through angle \(\pm\theta\) is bounded by \(\min(2\eps,H|\theta|^{1/3})\), since centering leaves differences unchanged.
Splitting the integral where the bounds agree and using \(|\cot(\theta/2)|\le2/|\theta|\) gives
\begin{equation}\label{eq:conjugate-endpoint-error}
  \begin{aligned}
      \|\im E\|_\infty&\le (4\eps/\pi)\big[3+\log\pi+3\log(H/(2\eps))\big] \\
      &<0.00418 .
    \end{aligned}
\end{equation}
Together with \(\|\re E\|_\infty\le2\eps\) this gives \(\|E\|_\infty<0.00429\), completing Eq.~\eqref{eq:trial-action-residual}.
Section~\ref{sec:endpoint-construction} then places the true endpoint in the disk of Eq.~\eqref{eq:endpoint-b}.

\subsubsection{The zero-free wedges and the cubic comparison}\label{sec:wedge-tests}
We now check the two geometric estimates used in Section~\ref{sec:geometry}.
The first lets us continue the chosen square root throughout the wedge.
The second controls the level of the path near a vertex, where the linear terms cancel.

\emph{The wedge.}
Recall \(\delta=b-kx\), \(Y=b-\ii r\) and \(F_\delta(Y)=pq/9\).
To test the sign in Eq.~\eqref{eq:slant-sector-test} on the two nonreal sides of the wedge, we expand \(F_\delta\) over ordered pairs of cube roots.
The diagonal weights sum to zero.
Reversing a pair cancels odd \(m+n\), and rotating it multiplies the coefficient of \(\delta^mY^n\) by \(\omega^{2+n-m}\).
Thus only \(n-m\equiv4\pmod6\) survives.
Using \(1-\omega=\sqrt3e^{-\ii\pi/6}\) for the pair \((1,\omega)\) gives
\begin{equation}\label{eq:corner-product-coefficients}
  [\delta^mY^n]F_\delta(Y)=\tfrac{2\,3^{(m+n)/2}}{3m!n!}(-1)^{(m+n)/2+(n-m-4)/6}.
\end{equation}

For \(0\le\delta\le3/20\) the inclined side in Fig.~\ref{fig:wedge}(b) is
\(Y=X(1-4\ii/5)\), where \(X=\re Y\).
Since \(F_0(0)=0\), we divide out the leading power near the corner.
Writing \(R=|Y|\), we cover \(R\le6/5\) by two regions.
For \(R=\sqrt\delta\,s\), \(0\le s\le3/2\), we divide by \(\delta^2\).
For \(q=\delta/R^2\le4/9\), with \(q\) the scale ratio of Eq.~\eqref{eq:outer-expansion-a}, we divide by \(R^4\).
The resulting monomials are multiples of \((\delta^{3/2})^j s^n\) and \((R^3)^j q^m\), respectively, where \(j=(2m+n-4)/3\) is a nonnegative integer by Eq.~\eqref{eq:corner-product-coefficients}.

The radial cutoff \(R=6/5\) reaches only \(X=6/\sqrt{41}>0.93\).
For \(0.93\le X\le1.2\) set \(\mathcal L_\delta(X)=\re F_\delta-3\im F_\delta\) on the inclined side.
Keeping one positive term and all negative terms through degree eight gives
\[
 \mathcal L_{\delta,\le8}(X)\ge
 \frac{641}{2500}X^4-\frac{17}{5}\delta^3X
 -\frac{1779}{5000}\delta^5X^3-\frac{615933}{1250000}\delta^2X^6 .
\]
The positive term exceeds \(0.1918005\) and the other three have total magnitude below \(0.046922\).
Only even degrees occur. Using \(\sqrt3(\delta+|Y|)<3\) and \(|\re z-3\im z|\le4|z|\) in Eq.~\eqref{eq:corner-product-coefficients} gives
\[
 |\mathcal L_\delta(X)-\mathcal L_{\delta,\le8}(X)|
 \le \frac83\sum_{k=10}^{\infty}\frac{3^k}{k!}
 \le \frac83\,\frac{3^{10}}{10!}\frac{1}{1-3/11}<0.059666 .
\]
Thus \(\mathcal L_\delta(X)>0.0852\) up to the right side of the wedge.

\begin{table}[tbp]
\caption{Tests for the wedges and the cubic comparison. The two scaled tests use the limiting values at the corner.}\label{tab:barrier-tests}
\centering
\begin{tabular}{@{}p{.28\textwidth}p{.66\textwidth}@{}}
\toprule
Quantity & Domain and test\\
\midrule
Wedge sides & Test Eq.~\eqref{eq:slant-sector-test} on the right and inclined sides for \(c_{\rm w}=17/10\), \(3/20\le\delta\le b\). For \(c_{\rm w}=5/4\), \(0\le\delta\le3/20\), test the right side and the inclined side through \(R=6/5\). The degree-eight estimate covers the rest.\\[3pt]
Endpoint disk & For center \(Y_0=X_0-\ii v_0\) and radius \(\rho=0.0045/|V|\), check \(X_0-c_{\rm w}v_0>\rho\sqrt{1+c_{\rm w}^2}\), \(W-X_0>\rho\), and \(\rho<v_0<33/50-\rho\).\\[3pt]
Cubic comparison & Enclose \(e''\) and \(e'/(b-\delta)\) on the respective intervals in Eq.~\eqref{eq:barrier-derivative-bounds} using 128 edge intervals and 32 integration panels.\\
\bottomrule
\end{tabular}
\end{table}
For the remaining side tests in Table~\ref{tab:barrier-tests} we retain total degree 30.
In each scaled region the absolute series is largest at the upper endpoints of both variables.
There the scaling factors are \((3/20)^{-2}\) and \((6/5)^{-4}\), both below 45.
At those endpoints and on the unscaled domains, \(\sqrt3(|\delta|+|Y|)<5\).
A common remainder bound for each component is therefore
\begin{equation}\label{eq:barrier-taylor-tail}
 45\cdot\tfrac23\,
 \frac{5^{31}}{31!}\frac{1}{1-5/32}<10^{-7}.
\end{equation}
We enclose the rational coefficients before evaluation and bisect boxes until the signs are decided.
The disk test uses \(Y_0=b-\ii(D/2-V^2h_0)\) and \(W=6/5\).
Together these checks justify the branch used in Section~\ref{sec:geometry} for \(\delta>0\).

\emph{The cubic comparison.}
Let \(g(\delta)=\Lambda(x)\) and \(e(\delta)=g(\delta)-\re G(\delta)\), with \(G\) from Eq.~\eqref{eq:cubic-comparator}.
Since \(X_1=b-\delta\),
\[
 g'=-2\int_0^{D/2}\re\partial_{X_1}\lambda\,\dd r,\qquad
 g''=2\int_0^{D/2}\re\partial_{X_1}^2\lambda\,\dd r,\qquad
 e''=g''+g'(0)/b .
\]
For each edge interval in Table~\ref{tab:barrier-tests} we use the 12-point rule on 32 equal \(r\)-panels.
On disks of radius \(0.03\) about their midpoints the first rectangle of Table~\ref{tab:action-tubes} excludes zeros.
The wave sums bound the two derivatives in modulus by
\[
 \frac{|\partial_{X_1}(pq)|}{2|\lambda|},\qquad
 \frac{|\partial_{X_1}^2(pq)|}{2|\lambda|}+\frac{|\partial_{X_1}(pq)|^2}{4|\lambda|^3},
\]
respectively. Using their common upper bound in Eq.~\eqref{eq:quadrature-remainder} gives an error below \(2.1\cdot10^{-10}\) in each integrated derivative.
In particular \(-0.416591<g'(0)<-0.416590\).

Reflection gives \(g'(b)=0\), and Eq.~\eqref{eq:cubic-boundary-data-a} gives \((\re G)'(b)=0\).
Hence
\[
 \frac{e'(\delta)}{b-\delta}
 =-\frac{1}{b-\delta}\int_\delta^b e''(s)\,\dd s\qquad(\delta<b).
\]
The upper bounds on \(e''\) give a lower bound on this quotient even at \(b\) by continuity.
Away from \(b\) we also use \(g'\) directly.
We obtain \(e''>1.8950\) on \([0,3/20]\) and \(e'/(b-\delta)>0.4228\) on \([3/20,b]\).
Since \(e'(0)=0\), \(e\) increases from the vertex to the midpoint, as needed in Eq.~\eqref{eq:conjugate-boundary-integral}.

\subsubsection{The limiting spacing}\label{sec:period-value}
The limiting spacing \(P_*=\pi/\ell\) depends only on the average of the action \(\Lambda\) on the original segments.
We can therefore compute it independently of the trial endpoint.
To express the harmonic measure at \(A\), let \(\theta\) be angular distance on the unit circle from the preimage of the edge midpoint toward the right vertex.
Then \(\sigma=\pi-3\theta\) in the coordinate \(-\zeta^3\).
The Schwarz--Christoffel derivative has modulus proportional to
\(|1+\zeta^3|^{-2/3}=(2\sin(\sigma/2))^{-2/3}\).
Setting \(v=(\sigma/\pi)^{1/3}\) cancels the singularity at the vertex.
With \(\operatorname{sinc}(u)=\sin(u)/u\) and \(\operatorname{sinc}(0)=1\), integration and normalization to the half-edge length give
\begin{subequations}\label{eq:SC}
\begin{gather}
  I_0(v)=\int_0^v\operatorname{sinc}(\pi s^3/2)^{-2/3}\,ds, \label{eq:SC-primitive} \\
  x(v)=\tfrac12(1-I_0(v)/I_0(1)), \label{eq:SC-coordinate} \\
  \ell=3\int_0^1v^2\Lambda(x(v))\,dv . \label{eq:SC-action}
\end{gather}
\end{subequations}
Here \(v\) runs from 0 at the vertex to 1 at the midpoint.
Folding the six half-edges onto one gives the probability measure \(\dd\sigma/\pi=3v^2\dd v\).
Since \(\delta=bI_0(v)/I_0(1)\) and \(I_0'(0)=1\), its density in \(\delta\) is comparable to \(\delta^2\) near zero.
This is the weight used in Section~\ref{sec:exact-asymp}.

On disks of radius \(0.03\) about \([0,1]\) we have \(|\pi v^3/2|<1.72\), so
\(|\operatorname{sinc}(\pi v^3/2)-1|\le\sinh(1.72)/1.72-1<0.58\).
Thus \(|I_0'|<2\), and \(I_0(1)\ge1\) gives \(|x'|<1\).
The continued \(kx(v)\) stays in the second rectangle of Table~\ref{tab:action-tubes}, giving \(|3v^2\Lambda(x(v))|<25\) for the continued integrand.

We use 64 cells in \(v\) and 16 in \(y\).
At each node and at \(v=1\) we enclose \(I_0(v)\) on 64 cells rescaled to \([0,v]\), including the error \(vE_{\rm GL}(2,1/(128\cdot0.03))\) before forming \(x(v)\).
The remaining error is at most
\(E_{\rm GL}(25,1/(128\cdot0.03))+E_{\rm GL}(8,1/(32\cdot0.11))\),
since the outer rule integrates \(3v^2\) exactly.
We compute \(\pi/\ell\) before rounding either enclosure and obtain
\begin{subequations}\label{eq:period-enclosures}
\begin{gather}
  2.07474227079462<\ell<2.07474227080042, \label{eq:period-enclosures-action} \\
  1.51420863102085<P_*<1.51420863102508 . \label{eq:period-enclosures-period}
\end{gather}
\end{subequations}

\subsubsection{The coefficient of the midpoint correction}\label{sec:coefficient-check}
To determine the sign of the shift at large \(t\), we compute
\(\gamma_{\mathrm{mid}}=\kappa(P_0)/\pi\) from Eq.~\eqref{eq:location-coefficient-integral}.
We first express the integral along each half-contour in terms of its endpoint.
For fixed \(X_1=kx\) and \(\delta>0\), set
\begin{subequations}\label{eq:midpoint-integrand-data}
\begin{gather}
  \alpha=\frac{\partial_r p}{p},\quad
  \beta=\frac{\partial_r q}{q}, \label{eq:midpoint-integrand-data-a} \\
  \widetilde c(r)=\frac{\alpha-\beta}{4\lambda},\quad
  \mathcal I(r)=\widetilde c(r)^2\lambda(r). \label{eq:midpoint-integrand-data-c}
\end{gather}
\end{subequations}
Since \(\dd u=\lambda\,\dd r\), we have \(\widetilde c(r)=c(u)\) on the half-contour.
In \(Y=b-\ii r\) coordinates the starting point \(r_c\) and \(r=0\) both lie on the real side of the wedge.
By convexity and holomorphy we may integrate \(\mathcal I\,\dd r\) from \(r_c\) to 0 and then along the segment to the endpoint \(r_e\).
Reflection interchanges \(p,q\) with their conjugates and gives
\(\mathcal I(-\bar r)=\overline{\mathcal I(r)}\).
The first segment on the imaginary \(r\)-axis contributes only an imaginary number.
We therefore set
\begin{equation}\label{eq:midpoint-primitive}
  G_{X_1}(r)=\widetilde c(r)+r\int_0^1 \mathcal I(sr)\dd s
\end{equation}
and use Eq.~\eqref{eq:SC-action} to write
\begin{equation}\label{eq:coefficient-halfedge}
  \gamma_{\mathrm{mid}}=\frac{1}{\pi}\int_0^1 3v^2\,\re G_{kx(v)}(r_e(v))\dd v .
\end{equation}
Here \(r_e(v)\) is the endpoint at \(x=x(v)\).
We can thus compute the leading shift without locating any magic couplings.

\emph{Error from replacing the endpoint.}
For \(V=-D/2+\ii X_1\) the true endpoint is \(r_e=D/2-V^2h\).
The disk of radius \(\varepsilon_r=0.0045/|V|\) about the trial endpoint \(r_0=D/2-V^2h_0\) contains \(r_e\) and lies in the wedge.
On this disk we bound \(G_{X_1}'\) using
\begin{subequations}\label{eq:midpoint-endpoint-derivative}
\begin{gather}
  \mathcal I=\frac{(\alpha-\beta)^2}{16\lambda}, \label{eq:midpoint-endpoint-derivative-a} \\
  G_{X_1}'=\frac{(\partial_r^2 p)/p-(\partial_r^2 q)/q-\tfrac32(\alpha-\beta)(\alpha+\beta)}{4\lambda}+\mathcal I . \label{eq:midpoint-endpoint-derivative-b}
\end{gather}
\end{subequations}

For the displacement itself we can use a sharper mean-square bound.
Subtracting the mean of the real residual in Section~\ref{sec:trial-accuracy} is an orthogonal projection in \(L^2(\dd\mu_A)\), so \(\|\re E\|_2\le\eps\).
Since \(E\) is holomorphic and \(E(A)=0\), its circle Fourier series gives \(\|\im E\|_2=\|\re E\|_2\).
Thus \(\|E\|_2\le\sqrt2\eps\).
By Eq.~\eqref{eq:move-b}, \(E=2U[\Psi(U,h)-\Psi(U,h_0)]\).
Integrating \(\re\partial_h\Psi>0.49\) along the segment between the two arguments gives
\begin{equation}\label{eq:midpoint-endpoint-displacement}
  |r_e-r_0|=|V|^2|h-h_0|\le\frac{|E|}{0.98|V|}.
\end{equation}
Denote by \(\gamma_{\mathrm{trial}}\) the result of replacing \(r_e\) by \(r_0\) in Eq.~\eqref{eq:coefficient-halfedge}.
Integrating \(G_{X_1}'\) along this displacement and applying Cauchy--Schwarz gives
\begin{equation}\label{eq:coefficient-error}
 |\gamma_{\mathrm{mid}}-\gamma_{\mathrm{trial}}|\le
 \frac{\sqrt{2}\eps}{0.98\pi}
 \left(\int_{\partial\Delta}\left[\frac{\sup_{|r-r_0|\le\varepsilon_r}|G_{X_1}'(r)|}{|V|}\right]^2\dd\mu_A\right)^{1/2},
\end{equation}
where we extend the integrand by symmetry.

\emph{Evaluating the two bounds.}
We use 384 cells in \(v\) and 80 in \(s\).
Left and right sums of the increasing integrand of \(I_0\) on 3072 equal intervals enclose \(x(v)\).
A cell \([v_{\rm L},v_{\rm R}]\) has mass \(v_{\rm R}^3-v_{\rm L}^3\) and weighted center
\(v_{\rm c}=3(v_{\rm R}^4-v_{\rm L}^4)/[4(v_{\rm R}^3-v_{\rm L}^3)]\).
We evaluate at \(v_{\rm c}\) and the midpoint \(s_{\rm c}\) of each \(s\)-cell.
Both centered first moments vanish, so we may subtract \(a_v(v-v_{\rm c})+a_s(s-s_{\rm c})\) without changing the integral.
We enclose the two derivatives by the chain rule in \(X_1,r\) and take \(a_v,a_s\) at the centers of these intervals.
The error in the cell average is then bounded by the sum of the interval half-widths times the corresponding mean absolute deviations.

A \(4\times4\) rectangular cover of each endpoint disk bounds the supremum in Eq.~\eqref{eq:coefficient-error}.
At 35 decimal digits of working precision we obtain
\begin{subequations}\label{eq:midpoint-certified-bounds}
\begin{gather}
  -0.08951565<\gamma_{\mathrm{trial}}<-0.08220295, \label{eq:midpoint-certified-bounds-trial} \\
  |\gamma_{\mathrm{mid}}-\gamma_{\mathrm{trial}}|<0.00033217. \label{eq:midpoint-certified-bounds-endpoint-error}
\end{gather}
\end{subequations}
Hence \(-0.08985<\gamma_{\mathrm{mid}}<-0.08187\).
By Eq.~\eqref{eq:location-asymptotic} the magic couplings lie below their cell midpoints for all sufficiently large indices.

\subsection{Verifying the crossing inequalities on the finite interval}\label{app:windows}
For the first six cells we verify Eq.~\eqref{eq:finite} using the trial endpoint \(e\) and the trial basis of Section~\ref{sec:trial}.
Recall \(\hat x=2x\), \(b=-V/\sqrt2\) and \(B=2|b|M\).
With \(\widehat H=D_t^\dagger BD_t\) and \(\ell=\ell_{P_0}\), set
\[
 E_\pm=\ell_{P_0}\re((-S)\widehat H)\pm\partial_t\widehat H-4I .
\]
Since \(E_\pm+4I=2|b|\mathcal C_\pm\), it suffices to show that \(\|E_\pm\|_2<4\) throughout
\(0\le\hat x\le1,\ 0\le t\le19/2\).
We first compute both matrices on a grid. We then use polynomial approximation to pass from the grid to the whole rectangle.

\emph{The transfer at a spatial grid point.}
For real \(t,\hat x\) let \(T\) be the transfer from \(r_c\in\ii\R\) to \(e\).
By Eq.~\eqref{eq:reflected-transfer} the transfer from \(-\bar e\) to \(r_c\) is \(JT^\dagger J\).
Since the waves are entire in \(r\), we can compute the product \(T_{\rm full}=TJT^\dagger J=W_tJ\) along the straight segment from \(-\bar e\) to \(e\).
Since \(\det T_{\rm full}=1\), Eq.~\eqref{eq:interface} gives
\[
 B=K(b)^{\dagger}J\operatorname{adj}(T_{\rm full})K(b).
\]
The two off-diagonal entries of \(B\) acquire factors \(e^{\ii\ell t}\) and \(e^{-\ii\ell t}\), respectively, in \(\widehat H\).

At each spatial node we split the segment into eight equal steps and expand the transfer on each step in a Taylor series in \(r\) about the starting point of that step, for \(|t|\le21/2\).
Let \(e^{G_j}\) bound the transfer norm on step \(j\) and \(e^{G_{\rm loc}}\) bound it on each disk centered at the start of a step with radius four times its length.
We obtain these bounds by integrating the norm of the generator and applying Gronwall's inequality.
At degree \(N\) the Taylor tail on each step is at most \(\tau_N=e^{G_{\rm loc}}4^{-N}/3\).
Expanding the product of the eight transfers bounds the total error by
\(e^{\sum_jG_j}[(1+\tau_N)^8-1]\).
We choose \(N\) so that even \(e^{\sum_jG_j}(e^{8\tau_N}-1)<2^{-35}\).

The product of the truncations is a polynomial in \(2t/21\).
The sum of the moduli of the coefficients above degree 110 is below \(2^{-35}\).
Thus each entry has error below \(2^{-34}\) on \(|t|\le21/2\).
This disk contains the unit disks centered on \([0,19/2]\), so Cauchy's estimate gives the same error for the \(t\)-derivative.
We propagate both errors through the formula for \(E_\pm\).

\emph{Between grid points.}
We approximate \(E_\pm\) by Chebyshev polynomials in one variable at a time, using three equal panels in \(\hat x\) and the full interval in \(t\).
To bound the truncation error we continue each variable to the corresponding Bernstein ellipse, the affine image of \((\xi+\xi^{-1})/2\) with \(|\xi|=2\).

For complex \(\hat x\) the initial point continues as \(-\overline{e(\overline{\hat x})}\) and the left factor in \(B\) as \(K(b(\overline{\hat x}))^\dagger\).
The right factor is \(K(b(\hat x))\).
Since \(\widehat H\) is Hermitian for real parameters, the holomorphic continuation of \(\re((-S)\widehat H)\) is \(-(S\widehat H+\widehat H S)/2\).
Write \(\Delta r=e(\hat x)+\overline{e(\overline{\hat x})}\).
On the unit parameter interval the generator is \(-\ii t\Delta r\left(\begin{smallmatrix}0&p\\q&0\end{smallmatrix}\right)\).
Its Hermitian part has zero diagonal, so its largest eigenvalue is at most
\begin{equation}\label{eq:transfer-logarithmic-norm}
 \tfrac12\!\left(|\re t|\,|\Delta r\,p-\overline{\Delta r\,q}|+
                  |\im t|\,|\Delta r\,p+\overline{\Delta r\,q}|\right).
\end{equation}
Exponentiating the integral of this bound controls \(\|T_{\rm full}\|_2\) and hence its adjugate, which has the same norm.

Including the \(K\) and phase factors gives a bound \(M_x\) on \(\|\widehat H\|_2\) for the spatial ellipse and the unit disks about real \(t\in[0,19/2]\).
Cauchy's estimate then gives \(\|E_\pm\|_2\le(\ell+1)M_x+4\) at the disk centers.
For the coupling ellipse we keep \(\hat x\) real and include unit disks about the ellipse by using \(|\re t|\le187/16,\ |\im t|\le73/16\).
The respective bounds for \(\|E_\pm\|_2\) are \(1.056\cdot10^{30}\) and \(1.859\cdot10^{21}\).

For any fixed unit vector the quadratic form of \(E_\pm\) is real on the interval.
A bound \(M\) on its ellipse gives Chebyshev coefficients of modulus at most \(2M2^{-j}\) by Cauchy's formula in \(\xi\).
The tail after degree \(d\) is therefore at most \(2M2^{-d}\).
Taking \(d=112\) in \(\hat x\) and \(83\) in \(t\) makes both errors smaller than \(\epsilon=10^{-3}\).

\emph{From the grid to the whole rectangle.}
For each degree \(d\) we sample at the rescaled Lobatto nodes \(\cos(j\pi/(5d))\), \(0\le j\le5d\).
For the approximating polynomial \(p_d\), the derivative of \(p_d(\cos\theta)\) vanishes at a maximum of \(|p_d(\cos\theta)|\).
The nearest node is within \(\pi/(10d)\), and Bernstein's inequality for trigonometric polynomials bounds the second derivative by \(d^2\) times the maximum.
Taylor's formula therefore bounds the maximum by \(F_*=(1-\pi^2/200)^{-1}\) times the nodal maximum.

Allowing for the truncation error, a nodal norm bound \(m\) gives \(F_*(m+\epsilon)+\epsilon\) in one variable, after taking the supremum over unit vectors.
The nodal norms for both signs are below \(m=3.519492\).
Applying the estimate first in \(t\) and then in \(\hat x\) gives
\[
 \max_\pm\|E_\pm\|_2\le F_*[F_*(m+\epsilon)+2\epsilon]+\epsilon<3.89858 .
\]
This proves Eq.~\eqref{eq:finite} with the margin \(4-3.899=0.101\) used in Section~\ref{sec:trial}.

\emph{The sign at \(t=9\).}
To decide whether the sixth root lies below 9, Corollary~\ref{cor:count121} also needs the sign in Eq.~\eqref{eq:node-sign}.
On the spatial grid \(\|\re((-S)B)-3I\|_2<2.24\) at \(t=9\).
Since \(D_9\) is unitary, the continued matrix \(-(SB+BS)/2-3I\) has norm at most \(M_x+3\) on the ellipse.
The spatial error estimate gives
\(\re((-S)B)\ge[3-F_*(2.24+\epsilon)-\epsilon]I>0.50 I\)
on the entire edge.

\subsection{Verifying the crossing inequalities for \texorpdfstring{\(t\ge9\)}{t >= 9}}\label{app:weighted-variation}
For the remaining cells we return to the constant-action paths of Section~\ref{sec:geometry}.
We first locate each path between two curves and then use the waves between these curves to bound the mode mixing and its effect on the crossing.
Our targets are \(B_\delta(P_0)<0.663510\) in Eq.~\eqref{eq:half-edge-angle-bound} and
\(\|\partial_tH\|/(\ell a_{\rm eff})<0.887\) in Eq.~\eqref{eq:onset}.
Here \(\ell=\ell_{P_0}\), \(u_*=\ell/2\), and the only estimate on \(t\) we need is \(1/t\le1/9\).

\emph{Locating the path.}
Return to \(b=k/2\), \(0<\delta=b-kx\le b\) and \(Y=b-\ii r\).
Recall the normalized waves, their product and its primitive,
\begin{subequations}\label{eq:normalized-corner-waves}
\begin{gather}
 p_\pm(Y)=\tfrac13\sum_{\mu^3=1}\mu\, e^{\pm\ii(\delta\bar\mu+Y\mu)}, \label{eq:normalized-corner-waves-a}\\
 F_\delta(Y)=p_+(Y)p_-(Y),\qquad
 \Phi_\delta(Y)=\int_0^Y\sqrt{F_\delta(w)}\,\dd w . \label{eq:normalized-corner-waves-b}
\end{gather}
\end{subequations}
On the upper edge \(p=3\omega p_-\) and \(q=3\omega^2p_+\).
At a fixed height \(v_{\rm g}\), write \(Y=X-\ii v_{\rm g}\).
The point \(Y_{\rm g}=x_{\rm g}(v_{\rm g})-\ii v_{\rm g}\) on the path satisfies \(\re\Phi_\delta(Y_{\rm g})=H_\delta\).
Since \(\partial_X\re\Phi_\delta=\re\sqrt{F_\delta}>0\) in the wedge, it suffices to find a left and a right barrier with
\[
 \re\Phi_\delta(Y_{\rm L})<H_\delta<\re\Phi_\delta(Y_{\rm R})
 \qquad(0\le v_{\rm g}\le v_e)
\]
at every height from the real axis to the endpoint \(Y_e\) [Fig.~\ref{fig:wedge}(b)].

We also need the action \(u=-3\im\Phi_\delta(Y_{\rm g})\).
Since \(\Phi_\delta\) is real on the real axis, we can evaluate \(u\) by integrating vertically at fixed \(x_{\rm g}\).
Its rate of change along the graph follows from Eq.~\eqref{eq:level-action-derivative}.
Thus
\begin{subequations}\label{eq:certified-graph-action}
\begin{align}
 u&=3v_{\rm g}\int_0^1\re\sqrt{F_\delta(x_{\rm g}-\ii\theta v_{\rm g})}\,\dd\theta, \label{eq:certified-graph-action-value}\\
 \frac{\dd u}{\dd v_{\rm g}}&=\frac{3|F_\delta(Y_{\rm g})|}{\re\sqrt{F_\delta(Y_{\rm g})}}. \label{eq:certified-graph-action-speed}
\end{align}
\end{subequations}

\emph{The level \(H_\delta\).}
Away from the vertex we can use the trial endpoint \(Y_0=b-\ii r_0\) directly.
Indeed Eqs.~\eqref{eq:move-b} and~\eqref{eq:level} give
\(6[H_\delta-\re\Phi_\delta(Y_0)]=\im E\),
so the error is below \(0.00070\) by Eq.~\eqref{eq:conjugate-endpoint-error}.
Near the vertex this fixed error can exceed the level itself.
We therefore estimate \(H_\delta/\delta^{3/2}\) by canceling the linear terms first.

Recall \(Y_A=D\eta\), \(\eta=e^{-\ii\pi/6}\) and
\(\dot\Phi_0=\left.\partial_\delta\Phi_\delta(Y_A)\right|_{0+}\).
With the cubic \(G\) of Eq.~\eqref{eq:cubic-comparator}, Eq.~\eqref{eq:level} becomes
\begin{equation}\label{eq:height-certificate}
 \begin{aligned}
  H_\delta&=\big[\re\Phi_\delta(Y_A)-\delta\re\dot\Phi_0\big]\\
  &\quad+\big[\delta\re\dot\Phi_0-\im G/6\big]+\im(G-L)/6 .
 \end{aligned}
\end{equation}
The second bracket is explicit. By Eqs.~\eqref{eq:slope-a} and~\eqref{eq:cubic-comparator} it equals
\(-g'(0)[\delta^2/D-2\delta^3/(3\sqrt3 D^2)]/6\).
We bound the last term using the edge data and the first bracket by integrating along the ray to \(Y_A\).

\emph{The harmonic conjugate.}
Equation~\eqref{eq:conjugate-boundary-integral} gives \(\im(G-L)\ge0\).
For an upper bound write \(s\) for the integration angle there.
By Eq.~\eqref{eq:SC-coordinate},
\[
 \delta(s)=b\,\frac{I_0((s/\pi)^{1/3})}{I_0(1)},\qquad
 C_0=\frac{b}{\pi^{1/3}I_0(1)},\qquad \delta(s)\ge C_0s^{1/3}.
\]
Set \(\delta_0=0.062\) and \(\sigma_0=\pi(0.075)^3\).
We check \(\delta(\sigma_0)>\delta_0\), so \(\delta=\delta(\sigma)\le\delta_0\) implies \(\sigma<\sigma_0\).
Split the integral at \(2\sigma\) and \(1/2\).

Recall that \(e(\delta)=g(\delta)-\re G(\delta)\) is the difference between the reference action and its cubic approximation.
For the first two pieces put \(s_1=2\sigma_0\), \(s_2=1/2\).
From the two-sided enclosures on the 128 intervals of Section~\ref{sec:wedge-tests}, take \(M_j\) to bound \(|e''|\) on \([0,\delta(s_j)]\).
Let \(\gamma_j\) bound \(I_0'\) up to \((s_j/\pi)^{1/3}\) and put \(c_j=\operatorname{sinc}((s_j+\sigma_0)/2)\).
Since \(e^\prime(0)=0\), we have \(|e^\prime(r)|\le M_j r\). Integrating this inequality and factoring the cosine difference into two sines gives
\[
 \begin{aligned}
 |e(\delta(s))-e(\delta(\sigma))|
 &\le \tfrac12 M_j |\delta(s)^2-\delta(\sigma)^2|
 \le \tfrac12 M_j C_0^2\gamma_j^2 |s^{2/3}-\sigma^{2/3}|,\\
 |\cos s-\cos\sigma|&\ge\tfrac12 c_j^2 |s^2-\sigma^2|.
 \end{aligned}
\]
On the last piece monotonicity bounds the numerator by \(e(b)-e(0)\).
Using \(\sin\sigma\le\sigma\) and \(\delta\ge C_0\sigma^{1/3}\), the three contributions to \(\im(G-L)/(6\delta^2)\) are bounded by
\[
 \frac{M_1\gamma_1^2}{6\pi c_1^2}
 \int_0^2\frac{\dd y}{1+y^{2/3}+y^{4/3}},\qquad
 \frac{2M_2\gamma_2^2}{3\sqrt[3]{2}\,\pi c_2^2},\qquad
 \frac{(\pi-1/2)(e(b)-e(0))\delta_0}
 {6\pi C_0^3(\cos\sigma_0-\cos(1/2))}.
\]
For the first bound substitute \(s=\sigma y\).
For the second use \(|s^{2/3}-\sigma^{2/3}|/|s^2-\sigma^2|\le s^{-4/3}\) and
\(\int_{2\sigma}^\infty s^{-4/3}\dd s=3(2\sigma)^{-1/3}\), rounded up to \(4(2\sigma)^{-1/3}\) in the calculation.
For the third use \(\sigma\le\delta^3/C_0^3\).
A left sum on 64 equal intervals for the decreasing integrand in the first bound gives a total below \(1.399860\).
Thus \(0\le\im(G-L)/6\le1.40\,\delta^2\) for \(0\le\delta\le\delta_0\).

\emph{The radial remainder.}
For the first bracket of Eq.~\eqref{eq:height-certificate} split the ray \(Y=\eta r\) at \(r=R_1\sqrt\delta\).
On the inner piece set \(r=\sqrt\delta\,s\).
After division by \(\delta^{3/2}\) its contribution is
\[
 \int_0^{R_1}\left\{
 \re\!\left[\eta\sqrt{\frac{F_\delta(\eta\sqrt\delta\,s)}{\delta^2}}\right]
 -\tfrac12 m(\delta^{3/2}s^3)\right\}\dd s .
\]
The subtracted term comes from the linear correction in Eq.~\eqref{eq:outer-linear-correction-a}, since \(\re(\ii\eta)=1/2\).

On the outer piece use \(q=\delta/r^2\), \(u_{\rm o}=r^3\) and \(\Fout,A_{\rm o},C_{\rm o}\) from Eq.~\eqref{eq:outer-expansion-a}.
With \(m=m(u_{\rm o})\), rationalization gives
\begin{equation}\label{eq:square-root-remainder}
 \eta\,[\sqrt{\Fout}-\sqrt{A_{\rm o}}-q\ii m]
 =q^2\frac{\eta(C_{\rm o}+m^2)}
       {\sqrt{\Fout}+\sqrt{A_{\rm o}}+q\ii m}.
\end{equation}
We check that the denominator excludes zero on every box.
Restoring the factor \(r^2\) in the original square root leaves
\(r^2q^2\,\dd r/\delta^{3/2}=\sqrt\delta\,\dd r/r^2\).
The substitution \(w=\sqrt\delta/r\) therefore gives a bounded integrand on \([\sqrt\delta/D,1/R_1]\) after reversing the limits.

For \(0<\delta\le2^{-14}\) we take \(R_1=6\).
The three terms of Eq.~\eqref{eq:height-certificate} then give \(1.71649<H_\delta/\delta^{3/2}<1.78555\).
We partition \([2^{-14},b]\) into 185 intervals \([\delta_L,\delta_R]\).
We take \(R_1=6,5,4\) for \(\delta_R\) in
\((0,0.025]\), \((0.025,0.04]\) and \((0.04,0.06]\), respectively.
For \(\delta_L\ge0.012\) we also use the direct estimate at \(Y_0\).
We intersect the enclosures where both apply and use the direct estimate alone beyond \(0.06\).

\emph{Checking the barriers.}
We now use the enclosure of \(H_\delta\) to check the two barrier inequalities.
For each polygonal barrier we integrate \(\re(\sqrt{F_\delta}\,\dd Y)\) from 0 to its first vertex on a straight segment and then along the barrier.
We check that the vertices lie in the wedge, which is convex, and that the values along every segment stay strictly below the level interval on the left and above it on the right.
The barriers cover all heights up to the largest possible \(v_e\) allowed by the endpoint disk.
Thus they enclose the unique graph of Section~\ref{sec:geometry} up to its endpoint.
We can now bound \(B_\delta=\tfrac14\int|\dd\log(p_+/p_-)|\) along this graph.

\emph{Near the vertex.}
For \(0<\delta\le2^{-14}\) split the path at heights \(8\sqrt\delta\) and \(0.22\), and denote the three contributions to \(B_\delta\) by \(b_1,b_2,b_3\) in order.
The inner barriers in \(Y/\sqrt\delta\) and the outer barriers in \(Y\) give
\(b_1<0.58355571\) and \(b_3<0.02472544\).
Between the cuts the rays \(X=1.55v_{\rm g}\) and \(X=1.95v_{\rm g}\) satisfy the same barrier inequalities.
As in Section~\ref{sec:glue}, the variation per unit height there is at most \(C_1v_{\rm g}^2+C_2\delta/v_{\rm g}^3\), with \(C_1=0.29630258\), \(C_2=0.91275010\).
Hence \(b_2\le C_1(0.22)^3/3+C_2/(2\cdot8^2)<0.00818254\), giving \(B_\delta<0.61648373\).

The first part allows the most variation but contributes little to the first moment because \(u\) is small there.
Integrating Eq.~\eqref{eq:certified-graph-action-speed} up to \(8\sqrt\delta\) gives \(u_8<0.00099528\).
Since \(u\) increases to \(u_*<1.03737114\), the first moment in Eq.~\eqref{eq:weighted-variation-data-a} satisfies
\[
 m_1(u_*)\le u_8 b_1+u_*(b_2+b_3)<0.03471861 .
\]
In Eq.~\eqref{eq:crossing-coercivity-b} we may bound both \(R=\int_0^{u_*}|\re c|\,\dd u\) and \(B_\delta\) by \(0.61648373\).
On each of 512 equal angular intervals the exponential is smallest at the left endpoint and the cosine at the right.
This gives \(a>0.259009\).
Thus the direct estimate of Section~\ref{sec:effective} gives
\[
 \frac{\|\partial_tH\|}{\ell a}\le\frac{2e^{2R}m_1(u_*)}{u_*a}<0.88678 .
\]

\emph{The rest of the half-edge.}
We construct barriers on each of the 185 intervals introduced above.
For the derivative test we bisect each interval, split each vertical step into four and divide the horizontal interval between the barriers into 16 parts.
To bound \(u\) from both sides we integrate Eq.~\eqref{eq:certified-graph-action-speed} from \(u=0\) on the real axis.

For \(\delta\le0.06\) the inner calculation uses \(Y/\sqrt\delta\) and \(u/\delta^{3/2}\).
The outer calculation starts before the inner one ends.
Counting the overlap twice only increases upper bounds on nonnegative integrals.
For the action itself, if \(U_{\rm in}\) bounds \(u\) at the end of the inner part, monotonicity lets us start the outer part with
\(0\le u\le\min(U_{\rm in},u_*)\).
This avoids counting the overlap twice in the lower bound.
Beyond \(0.06\) we use a single graph in \(Y\).
For intervals with \(\delta_R<1/4\) we also intersect the action bounds with Eq.~\eqref{eq:certified-graph-action-value}, using eight intervals in \(\theta\).

\emph{Bounding \(\partial_tH\).}
We need the mixing coefficient \(c\) and its derivative along the path.
With primes denoting \(Y\)-derivatives at fixed \(\delta\), put \(n=(p_-'p_+-p_+'p_-)/\ii\).
Since \(c=\tfrac14\partial_u\log(p/q)\) and \(\dd u=3\ii\sqrt{F_\delta}\,\dd Y\), we obtain
\begin{equation}\label{eq:certified-graph-coupling}
 c=\frac{n}{12(\sqrt{F_\delta})^3},\qquad
 \partial_u c=\frac{-\ii}{36F_\delta^2}\left(n'-\tfrac32 nF_\delta'/F_\delta\right).
\end{equation}
On each of the 370 intervals we enclose \(B_\delta,R\) and \(Q_{\rm osc}\) in Eq.~\eqref{eq:inverse-first-order-majorant}.
We compute \(a\) on 512 angular intervals as above.
As in Section~\ref{sec:effective}, whenever the upper bound on \(\eta_{\rm osc}=Q_{\rm osc}/18\) is below \(1/2\), we use \(a_{\rm eff}=\max\{a,(1-\eta_{\rm osc})^2\}\).
Otherwise \(a_{\rm eff}=a\).
This improvement brings the ratio below one on intervals where \(a\) alone is too small.

To bound the numerator we test the direct estimate on the full path and the estimate with a cut \(u_c\) in Eq.~\eqref{eq:transfer-derivative-bounds-inverse}.
We choose cuts at box boundaries, excluding the join between the inner and outer lists of boxes.
Because the two parts overlap, this join does not correspond to a single height.
Before a cut we integrate \(u|c|\) to bound \(m_1(u_c)\).
If the cut is past the endpoint this already covers the path.
Otherwise we bound \(\mathcal V(u_c)\) by integrating \(|c+u\partial_uc|\) after the cut and adding \(u_c|c(u_c)|+u_*|c(u_*)|\).
We enclose the complex sum before taking its modulus and use the endpoint disk for the last term.

For each interval we take the best of these bounds in the estimate of Section~\ref{sec:effective},
\[
 \frac{\|\partial_tH\|}{\ell a_{\rm eff}}\le
 \frac{e^{2R}}{u_*a_{\rm eff}}\min\!\left\{2m_1(u_*),\,2m_1(u_c)+\mathcal V(u_c)/9\right\}.
\]
The largest resulting upper bound is below \(7.309/9<0.813\).
Together with the vertex estimate this gives
\[
 \sup_{0<\delta\le b}B_\delta(P_0)<0.663510,\qquad
 \frac{\|\partial_tH\|}{\ell a_{\rm eff}}<0.887\quad(0<\delta\le b,\ t\ge9).
\]
These are Eqs.~\eqref{eq:half-edge-angle-bound} and~\eqref{eq:onset}.
Section~\ref{sec:effective} extends positivity of the crossing matrices to the vertices by continuity.

\emph{The sign at \(t=121\).}
For Corollary~\ref{cor:count121} fix \(t=121\) and set \(\epsilon_{121}(\zeta)=\|M(t,\zeta)-J_t\|_2\).
As in Section~\ref{sec:exact-asymp}, the projection of \(J_tv\) onto the nonnegative modes vanishes.
Thus \(\|h_t\|^2\le\int\epsilon_{121}^2\,\dd\mu_A\) and Eq.~\eqref{eq:schur-scalar} gives
\begin{equation}\label{eq:fixed-sign-schur}
 |f_{P_0}(t)-\cos(\ell t)|\le\int\epsilon_{121}\,\dd\mu_A+
                     \|A_t^{-1}\|\int\epsilon_{121}^2\,\dd\mu_A .
\end{equation}
Taking \(R,B_\delta\le0.663510\) in Eq.~\eqref{eq:crossing-coercivity-b} on 256 angular intervals gives \(a_{\min}>0.20\).
Hence \(\|A_t^{-1}\|<5\) and \(\epsilon_{121}\le1+e^{2B_\delta}<5\).
By Eq.~\eqref{eq:SC}, the region \(\delta<1/8\) and its symmetry images have total mass \(v_{1/8}^3<0.002\), where \(bI_0(v_{1/8})/I_0(1)=1/8\).
For \(\delta\ge1/8\) we obtain \(Q_{\rm osc}/18<1\).
Thus \(\|Y_*-I\|\le Q_{\rm osc}/(2t)<9/121\), which gives
\(\epsilon_{121}\le2\|Y_*-I\|+\|Y_*-I\|^2<0.155\).
Since \(\cos(121\ell)>0.960\) by Eq.~\eqref{eq:period-enclosures-action}, Eq.~\eqref{eq:fixed-sign-schur} yields
\[
 f_{P_0}(121)>0.960-0.002\cdot5-0.155-5(0.002\cdot25+0.155^2)>0.40 .
\]

\subsection{Explicit perturbation bounds for the first magic couplings}\label{app:first-quantitative}
The preceding argument gives a common neighborhood of \(P_0\) for all couplings without specifying its radius.
In Fourier space we can give explicit bounds for the first few couplings.
We use the maximum change in the moiré potential for the first root and the sum of the absolute changes in its Fourier coefficients for the first two.

\emph{The six symmetry blocks.}
By Sections~\ref{sec:roots} and~\ref{sec:bundle-criterion}, \(t\) is magic precisely when
\((I+tT_P)u=0\) has a nonzero solution at \(p=-2k=-4\pi/3\) (\(\rho=\chi\)), where \(T_P=kK_P\).
Rotation \(u(z)\mapsto u(\omega z)\) and parity \(u(z)\mapsto\sY u(-z)\) commute with each other and with \(T_P\).
Indeed \(\Dbar\) and \(V_P\) both raise the rotation index by one and anticommute with parity.
This gives six orthogonal blocks indexed by the rotation eigenvalue \(\omega^j\) and parity \(\sigma=\pm1\).

Write the frequencies as \(2kq\), where \(q=a+b\omega\), \(a,b\in\Z\).
The translation phase is \(\chi^{-(a+b)}\), so \(a+b\) is congruent to \(2\) on layer one and \(1\) on layer two modulo three.
Write the layer coefficients as \(u_q,\ii v_q\), respectively. The symmetries give \(u_{\omega q}=\omega^j u_q\) and \(v_{-q}=\sigma u_q\).
Thus one first-layer coefficient per rotation orbit determines the whole block.
The scaled free inverse \(k\Dbar^{-1}\) multiplies by \(1/(\ii q)\).
For \(P_0\) the wave indexed by \(\mu\) couples \(u_q\) to \(\ii v_{q-\mu}=\ii\sigma u_{\mu-q}\).
For any \(P\), the first row of \(V_P\) involves only the second layer, so changing parity reverses the sign of the reduced operator.
In a fixed rotation sector denote the positive-parity operator by \(\widehat T_P\) and put \(s=\sigma t\).
The two blocks reduce to \(I+s\widehat T_P\), with
\[
 (\widehat T_0u)_q=\frac1q\sum_{\mu^3=1}\mu\,u_{\mu-q},
 \qquad \widehat T_0=\widehat T_{P_0}.
\]

\subsubsection{Stability of the first root in the physical supremum norm}\label{app:first-sup}
We prove Proposition~\ref{prop:first-quantitative} for an admissible \(P\) with \(d=\|P-P_0\|_\infty\le3\cdot10^{-5}\) on the physical plane.
Here we use the \(\ell^2\) norm of the Fourier coefficients.
Keeping one representative per orbit divides the squared norm by six, the same factor for the input and output.
By Parseval's identity and \(|q|\ge1\), we therefore have \(\|\widehat T_P-\widehat T_0\|\le d\).

\emph{Reducing each block to one scalar.}
The factor \(1/q\) suppresses high frequencies.
For \(|s|\le3/5\) we can eliminate all but the lowest orbit, represented by \(q=-1\).
Separate it from the remaining orbits and define
\[
 \widehat T_P=\begin{pmatrix}a_P&b_P\\ c_P&D_P\end{pmatrix},\quad
 R_P=(I+sD_P)^{-1},\qquad \Phi_P(s)=1+s a_P-s^2 b_P R_P c_P .
\]
On the remaining rows \(|q|\ge2\), so \(\|D_P\|\le(3+d)/2\) and the Neumann series gives \(\|R_P\|<11\).
Thus the block is singular precisely when its Schur complement \(\Phi_P(s)\) vanishes.
The mirror symmetry \(u(z)\mapsto J\overline{u(-\bar z)}\) acts by \(u_q\mapsto\bar u_{\bar q}\).
It preserves each sector, commutes with \(\widehat T_P\) and fixes the orbit vector at \(-1\).
Hence \(\Phi_P\) is real for real \(s\).

At \(P_0\) the row at \(-1\) gives \(a_0=-\omega^{1+2j}-\omega^{2+j}\), equal to \(-2\) for \(j=1\) and \(1\) otherwise.
If \(e\) is the orbit vector at \(2\), then \(b_0=-e^\dagger\), \(c_0=e/2\).
To control the slope of \(\Phi_P/s\) we need sharper bounds on \(b_PR_P\) and \(R_Pc_P\) than the norm of \(R_P\) alone provides.

\emph{The next two shells.}
Since \(4|q|^2=(2a-b)^2+3b^2\), the only representatives with \(|q|^2<13\) are
\(-1,2,q_+=\omega-2,q_-=\bar\omega-2\).
Grouping the remaining orbits by squared radius \(4,7,\ge13\), write
\[
 D_0=\begin{pmatrix}0&L&0\\ v&H&E\\ 0&G&N\end{pmatrix}.
\]
The row at \(2\) has two entries of modulus \(1/2\) in the next shell.
The neighbors of \(q_+\) are \(2,\omega q_-,3-\omega\), and those of \(q_-\) are their conjugates.
The two links within the shell exchange the orbits up to phases, while the exterior links reach distinct orbits and reverse with the same wave.
Using also the convolution norm bound \(3\) on the exterior rows gives
\[
 \|L\|=1/\sqrt2,\quad \|v\|=\sqrt{2/7},\quad
 \|H\|=\|E\|=1/\sqrt7,\quad \|G\|=1/\sqrt{13},\quad \|N\|\le3/\sqrt{13}.
\]

Eliminating the exterior orbits and then the shell at squared radius 7 gives
\(R_N=(I+sN)^{-1}\), \(E_s=s^2ER_NG\) and \(Z_s=(I+sH-E_s)^{-1}\).
For \(|s|\le3/5\),
\[
 \|R_N\|<2,\quad \|E_s\|\le\frac{0.72}{\sqrt{91}}<0.076,\quad
 \|Z_s\|\le(1-0.6/\sqrt7-0.076)^{-1}<1.435 .
\]
Set \(g=LZ_s v\), \(h=1-s^2 g\). Then \(|h-1|\le0.36\cdot1.435/\sqrt7<0.20\), and elimination gives
\[
 \Phi_0(s)=1+s a_0+\frac{s^2}{2h},\quad
 R_0e=\frac1h\begin{pmatrix}1\\-s Z_s v\\s^2R_N G Z_s v\end{pmatrix},\qquad
 e^{\dagger}R_0=\frac1h(1,-sLZ_s,s^2LZ_s E R_N).
\]
Since the mirror fixes \(e\), \(1/h=e^\dagger R_0e\) is real for real \(s\), so \(h>0\).
Taking Euclidean norms gives \(\|b_0R_0\|<1.51\) and \(\|R_0c_0\|<0.70\).
For example, the row norm is at most \(1.25[1+(0.6\cdot1.435)^2(1+1.2^2/7)/2]^{1/2}\).
By the resolvent identity each bound \(M\) increases by at most \(11d(1+0.6M)\), giving
\[
 \|b_P R_P\|<1.52,\qquad \|R_P c_P\|<0.71.
\]

\emph{Monotonicity and stability.}
For real \(0<|s|\le0.6\), use \((sR_P)'=R_P^2\) to differentiate \(\Phi_P/s\).
To compare the two potentials, multiply \(I+s\widehat T_P\) and \(I+s\widehat T_0\) by the same row and column below and subtract.
This gives
\begin{align*}
 (\Phi_P/s)'&=-s^{-2}-b_P R_P^2 c_P<-1.6,\\
 (\Phi_P-\Phi_0)/s&=(1,-s b_0 R_0)(\widehat T_P-\widehat T_0)\begin{pmatrix}1\\-s R_P c_P\end{pmatrix}.
\end{align*}
The slope bound uses \(1/0.6^2-1.52\cdot0.71>1.6\).
The product of the row and column norms is at most
\(\sqrt{1+(0.6\cdot1.52)^2}\sqrt{1+(0.6\cdot0.71)^2}<1.5\).
Hence \(|\Phi_P-\Phi_0|\le1.5|s|d\).
Since \(h>0\), the formula for \(\Phi_0\) gives \(\Phi_0\ge0.4\) except when \(j=1\) and \(s>0\).
The perturbation preserves positivity in all other cases.

\emph{Locating the crossing.}
In the remaining block monotonicity allows at most one positive root.
To prove existence we use the cancellation between the two orbits of squared radius 7.
For \(j=1\),
\(L=(\omega,\bar\omega)/2\), \(v=(\omega/q_+,\bar\omega/q_-)^{\mathsf T}\) and
\(H=\left(\begin{smallmatrix}0&1/q_+\\1/q_-&0\end{smallmatrix}\right)\).
With \(Z^0=(I+sH)^{-1}=(I-sH)/(1-s^2/7)\), direct multiplication gives
\[
 LZ^0v=\frac{1-2s}{14-2s^2},\quad
 \frac{\|LZ^0\|}{\|L\|}=\frac{\|Z^0v\|}{\|v\|}
 =\frac{\sqrt{1+(s^2-s)/7}}{1-s^2/7}.
\]
For \(0.5\le s\le0.6\) we have
\(\|Z^0\|<1.295\), \(\|LZ^0\|<0.747\), \(\|Z^0v\|<0.565\) and \(|LZ^0v|<0.016\).
Expanding \(Z_s\) in \(E_s\) therefore gives
\[
 |g|<0.016+\frac{0.747\cdot0.565\cdot0.076}{1-1.295\cdot0.076}<0.055.
\]
It follows that
\[
 |\Phi_0-(1-2s+s^2/2)|\le\frac{0.6^4\cdot0.055}{2(1-0.36\cdot0.055)}<0.00364 .
\]
At \(s=0.583\) and \(s=0.589\) the quadratic equals \(0.0039445\) and \(-0.0045395\), respectively.
Both signs survive the approximation error and the perturbation \(1.5|s|d\).
Thus the remaining block has exactly one root for \(0<s\le3/5\), and the slope bound makes it simple.
Applying the mean value theorem to \(\Phi_P/s\) between the two roots for \(P_0\) and \(P\) bounds the displacement by \((1.5/1.6)d\le d\).

In the block inverse the singular term is \(\Phi_P^{-1}\) times a column and a row whose first entries are both one.
The pole is therefore simple with rank-one residue, giving algebraic simplicity by the resolvent argument of Section~\ref{par:pole}.
Exchanging parities sends \(t\) to \(-t\) at fixed \(s\), proving the negative-root statement of Proposition~\ref{prop:first-quantitative}.

\emph{A higher tunnelling harmonic.}
For the example in the Letter, take
\[
 P_\varepsilon(z,\tau)=P_0(z,\tau)-\varepsilon P_0(-2z,-2\tau),\qquad \varepsilon\in\R .
\]
The second triplet obeys Eq.~\eqref{eq:sym} since \(\chi(-2\gamma)=\chi(\gamma)\) and the scaling preserves rotation and reflection.
On the physical plane \(|P_0|\le3\) with equality at \(-A\), so \(d=3|\varepsilon|\).
Proposition~\ref{prop:first-quantitative} applies for \(|\varepsilon|\le10^{-5}\).
The three new wavevectors have length \(4k\), giving
\(\|P_\varepsilon-P_0\|_{\varsigma}=\sqrt3\,e^{4k\varsigma}|\varepsilon|\).
The first-root estimate gives no radius in this analytic norm for the whole sequence.

At \(\varepsilon=1\), \(P_\varepsilon/\sqrt2\) is the potential \(U_2\) in Ref.~\cite[Eq.~(1.12) and Fig.~1]{Deg} after the rescaling in Section~\ref{sec:model-count}.
Dividing the potential by \(\sqrt2\) multiplies the couplings by \(\sqrt2\) and preserves their multiplicities.

\subsubsection{The first six couplings and stability of the first two}\label{app:fourier-window}
To resolve several roots we retain more Fourier modes in each block and bound the omitted rows.
For \(P_0\) we locate the first six magic couplings in the disks of Table~\ref{tab:s-disks}, as shown in Fig.~1(b) of the Letter.
For admissible \(P\) with \(\mathfrak d=\sum_\nu|\widehat{P-P_0}_\nu|\le10^{-9}\), we prove that each of the first two disks contains one algebraically simple real root and that no other positive real magic coupling occurs through \(t=3\).

\begin{table}[htbp]
\caption{Disks in the complex coupling plane at \(P_0\). Row \(j\) encloses \(t_{j-1}(P_0)\). The decimal centers and radii are exact. The cutoff \(R\) is the retained Fourier radius for each disk test.}\label{tab:s-disks}
\begin{ruledtabular}
\begin{tabular}{r l l r}
Root & Center \(c\) & Radius \(r\) & \(R\)\\
\hline
1 & \(0.585663558389558\) & \(10^{-3}\) & 13\\
2 & \(2.22118217382013\) & \(3\cdot10^{-4}\) & 17\\
3 & \(3.7514055099052\) & \(10^{-5}\) & 22\\
4 & \(5.27649778298555\) & \(10^{-5}\) & 27\\
5 & \(6.79478505720699\) & \(3\cdot10^{-7}\) & 36\\
6 & \(8.3129991933320\) & \(10^{-6}\) & 39
\end{tabular}
\end{ruledtabular}
\end{table}

\emph{Fourier representatives and norm.}
In each rotation orbit choose the representative with lexicographically largest integer pair \((a,b)\).
For \(\mu^3=1\), define \(m(\mu,q)\in\{0,1,2\}\) by
\(\mu-q=\omega^{m(\mu,q)}\operatorname{rep}(\mu-q)\).
The rotation law then gives the restriction \(T\) of \(T_{P_0}\) to block \((j,\sigma)\),
\begin{equation}\label{eq:s-fourier-row}
 (Tu)_q=\frac{\sigma}{q}\sum_{\mu^3=1} \mu\,\omega^{j m(\mu,q)}\,u_{\operatorname{rep}(\mu-q)}.
\end{equation}
Here we use the supremum norm of the Fourier coefficients of the state.
Convolution and \(|q|\ge1\) give \(\|T_P-T_{P_0}\|_{\infty\to\infty}\le\mathfrak d\).
Each symmetry projection is an average of isometries with phase factors, so its norm is at most one.
Summing the six projected solutions bounds the full inverse norm by six times the largest block inverse norm.

This change of norm preserves nonzero eigenvalues and their algebraic multiplicities.
On bounded sequences \(T_P\) is compact since the factor \(1/q\) makes the omitted rows tend to zero in operator norm.
The exponential weight of Section~\ref{sec:model-count} gives all polynomially weighted Fourier \(\ell^1\) bounds by Cauchy--Schwarz.
Thus convolution preserves polynomial decay and \(T_P\) gains one power of decay.
On a generalized eigenspace for a nonzero eigenvalue, \(T_P^2\) is invertible, so each vector equals \(T_P^2w\) for some bounded \(w\).
It decays as \(O(|q|^{-2})\) and is square summable.
The reverse inclusion follows from \(\ell^2\subset\ell^\infty\).

\emph{An inverse bound on each disk.}
For a disk of center \(c\) and radius \(r\) we expect one block to be singular somewhere inside.
We add a rank-one term to that block so that we can bound all six inverses throughout the disk.
To choose the block we compute approximate eigenpairs on \(|q|\le R\) and minimize \(|1+c\lambda|\) over their eigenvalues \(\lambda\).
Extend the chosen eigenvector \(u\) by zero and normalize a largest component to \(u_\kappa=e_\kappa^\dagger u=1\).
Put \(Z(t)=I+tT+ue_\kappa^\dagger\) on this block and \(Z(t)=I+tT\) on the others.
The following tests on the full operators justify these numerical choices.

On each block extend a binary64 approximation to the truncated inverse of \(Z(c)\) by the identity on the exterior modes, calling the result \(B\).
Interval arithmetic bounds
\(\epsilon_{\rm inv}=\|I-BZ(c)\|_\infty\), \(b=\|BT\|_\infty\) and \(M=\|B\|_\infty\).
In the retained rows it suffices to include columns through \(|q|\le R+1\) by Eq.~\eqref{eq:s-fourier-row}.
In the exterior rows the residual and slope are bounded by \(3|c|/R\) and \(3/R\), since \(u\) vanishes there.
For \(|t-c|\le r\), \(\|I-BZ(t)\|_\infty\le\epsilon_{\rm inv}+rb\).
Hence
\begin{equation}\label{eq:s-full-residual}
 \epsilon_{\rm inv}+rb<1\quad\Longrightarrow\quad
 \|Z(t)^{-1}\|_\infty\le \frac{M}{1-\epsilon_{\rm inv}-rb}.
\end{equation}
Indeed \(BZ(t)\) is invertible by the Neumann series, so \(Z(t)\) is injective.
Being the identity plus a compact operator, it has index zero and is invertible, with inverse \((BZ(t))^{-1}B\).
The test succeeds for \(Z(t)\) in all six blocks on each disk.

\emph{Counting the roots.}
Only the modified block remains to be checked for singularities of \(I+tT\).
We factor
\[
 I+tT=Z(t)\big[I-Z(t)^{-1}u e_\kappa^{\dagger}\big].
\]
The second factor is singular precisely when \(g(t)=1-e_\kappa^\dagger Z(t)^{-1}u=0\).
Let \(M_*\) be the bound in Eq.~\eqref{eq:s-full-residual} and enclose
\(\epsilon_{\rm vec}=\|(I+cT)u\|_\infty\) including exterior rows.
Applying \(Z(t)^{-1}\) to \(Z(t)u=(2-t/c)u+(t/c)(I+cT)u\) and taking component \(\kappa\) gives
\begin{equation}\label{eq:s-disk-rouche}
 \left|g(t)-\frac{1-t/c}{2-t/c}\right|
 \le \frac{(1+r/c)M_*\epsilon_{\rm vec}}{1-r/c}.
\end{equation}
On the circle the comparison function has modulus at least \((r/c)/(1+r/c)\).
This exceeds the right side of Eq.~\eqref{eq:s-disk-rouche} in every case, with smallest margin above \(4.39\cdot10^{-8}\).
Since \(r<c\), the comparison function has one simple zero and no pole in the disk.
Rouché's theorem gives one simple zero of \(g\), and the inverse
\[
 (I+tT)^{-1}=Z(t)^{-1}
 +\frac{Z(t)^{-1}u e_\kappa^{\dagger}Z(t)^{-1}}{g(t)}
\]
has a simple pole with rank-one residue there.

The mirror symmetry pairs \(t\) and \(\bar t\).
Each disk is invariant under conjugation and contains just one root, so that root is real.
By Eq.~\eqref{eq:period-enclosures-period} the six diameters lie in the first six open cells, respectively.
The count in Section~\ref{sec:whole-ball} therefore identifies these roots as \(t_0,\ldots,t_5\) of \(P_0\).
In particular there are four through \(6\), five through \(15/2\) and six through \(9\).

\emph{Stability of the first two roots.}
On the first two circles Eq.~\eqref{eq:s-disk-rouche} gives a positive lower bound on \(|g|\).
The same vector identity bounds \(\|Z^{-1}u\|_\infty\) by \(\|u\|_\infty/(1-r/c)\) plus the right side of Eq.~\eqref{eq:s-disk-rouche}.
The inverse formula and the factor of six give full inverse bounds below \(10^4\) and \(1.01\cdot10^6\), respectively.
Multiplying each by \((c+r)10^{-9}\) gives a number less than one.
Thus the Neumann series keeps \(I+tT_{P_\theta}\) invertible on both circles along \(P_\theta=(1-\theta)P_0+\theta P\), \(0\le\theta\le1\).

Since both disks avoid zero, \(t\mapsto-1/t\) maps each circle to a contour in the resolvent set of \(T_{P_\theta}\).
The perturbation bound gives norm continuity of \(T_{P_\theta}\) in \(\theta\).
The corresponding Riesz projection therefore varies continuously and its rank remains one.
Conjugation symmetry again gives a simple real root in each disk.

It remains to exclude other real roots in \([0,3]\).
On the complement of the two open diameters take \(R=17\) and use the unmodified inverse test in each block.
For a subinterval of midpoint \(c'\), half-length \(h\) and upper endpoint \(t_+\), compute \(\epsilon_{\rm inv},b,M\) at \(c'\) and subdivide until
\begin{equation}\label{eq:s-gap-perturbation}
 \epsilon_{\rm inv}+h b+6t_+10^{-9}M<1.
\end{equation}
The largest accepted left side is below \(0.998987\).
Even if the blocks use different subdivisions, Eq.~\eqref{eq:s-full-residual} now gives
\(t\mathfrak d\,\|(I+tT_{P_0})^{-1}\|_\infty<1\)
at every point of the complement.
The Neumann series therefore excludes any additional real magic coupling through \(t=3\).

\subsection{Reproducing the numerical estimates}\label{app:replay}
The README in \texttt{verification.zip} gives the commands and identifies the log for each estimate.
Run the primary program \texttt{verify.py} and both standalone checks.
The primary program computes the enclosures in Sections~\ref{sec:checks}--\ref{app:weighted-variation} and the Fourier estimates of Section~\ref{app:fourier-window}.
The separate check \texttt{audit/check\_bounds.py} completes the inclined side of the wedge for \(0.93\le X\le1.2\) in Section~\ref{sec:wedge-tests}.
The check \texttt{audit/check\_summary.py} verifies the consequences of the printed bounds for the cell locations, the cutoffs and the midpoint shift.

The proof of Proposition~\ref{prop:first-quantitative} in Section~\ref{app:first-sup} is analytic.
The primary program also checks its scalar inequalities by rational arithmetic.

\section{Why the flat bands return}\label{sec:alternative-proofs}

In this section, we give an alternative proof of the infinitude of positive real magic couplings for the three-wave potential \(P_0\). Although this result already follows from the quantization law in Section~\ref{sec:real-couplings}, the alternative proof explains how the analytic structure of the eigenmodes of \(V_P\) forces flat bands to recur, without relying on the computer-assisted estimates of Section~\ref{sec:quantitative-estimates}.

The key idea is to introduce a winding number that, for sufficiently large \(t\), can change only at magic couplings. We then show that this winding number grows without bound as \(t\to+\infty\), which implies the existence of infinitely many magic couplings.

\subsection{A winding argument for the three-wave model}\label{sec:hex}

\begin{theorem}[Infinitely many real magic couplings]\label{thm:winding}
For the three-wave potential \(P_0\) the set of positive real magic couplings is unbounded.
\end{theorem}
Section~\ref{sec:winding-pert} extends the argument to sufficiently small symmetry-preserving perturbations for each \(\varsigma\ge10\).

\emph{What the winding counts.}
Fix \(P=P_0\). For real \(t\), choose a nonzero protected state \(s\) at \(p=0\) with the mirror normalization of Section~\ref{sec:frozen}.
We transfer \(s(z)\) from \(\bar z\) to the same endpoint \(\tau_A=\bar A\) for every \(z\).
By Lemma~\ref{lem:freeze}, the resulting spinor
\[
 H(z;t)=T_z(\bar A,\bar z)s(z;t)
\]
is holomorphic in \(z\) and has the same common zeros as \(s\).
Thus for nonmagic \(t\), \(H\) is nowhere zero by Eq.~\eqref{eq:common-zero-criterion}.

\begin{figure}[htbp]
\centering
\begin{tikzpicture}[scale=3.05, every node/.style={font=\small},line join=round]
\begin{scope}
\draw[thick] (0,.577)--(.5,.289)--(1,.577)--(1,1.155)--(.5,1.443)--(0,1.155)--cycle;
\draw[densely dashed,gray] (0,.577)--(1,1.155);
\draw[line width=2pt,teal!70!black] (.1667,1.251)--(.3333,1.347);
\fill (.7649,1.019) circle (.014) node[below right,inner sep=1pt] {$z_*$};
\node[left] at (0,.577){$A$}; \node[below] at (.5,.289){$v_1$}; \node[right] at (1,.577){$v_2$};
\node[right] at (1,1.155){$v_3$}; \node[above] at (.5,1.443){$C$}; \node[left] at (0,1.155){$B$};
\node[above left] at (.25,1.300){$\mathcal J$}; \node at (.39,.93){$\Omega_{\rm hex}$};
\end{scope}
\end{tikzpicture}
\caption{The winding number counts zeros of \(D_\xi\) inside the hexagon. On the highlighted segment \(\mathcal J\), the limiting ratio of the two components satisfies \((H_2/H_1)^2\to Q/P\) as \(t\to+\infty\) through nonmagic values. At the marked point \(z_*\) on \(Av_3\), \(Q/P\) has a simple zero. Both entries are evaluated at \(\tau=\bar A\).}\label{fig:hexagon}
\end{figure}
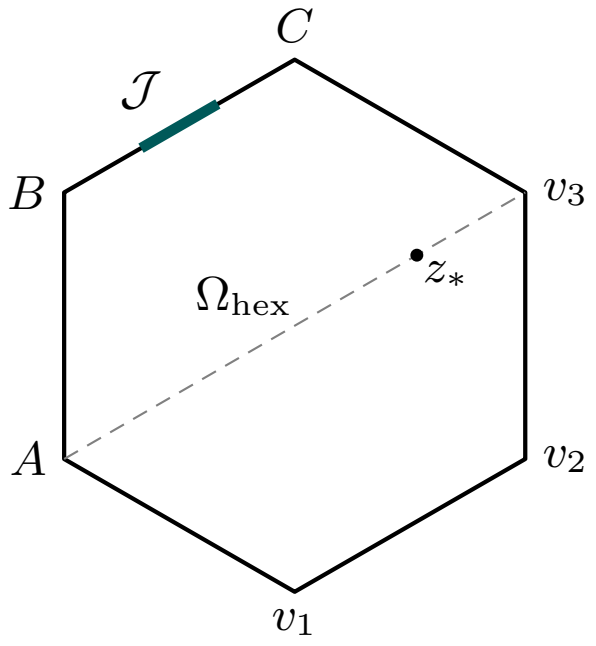

We follow the phase of a linear combination of \(H_1,H_2\) around the hexagon in Fig.~\ref{fig:hexagon}.
We choose this hexagon because all six sides are symmetry images of the segment \(AB\) on the imaginary axis, where \(s_1\) is real and \(s_2\) is purely imaginary.
Recall \(a=1/\sqrt3\), \(A=\ii a\), \(B=2\ii a\) and \(D=ka\).
The open hexagon \(\Omega_{\rm hex}\) has counterclockwise vertices
\begin{equation}\label{eq:hexagon-vertices}
  \begin{gathered}
    A,\quad v_1=(1+\ii a)/2,\quad v_2=1+\ii a,\\
    v_3=1+2\ii a,\quad C=1/2+5\ii a/2,\quad B .
  \end{gathered}
\end{equation}
Reflection across \(Av_3\) leaves the endpoint \(\bar A\) fixed.
With \(\xi=e^{\ii\pi/6}\) it sends \(D_\xi\) to its complex conjugate (Section~\ref{sec:boundary-mirror}).
We define \(D_\xi\) and its winding number \(m(t)\) by
\begin{equation}\label{eq:hexagon-projection}
 D_\xi=H_1-\xi H_2,\qquad
 m(t)=\frac{1}{2\pi}\Delta_{\partial\Omega_{\rm hex}}\arg D_\xi(\cdot;t).
\end{equation}
Here \(m(t)\) is defined when \(D_\xi\) is nonzero along the boundary, traversed counterclockwise. By the argument principle it counts the interior zeros of \(D_\xi\) with multiplicity.
These are spatial zeros at fixed \(t\). The two terms in \(D_\xi\) can cancel even when \(H\ne0\).

We need two estimates at large \(t\).
The first prevents such cancellation on the boundary and hence keeps \(m(t)\) constant between magic couplings.
The second determines the limiting direction of \(H\) on the middle third \(\mathcal J\) of \(CB\).
We will see why the behavior on this short segment forces \(m(t)\) to grow without bound.

\begin{lemma}[Boundary transfer]\label{lem:boundary}
At a point \(z\) on any side, transfer an incoming vector from \(\bar z\) to \(\bar A\) and denote the result by \(H\).
Suppose that, up to a common phase, the input has the form
\[
 \begin{cases}
 (u,\ii v)^{\mathsf T} &\text{on }AB,\ v_1v_2,\ v_3C,\\
 (u,\ii\omega v)^{\mathsf T} &\text{on }Av_1,\ v_2v_3,\ CB,
 \end{cases}\qquad u,v\in\R .
\]
There are constants \(c_*,t_{\rm w}>0\) such that \(|D_\xi|\ge c_*\|H\|\) for all such inputs and \(t\ge t_{\rm w}\).
As \(t\to+\infty\), the component ratio satisfies
\begin{subequations}\label{eq:boundary-ratio}
\begin{gather}
  H_2/H_1=-q+O(t^{-1}), \label{eq:boundary-ratio-a} \\
  q=\sqrt{Q(z,\tau_A)}/\sqrt{P(z,\tau_A)}, \label{eq:boundary-ratio-b}
\end{gather}
\end{subequations}
uniformly for \(z\in\mathcal J\) and all nonzero allowed inputs. The square roots are principal.
\end{lemma}

We first deduce Theorem~\ref{thm:winding} from this lemma.
Sections~\ref{sec:boundary-mirror} and~\ref{sec:boundary-airy} then prove the two estimates.

\subsubsection{The argument principle and the branch point}
The protected state satisfies the input conditions of Lemma~\ref{lem:boundary} by mirror symmetry on \(AB\) and the symmetries in Section~\ref{sec:boundary-mirror}.
For nonmagic \(t\ge t_{\rm w}\), \(H\ne0\), so the lemma gives \(D_\xi\ne0\) along the entire boundary.
Section~\ref{sec:site-criterion} gives a continuous choice of \(s\) near each such \(t\), and the transfer also depends continuously on \(t\).
Thus the boundary values of \(D_\xi\) trace a continuously varying loop that avoids zero.
A common rescaling of \(s\) leaves its winding unchanged, so \(m(t)\) is constant on each interval of nonmagic couplings above \(t_{\rm w}\).

\emph{A simple zero inside the hexagon.}
On \(\mathcal J\), Eq.~\eqref{eq:boundary-ratio} gives \((H_2/H_1)^2\to Q/P\) at \(\tau=\bar A\).
We will show that bounded winding would make \(Q/P\) the square of a meromorphic function throughout the hexagon.
Every zero of such a square has even order. We first locate a simple zero of \(Q/P\).

At \(A\), \(e^{\ii k(A\bar\mu+\bar A\mu)}=\mu\) for each \(\mu^3=1\).
With \(x=\ii k(z-A)\), Eq.~\eqref{eq:model-reference-potential} gives
\begin{equation}\label{eq:frozen-wave-sums}
  P(z,\tau_A)=\sum_{\mu^3=1}\mu^2 e^{x\bar \mu},\,
  Q(z,\tau_A)=\sum_{\mu^3=1}e^{-x\bar \mu}.
\end{equation}
Summing over the cube roots retains powers of \(x\) congruent to \(2\) modulo three in \(P\) and to \(0\) in \(Q\). Hence
\begin{equation}\label{eq:hexagon-wave-series}
  P=3\sum_{n\ge0}\frac{x^{3n+2}}{(3n+2)!},\quad
  Q=3\sum_{n\ge0}\frac{(-x)^{3n}}{(3n)!}.
\end{equation}
On the diagonal \(Av_3\), write \(z=A+\xi l/k\), \(0\le l\le 2D\). Then \(x=\omega l\) and
\[
 Q/3=e_0(l)=\sum_{n\ge0}\frac{(-1)^n l^{3n}}{(3n)!},
 \qquad e_0'(l)=-\sum_{n\ge0}\frac{(-1)^n l^{3n+2}}{(3n+2)!}.
\]
For \(0<l\le2\) the terms in the derivative decrease in absolute value, so \(e_0'(l)<0\).
Since \(e_0(0)=1\) and \(e_0(2)\le1-8/6+64/720<0\), there is a simple zero \(l_*\in(0,2)\).
At \(l_*\), \(P/3\) is a positive multiple of \(\omega^2\) by Eq.~\eqref{eq:hexagon-wave-series}.
As \(2D>2\), the point \(z_*=A+\xi l_*/k\) lies inside the hexagon.

\emph{Why bounded winding is impossible.}
Suppose \(m(t)\) stays bounded along a sequence of nonmagic couplings \(T_j\to+\infty\).
Passing to a subsequence, take \(m(T_j)=m\).
List the interior zeros of \(D_\xi(\cdot;T_j)\) as \(a_{j,1},\ldots,a_{j,m}\), with repetitions according to order.
We divide \(H\) by \(D_\xi\) to use the boundary bound and cancel the resulting poles with a polynomial of degree \(m\). Set
\begin{equation}\label{eq:pole-removal}
 \pi_j(z)=\prod_{\nu=1}^m(z-a_{j,\nu}),\qquad
 W_j(z)=\pi_j(z)\frac{H(z;T_j)}{D_\xi(z;T_j)} ,
\end{equation}
with \(\pi_j=1\) if \(m=0\).
The spinor \(W_j\) is holomorphic. Its definition and Lemma~\ref{lem:boundary} give
\begin{equation}\label{eq:arc-ratio-identity}
 W_{j,1}-\xi W_{j,2}=\pi_j\quad\text{in }\Omega_{\rm hex},\qquad
 \|W_j\|\le|\pi_j|/c_*\quad\text{on }\partial\Omega_{\rm hex}.
\end{equation}
The monic polynomials \(\pi_j\) are uniformly bounded on the closed hexagon since their degree is fixed and their zeros lie inside.
The maximum principle gives the same uniform boundedness for both components of \(W_j\).

On \(\mathcal J\), \(W_{j,2}/W_{j,1}=H_2/H_1\) at \(t=T_j\).
To use Eq.~\eqref{eq:boundary-ratio} without dividing by \(W_{j,1}\) in the interior, consider the holomorphic function
\begin{subequations}\label{eq:branch-obstruction}
\begin{align}
 B_j&=P W_{j,2}^2-Q W_{j,1}^2, \label{eq:branch-obstruction-a}\\
 B_j\big|_{\mathcal J}
 &=\left.\big[P(H_2/H_1)^2-Q\big]W_{j,1}^2\right|_{\mathcal J}
 =O(T_j^{-1}). \label{eq:branch-obstruction-b}
\end{align}
\end{subequations}
To pass this estimate to the interior, let \(\vartheta\) be the harmonic measure of \(\mathcal J\), with boundary values \(1\) on \(\mathcal J\) and \(0\) elsewhere.
The uniform bounds on \(P,Q,W_j\) give \(|B_j|\le C_0\) on the boundary, while Eq.~\eqref{eq:branch-obstruction-b} gives \(|B_j|\le C_1/T_j\) on \(\mathcal J\). The subharmonic maximum principle applied to \(\log|B_j|\) gives
\[
 |B_j(z)|\le C_0^{1-\vartheta(z)}(C_1/T_j)^{\vartheta(z)} .
\]
Since \(\mathcal J\) has positive length, \(\vartheta\) is positive in the interior. Thus \(B_j\to0\) uniformly on compact subsets.

After passing to a subsequence, the zeros \(a_{j,\nu}\) converge in the closed hexagon, so \(\pi_j\) converges to a monic polynomial \(\pi_\infty\).
By Montel's theorem we may also assume that \(W_j\) converges locally uniformly to a holomorphic spinor \(W\).
Taking limits in Eqs.~\eqref{eq:arc-ratio-identity} and~\eqref{eq:branch-obstruction-a} gives
\begin{equation}\label{eq:limiting-branch-identity}
 W_1-\xi W_2=\pi_\infty,\qquad P W_2^2=Q W_1^2 .
\end{equation}
The first identity excludes \(W\equiv0\), and the second then excludes either component vanishing identically.
Comparing orders at \(z_*\), where \(P\ne0\) and \(Q\) has a simple zero, gives the contradiction
\begin{equation}\label{eq:meromorphic-square-root}
 2\operatorname{ord}_{z_*}W_2=1+2\operatorname{ord}_{z_*}W_1 .
\end{equation}
The left side is even and the right side odd. Hence \(m(t)\to\infty\) as \(t\to+\infty\) through nonmagic values.
If the positive magic couplings were bounded, \(m(t)\) would eventually be constant.
This proves Theorem~\ref{thm:winding} once we establish Lemma~\ref{lem:boundary}.

\subsubsection{Transfer on the mirror sides}\label{sec:boundary-mirror}
We first verify the input conditions and prove the lower bound on four sides.
Throughout the proof of Lemma~\ref{lem:boundary} we drop the common phase of the input, since it affects neither the bound nor the component ratio.

\emph{Symmetries of the six sides.}
The maps
\[
 z\mapsto\omega^2 z+\omega,\qquad z\mapsto z+1,\qquad
 z\mapsto\omega z+1+3\ii a
\]
carry \(AB\) to \(Av_1,v_2v_3,CB\), respectively.
By Eq.~\eqref{eq:layer-translation-a} each translation multiplies the second component by \(\omega\).
Since \(s(\omega z)=s(z)\), the inputs on these three sides have the form \((u,\ii\omega v)^{\mathsf T}\) with \(u,v\) real.

Reflection across \(Av_3\) exchanges \(v_2v_3\) with \(v_3C\) and \(CB\) with \(v_1v_2\).
It acts on the two variables by
\[
 (z,\tau)\mapsto(\omega-\omega^2\bar z,\ \omega^2-\omega\bar\tau).
\]
By Eq.~\eqref{eq:protected-line} and mirror normalization it sends \(s\) to \((\bar s_1,-\omega\bar s_2)^{\mathsf T}\), giving the input conditions on the two remaining sides.
Applying Eq.~\eqref{eq:sym} to the transfer equation shows that the transformed spinor solves it on the reflected path with the reflected data.
Since the endpoint \(\bar A\) is fixed, uniqueness in Eq.~\eqref{eq:transfer-ivp} gives \(H\mapsto(\bar H_1,-\omega\bar H_2)^{\mathsf T}\).
Thus \(D_\xi\mapsto\bar D_\xi\) since \(\xi\omega=-\bar\xi\).

\emph{The sides through \(A\).}
On \(AB\) both entries \(P,Q\) are real along the imaginary segment from \(\bar z\) to \(\bar A\).
Equation~\eqref{eq:transfer-ivp-c} therefore preserves the form \((u,\ii v)^{\mathsf T}\).
The first map above sends this segment to the corresponding segment for \(Av_1\) by \(\tau\mapsto\omega\tau+\omega^2\), which fixes \(\bar A\).
The layer phase then gives the form \((u,\ii\omega v)^{\mathsf T}\) throughout that transfer.
In either case the cross term in \(|D_\xi|^2\) has magnitude \(|uv|\), so
\[
 |D_\xi|^2\ge u^2+v^2-|uv|\ge\tfrac12\|H\|^2 .
\]

\emph{The translated side \(v_2v_3\).}
Write \(z=1+z_d\), \(z_d=A+\ii d/k\), \(0\le d\le D\).
Translating by \(-1\) puts \(z_d\) on \(AB\) and moves the target to \(\bar A-1\).
We first transfer from \(\bar z_d\) to \(\bar A\) as on \(AB\), then continue horizontally to \(\bar A-1\).
On this second segment set \(\tau_p=\bar A-p/k\), \(0\le p\le k\), and write the spinor as \((u,v)^{\mathsf T}\).
With \(P,Q\) evaluated at \((z_d,\tau_p)\), we have
\begin{subequations}\label{eq:mirror-transfer}
\begin{gather}
 \frac{\dd u}{\dd p}=tPv,\qquad \frac{\dd v}{\dd p}=tQu, \label{eq:mirror-transfer-a}\\
 P=\sum_{\mu^3=1}\mu^2e^{-d\bar\mu-\ii p\mu},\qquad
 Q=\sum_{\mu^3=1}e^{d\bar\mu+\ii p\mu}. \label{eq:mirror-transfer-c}
\end{gather}
\end{subequations}
At \(p=0\), \(u\) is real and \(v\) purely imaginary. Thus the current \(\re(\bar u v)\) starts at zero and satisfies
\[
 \frac{\dd}{\dd p}\re(\bar u v)=t\big(\re Q\,|u|^2+\re P\,|v|^2\big).
\]
If both real parts are nonnegative, so is the current at \(p=k\).
Translating back gives \(H=(u,\omega v)^{\mathsf T}\) there, and hence
\[
 |D_\xi|^2=|u|^2+|v|^2+\sqrt3\,\re(\bar u v)+\im(\bar u v)
 \ge\tfrac12\|H\|^2 .
\]

To check the signs, for \(0\le j\le2\) put
\begin{subequations}\label{eq:series}
\begin{gather}
  p_j(y)=\sum_{n\ge0}\tfrac{y^{3n+j}}{(3n+j)!},\quad
  e_j(y)=\sum_{n\ge0}\tfrac{(-1)^ny^{3n+j}}{(3n+j)!}, \label{eq:series-a} \\*
  C_j(p)=\sum_{n\ge0}\frac{(-1)^np^{6n+2j}}{(6n+2j)!}. \label{eq:series-c}
\end{gather}
\end{subequations}
Only even powers of \(p\) contribute to the real parts.
For \(d^m p^{2n}\) the exponents of \(\mu\) in \(P,Q\) are \(2-m+2n\) and \(-m+2n\), respectively.
Keeping multiples of three and grouping \(n\) modulo three gives
\begin{subequations}\label{eq:mirror-real-parts}
\begin{gather}
 \re P/3=e_2 C_0+e_1 C_1+e_0 C_2, \label{eq:mirror-real-parts-a}\\
 \re Q/3=p_0 C_0-p_2 C_1+p_1 C_2, \label{eq:mirror-real-parts-b}
\end{gather}
\end{subequations}
where \(e_j,p_j\) are evaluated at \(d\) and \(C_j\) at \(p\).
For \(p\le k<2.1\), alternating series give \(C_0>0.88\), \(0\le C_1\le p^2/2\) and \(C_2\ge0.999p^4/24\).
For \(d\le D<1.25\), \(e_j(d)\asymp d^j\), \(p_0\ge1\), \(p_1\ge d\) and \(p_2\le1.034d^2/2\).
Thus \(\re P\gtrsim d^2+p^4\), and minimizing the quadratic in \(p^2\) gives
\begin{equation}\label{eq:mirror-current-positivity}
  \begin{aligned}
    \re Q/3&\ge 0.88-\frac{1.034d^2p^2}{4}+\frac{0.999d p^4}{24}\\
     &\ge 0.88-\frac{3(1.034)^2d^3}{8(0.999)}>0.09 .
  \end{aligned}
\end{equation}
This proves the bound on \(v_2v_3\), and reflection gives it on \(v_3C\).
It remains to treat \(CB\) and its reflection \(v_1v_2\).

\subsubsection{Transfer on the oblique side and turning-point matching}\label{sec:boundary-airy}
On \(CB\) we need both the lower bound on \(|D_\xi|/\|H\|\) and the limiting ratio \(H_2/H_1\) on \(\mathcal J\).
We will show that one mode dominates on \(\mathcal J\).
Near \(B\) both modes can contribute, so we must also bound their relative amplitudes there.

\emph{The path from \(\bar z\) to \(\bar A\).}
Fix \(z=B+\xi r/k\) on \(CB\), \(0\le r\le D\).
We transfer along two straight segments, \(\bar z\to\bar B\to\bar A\).
On the first, \(\tau=\bar B+\bar\xi l/k\) with \(l\) decreasing from \(r\) to \(0\).
Conjugating the wave sums and relabeling \(\mu\mapsto\omega^2\bar\mu\) gives \(P\in\R\) and \(Q=\omega^2 Q_{\rm in}\) with \(Q_{\rm in}\in\R\).
Writing the transferred spinor as \(Y=(u,\ii\omega v_{\rm in})^{\mathsf T}\) and using \(-\ii\bar\xi\omega=1\), we obtain
\begin{equation}\label{eq:incoming-system}
  h\frac{d u}{dl}=P v_{\rm in},\quad
  h\frac{d v_{\rm in}}{dl}=-Q_{\rm in}u,\quad
  h=1/t.
\end{equation}
Thus \(u,v_{\rm in}\) remain real up to \(\bar B\).

On the second segment \(\tau=\bar B+\ii y/k\), \(0\le y\le D\), write \(Y=(u,\ii v)^{\mathsf T}\).
Then \(u(0)\in\R\), \(v(0)\in\omega\R\), and \(Y(D)=H(z)\).
With \(r\) fixed, abbreviate
\begin{subequations}\label{eq:oblique-wave-arguments}
\begin{gather}
  P=P(B+\xi r/k,\bar B+\ii y/k), \label{eq:oblique-wave-arguments-a} \\
  Q=Q(B+\xi r/k,\bar B+\ii y/k). \label{eq:oblique-wave-arguments-b}
\end{gather}
\end{subequations}
Since \(hY'=-\ii V_PY\), where primes denote \(y\)-derivatives, we have
\begin{subequations}\label{eq:oblique-transfer-system}
\begin{gather}
  h\begin{pmatrix}u\\v\end{pmatrix}'= M_{\rm tr}(r,y)\begin{pmatrix}u\\v\end{pmatrix}, \label{eq:oblique-transfer-system-a} \\
  M_{\rm tr}(r,y)=\begin{pmatrix}0&P\\-Q&0\end{pmatrix}. \label{eq:oblique-transfer-system-b}
\end{gather}
\end{subequations}

\emph{Where the two modes coincide.}
Using \(\ii\xi=\omega\) and \(e^{\ii k(B\bar\mu+\bar B\mu)}=\mu^2\) gives
\begin{subequations}\label{eq:oblique-wave-sums}
\begin{gather}
  P=\sum_{\mu^3=1}\exp(\omega r\bar \mu-y\mu), \label{eq:oblique-wave-sums-a} \\
  Q=\sum_{\mu^3=1}\mu^2\exp(-\omega r\bar \mu+y\mu). \label{eq:oblique-wave-sums-b}
\end{gather}
\end{subequations}
A term \(r^m y^n\) survives the sum for \(P\) if \(n\equiv m\pmod3\), and for \(Q\) if \(n\equiv m+1\pmod3\). Using \eqref{eq:series-a} we obtain
\begin{subequations}\label{eq:oblique}
\begin{gather}
  P/3=p_0(r)e_0(y)-\omega p_1(r)e_1(y) +\omega^2p_2(r)e_2(y), \label{eq:oblique-c} \\
  Q/3=e_0(r)p_1(y)-\omega e_1(r)p_2(y) +\omega^2e_2(r)p_0(y). \label{eq:oblique-d}
\end{gather}
\end{subequations}
Near the origin, \(P/3\) starts with \(1\) and \(Q/3\) with \(y+\omega^2r^2/2\).
Thus for \(z=B\) the two eigenvectors coalesce at the start of this segment.
To see that this is the only such point, note that the three terms in each row have arguments \(0,-\pi/3,-2\pi/3\) whenever nonzero.
Projecting onto the middle ray gives at least half the sum of their moduli.
Since \(p_j(s),e_j(s)\asymp s^j\) for \(0\le s\le D\), we obtain
\[
 |P|\asymp1,\qquad |Q|\asymp y+r^2,\qquad -\im Q\asymp r^2+r y^2 .
\]
All comparison constants are uniform on the indicated ranges.

\emph{Growth and mixing of the two modes.}
For \(y+r^2>0\) define \(q,\beta\) and the growth rate \(g_{\rm tr}\) using principal square roots,
\begin{subequations}\label{eq:bridge}
\begin{gather}
  q=\sqrt Q/\sqrt P,\quad
  \beta=\ii\sqrt P\sqrt Q, \label{eq:bridge-a} \\
  g_{\rm tr}=\re\beta\gtrsim\tfrac{r^2+r y^2}{\sqrt{y+r^2}},\enspace
  g_{\rm tr}\gtrsim r\quad(D/2\le y\le D). \label{eq:bridge-c}
\end{gather}
\end{subequations}
Here \(q(r,D)\) is the ratio of square roots in Eq.~\eqref{eq:boundary-ratio-b}.
To prove Eq.~\eqref{eq:bridge-c}, set \(\theta=-(\arg P+\arg Q)/2\in[0,2\pi/3]\). Then
\(\sin\theta\gtrsim\theta\gtrsim-\im Q/|Q|\).
Since \(g_{\rm tr}=\sqrt{|PQ|}\sin\theta\), the bounds on \(|P|,|Q|\) and \(-\im Q\) give both inequalities.
We set \(g_{\rm tr}(0,0)=0\) by continuity.

Away from the turning point the eigenvectors of \(M_{\rm tr}\) are
\begin{equation}\label{eq:oblique-eigenvectors}
  b_\pm=\begin{pmatrix}1\\ \pm\ii q\end{pmatrix},\quad
  M_{\rm tr} b_\pm=\pm\beta b_\pm .
\end{equation}
The corresponding directions in the original layer components are \((1,-q)^{\mathsf T}\) and \((1,q)^{\mathsf T}\).
Write
\begin{subequations}\label{eq:eigenbasis-coefficients}
\begin{gather}
  \begin{pmatrix}u\\v\end{pmatrix}=a_+b_+ + a_-b_-, \label{eq:eigenbasis-coefficients-a} \\
  a_\pm=\tfrac12\bigl(u\pm v/(\ii q)\bigr). \label{eq:eigenbasis-coefficients-b}
\end{gather}
\end{subequations}
Where \(a_+\ne0\), let \(Z_{\rm rel}=a_-/a_+\).
At \(y=D\) we have
\begin{subequations}\label{eq:oblique-projection-bounds}
\begin{gather}
  H_1=a_+(1+Z_{\rm rel}),\quad
  H_2=-a_+q(1-Z_{\rm rel}), \label{eq:oblique-projection-bounds-a} \\
  D_\xi=a_+\bigl[(1+\xi q)+Z_{\rm rel}(1-\xi q)\bigr], \label{eq:oblique-projection-bounds-c} \\
  \|H\|\le |a_+|(1+|Z_{\rm rel}|)\sqrt{1+|q|^2}. \label{eq:oblique-projection-bounds-d}
\end{gather}
\end{subequations}
On \(\mathcal J\) we seek \(Z_{\rm rel}(D)=O(h)\).
On all of \(CB\) we need only bound \(|Z_{\rm rel}(D)|\) and keep the modulus of the bracket in Eq.~\eqref{eq:oblique-projection-bounds-c} away from zero.
As \(r\to0\) and \(h\to0\), even \(\limsup|Z_{\rm rel}(D)|\le2\) suffices.
Indeed, for \(q_0=q(0,D)\) we will verify \(|1+\xi q_0|>2|1-\xi q_0|\) in Eq.~\eqref{eq:limiting-projection-gap}.

To follow the amplitudes along the path, differentiate Eq.~\eqref{eq:eigenbasis-coefficients-a} using \(b_\pm'=\pm c(b_+-b_-)\), \(c=q'/(2q)\).
Comparing coefficients gives
\begin{subequations}\label{eq:oblique-coefficient-system}
\begin{gather}
  a_+'=(\beta/h-c)a_+ + c a_-, \label{eq:oblique-coefficient-system-a} \\
  a_-'=c a_+ +(-\beta/h-c)a_-. \label{eq:oblique-coefficient-system-b}
\end{gather}
\end{subequations}
Taking the ratio and using \(4c=Q'/Q-P'/P\) with bounded \(P',Q'\) yields
\begin{subequations}\label{eq:oblique-riccati-equation}
\begin{gather}
 Z_{\rm rel}'=-2\beta Z_{\rm rel}/h+c(1-Z_{\rm rel}^2), \label{eq:oblique-riccati-equation-a}\\
  |c|\lesssim(y+r^2)^{-1}. \label{eq:oblique-riccati-equation-b}
\end{gather}
\end{subequations}
The first term damps the relative amplitude at rate \(2g_{\rm tr}/h\), while the second mixes the modes as the eigenvectors change.

Two scales determine how much of the minus mode reaches the endpoint.
For \(r>0\), Eqs.~\eqref{eq:bridge-c} and~\eqref{eq:oblique-riccati-equation-b} give
\[
 \frac{h|c|}{g_{\rm tr}}
 \lesssim \frac{h}{(r^2+ry^2)\sqrt{y+r^2}}\le\frac{h}{r^3}.
\]
Thus \(r^3/h\) determines whether damping controls mixing from the start.
On the final half of the segment the integrated damping is at least a positive constant times \(r/h\).
Thus even if the initial mixing is large, the final damping suppresses its contribution when \(r/h\to\infty\), provided the ratio is bounded halfway along the segment.

\emph{Away from \(B\).}
Choose \(K\) large and suppose \(r\ge Kh^{1/3}\).
At \(y=0\), Eq.~\eqref{eq:oblique} gives \(P>0\), \(Q\in\omega^2\R_{>0}\), so \(\arg(\ii q)=\pi/6\).
Hence \(v/(\ii q)\) is purely imaginary while \(u\) is real.
For nonzero input, Eq.~\eqref{eq:eigenbasis-coefficients-b} gives \(|Z_{\rm rel}(0)|=1\).
At \(|Z_{\rm rel}|=2\) the derivative of the modulus is at most \(-4g_{\rm tr}/h+5|c|<0\) by the choice of \(K\).
Thus \(|Z_{\rm rel}|\le2\) throughout the segment. Indeed, if \(a_+\) vanished, invertibility of the transfer would give \(a_-\ne0\) there, forcing the ratio to exceed this bound first.

On \(D/2\le y\le D\), \(g_{\rm tr}\gtrsim r\) and \(c\) is bounded.
Integrating \((|Z_{\rm rel}|)'\le-2g_{\rm tr}|Z_{\rm rel}|/h+5|c|\), with the upper right derivative at zeros, gives
\begin{equation}\label{eq:grow}
  |Z_{\rm rel}(y)|\le 2e^{-c_3r/h}+C_3h/r,\qquad 3D/4\le y\le D ,
\end{equation}
with \(c_3,C_3>0\).
The first term bounds the contribution from \(y=D/2\) and the second bounds the mixing thereafter.
On \(\mathcal J\), \(D/3\le r\le2D/3\), so \(Z_{\rm rel}(D)=O(h)\).
Thus \(H_1\ne0\) for small \(h\) and
\begin{equation}\label{eq:oblique-endpoint-ratio}
  \tfrac{H_2}{H_1}=-q\,\tfrac{1-Z_{\rm rel}(D)}{1+Z_{\rm rel}(D)}=-q+O(h).
\end{equation}
This proves the ratio estimate in Lemma~\ref{lem:boundary}.
Moreover, \(\arg q\in[-\pi/3,\pi/3]\) by Eq.~\eqref{eq:oblique}, so \(|1+\xi q|\ge1\).
Since \(q(r,D)\) is bounded, Eqs.~\eqref{eq:oblique-projection-bounds-c}--\eqref{eq:oblique-projection-bounds-d} give the lower bound wherever \(Z_{\rm rel}(D)\) is uniformly small.

\emph{Near the turning point.}
For \(0\le r\le Kh^{1/3}\), the eigenvectors can be nearly parallel at \(y=0\).
We therefore solve the initial part of the transfer in the layer components.
To retain both terms \(y+\omega^2r^2/2\) in \(Q/3\) and balance the two equations, set
\[
 r=h^{1/3}\varrho,\quad 0\le\varrho\le K,\qquad
 y=h^{2/3}\sigma,\qquad u=U,\quad v=h^{1/3}V.
\]
Equation~\eqref{eq:oblique-transfer-system-a} becomes \(U'=PV\), \(V'=-h^{-2/3}QU\), with primes now denoting \(\sigma\)-derivatives.
Normalize the scaled input by \(|U(0)|^2+|V(0)|^2=1\) with \(U(0),V(0)/\omega\in\R\).
This common real rescaling preserves the direction at the endpoint.
On each fixed rectangle \(0\le\sigma\le M\), \(0\le\varrho\le K\), the leading terms of \(P,Q\) give uniform convergence of the coefficients, and hence of the transfer, to those of
\begin{equation}\label{eq:airy-limit-system}
  U'=3V,\quad
  V'=-3(\sigma+\omega^2\varrho^2/2)U .
\end{equation}
Eliminating \(V\) gives \(U''+9(\sigma+\omega^2\varrho^2/2)U=0\), which reduces to the Airy equation by a change of variable.
Set
\[
 a_{\rm Ai}(z)=2\sqrt\pi\,\Ai(z),\qquad c_A=9^{1/3},\qquad
 \eta_A=e^{\ii\pi/3},\qquad X_A=c_A(\sigma+\omega^2\varrho^2/2).
\]
Since \(a_{\rm Ai}''(z)=za_{\rm Ai}(z)\), two solutions have first components
\(a_{\rm Ai}(\bar\eta_A X_A)\) and \(a_{\rm Ai}(\eta_A X_A)\), and second components \(U'/3\).
Their Wronskian at \(X_A=0\) is a nonzero multiple of
\((\eta_A-\bar\eta_A)a_{\rm Ai}(0)a_{\rm Ai}'(0)\), since \(a_{\rm Ai}(0)>0\) and \(a_{\rm Ai}'(0)<0\)~\cite[Eqs.~9.2.3--4]{Airy}.
Denote the coefficients of these solutions by \(\alpha_+,\alpha_-\), respectively.

We must rule out \(\alpha_+=0\), since the first Airy solution will match the growing mode.
At \(\sigma=0\) the second solution has \(U=f(l)\), \(V/\omega=c_A f'(l)/3\), where \(l=c_A\varrho^2/2\) and \(f(l)=a_{\rm Ai}(\bar\eta_A l)\).
Since \(f''=-lf\), the derivative of \(\im(\bar f f')\) vanishes, so
\[
 \im(\bar f f')=\im(\bar\eta_A)a_{\rm Ai}(0)a_{\rm Ai}'(0)\ne0 .
\]
Thus \(\im(\bar U V/\omega)\ne0\) for every nonzero multiple of this solution at \(\sigma=0\), whereas the incoming data give zero.
Hence \(\alpha_+\ne0\).
By continuity on the compact set of normalized inputs and \(0\le\varrho\le K\), \(|\alpha_+|\) is bounded away from zero and \(|\alpha_-/\alpha_+|\le C_K\).

When \(r/h\) stays bounded, \(\varrho\to0\) and the final damping need not suppress the second mode.
We then need the sharper estimate at \(\varrho=0\).
Writing \(x=U(0)/a_{\rm Ai}(0)\) and \(y_1=3V(0)/[\omega c_A a_{\rm Ai}'(0)]\), both real, gives
\(\alpha_++\alpha_-=x\) and \(\bar\eta_A\alpha_++\eta_A\alpha_-=\omega y_1\).
Solving gives
\begin{equation}\label{eq:airy-initial-ratio}
 |\alpha_-/\alpha_+|=|x+y_1|/\sqrt{x^2-xy_1+y_1^2}\le2,
\end{equation}
since \(4(x^2-xy_1+y_1^2)-(x+y_1)^2=3(x-y_1)^2\).

\emph{Matching the Airy solutions to the two modes.}
Fix \(M\) large compared with \(1+K^2\) and match at \(y_0=Mh^{2/3}\).
We first let \(h\to0\) at fixed \(K,M\), then let \(M\to\infty\).
At \(\sigma=M\) both rotated arguments lie in \(|\arg z|\le4\pi/9\). With \(\zeta_A=2z^{3/2}/3\) on the principal branch, the uniform Airy expansions in this sector are~\cite[Eqs.~9.7.5--6]{Airy}
\[
 a_{\rm Ai}(z)=z^{-1/4}e^{-\zeta_A}\bigl(1+O(|\zeta_A|^{-1})\bigr),\qquad
 a_{\rm Ai}'(z)=-z^{1/4}e^{-\zeta_A}\bigl(1+O(|\zeta_A|^{-1})\bigr).
\]
The leading factors for the two solutions are therefore
\begin{equation}\label{eq:airy-asymptotic-factors}
 d_\pm=(e^{\mp\ii\pi/3}X_A)^{-1/4}\exp(\pm 2\ii X_A^{3/2}/3).
\end{equation}
Put \(\mu_M=M+\omega^2\varrho^2/2\).
Since \(q(r,y_0)/h^{1/3}\to\sqrt{\mu_M}\), the two eigenvectors in the scaled variables tend to \((1,\pm\ii\sqrt{\mu_M})^{\mathsf T}\).
After division by \(d_\pm\), the Airy solutions have components \(1+O_K(M^{-3/2})\) and \(\pm\ii\sqrt{\mu_M}(1+O_K(M^{-3/2}))\).
Thus Eq.~\eqref{eq:eigenbasis-coefficients-b} gives coefficient \(1+O_K(M^{-3/2})\) on the corresponding limiting eigenvector and \(O_K(M^{-3/2})\) on the other.

Here \(|d_-/d_+|\le1\) since \(\im X_A^{3/2}\le0\).
The exact scaled transfer and eigenvectors converge uniformly at fixed \(M\).
Dividing both amplitudes by \(\alpha_+d_+\) therefore gives a denominator \(1+O_K(M^{-3/2})+o_{h\to0;M}(1)\), bounded away from zero.
Consequently
\[
 Z_{\rm rel}(y_0)=\frac{\alpha_-}{\alpha_+}\frac{d_-}{d_+}
         +O_K(M^{-3/2})+o_{h\to0;M}(1).
\]
This bounds \(|Z_{\rm rel}(y_0)|\) uniformly.
When \(\varrho\to0\), continuity on the compact input set and Eq.~\eqref{eq:airy-initial-ratio} give an upper limit of at most \(2+O_K(M^{-3/2})\).

\emph{From the matching point to the endpoint.}
It remains to bound the mixing on \([y_0,D]\). Primes again denote \(y\)-derivatives.
Here \(r^2\le K^2y/M\), so the bounds on \(P,Q\) and their derivatives give
\[
 |\beta|\asymp\sqrt y,\qquad |\beta'|\lesssim y^{-1/2},\qquad
 |c|\lesssim y^{-1},\qquad |c'|\lesssim y^{-2}.
\]
Multiplying both amplitudes in Eq.~\eqref{eq:oblique-coefficient-system} by \(\exp(\int_{y_0}^y c(s)\,\dd s)\) removes the common diagonal term without changing their ratio. The remaining generator is
\begin{equation}\label{eq:oblique-reduced-generator}
  h^{-1}\Lambda+E,\enspace
  \Lambda=\diag(\beta,-\beta),\enspace
  E=\begin{pmatrix}0&c\\c&0\end{pmatrix}.
\end{equation}
To cancel \(E\) to leading order, write the coefficient vector as \((I+J_1)\) times a new vector, where
\[
 J_1=\frac{hc}{2\beta}\begin{pmatrix}0&-1\\1&0\end{pmatrix},
 \qquad [\Lambda,J_1]=-hE .
\]
Then \(\|J_1\|\lesssim hy^{-3/2}\lesssim M^{-3/2}\) and \(\|J_1'\|\lesssim hy^{-5/2}\).
The new generator is \(h^{-1}\Lambda+R\), with
\[
 R=(I+J_1)^{-1}(EJ_1-J_1'),\qquad
 \int_{y_0}^D\|R\|\,\dd y\lesssim h\int_{y_0}^D y^{-5/2}\dd y\lesssim M^{-3/2}.
\]

For the transformed ratio \(Z\) we have
\[
 Z'=-2\beta Z/h+R_{21}+(R_{22}-R_{11})Z-R_{12}Z^2 .
\]
Choose \(L\) larger than twice the uniform bound on \(|Z_{\rm rel}(y_0)|\) plus one.
On \(|Z|\le L\) the last three terms are bounded by \((1+L)^2\|R\|\).
Since \(\re\beta\ge0\), variation of constants bounds their contribution up to any first exit from this disk by \(O_K(M^{-3/2})\).
The change of variables alters bounded ratios by the same order because \(\|J_1\|\lesssim M^{-3/2}\).
For large \(M\) the ratio therefore starts inside the disk and cannot reach its boundary.
Returning to the original amplitudes gives
\begin{equation}\label{eq:outgoing-ratio-bound}
 |Z_{\rm rel}(D)|\le |Z_{\rm rel}(y_0)|\exp\!\left(-\frac2h\int_{y_0}^D g_{\rm tr}\,\dd y\right)+O_K(M^{-3/2}).
\end{equation}
On the final half of the segment \(g_{\rm tr}\gtrsim r\).
If \(r/h\to\infty\), the exponential tends to zero.
Letting \(h\to0\) and then \(M\to\infty\) gives \(Z_{\rm rel}(D)\to0\).
Equation~\eqref{eq:grow} gives the same conclusion for \(r\ge Kh^{1/3}\).
If \(r/h\) stays bounded, then \(\varrho\to0\), so the matching estimate and the same order of limits give \(\limsup|Z_{\rm rel}(D)|\le2\).

\emph{The endpoint bound.}
Suppose \(|D_\xi|/\|H\|\to0\) along a sequence on \(CB\) with \(h\to0\) and nonzero allowed inputs.
If \(r/h\to\infty\), this contradicts Eqs.~\eqref{eq:oblique-projection-bounds-c}--\eqref{eq:oblique-projection-bounds-d}, since \(Z_{\rm rel}(D)\to0\), \(|1+\xi q|\ge1\) and \(q(r,D)\) is bounded.
Otherwise pass to a subsequence with \(r/h\) bounded.
Then \(r\to0\) and \(q(r,D)\to q_0\).
At \(r=0,y=D\), Eq.~\eqref{eq:oblique-wave-sums} and \(\sqrt3 D/2=\pi/3\) give
\begin{equation}\label{eq:limiting-eigenvector-ratio}
 q_0=\sqrt{\frac{e^D+e^{-D/2}}{e^{-D}+e^{D/2}}}=e^{D/4}.
\end{equation}
Since \(1<q_0<2\), \(3(q_0+q_0^{-1})<15/2<5\sqrt3\), so
\begin{equation}\label{eq:limiting-projection-gap}
  |1+\xi q_0|^2-4|1-\xi q_0|^2=5\sqrt3\,q_0-3(1+q_0^2)>0.
\end{equation}
The endpoint identities and the triangle inequality give
\begin{equation}\label{eq:normalized-projection-bound}
  \frac{|D_\xi|}{\|H\|}
 \ \ge\
 \frac{|1+\xi q|-|Z_{\rm rel}(D)|\,|1-\xi q|}
      {(1+|Z_{\rm rel}(D)|)\sqrt{1+|q|^2}},
\end{equation}
whenever the numerator is positive.
By Eq.~\eqref{eq:limiting-projection-gap} and \(\limsup|Z_{\rm rel}(D)|\le2\), the right side has a strictly positive lower limit, again a contradiction.
This proves the bound on all of \(CB\), including \(B\).
Reflection gives it on \(v_1v_2\).
Together with Section~\ref{sec:boundary-mirror} and Eq.~\eqref{eq:oblique-endpoint-ratio}, this proves Lemma~\ref{lem:boundary} and completes the proof of Theorem~\ref{thm:winding}.\hfill\(\square\)

\subsection{Why the argument survives small changes in the moiré potential}\label{sec:winding-pert}

For fixed \(\varsigma\ge10\), we show that the same proof works for all \(P\in\mathcal B\) after decreasing its radius if necessary.
It suffices to preserve the estimates of Lemma~\ref{lem:boundary} and the simple zero of \(Q/P\) inside the hexagon at \(\tau=\bar A\).
The main issue is to keep the boundary estimates uniform near points where a coefficient vanishes.

Write \(\eps=\|P-P_0\|_\varsigma\) and let \(\Delta_P\) denote the change from \(P_0\) to \(P\) at the same coordinates.
The Fourier estimate following Eq.~\eqref{eq:analytic-tube-radius} bounds the changes in both entries by \(C\eps\) on
\[
 |z-c|\le2,\qquad |\tau-\bar c|\le2,\qquad c=A,B,
\]
since \(|z-\bar\tau|/2\le2\) there.
These regions cover the fixed endpoint over the hexagon and the transfer paths.
In the translated and oblique coordinates used below both distances are at most one, so Cauchy's estimates give uniform bounds on the Taylor series and their derivatives there.

Mirror symmetry makes the coefficient of \((z-c)^m(\tau-\bar c)^n\) in either entry \(\ii^{m+n}\) times a real number.
Rotation about \(c\) is rotation about zero followed by translation by \(-\gamma_c\), where \(\gamma_c=(\omega-1)c\).
Thus \(\omega^{m-n}\) must equal \(\omega\chi(\gamma_c)\) for \(P\) and \(\omega\chi(\gamma_c)^{-1}\) for \(Q\).
Since \(\gamma_A=\omega^2\) and \(\gamma_B=2\omega^2\), the allowed residues of \(m-n\) modulo three for \((P,Q)\) are \((2,0)\) at \(A\) and \((0,2)\) at \(B\).

\emph{The translated side.}
On the horizontal segment of Section~\ref{sec:boundary-mirror}, \(z_d=A+\ii d/k\) and \(\tau_p=\bar A-p/k\).
Only even \(n\) contribute to \(\re P\).
The selection rule at \(A\) requires \(m\ge2\) for \(n=0\) and \(m\ge1\) for \(n=2\). Hence
\begin{equation}\label{eq:mirror-perturbation}
 |\Delta_P\re P|\le C\eps(d^2+dp^2+p^4),\qquad |\Delta_P Q|\le C\eps .
\end{equation}
Since \(2dp^2\le d^2+p^4\), the bounds \(\re P\gtrsim d^2+p^4\) and \(\re Q\gtrsim1\) persist.
The current remains nondecreasing, and the other three sides in Section~\ref{sec:boundary-mirror} follow by the same symmetries.

\emph{The oblique side.}
On the first segment from \(\bar z\) to \(\bar B\), each Taylor term has a real coefficient times
\((\ii\xi)^m(\ii\bar\xi)^n=(-1)^n\omega^{m-n}\).
The residues at \(B\) give \(P\in\R\), \(Q\in\omega^2\R\), so the incoming plane is preserved.

On the second segment in Eq.~\eqref{eq:oblique-wave-arguments}, each term is a real multiple of \(\omega^m\).
Nonreal terms of \(P\) require \(m,n\ge1\).
For \(Q\), terms with \(m=0\) are real and require \(n\ge1\), while \(m=1\) requires \(n\ge2\).
With \(S_0=y+r^2\) and \(S_1=r^2+ry^2\), this gives
\begin{subequations}\label{eq:oblique-perturbation}
\begin{gather}
  |\Delta_P P|\le C\eps,\quad
  |\Delta_P\im P|\le C\eps r y, \label{eq:oblique-perturbation-a} \\
  |\Delta_P Q|\le C\eps S_0,\quad
  |\Delta_P\im Q|\le C\eps S_1 . \label{eq:oblique-perturbation-c}
\end{gather}
\end{subequations}
Thus \(|P|\asymp1\) and \(|Q|\asymp S_0\). For \(S_0>0\) the relative changes in both entries are \(O(\eps)\), so their arguments stay uniformly separated from \(\pm\pi\).
At \(y=0,r>0\) the first segment fixes the phases, so \(P>0\) and \(Q\in\omega^2\R_{>0}\) as before.

To retain the damping in Eq.~\eqref{eq:bridge-c} we need a bound that vanishes with \(r\).
For \(S_0>0\), \(\re\sqrt Q\asymp\sqrt{S_0}\), and rationalizing the difference gives \(|\Delta_P\sqrt Q|\lesssim\eps\sqrt{S_0}\).
Using \(\im\sqrt Q=\im Q/(2\re\sqrt Q)\) and \(|\im Q|\lesssim S_1\) for both potentials gives
\[
 |\Delta_P\im\sqrt Q|\lesssim\eps S_1/\sqrt{S_0},\qquad
 |\Delta_P\im\sqrt P|\lesssim\eps ry ,
\]
where the second estimate follows in the same way from \(|\im P|\lesssim ry\).
Since \(ryS_0\lesssim S_1\), expanding the imaginary part of \(\sqrt P\sqrt Q\) yields
\[
 |\Delta_P g_{\rm tr}|\lesssim\eps S_1/\sqrt{S_0}.
\]
This preserves Eq.~\eqref{eq:bridge-c} for small \(\eps\).
The derivative estimates for \(\beta\) and \(c=q'/(2q)\) follow as before from the modulus bounds and the uniform bounds on the first two derivatives of \(P,Q\).

\emph{The turning point.}
Under the rescaling of Section~\ref{sec:boundary-airy}, the constant term of \(P\) and the terms in \(y,r^2\) of \(Q\) give
\[
 P=p_B+O_{K,M}(h^{1/3}),\qquad
 h^{-2/3}Q=c_y\sigma+\omega^2c_r\varrho^2+O_{K,M}(h^{1/3}).
\]
The errors are uniform on each fixed scaled rectangle by the Taylor bounds above.
The coefficients \(p_B,c_y,c_r\) are real by the phase rule and close to \(3,3,3/2\), respectively.
Thus the limiting equations are
\[
 U'=p_B V,\qquad V'=-(c_y\sigma+\omega^2c_r\varrho^2)U .
\]
With \(\alpha=(p_B c_y/9)^{1/3}\), set
\[
 \widehat\sigma=\alpha\sigma,\qquad
 \widehat\varrho=\sqrt{2p_B c_r}\,\varrho/(3\alpha),\qquad
 \widehat V=p_B V/(3\alpha).
\]
These positive factors preserve the incoming plane and reduce the system to Eq.~\eqref{eq:airy-limit-system}.
At \(\sigma=M\) the eigenvector slopes in \((U,\widehat V)\) satisfy
\[
 \frac{\pm\ii p_B q(r,Mh^{2/3})}{3\alpha h^{1/3}}\ \longrightarrow\
 \pm\ii\sqrt{\widehat\sigma+\omega^2\widehat\varrho^2/2}.
\]
The scaling factors are bounded above and away from zero.
Hence the convergence at fixed \(K,M\) is uniform, and the Airy matching error is still \(O_K(M^{-3/2})\) as \(M\to\infty\).
In particular, when \(r/h\) stays bounded, \(\widehat\varrho\to0\) and Eq.~\eqref{eq:airy-initial-ratio} still gives \(\limsup|Z_{\rm rel}(D)|\le2\).

At \(y=D\) both entries are bounded away from zero, so \(q(r,D)\) is uniformly close to its reference value.
Thus \(|1+\xi q(r,D)|\) stays bounded away from zero on \(CB\), and the strict inequality \(|1+\xi q(0,D)|>2|1-\xi q(0,D)|\) persists at \(B\).
The two cases in the endpoint argument now give Lemma~\ref{lem:boundary} with uniform constants.

\emph{The interior zero.}
Choose a small closed disk about \(z_*\) inside the hexagon where, at \(\tau=\bar A\), the reference \(P\) has no zero and the reference \(Q\) has only the simple zero at \(z_*\).
For small \(\eps\) the change in each entry on the circle is smaller than its reference modulus there.
By Rouch\'e's theorem \(P\) stays nonzero in the disk and \(Q\) still has one simple zero.
The contradiction in Eq.~\eqref{eq:meromorphic-square-root} therefore applies to every potential in the smaller ball.
Thus each such potential has infinitely many positive real magic couplings.

\section{Complex magic couplings and generic multiplicity}\label{sec:pert}

So far we have varied \(t\) along the \emph{real} axis. For \(P\in\mathcal B\), the \hyperref[sec:analytic-geometric]{geometric argument} of Section~\ref{sec:frozen} gives one zero mode per chiral block at every momentum at each positive real magic coupling. Away from the real axis the multiplicity can be higher. In this section, we prove Theorem~\ref{thm:generic}, which states that nonreal magic couplings occur in quartets of equal geometric multiplicity and that, for \(P_0\) and generic nearby potentials, each open quadrant contains infinitely many degenerate magic couplings. Moreover, for generic nearby potentials, the algebraic and geometric multiplicities coincide and never exceed two (note that whether the same upper bound holds for the precise potential \(P_0\) remains open).

We first establish the quartet symmetry and prove the infinitude of degenerate magic couplings for \(P_0\) (Section~\ref{sec:quartets}). We then use rotation symmetry and a Fredholm determinant to extend this result to generic nearby potentials (Section~\ref{sec:abundance}). Finally, we study how the eigenvalues of \(K_P\) respond to perturbations of the moiré potential to establish the upper bound on their multiplicities (Sections~\ref{sec:split-block}--\ref{sec:coincident-blocks}).

\subsection{Symmetry and the three-wave potential}\label{sec:quartets}

We return to the unprotected momentum \(\mathbf p=(-2k,0)\), where \(\rho=\chi\) and the two layers acquire phases \(\chi,\chi^2\) under translation.
By Section~\ref{sec:roots}, \(t\) is magic precisely when \(d_P(t)>0\), where \(d_P(t)\) counts the independent zero modes on this fiber as in \eqref{eq:geometric-multiplicity}.
We first show how symmetry relates these modes at different complex couplings.

\begin{lemma}\label{lem:quartets}
For every admissible \(P\), no purely imaginary coupling is magic. Each nonreal magic coupling belongs to a quartet of four distinct magic couplings of equal geometric multiplicity, one in each open quadrant. For \(P=P_0\) infinitely many such quartets are degenerate.
\end{lemma}
\begin{proof}
Both \(J=\diag(1,-1)\) and the antilinear map \((\mathcal C u)(z)=\sY\overline{u(\bar z)}\) preserve this fiber.
Indeed, \(\chi(\bar\gamma)=\chi(\gamma)\), and conjugation interchanges the two phases before \(\sY\) interchanges the layers.
By \eqref{eq:sym-reflection}, \(\overline{V_P(\bar z,z)}=V_P(-z,-\bar z)\) and \(\sY V_P(-z,-\bar z)=-V_P(z,\bar z)\sY\).
Since \(\Dbar\overline{u(\bar z)}=\overline{(\Dbar u)(\bar z)}\) and \(J\) anticommutes with \(V_P\), we obtain
\begin{equation}\label{eq:complex-symmetries}
 D_{P,-t}J=JD_{P,t},\qquad
 D_{P,-\bar t}\mathcal C=\mathcal C D_{P,t}.
\end{equation}
Both maps are invertible, so \(d_P(t)=d_P(-t)=d_P(-\bar t)=d_P(\bar t)\).

For nonreal \(t\) the four couplings are distinct unless \(t=-\bar t\).
Suppose such a purely imaginary \(t\) were magic. Then a nonzero mode \(u\) and \(\mathcal C u\) solve the same equation.
By Section~\ref{sec:bundle-criterion}, each is a meromorphic function of \(z\) times the same protected state \(s\).
Thus their determinant vanishes wherever \(s\ne0\), and hence everywhere by continuity.
But at \(z=x\in\R\),
\[
 \det[u(x),(\mathcal C u)(x)]=\ii\bigl(|u_1(x)|^2+|u_2(x)|^2\bigr).
\]
This would force \(u\) to vanish along the entire real axis in the \(z\)-plane, contradicting the isolation of common zeros in Lemma~\ref{lem:freeze}.
Thus no nonzero purely imaginary coupling is magic, and \(t=0\) is already excluded by the invertibility of \(\Dbar\) on this fiber.

Becker, Humbert and Zworski proved that \(P_0\) has infinitely many distinct degenerate magic couplings~\cite[Theorem~3]{Deg}.
Under the change of coordinates in Section~\ref{sec:model-count}, their \(U_1\) is our \(P_0\), and their multiplicity is \(d_{P_0}(t)\) by Ref.~\cite[Theorem~1]{Deg}.
The \hyperref[sec:analytic-geometric]{geometric argument} in Section~\ref{sec:frozen} gives \(d_{P_0}(t)=1\) at every positive real magic coupling, and \eqref{eq:complex-symmetries} gives the same conclusion for negative real couplings.
All the degenerate couplings therefore belong to quartets, each contributing one member to every open quadrant.
\end{proof}

\emph{The role of mirror symmetry.}
In the example in the Letter, multiplying \(P_0\) by \(e^{\ii\phi}\) with \(\phi\notin\pi\Z\) breaks the mirror symmetry used above.
Since \(Q(z,\tau)=P(-z,-\tau)\), both entries acquire the same phase and \(D_{e^{\ii\phi}P_0,t}=D_{P_0,e^{\ii\phi}t}\).
Thus all magic couplings rotate by \(-\phi\).
The magic couplings of \(P_0\) form a countable set by compactness of \(K_{P_0}\), so only countably many angles modulo \(\pi\) can bring one of them onto the real axis.
We can therefore choose \(\phi\) arbitrarily small so that no real magic coupling remains.

\subsection{Infinitude for generic nearby potentials}\label{sec:abundance}
We now return to mirror-symmetric potentials \(P\in\mathcal B\).
Our goal is to show that, for generic \(P\), there are still infinitely many degenerate magic couplings.
We first show that a rotation-invariant zero mode at \(\rho=\chi\) detects precisely these couplings.

\emph{The rotation test.}
For \(t\ne0\), the zero-mode equation at \(\rho=\chi\) is equivalent to \(K_P u=\lambda u\) with \(\lambda=-1/(kt)\).
Rotation \((\mathcal R u)(z)=u(\omega z)\) and parity \((\mathcal P u)(z)=\sY u(-z)\) commute with each other. Both \(\Dbar\) and \(V_P\) raise the rotation index by one and anticommute with \(\mathcal P\). Hence \(K_P=\Dbar^{-1}V_P\) commutes with both symmetries.
The two symmetries divide \(L^2_\chi\) into six orthogonal blocks \((j,\sigma)\) with eigenvalues \(\omega^j\), \(j=0,1,2\), and \(\sigma=\pm1\), respectively.
Let \(K_P^{(0)}\) be the restriction to the rotation-invariant sector \(j=0\), including both parities.

\begin{lemma}\label{lem:rotation-test}
For \(t\ne0\),
\begin{equation}\label{eq:rotation-test}
 -1/(kt)\in\operatorname{spec} K_P^{(0)}
 \quad\Longleftrightarrow\quad d_P(t)\ge2 .
\end{equation}
\end{lemma}
\begin{proof}
Any nonzero eigenvalue of \(K_P^{(0)}\) is an eigenvalue of \(K_P\), so the corresponding \(t\) is magic.
Fix a magic \(t\) and put \(d=d_P(t)\).
We first count the common zeros of the two components of any nonzero mode \(u\) at \(\rho=\chi\).
By Section~\ref{sec:bundle-criterion}, \(u=f s\) as in \eqref{eq:bloch-factor}, with \(f\) meromorphic of Bloch phase \(\chi\). The protected state \(s\) has \(d\) common zeros counted with multiplicity by \eqref{eq:common-zero-multiplicity}.
The constant Bloch phases make \(f'/f\) periodic. Integrating it around a cell with no zeros or poles on the boundary shows that \(f\) has as many zeros as poles, counted with multiplicity.
Since the poles cancel against zeros of \(s\), multiplication by \(f\) leaves the total order of the common zeros equal to \(d\).

A rotation-invariant solution must vanish at both \(A\) and \(-A\).
Indeed, \((\omega-1)A=\omega^2\), and neither layer multiplier at \(\pm\omega^2\) equals one.
Since the two sites are distinct modulo \(\Gamma\), we have \(d\ge2\).

\phantomsection\label{sec:zero-mode-line}\emph{Possible orders of vanishing at the origin.}
To prove the converse for \(d\ge2\), it suffices to find a mode nonzero at the origin \(O\).
Indeed, its rotation average \((u+\mathcal R u+\mathcal R^2u)/3\) has the same nonzero value there.
We determine the possible orders at \(O\) for all \(d\ge1\), since we will need them again in Section~\ref{sec:coincident-blocks}.

For each integer \(r\ge0\) let \(\mathcal Z_r\) be the subspace of modes vanishing to order at least \(r\) at \(O\).
Write \(s=z^m s_*\) near \(O\), with \(s_*(0)\ne0\).
By the local cancellation in Section~\ref{sec:bundle-criterion}, each \(u\) is a holomorphic scalar times the same smooth spinor \(s_*\).
Thus \(u\in\mathcal Z_r\) has the form \(u(z)=z^r(\mathbf a+o(1))\), with \(\mathbf a\in\C s_*(0)\).
The map \(u\mapsto\mathbf a\) has kernel \(\mathcal Z_{r+1}\). Thus the dimension drops by one if order \(r\) occurs and stays the same otherwise.
Since \(\dim\mathcal Z_0=d\) and \(\mathcal Z_{d+1}=0\), exactly \(d\) of the orders \(0,\ldots,d\) occur.

To see which order is missing, suppose a mode has order \(d-1\).
Rotation and parity preserve each \(\mathcal Z_r\), so at least one of the six block projections of this mode retains order \(d-1\).
This projected mode has exactly one common zero away from \(O\).
Its zero set is invariant under the combined symmetry \(z\mapsto-\omega z\), so the remaining zero must be fixed modulo \(\Gamma\).
This is impossible since \(-\omega-1=\omega^2\) is a lattice unit and the only fixed point is \(O\).
The possible orders are therefore
\[
 \mathcal V_d=\{0,1,\ldots,d\}\setminus\{d-1\}.
\]
For \(d\ge2\) order zero occurs, so the rotation average gives the required eigenvector.
\end{proof}

\emph{Infinitely many degenerate couplings.}
By \eqref{eq:rotation-test} it remains to find infinitely many distinct nonzero eigenvalues of \(K_P^{(0)}\).
Following finitely many eigenvalues of \(K_{P_0}^{(0)}\) under perturbation would give a neighborhood of \(P_0\) that could shrink as their number grows.
Instead, we detect infinitude through the coefficients of a single Fredholm determinant.

\begin{proposition}\label{prop:infinitely-many}
For a residual set of potentials \(P\) in \(\mathcal B\), each open quadrant contains infinitely many distinct magic couplings with \(d_P(t)\ge2\). For each fixed direction \(g\in\pertspace_{\varsigma,\R}\) this conclusion also holds at \(P=P_0+ug\) for all but countably many real \(u\) with \(P\in\mathcal B\).
\end{proposition}
\begin{proof}
On either shifted Fourier lattice of Section~\ref{sec:roots}, the singular values \(2/|\nu|\) of \(\Dbar^{-1}\) have summable fourth powers.
Since \(P_0\) is a finite Fourier sum satisfying \eqref{eq:sym}, both \(P_0\) and \(P=P_0+g\) belong to \(\pertspace_{\varsigma,\R}\). Cauchy--Schwarz gives \(\sum_\nu|\widehat P_\nu|\le\|P\|_{\varsigma}(\sum_\nu e^{-2\varsigma|\nu|})^{1/2}\), which bounds both entries of \(V_P\) uniformly.
Hence \(P\mapsto K_P^{(0)}\) is continuous and linear into the Schatten class \(\mathfrak S_4\).
By the Schatten product inequality, \(\mathcal A_P=(K_P^{(0)})^4\) is trace class, so we can use the ordinary Fredholm determinant~\cite[Sec.~3]{Bornemann},
\begin{equation}\label{eq:nonreal-determinant}
 \mathcal D_P(\zeta)=\det(I-\zeta\mathcal A_P)
 =\prod_j(1-\zeta\lambda_j^4)
 =\sum_{m=0}^\infty a_m(P)\zeta^m ,
\end{equation}
where the \(\lambda_j\) are the nonzero eigenvalues of \(K_P^{(0)}\), repeated with algebraic multiplicity.
Each has finite multiplicity and at most four distinct eigenvalues share a fourth power.
Thus \(\mathcal D_P\) is a polynomial exactly when there are only finitely many distinct nonzero eigenvalues.

Logarithmic differentiation near \(\zeta=0\) gives
\[
 a_0(P)=1,\qquad m a_m(P)=-\sum_{q=1}^m a_{m-q}(P)\tr(\mathcal A_P^q).
\]
By the Schatten product inequality each trace is a continuous homogeneous polynomial of degree \(4q\) in \(P\). Induction gives the same property for \(a_m\) with degree \(4m\).

By Lemmas~\ref{lem:quartets} and~\ref{lem:rotation-test}, \(\mathcal D_{P_0}\) has infinitely many zeros, so \(a_m(P_0)\ne0\) for infinitely many \(m\).
For each such \(m\), \(a_m(P_0+ug)\) is a polynomial in \(u\) nonzero at \(u=0\), with only finitely many real zeros.
Thus \(\{P\in\mathcal B:a_m(P)\ne0\}\) is open and dense. Indeed, for any \(P\in\mathcal B\) take \(g=P-P_0\) and let \(u\to1\) avoiding those zeros.

Intersecting these sets gives a residual set in \(\mathcal B\) and excludes at most countably many amplitudes along each fixed direction.
In either case \(\mathcal D_P\) has infinitely many nonzero coefficients. Hence \(K_P^{(0)}\) has infinitely many distinct nonzero eigenvalues, giving infinitely many degenerate couplings by \eqref{eq:rotation-test}.
Section~\ref{sec:frozen} and \eqref{eq:complex-symmetries} exclude real degeneracies throughout \(\mathcal B\).
Lemma~\ref{lem:quartets} then places infinitely many in each open quadrant.
\end{proof}

\subsection{Simplicity within each symmetry block}\label{sec:split-block}

Proposition~\ref{prop:infinitely-many} gives infinitely many couplings of geometric multiplicity at least two.
To bound the algebraic multiplicity from above, we first show that generically each symmetry block has only simple nonzero eigenvalues. Section~\ref{sec:coincident-blocks} then bounds the number of blocks sharing an eigenvalue.

\emph{Perturbing a finite set of eigenvalues.}
Fix \(P\in\mathcal B\) and finitely many disjoint disks in the \(\lambda\)-plane whose closures miss zero and whose boundaries avoid the spectrum of \(K_P\).
We vary \(P\) in a small open ball inside \(\mathcal B\) where the boundaries remain free of spectrum.
In particular, all perturbations preserve mirror symmetry.

On each block the Riesz projection \(\Pi\) for a disk is the integral of \((\lambda I-K_P)^{-1}/(2\pi\ii)\) around its boundary.
It selects the generalized eigenspaces in the disk.
The resolvent series makes \(\Pi\) real analytic in \(P\). Its rank is finite and locally constant, since projections differing by less than one in norm have the same rank.
Thus the total algebraic multiplicity in each disk is fixed, although an eigenvalue may split.

\emph{How the two entries of the potential contribute.}
The generic simplicity argument for independently variable entries~\cite[Lemma~7.2]{Deg} does not directly apply here, since \(Q(z,\tau)=P(-z,-\tau)\).
We show that the two entries contribute equally to the matrix element between a right and an adjoint eigenvector, and that some admissible perturbation makes it nonzero.

Fix a block \((j,\sigma)\) and nonzero eigenvectors \(\phi,\widetilde\phi\) of \(K_P,K_P^\dagger\) in this block with eigenvalues \(\lambda\ne0,\bar\lambda\), respectively.
Set \(t=-1/(k\lambda)\).
To express the perturbation in terms of zero modes, put
\[
 v=(\Dbar^{-1})^\dagger\widetilde\phi,\qquad
 u=(\ii\sY)^{-1}\overline v=(-\bar v_2,\bar v_1)^{\mathsf T}.
\]
Indeed, \(V_P^\dagger v=\bar\lambda\Dbar^\dagger v\) and \(\Dbar^\dagger=-\partial_z\) give \(\Dbar\overline v=ktV_P^{\mathsf T}\overline v\).
Since \(V_P^{\mathsf T}(\ii\sY)=-(\ii\sY)V_P\), we have \(D_{P,t}u=0\), just as for \(\phi\).

The map \(\widetilde\phi\mapsto u\) is antilinear and injective.
As \(\Dbar^{-1}\) lowers the rotation index and reverses parity, its adjoint sends \((j,\sigma)\) to \((j+1,-\sigma)\).
Conjugation negates the index and reverses parity again since \(\overline{\sY}=-\sY\).
The layer exchange restores the phases \((\chi,\chi^2)\), so \(u\) belongs to \((-j-1,\sigma)\), with indices taken modulo three.

Write a dot for the derivative along \(P+\varepsilon h\), with \(h\in\pertspace_{\varsigma,\R}\), and suppress \(\tau=\bar z\).
Since \(\dot K_P=\Dbar^{-1}\dot V_P\), the pairing, linear in its second entry, is
\begin{equation}\label{eq:pair}
 \begin{aligned}
 \langle\widetilde\phi,\dot K_P\phi\rangle
 &=\langle v,\dot V_P\phi\rangle\\
 &=\int_X\big[h(z)\phi_2(z)u_2(z)-h(-z)\phi_1(z)u_1(z)\big]\dd A(z)\\
 &=2\int_X h(z)\phi_2(z)u_2(z)\dd A(z).
 \end{aligned}
\end{equation}
Here \(\dd A\) is area measure on a moir\'e cell.
In the second term we changed \(z\) to \(-z\) and used \(\psi_1(-z)=-\ii\sigma\psi_2(z)\) for both \(\psi=\phi\) and \(\psi=u\).

\emph{Finding a perturbation with nonzero pairing.}
We first check that \(b=\phi_2u_2\) is nonzero in a punctured disk about \(O\).
For a mode \(\psi\) of order \(n\) in a block \((j,\sigma)\), the \hyperref[sec:zero-mode-line]{local form} in Section~\ref{sec:abundance} gives \(\psi(z)=z^n(\mathbf a+o(1))\) with \(\mathbf a\ne0\).
Rotation and parity imply
\[
 \omega^j=\omega^n,\qquad (-1)^n\sY\mathbf a=\sigma\mathbf a .
\]
Both entries of \(\mathbf a\) are nonzero, so \(\psi_2\) has the same order as \(\psi\). This applies to both \(\phi\) and \(u\).

The layer phases and rotation indices give \(b(z+\gamma)=\chi(\gamma)b(z)\) and \(b(\omega z)=\omega^{-1}b(z)\).
Thus \(\overline b\) has the translation and rotation laws of \(h\).
Approximate \(\overline b\) in \(L^2\) by finite Fourier sums on \((2k,0)+\Gamma^*\), projecting each onto rotation character \(\omega\) by averaging.
For each resulting sum \(H\), the reflection \(H^\#(z)=\overline{H(-\bar z)}\) preserves both laws.
Hence
\[
 H=h_1+\ii h_2,\qquad h_1=(H+H^\#)/2,\quad h_2=(H-H^\#)/(2\ii)
\]
with \(h_1,h_2\in\pertspace_{\varsigma,\R}\).
If \(\int_X h b\dd A=0\) for every admissible direction \(h\), then \(\int_X H b\dd A=0\) for each sum.
Passing to the limit gives \(\int_X|b|^2\dd A=0\), a contradiction. Thus some admissible \(h\) makes \eqref{eq:pair} nonzero.

\emph{Why a repetition cannot persist.}
A persistent repetition would instead force \eqref{eq:pair} to vanish for a fixed pair in every direction.
In any smaller open ball choose a potential maximizing the number of distinct eigenvalues of this block in the disks.
Their number is bounded by the sum of the Riesz ranks.
Isolate the distinct eigenvalues in smaller disjoint disks and shrink the ball about this potential.
The ranks stay fixed, and no eigenvalue can split since this would increase the number of distinct eigenvalues.

Suppose an eigenvalue has algebraic multiplicity \(m>1\). Since it is the only eigenvalue in its smaller disk, \(\lambda(P)=\tr(K_P\Pi)/m\) is real analytic, where \(\Pi\) is the Riesz projection for that disk.
On this block let \(N(P)=K_P-\lambda(P)I\).
Let \(\ell\le m\) be the maximum length of a Jordan chain for this eigenvalue as \(P\) varies in the ball. Then \(N^\ell\Pi=0\) throughout the ball. At a potential attaining \(\ell\), choose a fixed vector \(w\) such that
\[
 \phi(P)=N(P)^{\ell-1}\Pi(P)w\ne0 .
\]
This vector stays nonzero nearby and satisfies \(N(P)\phi(P)=0\).
Differentiating and pairing with any adjoint eigenvector \(\widetilde\phi\) eliminates \(N\dot\phi\) and gives
\[
 \langle\widetilde\phi,\dot K_P\phi\rangle
 =\dot\lambda\,\langle\widetilde\phi,\phi\rangle .
\]

If \(\ell\ge2\), then \(\phi\) lies in the range of \(N\) and is orthogonal to every adjoint eigenvector.
If \(\ell=1\), the eigenvalue is semisimple and its adjoint eigenspace has dimension \(m>1\), so we can again choose a nonzero \(\widetilde\phi\) orthogonal to \(\phi\).
For this fixed pair, \eqref{eq:pair} would vanish in every direction, contradicting the Fourier argument above.

Thus simplicity in the selected disks is dense for each block.
It is open because a simple eigenvalue can be isolated by a contour with Riesz rank one.
Intersecting the six open dense sets gives simultaneous simplicity in all blocks.

\subsection{When different blocks share an eigenvalue}\label{sec:coincident-blocks}

On the open dense set just obtained, a repeated eigenvalue in the selected disks must be shared by different blocks.
If the blocks continue to share it under perturbations, they must give the same derivative in every direction.
We use \eqref{eq:pair} to show that at most two blocks can do so.

\begin{proposition}\label{prop:generic-bound}
On a residual subset of \(\mathcal B\), every nonzero eigenvalue of \(K_P\) is semisimple with multiplicity at most two.
\end{proposition}
\begin{proof}
\emph{Equal derivatives give equal products.}
In any open ball where each block has simple eigenvalues in the selected disks, maximize the number of distinct eigenvalues of the full operator in those disks.
As in Section~\ref{sec:split-block}, isolate each in a smaller disk and shrink the ball.
The block ranks stay fixed and maximality prevents splitting. Thus in each smaller disk a fixed set of blocks contributes to a single eigenvalue \(\lambda(P)\).

Fix one such eigenvalue and put \(t=-1/(k\lambda)\).
Each participating block contributes one simple eigenvalue, so their direct sum is semisimple and the number of blocks is \(d=d_P(t)\).
In each block choose eigenvectors \(\phi_i,\widetilde\phi_i\) as in Section~\ref{sec:split-block}, normalized by \(\langle\widetilde\phi_i,\phi_i\rangle=1\).
Indeed, the range of \(K_P-\lambda I\) in this block is the orthogonal complement of the adjoint eigenspace by the Fredholm alternative. Orthogonality would therefore give a Jordan chain of length two.

The \(\phi_i\) form a basis of the eigenspace. Applying the injective antilinear map of Section~\ref{sec:split-block} to the \(d\) independent \(\widetilde\phi_i\) gives a second basis \(u_i\).
The derivative identity in that section and \eqref{eq:pair} give
\[
 \dot\lambda=2\int_X h\,\phi_{i,2}u_{i,2}\dd A,\qquad h\in\pertspace_{\varsigma,\R}.
\]
Here the second subscript denotes the layer. Since \(\dot\lambda\) is the same for all \(i\), the difference of any two products pairs to zero with every \(h\).
It obeys the same translation and rotation laws as \(b\) in Section~\ref{sec:split-block}. The Fourier argument there gives zero \(L^2\) norm for the difference, so the products agree everywhere by continuity.

\emph{Why a coincidence of three or more blocks cannot persist.}
Let \(n_i,n_i'\) be the orders of \(\phi_i,u_i\) at \(O\), respectively.
At a given order \(n\) all leading vectors \(\mathbf a\) lie on the same line \(\C s_*(0)\) by Section~\ref{sec:abundance}.
Thus \(\omega^j=\omega^n\) and \((-1)^n\sY\mathbf a=\sigma\mathbf a\) determine both symmetry labels.
Two symmetry eigenmodes of the same order therefore belong to the same block, where the eigenspace is one-dimensional.
Consequently each of our two bases realizes all \(d\) possible orders exactly once,
\begin{equation}\label{eq:allowed-coefficient-orders}
 \{n_i:1\le i\le d\}=\{n_i':1\le i\le d\}
 =\mathcal V_d=\{0,1,\ldots,d\}\setminus\{d-1\}.
\end{equation}
The second component has the same order as the spinor, so equality of the products makes \(n_i+n_i'\) independent of \(i\).
If \(d\ge3\), the orders \(0\) and \(d\) in the first list force the common sum to be at most \(d\) and at least \(d\), respectively.
But then order \(1\) would need a partner of order \(d-1\), which is missing.
Thus \(d\le2\). For \(d=2\), however, the orders \(\mathcal V_2=\{0,2\}\) allow the common sum \(0+2=2+0\).

\emph{Removing the spectral cutoff.}
For each \(n\ge1\) require every eigenvalue with \(|\lambda|\ge1/n\) to be simple in each participating block and to have total algebraic multiplicity at most two.
By compactness these eigenvalues are finite in number. Choose \(0<r<1/n\) so that the rest of the spectrum lies in \(|\lambda|<r\), and isolate each selected eigenvalue in a disk with closure in \(|\lambda|>r\), keeping the disks disjoint.
Off the disks the resolvent is uniformly bounded on \(r\le|\lambda|\le\|K_P\|+1\), so no other eigenvalue can reach the cutoff under small perturbations.

The preceding argument on these disks gives density for this cutoff.
At a potential satisfying both conditions, each disk has total Riesz rank at most two and rank at most one per block.
These bounds persist, proving openness.
Intersecting the open dense sets over \(n\) gives the proposition.
\end{proof}

Intersecting the residual sets of Propositions~\ref{prop:infinitely-many} and~\ref{prop:generic-bound} proves Theorem~\ref{thm:generic}\ref{item:doubles}. Infinitely many couplings in each open quadrant then have geometric and algebraic multiplicity two.
The upper bound at \(P_0\) itself remains open.

\emph{Exact multiplicity along a generic direction.}
Proposition~\ref{prop:infinitely-many} gives the lower bound along every fixed direction, with at most countably many exceptional amplitudes.
To obtain the upper bound along a generic direction, we first impose it at nonzero rational amplitudes and then use analyticity in the amplitude.

\begin{corollary}[Perturbations along a generic direction]\label{cor:direction}
For a residual set of \(g\in\pertspace_{\varsigma,\R}\), the conclusion of Theorem~\ref{thm:generic}\ref{item:doubles} holds at \(P=P_0+ug\) for all but countably many real \(u\) with \(P\in\mathcal B\).
\end{corollary}
\begin{proof}
For each nonzero rational \(u\), \(g\mapsto P_0+ug\) maps the open set \(\{g:P_0+ug\in\mathcal B\}\) homeomorphically onto \(\mathcal B\).
Pull back the open dense sets for all cutoffs in Proposition~\ref{prop:generic-bound}.
The excluded sets are nowhere dense in this domain and hence in the whole direction space, since the boundary of the domain has empty interior.
Excluding them for all nonzero rational \(u\) leaves a residual set of directions.

Fix such a direction and a cutoff \(1/n\).
Near each allowed amplitude choose disks as above. Take a small interval on which the boundaries avoid the spectrum and the disks contain every eigenvalue with \(|\lambda|\ge1/n\).
Choose \(m\) so large that the closed disks lie in \(|\lambda|>1/m\).
At a nonzero rational amplitude in the interval, both conditions for the finer cutoff \(1/m\) thus hold throughout these disks.

For one disk let \(p\) be the characteristic polynomial of \(K_P\) restricted to the range of its Riesz projection.
Its coefficients and those of the block polynomials are real analytic in \(u\), since traces of powers determine them.
The block discriminants vanish at repetitions within a block. For roots of multiplicity at least three in \(p\), consider
\[
 B_c(p)=\prod_{p(\lambda)=0}\bigl(p'(\lambda)+c\,p''(\lambda)\bigr),
\]
counting roots with multiplicity. By symmetry in the roots, \(B_c(p)\) is polynomial in the coefficients of the monic polynomial \(p\).
A root of multiplicity at least three forces \(B_c(p)=0\) for every \(c\).
At the chosen rational amplitude, \(p'\) and \(p''\) never vanish together at a root, so each root excludes at most one \(c\).
For each disk fix a \(c\) giving \(B_c(p)\ne0\) at that amplitude.

Multiply these factors and the discriminants of all block polynomials of degree at least two.
The product is real analytic and nonzero at the chosen rational amplitude.
Every failure of either condition at the original cutoff is among its isolated zeros.
A countable cover by such intervals, followed by the union over \(n\), gives at most countably many exceptional amplitudes.
Adding the exceptions from Proposition~\ref{prop:infinitely-many} proves the corollary.
\end{proof}

Thus along a generic direction we obtain infinitely many double magic couplings in each open quadrant. Along an arbitrary fixed direction we still obtain infinitely many with \(d_P(t)\ge2\). Both statements allow at most countably many exceptional amplitudes.

\appendix
\section{The possible common zero of a protected state}\label{app:site}
We prove the \hyperref[sec:analytic-geometric]{geometric claim} in Section~\ref{sec:frozen} for real \(t\) and all sufficiently small admissible perturbations of \(P_0\). The goal is to show that a protected state can have a common zero only at \(-A\) modulo \(\Gamma\), and that this zero must be simple in space. The argument adapts the energy identity and the relation between three lattice translates in the note
\href{https://math.berkeley.edu/~zworski/TBG.pdf}{\emph{The 3/2 law in TBG}}
(Secs.~2.3, 3.1, 4.1 and Appendix~A), shared with us by Maciej Zworski. We use a constant vector in the two determinants and apply the minimum principle on one triangular sector of a moiré cell.

Take \(t\ge0\), since \(J\) carries solutions at \(t\) to solutions at \(-t\). Choose the mirror normalization of Section~\ref{sec:frozen}. Write \(\mathcal T_0\) for the closed triangle with vertices \(0,z_\pm=-1/2\pm\ii a/2\), and \(I=-1/2+\ii[-\sqrt3/2,\sqrt3/2]\).

Our strategy is to construct a holomorphic function with positive real part in the sector, in which each common zero of \(s\) occurs at least twice. Positivity rules out interior zeros and restricts the possible orders at the boundary. To keep the denominator of this function away from zero, we use a quadratic form that is nondecreasing along the transfer. Its monotonicity follows from the two signs
\[
 R_+(z,x):=\re(\omega P(z,-x))\ge0,\qquad
 R_-(z,x):=\re(\omega^2 Q(z,-x))\ge0
 \quad(z\in\mathcal T_0\cup I,\ 0\le x\le1).
\]

\emph{The three-wave signs.}
For \(P_0\), conjugating \(z\) interchanges \(R_+\) and \(R_-\). Set \(c=\pi/3,\ \lambda=\sqrt3\). On \(z=\omega\ii y\), \(0\le y\le a\), put \(u=cx,\ v=\pi y/\lambda\), so \(0\le u,v\le c\). Expanding the waves and putting \(L=\cos(2c-2u-v)\) gives
\[
 \begin{aligned}
 a_+ := e^{-v/\lambda}R_+ &=L+e^{\lambda(u-v)}\cos(2c-u)+e^{-\lambda u}\cos(u+v),\\
 a_- := e^{v/\lambda}R_- &=L+e^{\lambda(v-u)}\cos u+e^{\lambda u}\cos(2c-u-v).
 \end{aligned}
\]
At \(v=0\) both equal \(\re(3\omega\sum_{j\ge0}(-2\ii u)^{3j+2}/(3j+2)!)\ge2u^2\). Indeed the first term contributes \(3u^2\), and the absolute tail is at most \(6u^2(k^3/60)/(1-k^3/336)\le u^2\).
For \(u\le c/2\) the middle term in \(a_+\) is nonpositive. Since \(e^{\lambda v}\cos v\) increases on \([0,c]\), we have \(e^{-\lambda v}\le\cos v\). Using this inequality there and \(e^{\lambda v}\ge\cos v\) in \(a_-\) yields
\[
 \begin{aligned}
 a_+ &\ge 2u^2\cos v+
 [\sin(2c-2u)-e^{-\lambda u}\sin u]\sin v
 \ge 2u^2\cos v+\tfrac{\lambda-1}{2}\sin v\quad (u\le c/2),\\
 a_- &\ge 2u^2\cos v+
 [\sin(2c-2u)+e^{\lambda u}\sin(2c-u)]\sin v
 \ge 2u^2\cos v+\tfrac{\lambda}{2}\sin v\quad (0\le u\le c).
 \end{aligned}
\]
For \(u\ge c/2\), \(L\ge1/2\) and the last two terms of \(a_+\) have nonnegative sum since \(\cos(u+v)\ge-\cos(2c-u)\) and \(2u\ge v\). This proves \(R_\pm\gtrsim |z|+x^2\) on both sloping sides.

On \(z=-1/2+\ii y\in I\) put \(u=c(x-1/2)\), \(v=-\pi y/\lambda\), \(\gamma=c+v\). Directly,
\[
 R_+=e^{2v/\lambda}\cos(2u)+2e^{-v/\lambda}
 \big(\cosh(\lambda u)\cos u\cos\gamma+\sinh(\lambda u)\sin u\sin\gamma\big).
\]
Here \(|u|\le\pi/6\), \(-\pi/6\le\gamma\le5\pi/6\). The parenthesis is nonnegative for \(0\le\gamma\le\pi/2\), and positive for \(\gamma<0\) since \(|\tan u\tan\gamma|\le1/3\). For \(\gamma>\pi/2\),
\(2e^{-\lambda v}\sin(v-\pi/6)\le e^{-\pi/\lambda}\) by maximization at \(v=\pi/3\).
Thus \(e^{-2v/\lambda}R_+\ge1/2-e^{-\pi/\lambda}\cosh(\lambda\pi/6)>0\).
This proves strict positivity on \(I\). The minimum principle applied to \(R_\pm-c_0(x^2-\re z)\) for small \(c_0>0\) proves \(R_\pm\gtrsim |z|+x^2\) throughout \(\mathcal T_0\).

\emph{Persistence under perturbation.} The lower bound vanishes at \(z=x=0\), so a uniform absolute bound on the perturbation alone would lose the sign there. Rotation forces the perturbation to vanish to the required order. All arguments here satisfy \(|z+x|\le1\) by convexity. Fourier Cauchy--Schwarz in the norm of Section~\ref{sec:model-count} therefore bounds all fixed derivatives of \(g=P-P_0\) on a neighborhood of these arguments and their negatives by \(C\|g\|_{\varsigma}\). Rotation gives \(g(0,0)=\partial_\tau g(0,0)=0\), so
\(|g(\pm z,\mp x)|\le C\|g\|_{\varsigma}(|z|+x^2)\).
This proves both signs in a single neighborhood independent of \(t\).

\emph{The two determinants.}
The first determinant below detects a component of the transferred state. The second will serve as the denominator. Let \(H(z)=T_z(0,\bar z)s(z)\), \(M_z(x)=T_z(-x,0)\), \(e=(1,\ii)^{\mathsf T}/2\), and put
\[
 G(z)=2\ii\det(e,H(z)),\qquad
 d(z)=2e^{\ii\pi/3}\det(M_z(1)e,U_1^{-1}e).
\]
By Lemma~\ref{lem:freeze} and symmetry, \(H\) is holomorphic, \(H(z+1)=U_1M_z(1)H(z)\), \(G(\omega z)=G(z)\), and \(G(-\bar z)=\overline{G(z)}\). For \(\mathcal J=\left(\begin{smallmatrix}0&\omega^2\\ \omega&0\end{smallmatrix}\right)\) and \(u(x)=M_z(x)e\), the equation \(u'=kt V_P(z,-x)u\) gives
\[
 (u^{\dagger}\mathcal J u)'=2kt(R_-|u_1|^2+R_+|u_2|^2)\ge0 .
\]
The quadratic form takes the values \(\sqrt3/4\) and \(-\sqrt3/4\) on \(e\) and \(U_1^{-1}e\), respectively. Thus \(M_z(1)e\) cannot be parallel to \(U_1^{-1}e\), and \(d\ne0\) on \(\mathcal T_0\cup I\).
On \(I\), \(z+1=-\bar z\) gives \(V_P(z,x-1)=\mathcal J V_P(z,-x)^{\dagger}\mathcal J\).
Thus \(u(1-x)^{\dagger}\mathcal J u(x)\) is constant, and \(d(z)=2e^{\dagger}\mathcal J u(1)=2u(1/2)^{\dagger}\mathcal J u(1/2)>0\).

\emph{A positive real part.}
The translation law makes both \(G(z)\) and \(G(z+1)\) vanish at a common zero of the state. To exploit this doubling of the order, consider the holomorphic quotient
\[
 \mathcal A(z)=e^{-\ii\pi/3}G(z)G(z+1)/d(z)
\]
on a neighborhood of \(\mathcal T_0\). On its vertical edge \(\re \mathcal A=|G(z)|^2/(2d(z))\ge0\). These data are positive somewhere. Otherwise \(G\) vanishes identically by continuation on a neighborhood of the closed unit disk. Vanishing of both \(G(z)\) and \(G(z+1)\) would then force \(H(z)=0\) by \(d(z)\ne0\), contradicting the choice of \(s\).

On each sloping edge we compare three translates. Take \(0<y<a\) and set \((z_0,\eta)=(\ii y,\omega)\) on the lower edge and \((-\ii y,\omega^2)\) on the upper edge.
Write \(z=\eta z_0,\ z_1=z_0+\bar\eta\in I,\ z_2=z_1+1=z_0-\eta=-\bar z_1\).
At \(z_0\) set \(u_{z_0+\ell}=T_{z_0}(0,-\bar\ell)U_\ell^{-1}e\) for \(\ell=0,\bar\eta,-\eta\).
Then \(G(z_0+\ell)=2\ii\chi(\ell)\det(u_{z_0+\ell},H(z_0))\). The three paired determinants are
\[
 2\det(u_{z_0},u_{z_1})=e^{-\ii\pi/3}d(z),\qquad
 2\det(u_{z_2},u_{z_0})=e^{\ii\pi/3}\overline{d(z)},\qquad
 2\det(u_{z_1},u_{z_2})=-d(z_1).
\]
For the first rotate \((z_0,-\eta x)\) to \((z,-x)\). The second follows from \(u_{z_2}=J\overline{u_{z_1}}\), \(u_{z_0}=J\overline{u_{z_0}}\).
For the third translate \((z_0,-\eta-x)\) to \((z_1,-x)\), multiplying the determinant by \(\chi(\bar\eta)=\omega\). Pair the identity
\(\det(u_{z_1},u_{z_2})u_{z_0}+\det(u_{z_2},u_{z_0})u_{z_1}+\det(u_{z_0},u_{z_1})u_{z_2}=0\)
with \(H(z_0)\) by taking determinants. Since \(G(z_0)\) is real, \(G(z_2)=\overline{G(z_1)}\) and \(z+1=\eta z_1\), this gives
\[
 d(z_1)G(z_0)=2\re\!\left(e^{-\ii\pi/3}\overline{d(z)}G(z_1)\right),
 \qquad \re \mathcal A(z)=\frac{d(z_1)G(z_0)^2}{2|d(z)|^2}\ge0 .
\]
The minimum principle yields \(\re \mathcal A>0\) in the open triangle.

\emph{Counting common zeros.}
A common zero of \(s\) of order \(m\) gives a zero of \(\mathcal A\) of order \(n\ge2m\), so it must lie on the boundary. At a point of interior angle \(\alpha\), the leading Taylor term has nonnegative real part along every inward ray, hence \(n\alpha\le\pi\). This excludes the open edges (\(\alpha=\pi\)) and allows only simple zeros of \(s\) at the vertices (\(\alpha=\pi/3\)). At \(0\), rotation invariance of \(H\) forces the order to be a multiple of three. At \(A\), a simple zero would give \(s(A+h)=hv+O(|h|^2)\) with \(v\ne0\). Since \(\omega A=A+\omega^2\), one would have \(v=\omega U_{\omega^2}v\), impossible. This excludes \(z_-=\omega A\), leaving \(z_+=-A+\omega\).
Rotations and \(z\mapsto-\bar z\) carry the triangle onto the six sectors of a fundamental hexagon and preserve the class of \(-A\).
Since \(s_2(\pm A)=0\) by symmetry and \(s_1(A)\ne0\), a common zero occurs exactly when \(F(t)=s_1(-A)/s_1(A)\) vanishes. By \eqref{eq:common-zero}, this gives one zero mode per chiral block at every momentum.

\interlinepenalty=10000\relax
\hypersetup{allcolors=red}
\bibliography{reference}